\documentclass[aps,prb,longbibliography,showpacs,floatfix,superscriptaddress,twocolumn,10pt]{revtex4-2}

\usepackage[english]{babel}
\usepackage{blindtext}
\usepackage{amsmath,amsfonts,amssymb}
\usepackage{graphicx}
\usepackage{times}
\usepackage{color}

\usepackage{subfigure}
\usepackage{indentfirst}
\usepackage{setspace}
\usepackage{bm}% bold math

\usepackage[colorlinks,linkcolor=blue,anchorcolor=blue,citecolor=green]{hyperref}
\usepackage[utf8]{inputenc}
\usepackage{MnSymbol}
\usepackage{CJKutf8}
\usepackage{subfiles}

\DeclareMathOperator{\Tr}{Tr}

\graphicspath{{fig}}

\allowdisplaybreaks

\makeatother

\begin{document}

	\title{Scaling properties of measurement-induced phase transitions in one-dimensional free Majorana systems}
	\author{Bo Fan (\begin{CJK*}{UTF8}{gbsn}范波\end{CJK*}) }
	\affiliation{\mbox{Institute for Quantum Materials and Technologies, Karlsruhe Institute of Technology, 76131 Karlsruhe, Germany}}
	\affiliation{\mbox{Institut f\"ur Theorie der Kondensierten Materie, Karlsruhe Institute of Technology, 76131 Karlsruhe, Germany}}
	\author{Igor Poboiko}
	\affiliation{\mbox{Institute for Quantum Materials and Technologies, Karlsruhe Institute of Technology, 76131 Karlsruhe, Germany}}
	\affiliation{\mbox{Institut f\"ur Theorie der Kondensierten Materie, Karlsruhe Institute of Technology, 76131 Karlsruhe, Germany}}
	\author{Alexander D. Mirlin}
	\affiliation{\mbox{Institute for Quantum Materials and Technologies, Karlsruhe Institute of Technology, 76131 Karlsruhe, Germany}}
	\affiliation{\mbox{Institut f\"ur Theorie der Kondensierten Materie, Karlsruhe Institute of Technology, 76131 Karlsruhe, Germany}}
	
	\vspace{0.2cm}
	\date{\today}
	\vspace{0.3cm}
	
	\begin{abstract}
We explore the measurement-induced phase transitions (MIPTs) in a Majorana-chain model involving unitary evolution with a nearest-neighbor coupling $J$ and  monitoring implemented via a quantum state diffusion protocol. The numerically obtained phase diagram and scaling of observables are consistent with analytical predictions using the mapping to the nonlinear sigma model (NLSM) theory.  For $J\ne 0$, the problem belongs to symmetry class DIII and exhibits ``metal-insulator'' transitions between a phase with the half-chain entanglement entropy growing as $\ln^2 L$ (where $L$ is the chain length), and two topologically distinct area-law phases. In the measurement-only limit ($J=0$), the model is in symmetry class D, and there is a direct transition between the topologically distinct localized phases. This transition bears similarity with the conventional (class-A) quantum-Hall transition in two-dimensional (2D) disordered systems. Performing numerical simulations for system lengths up to $L=2048$, we determine scaling properties at these MIPTs, including the critical exponents $\nu$ of the correlation (localization) length and the multifractal spectra characterizing fluctuations of the two-point correlation function. We find $\nu \simeq 1.80$ for the quantum-Hall-like transition in class D and $\nu \simeq 2.4$ for the MIPT in class DIII. They are substantially larger than corresponding 2D Anderson-transition exponents, which demonstrates a difference in universality classes, with an increase in $\nu$ from the $R\to 0$ replica limit for Anderson transitions to the $R\to 1$ replica limit for MIPTs. 
Further, we study fluctuations of the mutual information of two disjoint subsystems, which exhibit scale invariance at MIPTs, scaling related to Kardar-Parisi-Zhang physics in the localized phases, and behavior akin to universal conductance fluctuations in the delocalized phase.

	\end{abstract}
	
	\maketitle
	\tableofcontents

	\section{Introduction}

    Measurements play a fundamental role in quantum mechanics and can profoundly alter the dynamics of quantum many-body systems, driving new types of physics. 
	Repeated projective measurements or continuous monitoring, competing with unitary dynamics, can drive measurement-induced phase transitions (MIPTs) between distinct dynamical phases characterized by different entanglement scaling behavior of the dynamic steady state as the measurement rate or strength increases \cite{Li2018a,Skinner2019a,Li2019a}. MIPTs have opened a new direction in the study of nonequilibrium quantum systems, as they differ fundamentally from the conventional quantum phase transitions \cite{Sachdev2011}, which are characterized by the properties of the ground state or the equilibrium ensemble. Instead, MIPTs are intrinsically dynamical and are associated with the dynamics of individual quantum trajectories generated by particular sequences of measurement outcomes.

    The early progress in this field has focused largely on interacting quantum circuits
\cite{Li2018a,Skinner2019a,Li2019a,Choi2020a,carisch2023,hamazaki2026introduction,Bao2020a,Jian2020a,Bao2020a,Zabalo2020a,Iaconis2020a,Turkeshi2020a,zhang2020c,Szyniszewski2020,nahum2021a,Agrawal2022,Barratt2022,Halpern2023,Fisher2023} and provided also experimental evidences of MIPTs \cite{arute2019quantum,daley2022practical,Noel2022a,Koh2022}. At the same time, the exponential growth of the underlying Hilbert space severely constrains numerical simulations \cite{Li2019a,Skinner2019a,Szyniszewski2020,poboiko2024}, making systematic computational studies of finite-size scaling and reliable determination of critical exponents of different universality classes of these transitions highly demanding.

    More recently, another class of monitored systems---that of non-interacting many-body fermion systems---attracted a great deal of attention
\cite{cao2019a,Coppola2022,alberton2021a,Jian2022,szyniszewski2023,fava2023,Kells2023,poboiko2023,Jian2023,poboiko2023a,chahine2024,schiro2024,fava2024,poboiko2025measurement,poboiko2025,poboiko2025measurement,garcia2025,pan2025topological,xiao2026symmetry,bhuiyan2026free,garcia2026b}. These systems, which show very rich physics including the MIPTs, at the same time provide a particularly useful setting to overcome the above computational limitations. When both the unitary dynamics and the measurements preserve fermionic Gaussianity throughout the evolution, the full many-body state can be completely characterized by the correlation matrix whose dimension grows only linearly with the real-space system volume. The computational tractability has made monitored free fermions an important platform for investigating the scaling and universality classes of MIPTs. 

Field theories of monitored free-fermion systems are replica nonlinear sigma models (NLSMs), which provides a link \cite{Jian2022,poboiko2023,Jian2023,fava2023} to theories of disordered systems and Anderson localization \cite{evers08}. 
More specifically, this analytical description establishes an analogy between the measurement-induced physics of $d$-dimensional systems and the physics of the Anderson localization problem in $d+1$ dimensions, with the additional dimension originating from time.
This connection allows one to extend the tenfold Altland-Zirnbauer (AZ) classification  \cite{altland1997nonstandard,schnyder2008classification} to monitored systems \cite{Jian2022,xiao2026symmetry,bhuiyan2026free}. A central question  that then arises is what are universal properties of the MIPTs of various symmetry classes, including possible transitions between topologically distinct phases. For Anderson transitions in disordered systems, the corresponding critical phenomena reveal very rich physics \cite{evers08} that has been extensively studied for various universality classes (determined by spatial dimensionality, symmetry, and topology). This includes, in particular, scaling properties around the transition points \cite{Ohtsuki2014,slevin2016,wang2021,Wang2021multicriticality} as well as multifractality of wavefunctions at criticality \cite{Mirlin2000multifractality,Mildenberger2002dimensionality,Mirlin2003wavefunction,Obuse2007multifractality,Evers2008multifractality,Obuse2008boundary,Obuse2010confromal,Puschmann2021quartic}.

For the case of complex free fermions under local density monitoring, the problem belongs to the symmetry class AIII or BDI  \cite{poboiko2023, fava2024}. A mapping to the NLSM with its subsequent renormalization group analysis yields then the following results.
For $d=1$ spatial dimensionality, the system  is found to be in the area-law phase (in the limit of large spatial scale, $L \to \infty$) for any monitoring rate $\gamma > 0$ \cite{poboiko2023, fava2024}. For $d > 1$, an MIPT emerges, which separates the ``localized'' (area-law) phase from the ``delocalized'' phase with the entanglement entropy scaling as $S(L) \propto L^{d-1} \ln L$ \cite{poboiko2023a, chahine2024}. As pointed out above, the MIPT bears analogy with an Anderson transition in $d+1$ dimensions. It should be emphasized, however, that the analogy here does not mean equivalence, since the replica limit $R\to 1$ characterizing the NLSM field theories for MIPT is distinct from the $R \to 0$ limit characteristic for Anderson transitions. 
For $d=2$, the critical exponent $\nu$ of the correlation (localization) length at the MIPT of symmetry class BDI was determined numerically by several approaches to be $\nu \simeq 1.3 - 1.4$ \cite{poboiko2023a,garcia2025,poboiko2026quantum}.
The papers \cite{poboiko2023,poboiko2023a,poboiko2025} also emphasized physically insightful analogies between charge correlations and  entanglement in monitored systems and transport observables in disordered systems. Further, scale invariance of distributions of various observables and multifractal scaling properties of the correlation function at the MIPT point were demonstrated \cite{poboiko2025}. 
 
For several symmetry classes, the free-fermion MIPTs are possible already for $d=1$, in analogy with Anderson transitions in two-dimensional systems. This includes, in particular, the classes DIII and D that can be realized in models of monitored Majorana fermions \cite{fava2023,Jian2022,Jian2023,Kells2023,pan2025topological,oshima2025topology}. 
(We note by passing that it was found in
Refs.~\cite{bhuiyan2026free,xiao2026symmetry} that the realization of MIPTs in the remaining six symmetry classes---i.e., all except AIII, BDI, DIII, and D---requires a protocol with an additional postselection.)
In the case of class DIII, the NLSM analysis for $d=1$ predicts  an entangled phase characterized by the $\ln^2 L$ scaling of the entanglement entropy that separates two area-law phases \cite{fava2023}, as also confirmed by numerical simulations. Furthermore, these two area-law phases are topologically distinct
\cite{fava2023,Kells2023,pan2025topological,oshima2025topology,xiao2026symmetry}, representing counterparts of  class-DIII $\mathbb{Z}_2$ topological-insulator phases in two dimensions. In the measurement-only limit, which realizes class D, no entangled phase was found, with a direct MIPT between two topologically distinct area-law phases \cite{Kells2023,fava2023}.
It is also worth mentioning that 
Ref.~\cite{wang2025decoherence} demonstrated an equivalence between
the class-D MIPT and the decoherence-induced mixed state transition in $d+1$ dimensions. Furthermore, a recent study \cite{yang2026decoding} established a duality between the problem of decoding coherent errors in toric codes on square and honeycomb lattices and that of monitored Majorana dynamics in 1+1 space-time dimensions. 

Monitored Majorana systems have thus emerged as a versatile platform for investigation of MIPTs and associated topology and criticality in $d=1$ spatial dimensionality. This calls for a systematic study of scaling properties at and across the MIPTs in monitored Majorana chains, including averages of various observables describing quantum correlations and quantum information as well as their fluctuations. In the present work, we address this problem within a model of Majorana chain with constant, time-independent hopping $J$, subjected to continuous monitoring  implemented via the quantum state diffusion protocol. The monitoring strengths are in general different for odd and even bonds, which allows us to study various phases and MIPTs in class DIII (for $J\ne 0$) and in class D (for $J=0$). 

Our key results can be summarized as follows. First, we carry out an analytical study of the considered model by mapping it to an NLSM. Second, we perform the numerical scaling analysis of the entanglement entropy and of the mutual information. This allows us to determine critical points for various values of $J$ (and thus the phase diagram) as well as the values of the correlation-length critical exponents $\nu$ for both classes DIII and D. Third, we characterize mesoscopic fluctuations of the correlation function and of the mutual information across the MIPTs in both symmetry classes. In particular, at criticality, we demonstrate multifractality of the correlation function and determine the corresponding spectra of anomalous dimensions (and, correspondingly, singularity spectra) for MIPTs of both classes DIII and D. The numerically obtained fluctuations of mutual information at the transitions and in localized and delocalized phases are also consistent with analytical expectations and bear  analogy with the conductance distributions across Anderson transitions in disordered systems.  
The rest of the paper is organized as follows.  In Sec.~\ref{sec:model}, we introduce the monitored Majorana model studied in this work  and describe the numerical approaches. Section \ref{sec:theory} contains  the analytical study of the model, including the replicated Keldysh path-integral formulation, the symmetry analysis, the derivation of the NLSM effective field theory, and the analysis of its implications for the phase diagram and scaling properties.  
In Sec.~\ref{sec:numerical}, we present our numerical results. They include the scaling analysis, with the resulting phase diagram and the values of the critical exponent $\nu$, the multifractality analysis at the MIPT points, and the investigation of mesoscopic fluctuations across the transitions. Whenever applicable, we perform a comparison of the numerical results with analytical predictions. 
We also compare, whenever possible, with previous numerical results obtained for different models of the same symmetry class, which serves as verification of the universality of MIPT.  Finally, in Sec.~\ref{sec:summary}, we summarize the results of this work and discuss directions of future research. Some technical details of our analytical calculations and numerical simulations are presented in appendices.

\section{Model and observables}
    \label{sec:model}

\subsection{Microscopic model and its numerical implementation}
\label{sec:implementation}
	
	We consider a one-dimensional chain of $L$ Majorana fermions $\hat{\gamma}_j$, with $j = 1,2,\dots,L$. The unitary dynamics is governed by the Hamiltonian:
	\begin{equation}
		\hat{H} = J\sum_{j=1}^{L} i \hat{\gamma}_j\hat{\gamma}_{j+1},
        \label{eq:Hamiltonian}
	\end{equation}
	where $J$ is a real coupling constant, and $\hat{\gamma}_j$ are Majorana operators that satisfy 
    $\{\hat{\gamma}_i, \hat{\gamma}_j\} = 2\delta_{ij}$ and $\hat{\gamma}_j^\dagger = \hat{\gamma}_j$. Unless otherwise specified, we impose periodic boundary conditions $\hat{\gamma}_{L+1} \equiv \hat{\gamma}_{1}$.

    An equivalent description of the same model, that is convenient for numerical implementation, can be obtained by transforming to the complex fermions via
	\begin{equation}
		\hat{\gamma}_{2n-1} = \hat{c}_n + \hat{c}_n^\dagger, \quad
		\hat{\gamma}_{2n} = -i (\hat{c}_n - \hat{c}_n^\dagger).
	\end{equation}
	where $n = 1, \dots, N$ and $N = L/2$. 
    The Hamiltonian then acquires the Kitaev-chain form:
	\begin{equation}
		\begin{aligned}
			\hat{H}_{\text{Kitaev}} 
			= \sum_{n=1}^{N} \Big[
			&- J (\hat{c}_n^\dagger \hat{c}_{n+1} + \hat{c}_n \hat{c}_{n+1} + \text{h.c.})\\
			&- 2J \left(\hat{c}_n^\dagger \hat{c}_n - \frac{1}{2}\right)
			\Big].
		\end{aligned}
		\label{eq.H_kitaev}
	\end{equation}

	In addition to unitary evolution, the system is subject to continuous weak measurements of the parities for neighboring Majorana pairs $\hat{{\cal O}}_j = i \hat{\gamma}_j \hat{\gamma}_{j+1}$.	We distinguish between odd and even bonds:
	\begin{equation}
\begin{aligned}
\hat{{\cal O}}_{2n-1} & = i \hat{\gamma}_{2n-1}\hat{\gamma}_{2n}=2\hat{c}^{\dagger}_{n}\hat{c}_{n}-1 \,,\\
\hat{{\cal O}}_{2n} & = i \hat{\gamma}_{2n}\hat{\gamma}_{2n+1}=\left(\hat{c}_{n}-\hat{c}^{\dagger}_{n}\right)\left(\hat{c}_{n+1}+\hat{c}^{\dagger}_{n+1}\right).
\end{aligned}
\label{eq:Measurements}
\end{equation}
	
	The measurement protocol is implemented via quantum state diffusion (QSD), where the stochastic evolution of the wavefunction $|\psi_t\rangle$ is given by the stochastic Schr{\"o}dinger equation \cite{gisin1992quantum,cao2019a,fava2023}:
	\begin{equation}
    \begin{aligned}
		d|\psi_t\rangle =
		\Big[
		&- i \hat{H} dt
		+ \sum_j d\xi_j (  \hat{{\cal O}}_j - \langle \hat{{\cal O}}_j \rangle_t)\\
		&- \frac{1}{2} \sum_j \Gamma_j (\hat{{\cal O}}_j - \langle \hat{{\cal O}}_j \rangle_t)^2 dt
		\Big] |\psi_t\rangle.
	\end{aligned} \label{eq:stochastic}
    \end{equation}
	Here $\Gamma_j$ are the measurement rates and $d\xi_j$ are independent Wiener increments satisfying
	\begin{equation}
		\mathbb{E}[d\xi_j] = 0, \quad
		\mathbb{E}[d\xi_i d\xi_j] = \Gamma_j \delta_{ij} dt,
	\end{equation}
    and $\left\langle \hat{{\cal O}}_j\right\rangle_t = \left\langle \psi_t \middle| \hat{{\cal O}}_j \middle| \psi_t \right\rangle$.
	
\begin{figure}
		\centering
		\includegraphics[height=4.5cm]{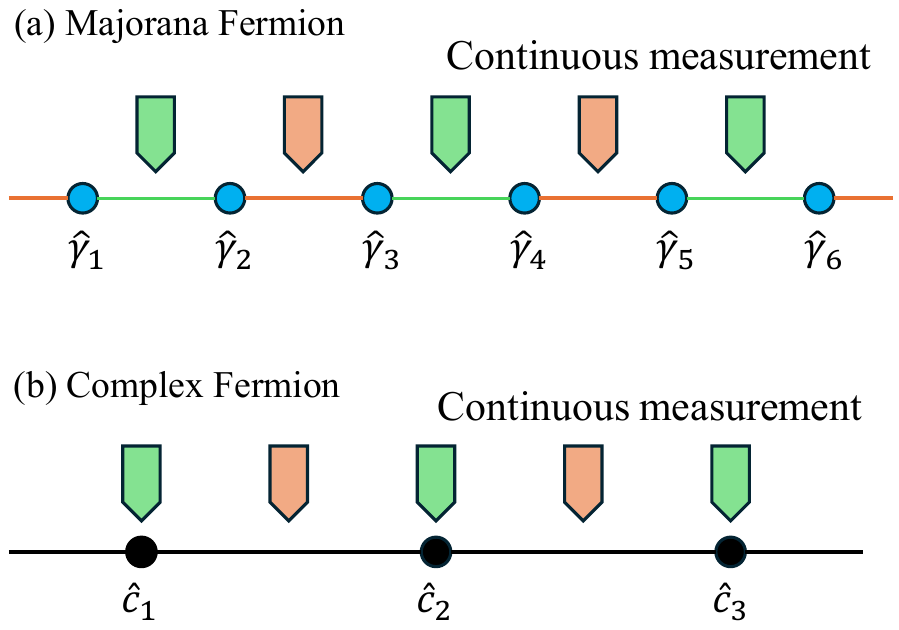}
		\caption{Sketch of the monitored Majorana chain and its effective complex-fermion description. (a) Majorana chain subject to continuous measurement. The green (orange) probes denote the measurement of the odd (even) Majorana bonds. (b) Under the canonical transformation, the model maps onto a chain of $N = L/2$ complex fermions. The odd-bond measurement becomes on-site parity measurement $\hat{{\cal O}}_{2n-1}=2 \hat{c}_n^\dagger \hat{c}_n - 1$ (green probes), while the even-bond measurement becomes the intersite measurement $\hat{{\cal O}}_{2n} = \hat{c}_n \hat{c}_{n+1} + \hat{c}_n \hat{c}_{n+1}^\dagger - \hat{c}_n^\dagger \hat{c}_{n+1} - \hat{c}_n^\dagger \hat{c}_{n+1}^\dagger$ (orange probes). 
        }\label{Fig:sketch}
	\end{figure}

	We introduce a parameter $\mu \in [0,1]$ to tune the relative measurement strength between the odd and even bonds:
	\begin{equation}
		\Gamma_o := \Gamma_{2n-1}  = \tanh^{-1}(\mu), \quad
		\Gamma_e := \Gamma_{2n}  = \tanh^{-1}(1 - \mu).
        \label{eq:Gamma}
	\end{equation}
	In the limit $\mu \rightarrow 0$, we have $\Gamma_{e} \rightarrow \infty$ and $\Gamma_{o}=0$, i.e., the even bonds are measured with an infinite rate, while the odd bonds are not measured at all. This corresponds to the Zeno limit for even bonds. 
    In the opposite limit, $\mu \rightarrow 1$, we have $\Gamma_{o} \to \infty$ and $\Gamma_{e}=0$, i.e., the Zeno limit for odd bonds. 
	A sketch of the monitored Majorana chain with the corresponding complex-fermion description is shown in Fig.~\ref{Fig:sketch}.
	
	It is worth mentioning differences between our microscopic model and the monitored Majorana random quantum circuit model studied in Ref.~\cite{fava2023}. Specifically, the unitary dynamics in Ref.~\cite{fava2023}
    was  effectively governed by a time-dependent random Hamiltonian and the measurement strength remained finite. In contrast, we consider here a static, non-random, translation-invariant Hamiltonian. Also, the parameter $\mu$ in our setting allows the effective measurement strength to become arbitrarily large at $\mu \to 0$ and $\mu \to 1$, thereby providing access to the Zeno limits.

%%%%%%%%%%%%%%%%%%%
    %%%%%%%%%%%%%%%%%%%%%%

Crucially, all the terms in Eq.~\eqref{eq:stochastic} are quadratic with respect to fermion operators (owing to the Gaussianity of $\hat{H}$ and $\hat{\cal O}_j$, and the identity $\hat{\cal O}^2_j = 1$).
As a consequence, the many-body state $|\psi_t\rangle$
of the system retains its Gaussian character throughout the evolution. We can therefore represent $|\psi_t\rangle$ in terms of single-particle (Bogoliubov) modes. This permits an efficient computational modeling of the evolution of rather large systems, avoiding the numerical complexity related to the exponential growth of the many-body Hilbert space with $L$. 
Details of the computational approach for the implementation of the evolution of the system (which largely follows Refs.~\cite{turkeshi2021,fava2023,Kells2023})  are presented in Appendix \ref{app:implementation}.

\subsection{Physical observables}
\label{sec:observables}

    Here we define key observables characterizing a state of the Majorana chain that are studied in this work. We explore average values of these observables and their fluctuations over the ensemble of quantum trajectories.

    We characterize the state by the correlation matrix $D$, which has the following block structure in the Nambu space:
    \begin{equation}
		D_{ij}  = \begin{pmatrix}
		    \langle \hat{c}_i^\dagger \hat{c}_j\rangle &  \langle \hat{c}_i^\dagger \hat{c}_j^\dagger \rangle \\
            \langle \hat{c}_i \hat{c}_j\rangle &  \langle \hat{c}_i \hat{c}_j^\dagger\rangle 
		\end{pmatrix}.
    \end{equation}
	For a subsystem $X$, we extract the reduced correlation matrix $D_X$ as the corresponding block of $D$.
    The entanglement entropy is then computed through
	\begin{equation}
		S_X = - \sum_{i}^{\ell_X} ( \lambda_i \ln(\lambda_i) + (1 - \lambda_i) \ln(1 - \lambda_i) ), \label{eq.Sx}
	\end{equation}
	where  $\{\lambda_i, 1-\lambda_i \}_{i=1,...,\ell_X}$ are the eigenvalues of $D_X$.
In particular, we study the half-chain entanglement entropy $S_A$, where $A$ is half of the chain.

Another very useful quantum-information observable that we consider below is the mutual information between two subsystems. Specifically, we divide the system into four subsystems $a, b, c, d$ of equal lengths $L/4$, and then compute the mutual information between two disjoint regions $a$ and $c$:
	\begin{equation}
		\mathcal{I}_{ac} = S_a + S_c - S_{a \cup c}. \label{eq.Iac}
	\end{equation}
    
    Further, the Majorana correlation matrix is defined as
	\begin{equation}
		G_{ij} = \langle i \hat{\gamma}_i \hat{\gamma}_j \rangle. \label{eq.G_ij}
	\end{equation}
	The Majorana correlation matrix $G$ is related to the Nambu correlation matrix $D$ via $G = i R^* D R^T$, with $2N\times2N$ matrix $R$ defined as:
	\begin{equation}
		R=\begin{pmatrix}\mathbb{I}_{N}\otimes\begin{pmatrix}1\\
-i
\end{pmatrix}, & \mathbb{I}_{N}\otimes\begin{pmatrix}1\\
i
\end{pmatrix}\end{pmatrix}
		\label{eq.mat_R}
    \end{equation}
    By using 
    $G_{ij}$, we define the correlation function 
  \begin{equation}
		C(r) = |G_{i,i+r}|^2 = \langle i \hat{\gamma}_i \hat{\gamma}_{i+r} \rangle^2, \qquad r>0. \label{eq.Cr}
	\end{equation}  
    This quantity provides a natural measure of Majorana pairing correlations and will be used below to characterize the spatial correlations across the measurement-induced phase diagram.

	For Gaussian states of complex fermions, the Klich-Levitov relation \cite{levitov2009} connects the entanglement entropy to the cumulants of the particle number fluctuation. 
    As discussed in  Appendix~\ref{app:Klich_Levitov},
    this relation can be generalized to Gaussian states of Majorana fermions. The generalized relation, which links the entanglement entropy to the cumulants of ``quasi-charge'' defined in Appendix~\ref{app:Klich_Levitov}, reads
    \begin{equation}
		S_X = \sum_{q=1}^{\infty} {\frac{\zeta(2q)}{2^{2q}}} C_X^{(2q)} = \frac{\pi^2}{24} C^{(2)}_X + \frac{\pi^4}{1440} C^{(4)}_X + \cdots . \label{eq.Klich_Levitov_S}
	\end{equation}
	Here $\zeta(2q)$ is the Riemann zeta function and $C_X^{(2q)}$ are cumulants of the quasi-charge. In particular, the second cumulant determining the leading-order term is given by
	\begin{equation}
		C^{(2)}_X = \sum_{i\in {X},j\notin {X}} |G_{ij}|^2. \label{eq.C2}
	\end{equation}
    
    For complex fermions,
    it has been shown that the leading-order term proportional to the second cumulant provides a very good approximation to the entanglement entropy \cite{Burmistrov2017,poboiko2023,poboiko2023a,poboiko2025,garcia2025,fan2026entanglement}. We have checked that this approximation, 
    \begin{equation}
    S_X \approx \frac{\pi^2}{24} C^{(2)}_X \,,
    \label{eq:S-C2-approx}
    \end{equation}
    holds with a good numerical accuracy also for the Majorana-chain model, see Appendix~\ref{app:Klich_Levitov}.
    Similarly, the mutual information $\mathcal{I}_{ac}$, Eq.\eqref{eq.Iac}, is well approximated by the first term of the corresponding expansion proportional to the covariance $G_{ac}$ between the regions $a$ and $c$, 
	\begin{equation}
		\mathcal{I}_{ac} \approx  \frac{\pi^2}{12}G_{ac} \equiv  \frac{\pi^2}{12} \sum_{i\in {a},j\in {c}} |G_{ij}|^2. \label{eq.Gac}
	\end{equation}

	These quantities allow us to characterize different phases of the monitored Majorana chain and phase transitions between them. 
    For the numerical investigation, we have calculated an ensemble of quantum trajectories for each system size $L$, with the number of independent quantum trajectories being between 64 and $2\times 10^4$, depending on $L$. 
    To further improve the statistics, we additionally average over spatial shifts within each sample and over different time windows within the steady-state regime.

	\section{Analytical treatment} \label{sec:theory}

\subsection{Fermionic Keldysh path integral and symmetry analysis}
\label{sec:symmetries}

The theoretical description of the system is based on the fermionic Keldysh replicated path integral approach \cite{poboiko2023}. For a given quantum trajectory $\mathcal{T}$, we introduce a coherent state path integral representation for the non-normalized density matrix $\hat{D}_{{\cal T}}=\hat{S}_{{\cal T}}\hat{\rho}_{0}\hat{S}^{\dagger}_{\mathcal{T}}$, where $\hat{S}_{\mathcal{T}}$ is the non-unitary evolution operator including both the unitary component due to the Hamiltonian continuous evolution, and the Kraus operators corresponding to the measurements encoded in the quantum trajectory $\mathcal{T}$. The corresponding path integral then reads:
\begin{equation}
\hat{D}_{{\cal T}}=\int{\cal D}\chi\exp\left(\frac{i}{2}\int dt\,\chi^{T}(t){\cal L}_{\chi,{\cal T}}(t)\chi(t)\right),
\label{eq:Majorana:PathIntegral}
\end{equation}
with $\chi = (\chi_{+},\chi_{-})$ being the real Grassmann fields defined on the Keldysh contour, and the Lagrangian matrix having the standard form in the $2\times2$ Keldysh space:
\begin{equation}
{\cal L}_{{\chi,\cal T}}(t)=\begin{pmatrix}i\partial_t-H-iM_{{\cal T}}(t) & 0\\
0 & -i\partial_{t}+H-iM_{{\cal T}}(t)
\end{pmatrix}_{\text{K}}.
\label{eq:MajoranaLagrangian}
\end{equation}
Here 
\begin{equation}
M_{{\cal T}}(t)=\sum_{n}\xi_{n}(t)\,{\cal O}_{n}
\end{equation}
is a single-particle operator encoding the quantum trajectory, with $\xi_n(t)$ being random white noise $\left\langle \xi_{n}(t)\xi_{m}(t^{\prime})\right\rangle =\Gamma_{n}\delta_{nm}\delta(t-t^{\prime})$, and single-particle matrices $H$ and $\mathcal{O}_n$ corresponding to the Hamiltonian \eqref{eq:Hamiltonian} and measurement operators \eqref{eq:Measurements} via $\hat{H} = \hat{\gamma}_i H_{ij} \hat{\gamma}_j / 4$ and $\hat{\mathcal{O}}_n = \hat{\gamma}_i (\mathcal{O}_{n})_{ij} \hat{\gamma}_j / 4$. Both matrices are Hermitian and have particle-hole symmetry, $H = H^\dagger = -H^T$ and $\mathcal{O}_{n}=\mathcal{O}_{n}^{\dagger}=-\mathcal{O}_{n}^{T}$.

Since the matrix \eqref{eq:MajoranaLagrangian} is not Hermitian, one cannot directly apply to it the Altland-Zirnbauer classification of the disordered Hamiltonians. However, it can be made Hermitian by means of a simple transformation:
\begin{equation}
\chi=U\eta,\quad U=\frac{1}{\sqrt{2}}\begin{pmatrix}1 & i\\
i & 1
\end{pmatrix}_{\text{K}}.
\end{equation}
The quadratic action in terms of the $\eta$ fermions then acquires the following form:
\begin{equation}
    {\cal L}_{\eta}=U^{T}{\cal L}_{\chi}U=\begin{pmatrix}i\partial_{t}-H & M_{\mathcal{T}}(t)\\
M_{\mathcal{T}}(t) & -(i\partial_{t}-H)
\end{pmatrix}_{\text{K}},
\end{equation}
which is now manifestly Hermitian ${\cal L}^{\dagger}_{\eta}={\cal L}_{\eta}$, has a particle-hole symmetry ${\cal L}^{T}_{\eta}=-{\cal L}_{\eta}$, as well as chiral symmetry $\mathcal{C} = \tau_y$ with $\left\{ {\cal L}_{\eta},\mathcal{C}\right\} =0$. This implies that the system also has a time-reversal symmetry ${\cal T}=i\tau_{y}{\cal K}$ (with $\mathcal{K}$ being the complex conjugation operator) which squares to ${\cal T}^2 = -1$, rendering the corresponding Altland-Zirnbauer symmetry class to be that of the disordered system with the Hamiltonian class DIII.

There exists, however, a special scenario where the system hosts an additional chiral symmetry, such as $\Xi=(-1)^{n}\tau_{x}$ (where $n$ enumerates lattice sites). This scenario is realized when $\left[(-1)^n, H\right] = \left\{(-1)^n, \mathcal{M}_{\mathcal{T}}(t)\right\} = 0$; for the model studied in the present paper, this is exactly the case in the measurement-only limit, $J = 0$. Two chiral symmetries imply the presence of a conventional unitary symmetry $\mathcal{S} = -i \Xi {\cal C}$, which commutes with the Lagrangian $\left[\mathcal{S}, \mathcal{L}_{\eta}\right] = 0$, so that the system is split into two blocks corresponding to the eigenvalues $\mathcal{S} = \pm 1$. 
The Altland-Zirnbauer classification then has to be applied to each of the blocks separately. Since $\mathcal{T} S \mathcal{T}^{-1} = -\mathcal{S}$, the time-reversal symmetry interchanges these two blocks; thus, it is absent within each block. As a consequence, the only symmetry that remains within each block is the particle-hole symmetry $\mathcal{P} = \mathcal{K}$ which squares to unity, rendering the symmetry class to be D.

\subsection{Nonlinear sigma-model}
\label{sec:NLSM}

To incorporate the Born's rule probabilities of the quantum trajectories $P_{\cal T} = \Tr \hat{D}_{\cal T}$, and to calculate the quantities that are non-linear in the density matrix, we utilize the standard replica trick, in which we consider $R$ replicas of the matrix $\hat{D}_{\cal T}$, and, in the end, take the replica limit 
\begin{equation}
R \to 1,
\end{equation}
see Refs.~\cite{Jian2023,poboiko2023,fava2023}. 
The Lagrangian of the replicated theory is then invariant with respect to continuous rotations 
of fermion fields in the combined Keldysh-replica space that are compatible with the symmetries described in Sec.~\ref{sec:symmetries}, which gives rise to the Goldstone modes. 
The long-wavelength theory that describes these Goldstone modes 
and their coupling is a NLSM.
Its detailed derivation, which 
follows the conventional route involving the Hubbard-Stratonovich transformation with the subsequent gradient expansion is presented in Appendix~\ref{app:NLSM}. 

In the generic case with the unitary evolution present (class DIII), the relevant modes live on the special orthogonal group, $O(x,t) \in \mathrm{SO}(R)$, corresponding to rotations in the replica space. The NLSM action takes then the form
\begin{equation}
{\cal L}_{\text{DIII}}=\frac{1}{4}\Tr\left(D_{t}\partial_{t}O^{T}\partial_{t}O+D_{x}\partial_{x}O^{T}\partial_{x}O\right),
\label{eq:action:DIII}
\end{equation}
with the following microscopic values of the temporal and spatial diffusion coefficients:
\begin{align}
D_{t}&=\frac{1}{16(\Gamma_{e}+\Gamma_{o})},
\label{eq:Dt}\\
D_{x}&=\Gamma_{e}+\Gamma_{o}+\frac{J^{2}}{\Gamma_{e}+\Gamma_{o}}\notag\\
&-\frac{2(\Gamma_{e}-\Gamma_{o})^{2}}{\Gamma_{e}+\Gamma_{o} + \sqrt{4J^{2}+\left(\Gamma_{e}+\Gamma_{o}\right)^{2}}}.
\label{eq:Dx}
\end{align}

When the unitary evolution is absent ($J=0$; class D), the symmetry is enhanced and the relevant Goldstone modes live on the coset space $Q(x,t) \in \mathrm{SO}(2R) / \mathrm{U}(R)$, corresponding to rotations involving both Keldysh and the replica spaces. Furthermore, the 
NLSM target space has then a non-trivial second homotopy group,
\begin{equation}
\pi_2(\mathrm{SO}(2R) / \mathrm{U}(R)) = \mathbb{Z},
\label{eq:pi_2-class_D}
\end{equation}
which allows for the topological $\theta$-term on this manifold, and the action takes the form
\begin{equation}
{\cal L}_{\text{D}}=\frac{1}{8}\Tr\left(D_{t}\left(\partial_{t}Q\right)^{2}+D_{x}\left(\partial_{x}Q\right)^{2}+\frac{\theta}{2 \pi} Q\partial_{t}Q\partial_{x}Q\right).
\label{eq:action:D}
\end{equation}
Here, $D_t$ is given by Eq.~\eqref{eq:Dt}, $D_x$ is given by  Eq.~\eqref{eq:Dx} at $J = 0$, 
\begin{equation}
D_x = \frac{4\Gamma_e\Gamma_o}{\Gamma_e + \Gamma_o}\,,
\label{eq:Dx-classD}
\end{equation}
and the $\theta$-angle is given by
\begin{equation}
\theta = 2 \pi \frac{\Gamma_o}{\Gamma_e + \Gamma_o}\,.
\label{eq:theta}
\end{equation}

Upon suitable rescaling of coordinates, the action can be made isotropic in space-time, making manifest the dimensionless coupling constant
\begin{equation}
g = \sqrt{D_t D_x}
\label{eq:g}
\end{equation}
that governs the dynamics. The coupling $g$ is a counterpart of the dimensionless conductivity (or, equivalently, dimensionless conductance) in the theory of transport and Anderson localization in 2D disordered systems. In the case of class D, the second coupling (topological angle) $\theta$ is a counterpart of the Hall conductivity. We also note that, for class D, the couplings $g=\sqrt{\Gamma_e\Gamma_o}/2(\Gamma_e + \Gamma_o)$ and $\theta$, Eq.~\eqref{eq:theta}, satisfy the semicircle relation 
\begin{equation}
\left(\frac{\theta}{2\pi}- \frac{1}{2}\right)^2 + (2g)^2 = \frac{1}{4}\,.
\label{eq:semicircle}
\end{equation}

It is worth mentioning that 
the above calculation of the ``conductivity'' $g$ (which should be understood as a bare coupling as discussed below, see Sec.~\ref{sec:RG}) is, strictly speaking, parametrically controlled when $g \gg 1$, i.e., $J \gg \Gamma_e + \Gamma_o$. In this limit, we get $g \simeq J / 4(\Gamma_e + \Gamma_o)$. For smaller $J$, when the above formulas give $g$ of order unity, they should be viewed as an estimate of the bare coupling.

\subsection{Observables and boundary conditions}

The nonlinear sigma model, Eqs.~(\ref{eq:action:DIII}) and (\ref{eq:action:D}), is defined in the time interval, $t \in (t_i,t_f)$, where the monitored dynamics is implemented.
This implies that we start from some initial state at time $t = t_i$, then evolve the system up to $t=t_f$, and finally evaluate the observables at time $t = t_f$. 
As we are interested in the steady-state limit in this paper, we can take $t_i \to -\infty$ and put $t_f = 0$. The NLSM theory then has to be supplied with the boundary conditions for 
$O$-matrix (in class DIII) or $Q$-matrix (in class D) at $t = t_f$.
These boundary conditions depend on the observables we are interested in, and are discussed in detail in Appendix~\ref{app:boundary}.

We start with the ``quasi-charge'' full counting statistics. To define it, we consider a replica of our Majorana chain, which is described by the operators $\hat{\gamma}^\prime_n$, and introduce a charge-like operator $\hat{n}_n = (1 + i \hat{\gamma}_n \hat{\gamma}_n^\prime)/2$. This construction allows us to define the generalized full counting statistics for this ``quasi-charge'':
\begin{align}
Z_{\text{FCS}}[\lambda]&:=\overline{\prod^{M}_{r=1}\left\langle \exp\left(i\sum_{n}\lambda^{(r)}_{n}\left(\hat{n}_{n}-\frac{1}{2}\right)\right)\right\rangle }\label{eq:FCS:def}\\
&=e^{-i \Tr \lambda / 2}\overline{\prod^{M}_{r=1}\det\left(1+ iG/2-\exp(i \lambda^{(r)})iG/2\right)},
\end{align}
For the specific choice of sources
\begin{align}
\lambda^{(1,\dots,M-1)}_{n}&=\lambda\,I_{X}(n),\\
\lambda^{(M)}_{n}&=-(M-1)\lambda\,I_{X}(n),
\end{align}
with the indicator function $I_X(n) = 1$ for $n \in X$ and zero elsewhere, it yields
\begin{equation}
Z^{(M)}_{\text{FCS}}(\lambda)=\overline{\left\langle e^{i\lambda\hat{N}_{X}}\right\rangle ^{M-1}\left\langle e^{-i\lambda(M-1)\hat{N}_{X}}\right\rangle },
\end{equation}
and then the standard full counting statistics is given by:
\begin{align}
\chi(\lambda)&:=\overline{\ln\left\langle e^{i\lambda\left(\hat{N}_{X}-\left\langle \hat{N}_{X}\right\rangle \right)}\right\rangle }=\sum^{\infty}_{q=1}\frac{(i\lambda)^{q}}{q!}\tilde{C}^{(q)}_{X}\\
&=\lim_{M\to1}\frac{\partial}{\partial M}\ln Z^{(M)}_{\text{FCS}}(\lambda),
\end{align}
with $\tilde{C}_X^{(q)} = C_X^{(q)} / 2^q$.

To calculate this quantity analytically, we introduce a ``twist'' matrix in a replica space:
\begin{equation}
{\cal T}[\lambda]=\bigoplus^{M}_{r=1}\begin{pmatrix}\cos\lambda^{(r)} & \sin\lambda^{(r)}\\
-\sin\lambda^{(r)} & \cos\lambda^{(r)}
\end{pmatrix}\oplus\mathbb{I}_{R-2M}.
\label{eq:TwistMatrix}
\end{equation}
The full counting statistics then corresponds to the partition function of the NLSM with the following boundary conditions:
\begin{align}
\text{class DIII:}\quad O(x,t=0)&={\cal T}[\lambda(x)],
\label{eq:BC:DIII}\\
\text{class D:}\quad Q(x,t=0)&=\begin{pmatrix}0 & -i{\cal T}[\lambda(x)]\\
i{\cal T}^T[\lambda(x)] & 0
\end{pmatrix}.
\label{eq:BC:D}
\end{align}

To calculate the $M$-th purity $\gamma^{(M)}_{X}=\overline{\Tr\left(\hat{\rho}^{M}_{X}\right)}$, we need to cyclically couple $M$ replicas of the Keldysh contour, which yields another twist matrix (which is shown here as an example for $M=3$), cf. Refs.~\cite{fava2023,poboiko2024}:
\begin{equation}
\mathcal{T}_{M}=\begin{pmatrix}0 & -1 & 0\\
0 & 0 & -1\\
1 & 0 & 0
\end{pmatrix}_{M\times M}\oplus\mathbb{I}_{R-M} \,.
\label{eq:TwistMatrix:ent}
\end{equation}
The resulting NLSM boundary conditions have the same form as given by Eqs.~(\ref{eq:BC:D}) and (\ref{eq:BC:DIII}), with the twist matrix \eqref{eq:TwistMatrix:ent} inside the region $x \in X$ and identity matrix elsewhere. 

Having derived how the source fields enter the field theory, we can proceed to the calculation of the correlation functions. The quasi-charge correlation function, defined as
\begin{equation}
\tilde{\cal C}(x,y)=\overline{\left\langle \hat{n}_{x}\hat{n}_{y}\right\rangle }-1/4=\frac{1}{2}\delta_{xy}-\frac{1}{4}\overline{\left|G_{xy}\right|^{2}},
\end{equation}
then translates to the boundary correlation function of the temporal NLSM currents,
\begin{multline}
\tilde{\cal C}(x,y)=\lim_{t,t^{\prime}\to-0}\Bigg(D_{t}\delta(x-y)\delta(t-t^{\prime})\\-D^{2}_{t}\left\langle {\cal J}^{ab}_{t}(x,t){\cal J}^{ab}_{t}(y,t^{\prime})\right\rangle \Bigg),
\label{eq:ChargeCorr:current}
\end{multline}
with
\begin{equation}
{\cal J}_{t}=\begin{cases}
\partial_{t}OO^{T}, & \text{class DIII},\\
\partial_{t}QQ, & \text{class D}.
\end{cases}
\label{eq:Cxy-NLSM-corr-func}
\end{equation}
In class DIII, labels $a,b$ correspond to two arbitrary distinct replicas, whereas in class D, they additionally carry the ``+'' Keldysh label. No summation over $a,b$ is performed in Eq.~\eqref{eq:ChargeCorr:current}.

\subsection{Quasiclassical approximation}
\label{sec:qiasiclassical}

For large conductivity, $g \gg 1$, the partition function  can be calculated in the leading order by using the quasiclassical approximation.
Furthermore, in class D, the solution to the equations of motion has the block-off-diagonal form in the Keldysh space and can be parametrized by the same orthogonal matrix $O$ as in class DIII. Upon such parametrization, the action in class D exactly reduces to the action in class DIII, implying the equivalence of the semiclassical results in both symmetry classes (provided the coupling constant $g$ has the same value).
 The solution for the matrix $O$ can be parametrized by $M$ real fields $\phi_r(x)$ as $O(x)=\exp\left(i\sum_{r}\left(\sigma_{y}\right)_{2r-1,2r}\phi_{r}(x)\right)$, with the Pauli matrix $\sigma_y$ acting on replicas $(2r-1,2r)$. The quasiclassical action then takes the form
\begin{equation}
{\cal L}_{\text{DIII}}=\frac{1}{2}\sum_{r=1}^{M}\left(D_{t}(\partial_{t}\phi_{r})^{2}+D_{x}(\partial_{x}\phi_{r})^{2}\right),
\end{equation}
with the boundary conditions $\phi_r(x,0) = \lambda^{(r)}(x)$. Thus, it is sufficient to solve the Laplace equation for $\phi_r(x,t)$; the solution can be expressed using the Green's function for the half-plane,
\begin{equation}
\phi_{r}(x,t)=-D_{t}\lim_{t^{\prime}\to-0}\int dx^{\prime}\partial_{t^{\prime}}G(x-x^{\prime},t,t^{\prime})\lambda^{(r)}(x^{\prime}),
\end{equation}
with the Green's function
\begin{equation}
G(x,t,t^{\prime})=\int\frac{d\omega dq}{(2\pi)^2}\frac{e^{iqx}\left(e^{i\omega(t-t^{\prime})}-e^{i\omega(t+t^{\prime})}\right)}{D_{t}\omega^{2}+D_{x}q^{2}}.
\end{equation}
The resulting action then reads:
\begin{equation}
\ln Z_{\text{FCS}}[\lambda]=-\frac{1}{2}\sum_{r}\int dxdx^{\prime}\lambda^{(r)}(x)\tilde{\cal C}(x-x^{\prime})\lambda^{(r)}(x^{\prime}),
\label{eq:FCS}
\end{equation}
with the quasi-charge correlation function
\begin{multline}
\tilde{\cal C}(x-x^{\prime})=\lim_{t,t^{\prime} \to -0}\Bigg(D_{t}\delta(t-t^{\prime})\delta(x-x^{\prime})\\-D^{2}_{t}\partial_{t}\partial_{t^{\prime}}G(x-x^{\prime},t,t^{\prime})\Bigg)
\end{multline}
(cf. Eq.~\eqref{eq:ChargeCorr:current}), which yields:
\begin{equation}
\tilde{\cal C}(q)=g|q|,\quad \tilde{\cal C}(r) = -g / \pi \tilde{r}^2,
\label{eq:C-tilde-result-semicl}
\end{equation}
and
\begin{equation}
C(r)=-4\tilde{\cal C}(r)=4g/\pi \tilde{r}^{2},
\end{equation}
with $\tilde{r} = (L/\pi) \sin(\pi r/L)$.

The counting statistics, Eq.~\eqref{eq:FCS}, is quadratic in $\lambda$, implying that, in the quasiclassical (large-$g$) approximation, higher cumulants are absent.  Thus, higher cumulants are suppressed by additional powers of $1/g$, which in particular implies that the approximation \eqref{eq:S-C2-approx} is parametrically justified.
The second cumulant of quasi-charge and the entropy for the half-system $A$ can then be easily obtained from the correlation function, yielding:
\begin{equation}
C^{(2)}_{A}(L)\approx\frac{8g}{\pi}\ln\frac{L}{\ell_{0}},\qquad S_A(L)\approx\frac{\pi g}{3}\ln\frac{L}{\ell_{0}}.  
\label{eq:CA2-SA-quasicl}
\end{equation}
The quasiclassical results for the quasi-charge covariance and the mutual information for the geometry discussed in Sec.~\ref{sec:observables} also follow directly from the correlation function \eqref{eq:C-tilde-result-semicl}, which yields
\begin{equation}
\label{eq:Gac_Iac_quasicl}
G_{ac}\approx\frac{4\ln2}{\pi}g\,,\qquad{\cal I}_{ac}\approx\frac{\pi\ln2}{3}g\,.
\end{equation}

\subsection{Renormalization group}
\label{sec:RG}

The value of the coupling constant $g$ given by Eqs.~(\ref{eq:Dt}), (\ref{eq:Dx}), and (\ref{eq:g}) should be understood as its ``bare'' value defined at the ultraviolet scale of the order of the mean-free path, $g(\ell \sim \ell_0) \equiv g_0$.
This value changes 
when one considers the system 
on larger length scales due to coupling between Goldstone modes (which is neglected in the quasiclassical approximation).
This process is conventionally described by the renormalization group (RG) technique.

We start our discussion with class DIII, where the one-loop RG equation for the scale-dependent coupling constant $g(\ell)$ takes the form:
\begin{equation}
\frac{dg}{d\ln\ell}=\frac{2-R}{4\pi} + O(g^{-1})\qquad(\text{class DIII}),
\label{eq:RG-DIII}
\end{equation}
see Refs.~\cite{HikamiRG,wegner1989,evers08,fava2023}.
This RG equation implies that, if the bare value of the coupling constant is sufficiently large, the system flows (for $R < 2$) to the weak-coupling stable fixed point $g \to \infty$, a phenomenon known in the context of Anderson-localization physics as anti-localization. Integration of this equation  yields (for $R \to 1$, which is the replica limit relevant in the case of the measurement-induced dynamics)
\begin{equation}
g(\ell)=g_0+\frac{1}{4\pi}\ln\frac{\ell}{\ell_{0}}.
\label{eq:RG-equation-DIII}
\end{equation}

The RG flow \eqref{eq:RG-equation-DIII}
renormalizes the values of the observables obtained in the previous section within the quasiclassical approximation (which discards the renormalization). 
In particular, the quasi-charge covariance and the mutual information for subsystems of the size $\sim L$ are determined by the renormalized value of the coupling at the scale $\ell \sim L$, yielding:
\begin{align}
G_{ac}(L)&\approx\frac{\ln2}{\pi^{2}}\ln\frac{L}{\ell_{0}}+\frac{4\ln2}{\pi}g_0 \,,
\label{eq:Gac-log}
\\[0.1cm]
{\cal I}_{ac}(L)&\approx\frac{\ln2}{12}\ln\frac{L}{\ell_{0}}+\frac{\pi\ln2}{3}g_0.
\label{eq:mutual-information:log}
\end{align}
Similarly, the quasi-charge correlation function is determined by the coupling $g(\ell)$ at length scales $\ell \sim \tilde{r}$, which yields:
\begin{equation}
C(r)=\frac{1}{\tilde{r}^{2}}\left(\frac{4g_0}{\pi}+\frac{1}{\pi^{2}}\ln\frac{\tilde{r}}{\ell_{0}}\right)
\label{eq:Cr:log}
\end{equation}
At sufficiently short length scales, $L \ll \ell_0\exp(4 \pi g_0)$, the term proportional to $\ln(L/\ell_0)$ 
in Eqs.~\eqref{eq:Gac-log} and 
\eqref{eq:mutual-information:log}
yields a small correction to the Gaussian value (proportional to $g_0$) obtained in 
Sec.~\ref{sec:qiasiclassical}.
On the other hand,
for $L \gg \ell_0\exp(4 \pi g_0)$, the $\ln L$ terms become dominant, thus yielding  the asymptotic scaling at $L\to \infty$. Note that this asymptotic $\ln L$ scaling is fully universal, i.e., its prefactor is independent of the microscopic parameters which determine the bare coupling $g_0$. The analogous statement applies also to the logarithmic term in Eq.~\eqref{eq:Cr:log}.

The quasi-charge covariance and the entanglement entropy are logarithmic already in the quasiclassical approximation, Eq.~\eqref{eq:CA2-SA-quasicl}, which is a manifestation of the fact that all intermediate length scales $\ell$ between  $\ell_0$ and $L$ contribute to their values. Taking into account the renormalization of $g(\ell)$, we obtain
\begin{align}
C^{(2)}_{A}(L)&\approx\frac{8}{\pi}\int^{\ln L}_{\ln\ell_{0}}g(\ell)d\left(\ln\ell\right)\approx\frac{8g_0}{\pi}\ln\frac{L}{\ell_{0}}+\frac{1}{\pi^{2}}\ln^{2}\frac{L}{\ell_{0}},
\label{eq:cumualnt:log}\\
S_{A}(L)&\approx\frac{\pi g_0}{3}\ln\frac{L}{\ell_{0}}+\frac{1}{24}\ln^{2}\frac{L}{\ell_{0}}\,.
\label{eq:entropy:log}
\end{align}
The result for the entropy $S_{A}(L)$ is in agreement \footnote{To compare our result \eqref{eq:entropy:log} with the corresponding formula in Ref.~\cite{fava2023}, one should take into account that (i) our bare conductance $g_0$ is related to the bare coupling $g_B$ of Ref.~\cite{fava2023} via $g_0 = 2/g_B^{\cite{fava2023}}$; (ii) the entropy in Ref.~\cite{fava2023} is calculated for open boundary conditions, i.e., for a single cut, while we consider periodic boundary conditions and thus two cuts, which gives an additional factor of two in $S_{A}(L)$.} with that obtained in Ref.~\cite{fava2023}.

The one-loop RG equation \eqref{eq:RG-DIII} is parametrically controlled for $g \gg 1$. If the bare coupling $g_0$ is sufficiently large, it will increase under RG, which implies that the system is in the ``metallic'' phase. On the other hand, for a small bare ``conductivity'' $g_0$, one expects that the localization will develop, with $g(\ell)$ vanishing exponentially with increasing $\ell$. In this connection, we note that $g_0 \ll 1$ in our model is obtained, according to Eqs.~(\ref{eq:Dt}), (\ref{eq:Dx}), and (\ref{eq:g}), when either $\Gamma_o \to \infty$ (i.e., $\mu \to 1$) or $\Gamma_e \to \infty$ (i.e., $\mu \to 0$). In the first case, the system is in the Zeno limit with respect to odd bonds, while, in the second case, it is in the Zeno limit with respect to even bonds. In both cases, this implies localization. These two cases are, however, distinct, which can be seen by considering the situation with open boundary conditions: for $\mu\to 0$, the Majorana states on sites $1$ and $L$ are not affected by measurements, while there are no such states for $\mu\to 1$. 
Thus, there are two topologically distinct localized phases that contain the axes $\mu=0$ and $\mu=1$, respectively. This conclusion is consistent with the existence of $\mathbb{Z}_2$ topological insulators in class DIII in two dimensions, which is related to the first homotopy group of the NLSM target space, 
\begin{equation}
\label{eq:pi_1_DIII}
\pi_1(\text{SO}(R))= \mathbb{Z}_2 \,.
\end{equation}

The phase diagram of the model in the $(\mu, J)$ plane thus should contain two localized phases, which realize the $\mathbb{Z}_2$ topology and are adjacent to the axes $\mu=0$ and $\mu=1$, respectively, and a delocalized phase in between. A controllable description of ``metal-insulator'' MIPTs between the delocalized phase and any of the localized phases does not exist since the field theory at $g \sim 1$ is not parametrically controlled. We restrict ourselves to a brief qualitative discussion of mechanisms driving the localization at sufficiently small $g$ within the NLSM framework. 
First of all, the beta function \eqref{eq:RG-DIII} contains contributions of higher loops that may contribute to the localization. 
Second, the homotopy group \eqref{eq:pi_1_DIII}
implies the existence of vortices of the NLSM field. 
It was shown in Ref.~\cite{koenig2012metal-insulator} (see also Ref.~\cite{Karcher2023AIII}) 
that such vortices govern the Anderson metal-insulator transition in 2D systems of chiral classes AIII, BDI, and CII (for which the first homotopy group of the NLSM manifold is $\mathbb{Z}$). For these symmetry classes, the perturbative beta function is zero to all orders, so that the localization is solely due to vortices. It was further pointed out in Ref.~\cite{koenig2012metal-insulator} that, in the classes AII and DIII, there will be $\mathbb{Z}_2$ vortices of the NLSM field that will contribute to Anderson localization. 
In Ref.~\cite{fu2012topology}, it was argued that these vortices are 
the key driving mechanism in the class AII. In Ref.~\cite{fava2023}, a related analysis was developed for class DIII with $R=2-\epsilon$ replicas, where $\epsilon \ll 1$. 

Third, it was found in the case of Anderson transitions (corresponding to the $R\to 0$ replica limit) that NLSM target manifolds for classes DIII and D are in general $\mathrm{O}(R)$ and $\mathrm{O}(2R)/\mathrm{U}(R)$, respectively, i.e., contain two disconnected parts. It was shown that this additional $\mathrm{O}(1) = \mathbb{Z}_2$ degree of freedom---which leads to existence of domain walls, i.e., ``jumps'' of the NLSM field between two disconnected components of the target space---is  crucial for the possibility of localization in classes D and DIII \cite{chalker2001thermal,gruzberg2013classification,altland2015topology}. 
Furthermore, Ref.~\cite{Karcher2022AII} demonstrated a strong violation of Weyl symmetry relations between generalized multifractality exponents at Anderson transitions of classes D and DIII, which is caused by these domain walls. 
Moreover, it was shown in Ref.~\cite{chalker2001thermal} that the class-D NLSM manifold is reduced to $\text{SO}(2R)/\text{U}(R)$ (i.e., the domain walls are ``switched off'') for a special type of disorder. It remains to be studied whether the 
NLSM target spaces for the physics of monitored systems of classes DIII and D may also be $\text{O}(R)$ and $\text{O}(2R)/\text{U}(R)$
[rather than $\text{SO}(R)$ and $\text{SO}(2R)/\text{U}(R)$], how this is influenced by the choice of the initial state and by the measurement protocol, and whether the associated domain walls play an important role for MIPTs. 

We now turn to the discussion of the RG flow in class D. In this case, the one-loop $\beta$-function for the coupling constant $g$ vanishes in the limit $R \to 1$, so that the dominant perturbative contribution is provided by the
two-loop term:
\begin{equation}
\frac{dg}{d\ln\ell}=-\frac{R-1}{2\pi}-\frac{R^{2}-3R+4}{8\pi^{2}g}+O(g^{-2})\underset{R\to1}{\approx}-\frac{1}{4\pi^{2}g} \,.
\label{eq:betag:D}
\end{equation}
The negative sign implies a localizing character of the RG flow. Thus, in the absence of the topological term---i.e., for the topological angle $\theta$ equal to zero or, more generally, to an integer multiple of $2\pi$---the system is in the localized phase at large $L$. In view of the topological character of the $\theta$-term, the coupling $\theta$ is not expected to be renormalized or to affect the renormalization of $g$ to any order of the perturbation theory. The situation here is remarkably similar to that known for the theory of the integer quantum Hall (IQH) effect (which belongs to the symmetry class A, with the 
NLSM manifold $\text{U}(2R)/\text{U}(R)\times \text{U}(R)$ and replica limit $R\to 0$), see
Refs.~\cite{levine1983electron,
khmelnitskii1983quantization,
prusiken1984on,
pruisken1985dilute,
huckestein1995scaling}. 
Specifically, the influence of $\theta$ on the renormalization of $g$ as well as the renormalization of $\theta$ itself should arise due to topologically non-trivial configurations of the NLSM field, the instantons. The resulting two-parameter RG flow in the $(g, \theta)$ plane is expected to be analogous to the Khmelnitskii-Pruisken flow diagram for the IQH effect in the $(\sigma_{xx}, \sigma_{xy})$ plane \cite{
khmelnitskii1983quantization,
pruisken1985dilute}. In particular, we expect attractive fixed points of RG at $g=0$ and $\theta= 2\pi n$ with $n\in \mathbb{Z}$, which correspond to topologically distinct localized phases in correspondence with the $\mathbb{Z}$ topology, Eq.~\eqref{eq:pi_2-class_D}. Each of these topological-insulator fixed points should have a basin of attraction given by $2\pi(n-1/2) < \theta < 2\pi(n+1/2)$. The attraction domains of the insulating fixed points are separated by critical lines $\theta = 2\pi(n+1/2)$ with $n\in \mathbb{Z}$, where the RG flow is towards the fixed points at $g = g_c$. These fixed points, attractive in $g$ direction and repulsive in $\theta$ direction, govern the MIPTs between the topologically distinct localized phases and bear analogy with the IQH transitions.

In the microscopic model considered in this paper, the topological angle $\theta$ varies monotonically between zero and $2\pi$ when $\mu$ changes between zero and unity. Thus, there is a single MIPT critical point at $\theta=\pi$ corresponding to $\mu=0.5$, which is a transition between the $n=0$ and $n=1$ localized phases. To realize further localized phases and transitions between them (as allowed by the $\mathbb{Z}$ topology of class D), 
one can consider a model built out of several appropriately coupled chains or, alternatively, a chain with longer-range hopping or measurements.

	\section{Numerical analysis} \label{sec:numerical}

    After having discussed the analytical formalism and predictions, we turn to the presentation of our numerical results.
	
	\subsection{Phase diagram} \label{sec:numerical_phase}
	
\begin{figure*}[t]
	\centering
	\includegraphics[height=5.25cm]{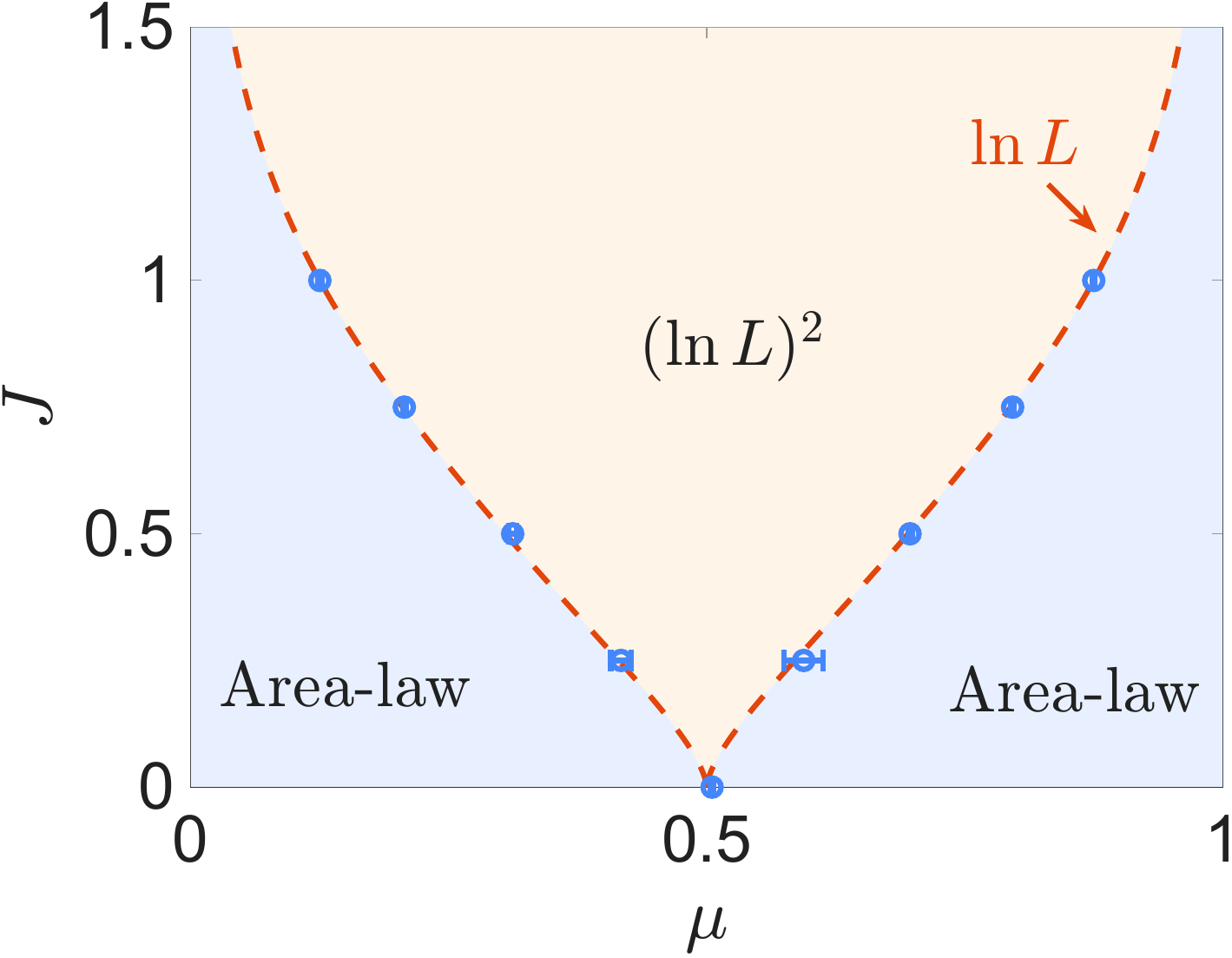} \hspace{0.2cm}
	\includegraphics[height=5.25cm]{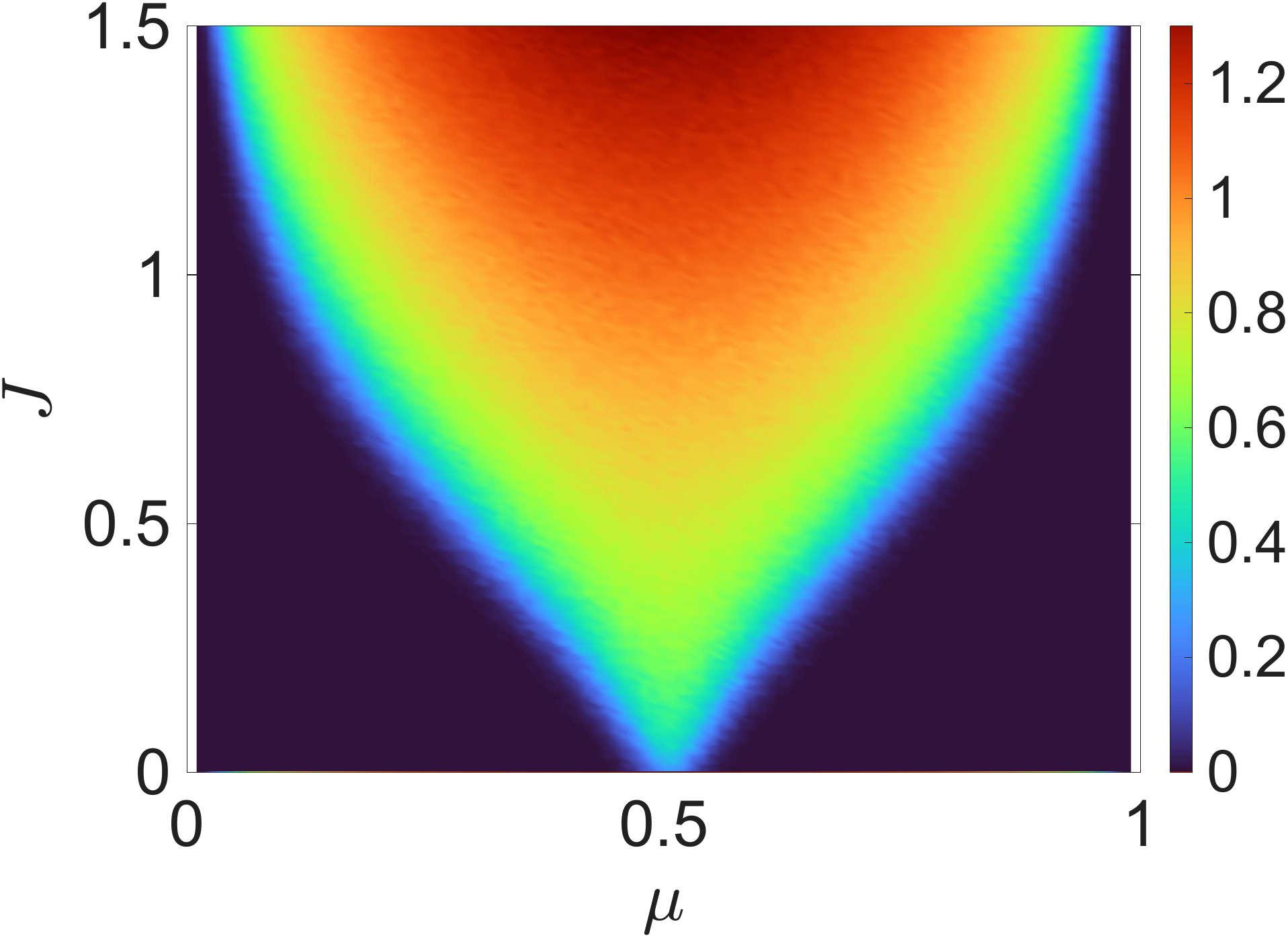}
	\caption{{\it Left:} Phase diagram of the monitored Majorana chain in the parameter plane $(\mu, J)$, where  $J$ is the coupling in the Majorana-chain Hamiltonian
		\eqref{eq:Hamiltonian}, while
		$\mu$ governs the measurement strength on odd and even bonds via 
		$\Gamma_{2n-1} = \tanh^{-1}(\mu)$ and $\Gamma_{2n} = \tanh^{-1}(1-\mu)$. The blue symbols denote positions of MIPTs obtained numerically via the finite-size scaling analysis for $J=0, 0.25, 0.5, 0.75$, and 1.0. 
		The red dashed lines are phase boundaries (i.e., MIPT lines) obtained as a smooth fit to the above points, which also takes into account that the $\mu=0$ and $\mu=1$ axes correspond to the Zeno limit for even and odd bonds, respectively, and thus must belong entirely to the phases with the area-law behavior of the entanglement entropy $S$.
		The two area-law phases are distinguished by a $\mathbb{Z}_2$ topological invariant. In the measurement-only limit ($J = 0$), which realizes the symmetry class D, the two area-law phases are separated by a critical point with logarithmic entanglement growth, $S \sim \ln L$. For $J > 0$ (symmetry class DIII), the central region is a delocalized phase with $S \sim \ln^2 L$ scaling. The MIPT lines (separating this phase from the area-law phases) are characterized by the $S \sim \ln L$ scaling. 
		{\it Right:} Mutual information $\mathcal{I}_{ac}$ (see color code on the right) in the $\mu - J$ plane for the system of size $L= 1024$, serving as an
		illustration of the phase diagram. 
	}\label{Fig:phase_diagram_Majorana}
\end{figure*}

	We find it instructive to begin with an overview of the phase diagram 
    that we found numerically, which is shown in Fig.~\ref{Fig:phase_diagram_Majorana}. This  phase diagram is obtained numerically from the finite-size scaling analysis of the mutual information, as detailed in Sec.~\ref{sec:numerical_fss} below. 
The extracted phase boundaries $\mu_{c}(J)$ and $\mu'_{c}(J)=1- \mu_{c}(J)$ separate two topologically distinct localized phases from the intervening delocalized phase that exists for any $J>0$, where the symmetry class is DIII. The mutual information \eqref{eq.Iac} decreases rapidly with increasing system size $L$ in the localized phases and grows logarithmically with $L$ in the central, delocalized phase (Sec.~\ref{sec:numerical_fss}).  In the measurement-only limit, $J=0$, when the system belongs to the symmetry class D, there is a direct transition between the two localized phases via a critical point at $\mu_c =0.5$. The mutual information is finite and $L$-independent (in the large-$L$ limit) at this critical point and at the class-DIII transition lines. 

The half-chain entanglement entropy $S_A$ obeys the area law in the localized phases and grows asymptotically as $\ln^2L$ in the delocalized phase. At the MIPT line in class DIII and at the critical point of class D, it grows as $S_A \propto \ln L$. The scaling behavior in different phases and at criticality is consistent with the analytical predictions obtained within  the NLSM formalism, see Sec.~\ref{sec:NLSM} and Ref.~\cite{fava2023}, and with numerical findings for the Majorana random quantum circuit model \cite{fava2023}.

%%%%%%%%%%%%%%%%%%%%%%
%%%%%%%%%%%%%%%%%%%%%

It is worth mentioning that there is a certain analogy between the scaling in different phases of the present model and that in the Majorana loop models
\cite{nahum2013loop,sang2021entanglement,Klocke2023,klocke2025entanglement} corresponding to Majorana systems with particular discrete types of unitary dynamics and of measurements. We note that, despite this analogy, the Majorana loop models belong to universality classes different from those of the monitored Majorana chain that we study, see in particular a discussion in Ref.~\cite{fava2023}.

	\subsection{Finite-size scaling and correlation-length critical exponents}
	\label{sec:numerical_fss}
	
	To identify the critical point and to determine the critical exponent $\nu$ of the MIPT, we perform, for several values of the coupling $J$ in the Hamiltonian \eqref{eq:Hamiltonian}, 
    the scaling analysis of the mutual information $\mathcal{I}_{ac}$ defined in Eq.~\eqref{eq.Iac} (and averaged as described in the end of Sec.~\ref{sec:observables}, which we will denote by an overbar).

    In the vicinity of the transition point $\mu_c$, the average mutual information $\overline{\mathcal{I}_{ac}}$ should follow the scaling ansatz \cite{Skinner2019a,Jian2023,poboiko2023a}  
    \begin{equation}
    \overline{\mathcal{I}_{ac}} = F[(\mu - \mu_c) L^{1/\nu}],
    \label{eq:I_ac-scaling-ansatz}
    \end{equation} 
    where $\nu$ is the correlation-length exponent. Both the exponent $\nu$ and the scaling function $F(x)$ are expected to be universal for a given universality class of MIPT.
    Technical details of extracting the critical measurement strength $\mu_c$ and critical exponent $\nu$ and of estimating the corresponding errors are presented in Appendix~\ref{app:scaling_analysis}. 
    
\begin{figure*}
  	\centering
  	\subfigure[]{\label{fig:Iac_vs_mu_J0}
  		\includegraphics[width=5cm]{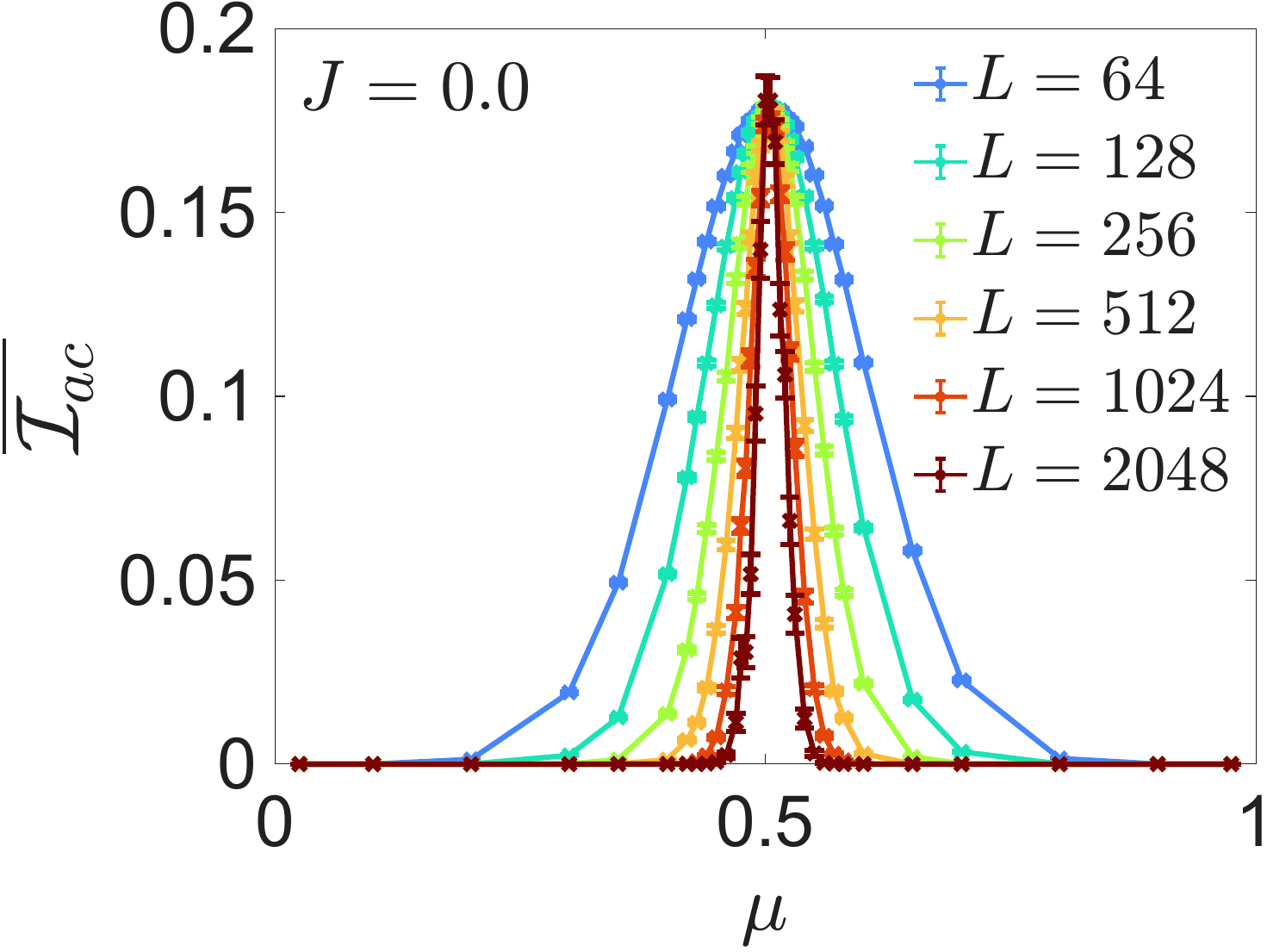}} \hspace{0.25cm}
  	\subfigure[]{\label{fig:collapse_Iac_vs_mu_J0_abs}
  		\includegraphics[width=5cm]{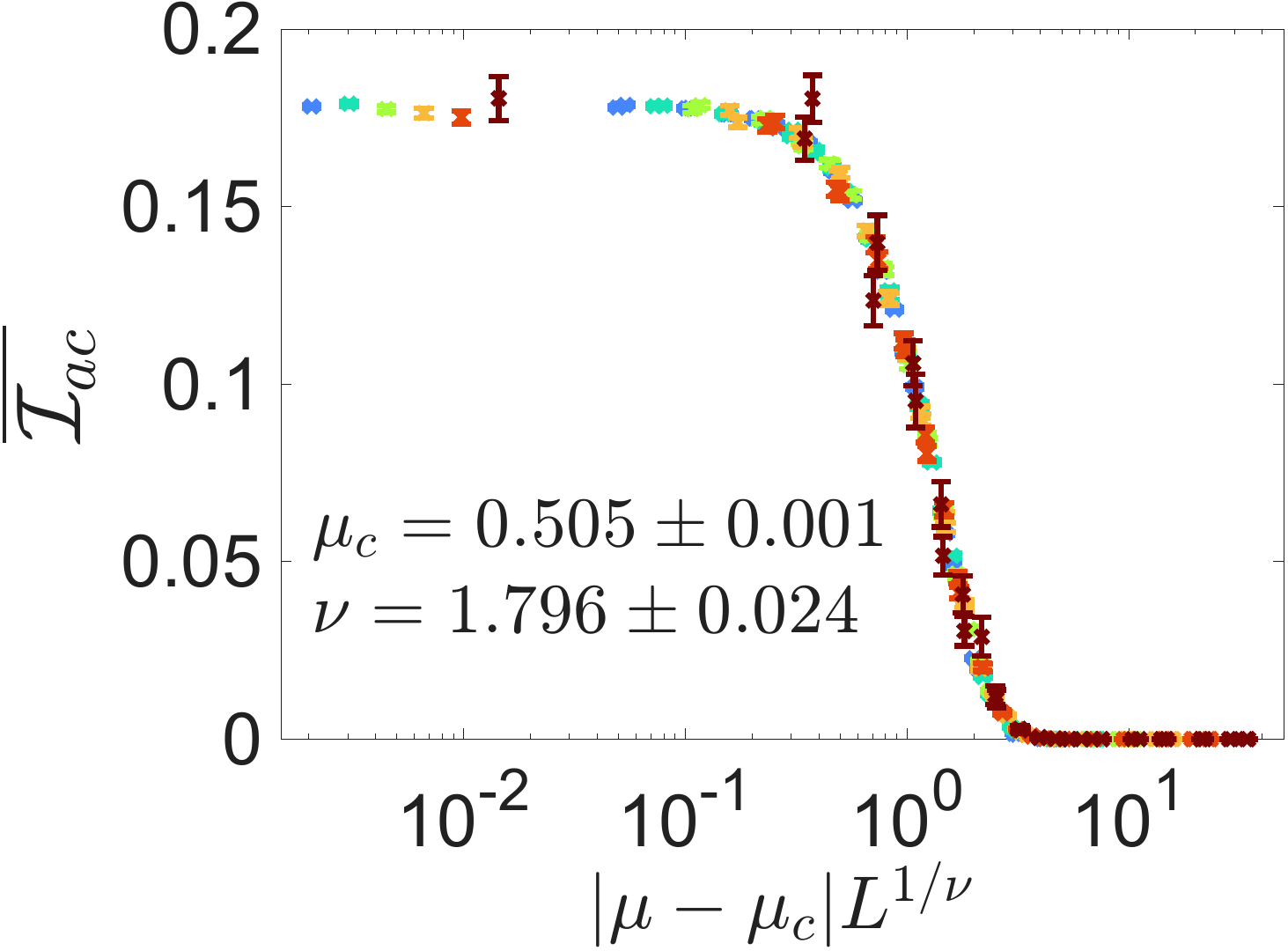}}\\
  	\subfigure[]{\label{fig:Iac_vs_mu_J0p75}
  		\includegraphics[width=5cm]{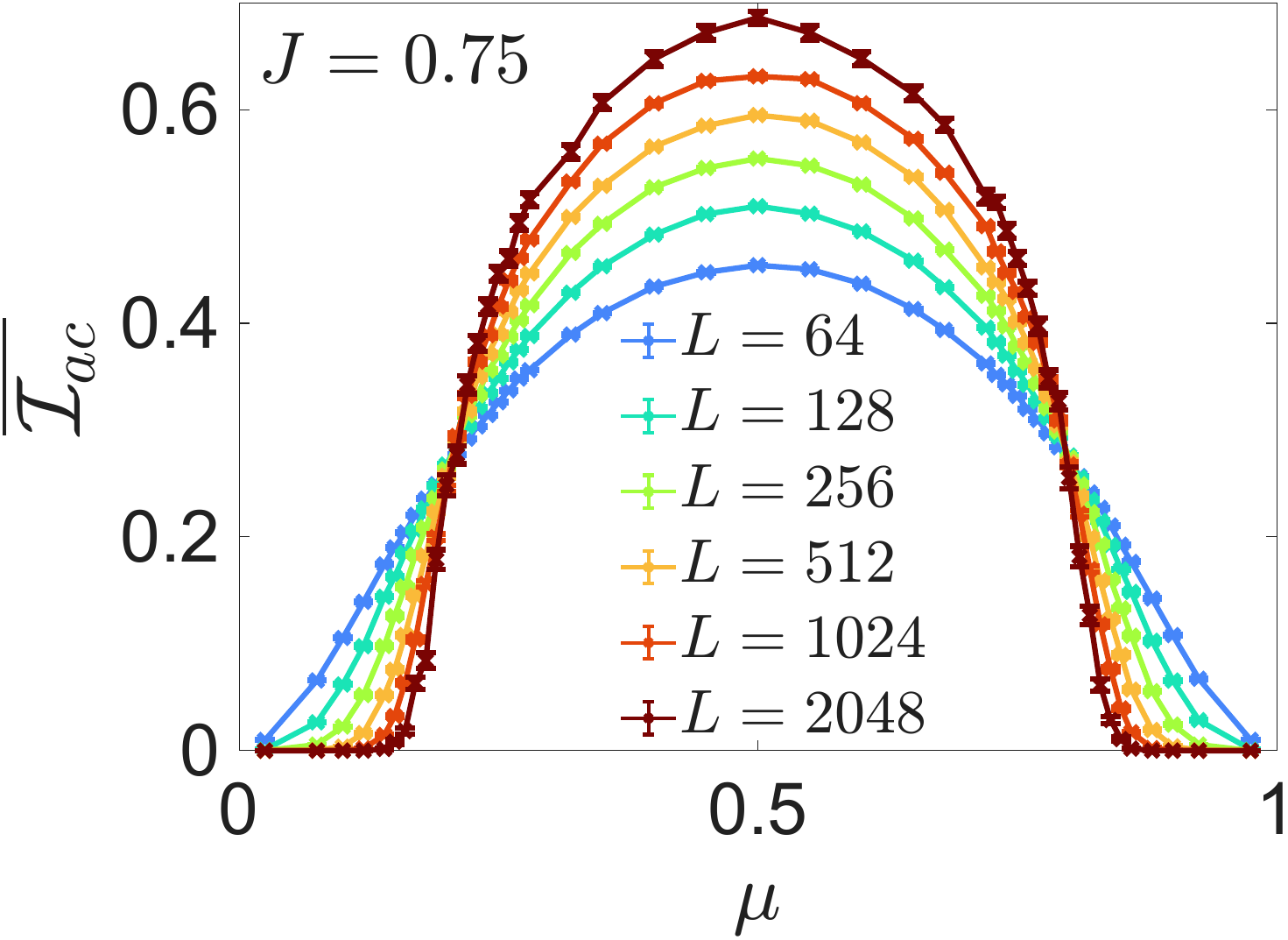}} \hspace{0.25cm}
  	\subfigure[]{\label{fig:collapse_Iac_vs_mu_J0p75_abs}
  		\includegraphics[width=5cm]{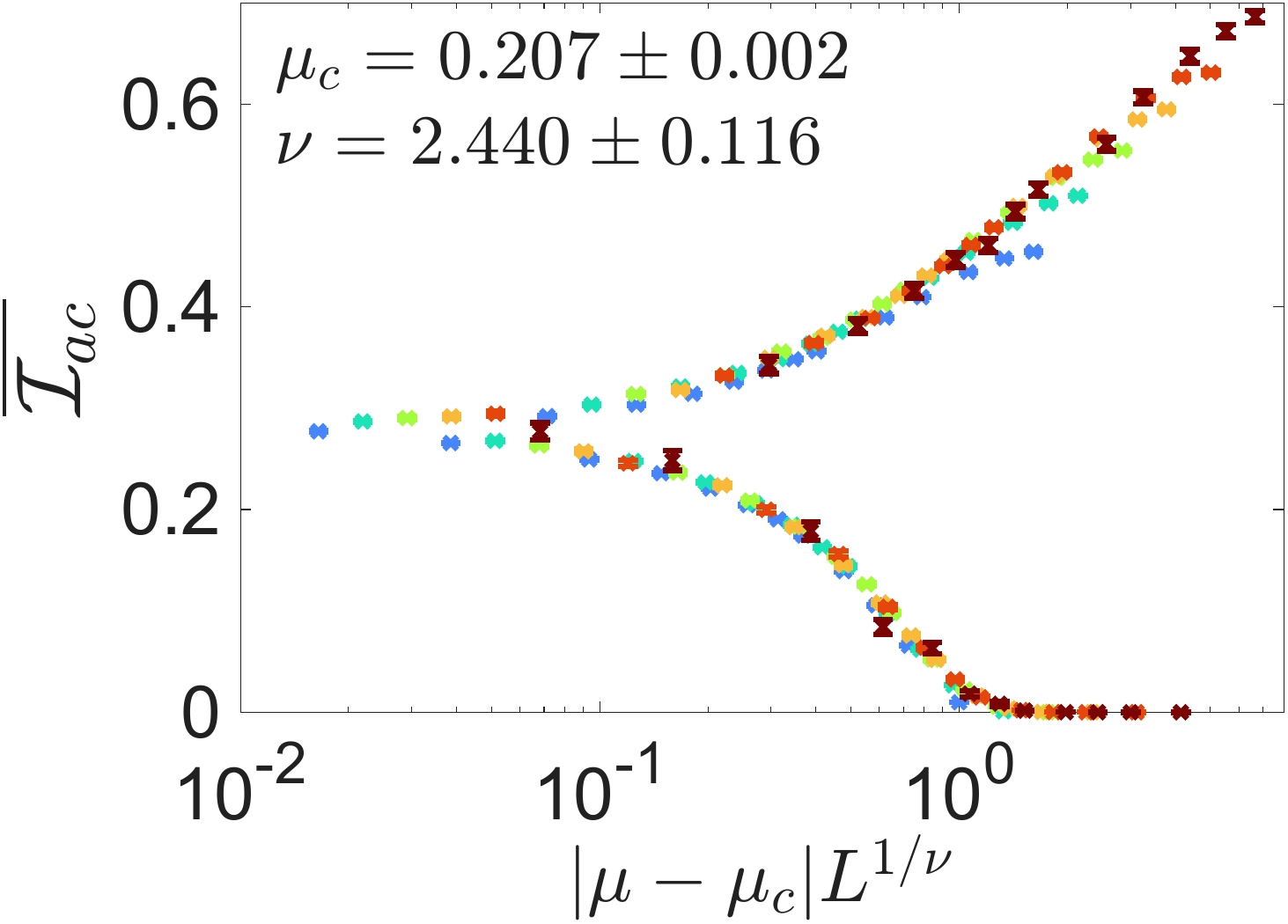}}
  	\caption{ Determination of MIPT points and of the correlation-length critical index $\nu$ by scaling analysis of the mutual information $\mathcal{I}_{ac}$ (defined in Eq~\eqref{eq.Iac}).
  		(a) $\overline{\mathcal{I}_{ac}}$  as a function of $\mu$ for the measurement-only model ($J = 0$) that belongs to the symmetry class D.
  		(b) The same data collapsed according to
  		Eq.~\eqref{eq:I_ac-scaling-ansatz}, which yields the transition point $\mu_c=0.5$ and  
  		the critical exponent $\nu \sim 1.80 \pm 0.02$. (c), (d) Analogous data for $J=0.75$ (symmetry class DIII), yielding the MIPT at $\mu_c = 0.207 \pm 0.002$ with the critical exponent $\nu = 2.44 \pm 0.12 $.
  	}\label{Fig:Iac_vs_mu_J_com}
  \end{figure*}

  We begin with the measurement-only limit ($J=0$, class D). Figure~\ref{fig:Iac_vs_mu_J0}
   shows the numerical data for the average  $\mathcal{I}_{ac}$ as a function of $\mu$ for system sizes from $L=64$ to $L=2048$. It is seen that $\overline{\mathcal{I}_{ac}}$ has a finite limit ($\approx0.177$) at $\mu_c=0.5$ and tends to zero with increasing $L$ away from this point, in full agreement with expected transition between two distinct insulating phases. 
   Figure~\ref{fig:collapse_Iac_vs_mu_J0_abs}
   shows the data collapsed to a single scaling curve according to  Eq.~\eqref{eq:I_ac-scaling-ansatz}. The value of the localization-length exponent $\nu$ obtained from the optimal data collapse is $\nu = 1.80\pm0.02$.
  This value of $\nu$ is consistent with those obtained for two very different models that were argued to be described by the same class-D NLSM with a topological term: the decoherence-induced mixed state transition in two dimensions \cite{wang2025decoherence}
  ($\nu=1.72 \pm 0.08$) and the error-decoding transition in toric-code systems \cite{yang2026decoding} 
  ($\nu=1.75^{+0.12}_{-0.06}$). This agreement between the values of $\nu$ strongly supports the analytical arguments that all three transitions indeed belong to the same universality class. The critical index $\nu$ for MIPT in a class-D model that substantially differs from our model was numerically estimated in Ref.~\cite{Kells2023}, where the value $\nu \approx 1.67$ was reported. This value is rather close to our result, with a deviation that can probably be attributed to the fact that system sizes in Ref.~\cite{Kells2023} were considerably smaller (with the largest value $L=256$) than in our work.

  %%%%%%%%%%%%%%%%%%%%%%%%%%%%%%
  %%%%%%%%%%%%%%%%%%%%%%%%%

It is instructive to compare the obtained value of $\nu$ with that for the corresponding Anderson-localization transition in a two-dimensional (2D) disordered system of class D. Such a transition between the two topologically distinct insulating phases is known as the thermal quantum Hall (TQH) transition. Analytical arguments suggest that it is governed by the clean Ising fixed point since weak disorder is (marginally) irrelevant at this point. This implies $\nu=1$. Indeed, the numerical study in Ref.~\cite{Wang2021multicriticality} yielded values between 1.00 and 1.02 for the exponent $\nu$ of this transition, in agreement with the analytical prediction. We thus see that the value $\nu=1.80 \pm 0.02$ for the class-D MIPT is substantially larger than $\nu=1$ for the TQH transition. Both transitions are described by the same 2D NLSM with topological term, with the difference only in replica limits: $R\to 0$ for the Anderson localization TQH transition vs. $R\to 1$ for its MIPT counterpart. 
The clear difference in the values of the exponent $\nu$ is a manifestation of the fact that the different replica limits place these two transitions in different universality classes. In this connection, it is worth pointing out a further manifestation of this difference: the phase diagram of a 2D class-D disordered system contains also a delocalized (``thermal metal'') phase \cite{senthil2000quasiparticle,bocquet2000disordered,chalker2001thermal,mildenberger2007density,evers08,Laumann2012disorder,Fulga2020temperature,Wang2021multicriticality}, while there is no such phase in the case of a monitored system. This is because the leading loop contribution to the NLSM RG beta-function is of antilocalizing character for $R\to 0$, whereas it becomes localizing for $R\to 1$, see Eq.~\eqref{eq:betag:D}.

The same type of scaling analysis can be performed by using the covariance $G_{ac}$ of the two disjoint regions $a$ and $c$ [defined in Eq.~\eqref{eq.Gac}] as an observable. We have verified that it leads to essentially the same result for the exponent $\nu$, see Appendix 
\ref{app:scaling_analysis_G_ac} with Fig.~\ref{Fig:Gac_vs_mu_com}.

	Turning on the unitary dynamics (i.e., considering $J\neq0$) changes the symmetry class to DIII. 
Figure~\ref{fig:Iac_vs_mu_J0p75} shows the numerical results for the representative case $J=0.75$. The mutual information data now exhibit two symmetric crossing points $\mu_c$ and $1-\mu_c$, yielding locations of MIPTs.
As a sanity check, we have provided separated scaling analysis for both of them to verify that they yield the same scaling behavior. The data collapse, Fig.~\ref{fig:collapse_Iac_vs_mu_J0p75_abs}, gives the value $\nu = 2.44 \pm 0.12$ for the critical exponent. For $J=1$, we get very close values 
($\nu = 2.40 \pm 0.11$ and $2.42 \pm 0.05$ for two transition points), which supports the expected universality of the transition
(see Fig.~S1 in Supplemental Material \cite{suppl}). 
Combining these results, we get $\nu = 2.4 \pm 0.1$ for the critical exponent of the class-DIII MIPT.

We note that, when $J$ is reduced (we considered $J=0.5$ and $J=0.25$), the values of $\nu$ obtained from the scaling collapse get slightly reduced (see Fig.~S1 in Supplemental Material \cite{suppl}). 
Also, the quality of the collapse becomes substantially worse for $J=0.25$, which is also reflected in a substantial increase of statistical error bars for the estimated values of $\nu$. We attribute this to the fact that, with decreasing $J$, the two transition points approach each other and also the class-D critical point. For this reason, larger values of $L$ are required to obtain the exponent $\nu$ with high accuracy by studying the MIPT at small $J$. 

Our result $\nu = 2.4 \pm 0.1$ for the class-DIII MIPT is somewhat  larger than the value $\nu=2.1 \pm 0.1$ reported in Ref.~\cite{Jian2023} for a model of Majorana random quantum circuit.
We note that system sizes in Ref.~\cite{Jian2023} were smaller (the maximal system size there is $L=512$), which may explain the difference.
Also, a value of the exponent,
$\nu = 2.28^{+0.17}_{-0.23}$, that is very close to our result was obtained in Ref.~\cite{yang2026decoding} for the class-DIII error-decoding transition in toric codes, which supports the argument that the model considered there (very different microscopically) belongs to the same universality class. 

 The obtained value of the critical exponent, $\nu = 2.4 \pm 0.1$,  should be compared with the value of $\nu$ for the Anderson metal-insulator transition in 2D system of class DIII, $\nu = 1.38 \pm 0.05$  \cite{Luo2022unifying}. The very significant difference in the values of $\nu$ demonstrates that the two transitions belong to different universality classes. This is in full analogy with the above discussion for class D: the MIPT and the Anderson transition are described by the same NLSM but with different replica limits ($R\to 1$ vs. $R\to 0$).

	\subsection{Scaling of entanglement entropy and of mutual information}
	\label{sec:numerical_entanglement}
	
	We next explore the scaling of the (ensemble-averaged) half-system entanglement entropy $\overline{S_A}$ and mutual information $\overline{\mathcal{I}_{ac}}$ across the phase diagram, including the localized and delocalized phases and the MIPT points $\mu_c(J)$.

\begin{figure}[!htbp]
	\centering
	\subfigure[]{\label{fig:SA_vs_mu_J0}
		\includegraphics[width=5cm]{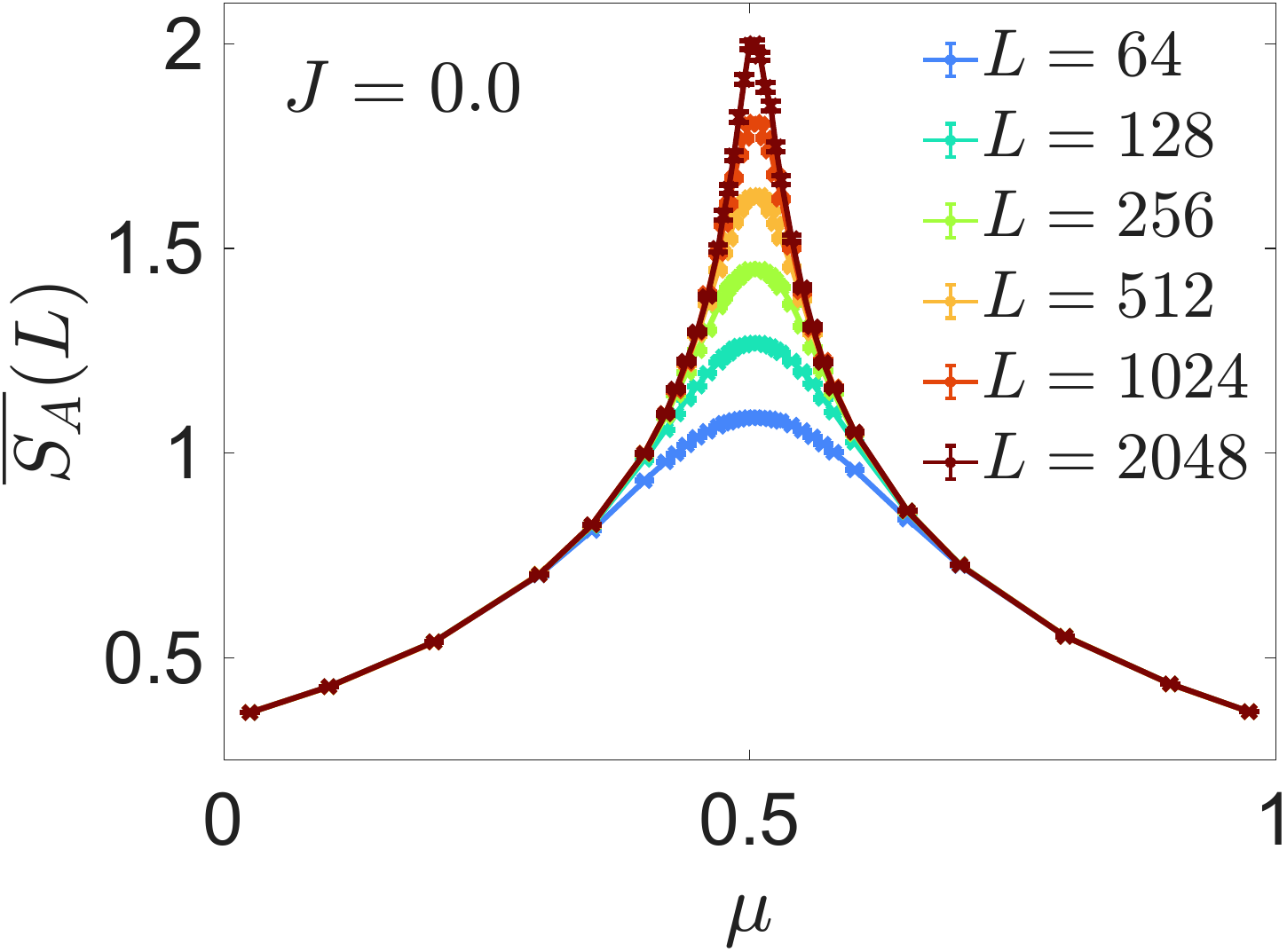}} \\ \vspace{-0.1cm}
	\subfigure[]{\label{fig:SA_vs_L_J0_mu0p4_0p5}
		\includegraphics[width=5cm]{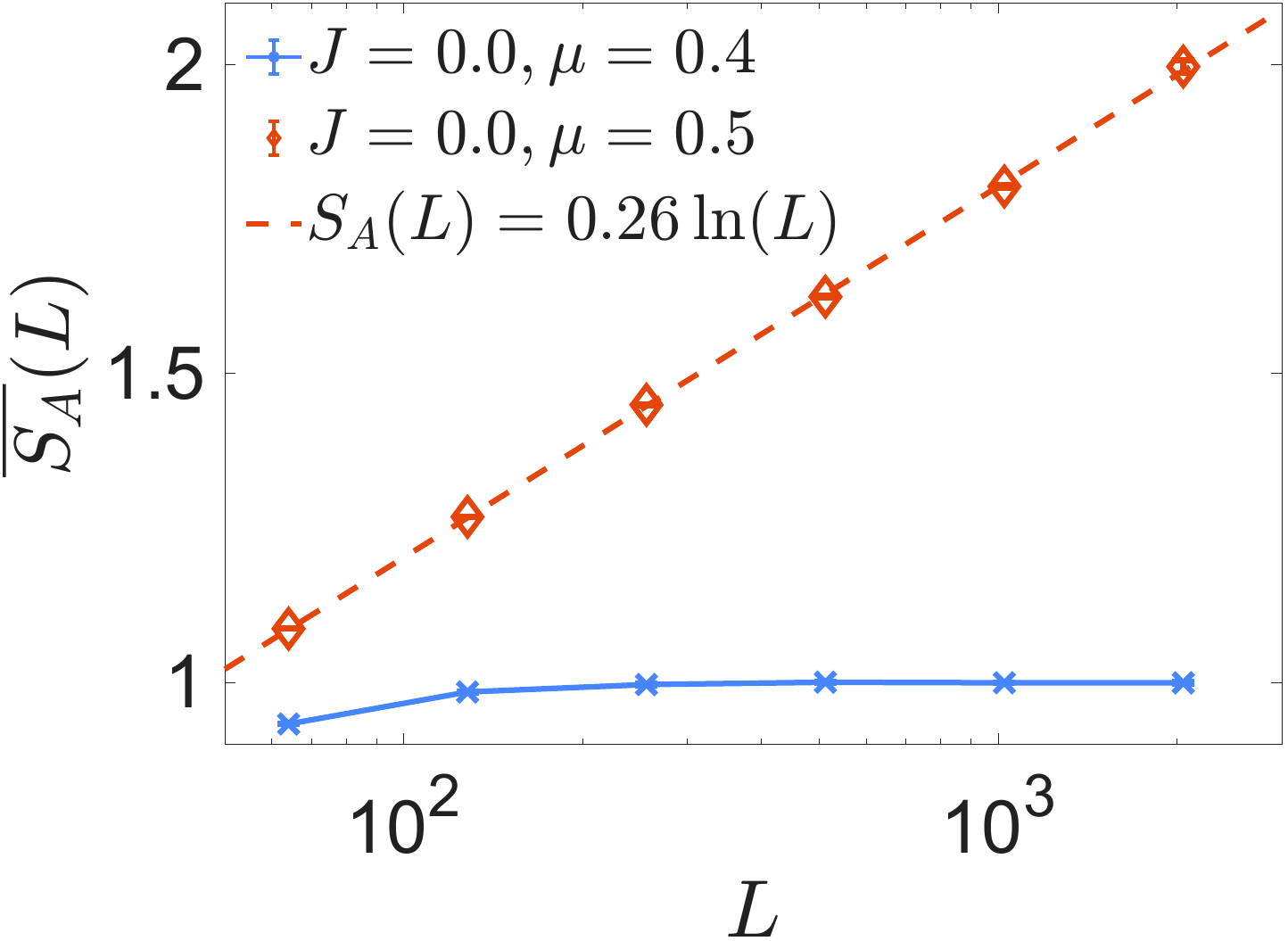}}  \vspace{-0.1cm}
	\caption{\subref{fig:SA_vs_mu_J0} Bipartite entanglement entropy $S_A$ [defined in Eq~\eqref{eq.Sx}] as a function of $\mu$ for the measurement-only dynamics ($J = 0$, class D). \subref{fig:SA_vs_L_J0_mu0p4_0p5} Entanglement entropy $S_A$ as a function of system size $L$ in the area-law phase, $\mu = 0.4$, and at the critical point $\mu=\mu_c = 0.5$. At criticality, the entanglement entropy exhibits a logarithmic growth, $S_A\simeq 0.26 \ln L$. 
	}\label{Fig:SA_vs_mu_J0_com}
\end{figure}

In Fig.~\ref{Fig:SA_vs_mu_J0_com}, results for $\overline{S_A}$ in the measurement-only model, $J=0$ (class D), are shown. For any $\mu \neq 0.5$, the system exhibits the area-law entanglement scaling, with the dependence $\overline{S_A}(L)$ saturating at a finite value for a sufficiently large $L$. In contrast, at the critical point of the MIPT, $\mu = 0.5$, the entropy $\overline{S_A}$ shows a logarithmic growth with system size, $\overline{S_A} = \chi \ln L$ with $\chi \simeq 0.26$. 
Thus, in the measurement-only limit, the two area-law phases are separated by a scale-invariant MIPT critical point characterized by logarithmic entanglement, in full consistency with analytical expectations and with the above scaling analysis of the mutual information.

%%%%%%%%%%%%%%%%%%%%%%%
%%%%%%%%%%%%%%%%%%

The following comment is in order here. Remarkably, the numerically obtained value of $\chi$ at the class-D MIPT is very close to the value $\pi/12 \approx 0.262$ given by Eq.~\eqref{eq:CA2-SA-quasicl} if one uses there the value $g_0=1/4$ as given by Eq.~\eqref{eq:semicircle} at $\theta=\pi$. 
(The same applies also to the values of $\overline{G_{ac}}$ and $\overline{{\cal I}_{ac}}$ at the transition, which are very close to those given by Eq.~\eqref{eq:Gac_Iac_quasicl} with $g=1/4$.)
This appears to be a coincidence, since Eq.~\eqref{eq:CA2-SA-quasicl} is controllable only at large $g$, see also a comment in the end of Sec.~\ref{sec:NLSM}. However, this is a very lucky coincidence, as it allows us to study the MIPT critical behavior very efficiently at accessible system sizes. If the bare conductivity $g_0$ would be substantially larger, system sizes $L> \ell_0 \exp(2\pi^2 g_0^2)$ would be required to study the critical behavior, as follows from Eq.~\eqref{eq:betag:D}.

\begin{figure}[!htbp]
    	\centering
    	\subfigure[]{\label{fig:SA_vs_L_logsquare_mu0p5}
    		\includegraphics[width=5cm]{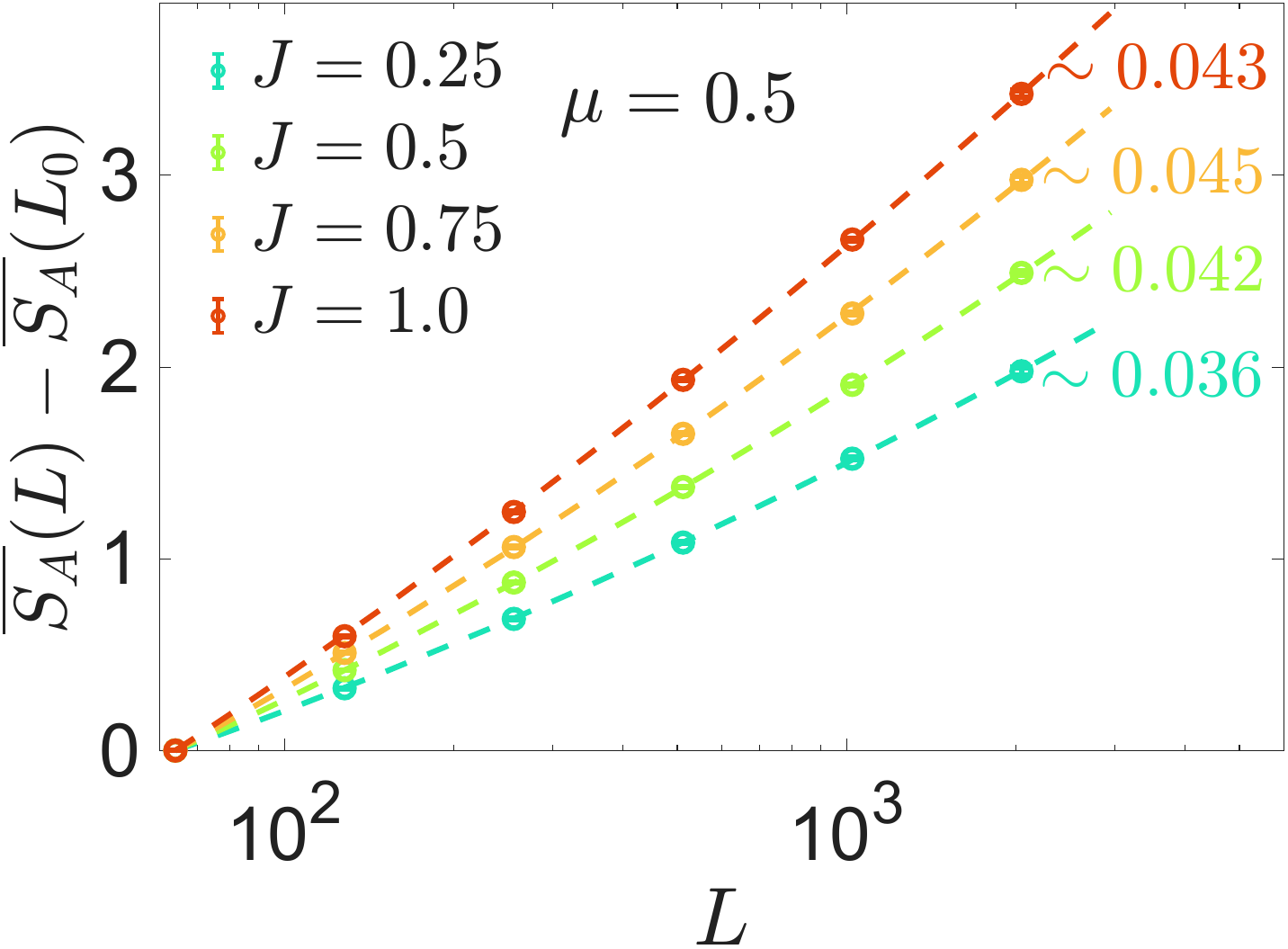}} \\ \vspace{-0.1cm}
    	\subfigure[]{\label{fig:SA_vs_L_critical_com}
    		\includegraphics[width=5cm]{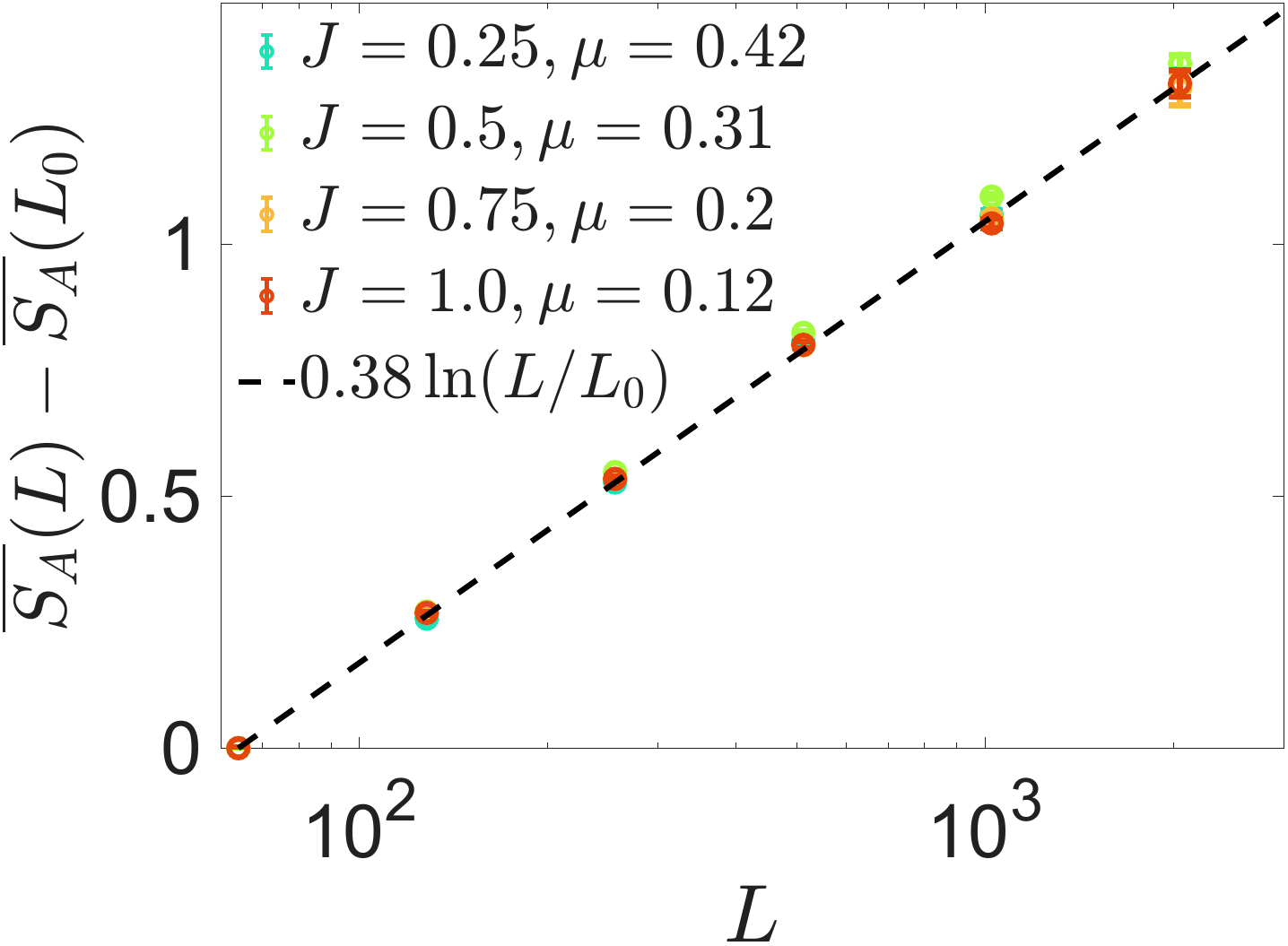}} \vspace{-0.1cm}
    	\caption{Bipartite entanglement entropy $\overline{S_A}$ as a function of system size $L$ in class DIII. \subref{fig:SA_vs_L_logsquare_mu0p5} Scaling of $\overline{S_A}$ in the delocalized phase for four values of $J$. The dashed lines are the fits to $\overline{S_A}(L) -  \overline{S_A}(L_0)= a[(\ln L)^2 - (\ln L_0)^2] + b \ln(L/L_0)$, with $L_0 = 64$. The values of  $a$ obtained from the fits are shown in the plot. \subref{fig:SA_vs_L_critical_com} Scaling of $\overline{S_A}$ at the critical points $\mu=\mu_c(J)$ for four values of $J$. The data exhibit a logarithmic growth $\overline{S_A}(L) - \overline{S_A}(L_0) = \chi\ln (L/L_0)$, with $\chi \simeq 0.38$. 
    	}\label{Fig:SA_vs_L}
    \end{figure}

In Fig.~\ref{Fig:SA_vs_L}, results for the entropy scaling for $J>0$ (i.e., in class DIII) are shown. In this symmetry class, two localized (area-law) phases are separated by a delocalized phase. In this phase, the NLSM coupling (the counterpart of conductivity of a disordered system) increases logarithmically with $L$ under RG, in analogy with weak antilocalization in 
disordered 2D systems of classes AII, D, and DIII. As a result, the asymptotic scaling of the entanglement entropy should be $\overline{S_A}\sim \ln^2 L$ \cite{fava2023}.
In Fig.~\ref{fig:SA_vs_L_logsquare_mu0p5}, we present numerical data for the delocalized phase ($\mu=0.5$
and four different values of $J$). It is seen that the analytically expected fit
\begin{equation}
\overline{S_A}(L)-\overline{S_A}(L_0) = a[(\ln L)^2-(\ln L_0)^2]+b\ln(L/L_0)
\end{equation}
(where we choose $L_0 = 64$, our smallest size) excellently describes the data. 
While the value of $b$ here is non-universal, the constant $a$ should be universal, as it is determined by the universal prefactor of the logarithmic ``weak antilocalization'' correction resulting from the RG for the NLSM. Specifically, the analytical result \eqref{eq:entropy:log} implies
$a=1/24$. 
Indeed, as shown in Fig.~\ref{fig:SA_vs_L_logsquare_mu0p5}, we obtain numerically $a\simeq 0.04$ for all considered points in the delocalized phase, in agreement with the analytical prediction. 
    
    %%%%%%%%%%%%%%%%%%%%%%
    %%%%%%%%%%%%%%%%%%%%%

    Figure~\ref{fig:SA_vs_L_critical_com} displays the dependence of $\overline{S_A}(L)$ on $\ln L$ at critical points $\mu=\mu_c(J)$ for four values of $J$. All the critical data sets collapse onto a straight line  $\overline{S_A}(L) - \overline{S_A}(L_0) = \chi \ln(L/L_0)$ with $\chi \simeq 0.38$,  thus providing an excellent demonstration of universality of the MIPT critical theory. As a further manifestation of universality, this value is in very good agreement with the result $\chi= 0.39 \pm 0.02$ reported for monitored Majorana random quantum circuit in Ref.~\cite{Jian2023}.

\begin{figure*}[!htbp]
		\centering
		\subfigure[]{\label{fig:Iac_vs_L_logfit_com}
			\includegraphics[width=5.5cm]{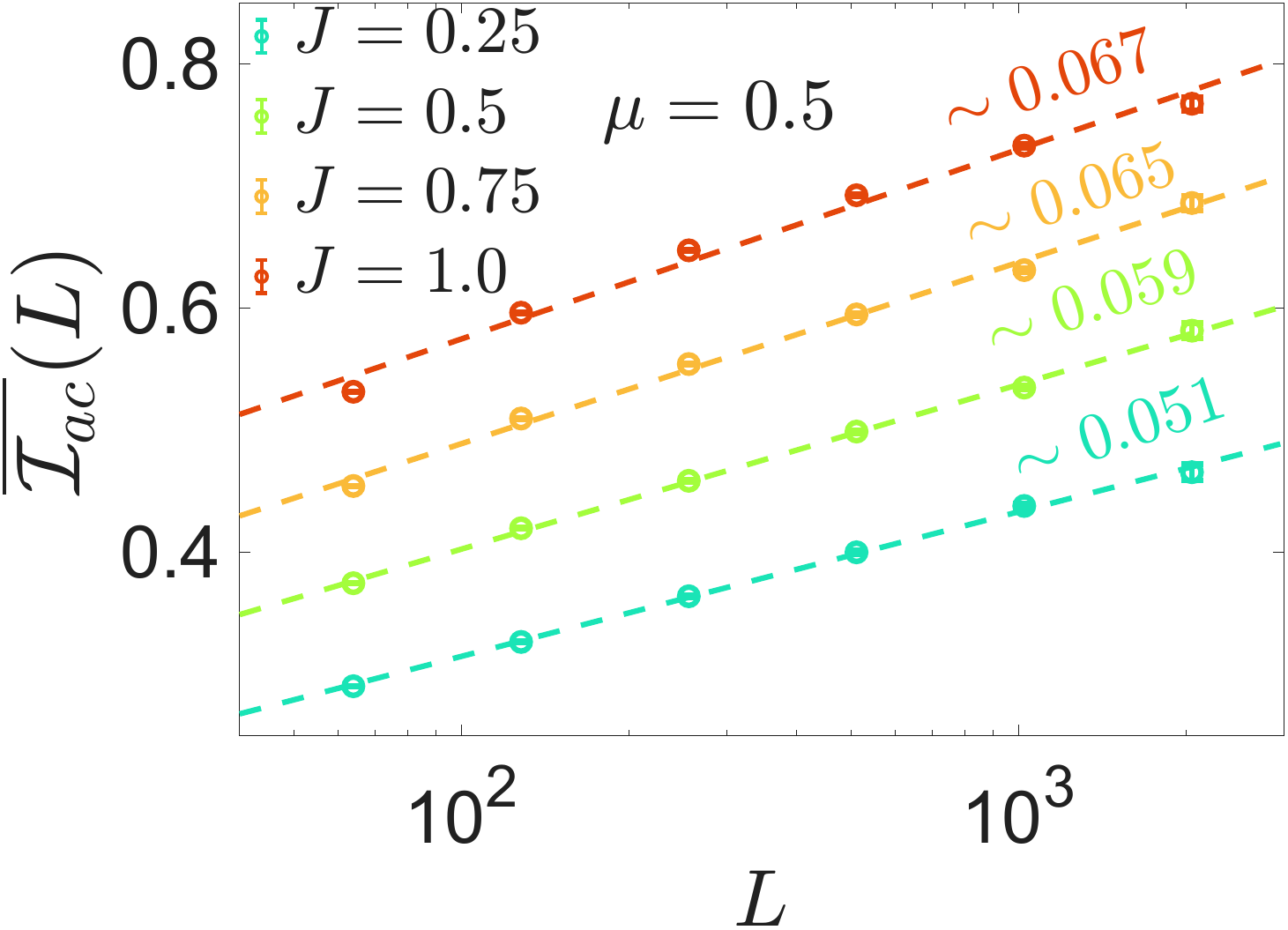}}
		\subfigure[]{\label{fig:Iac_vs_L_critical_com}
			\includegraphics[width=5.5cm]{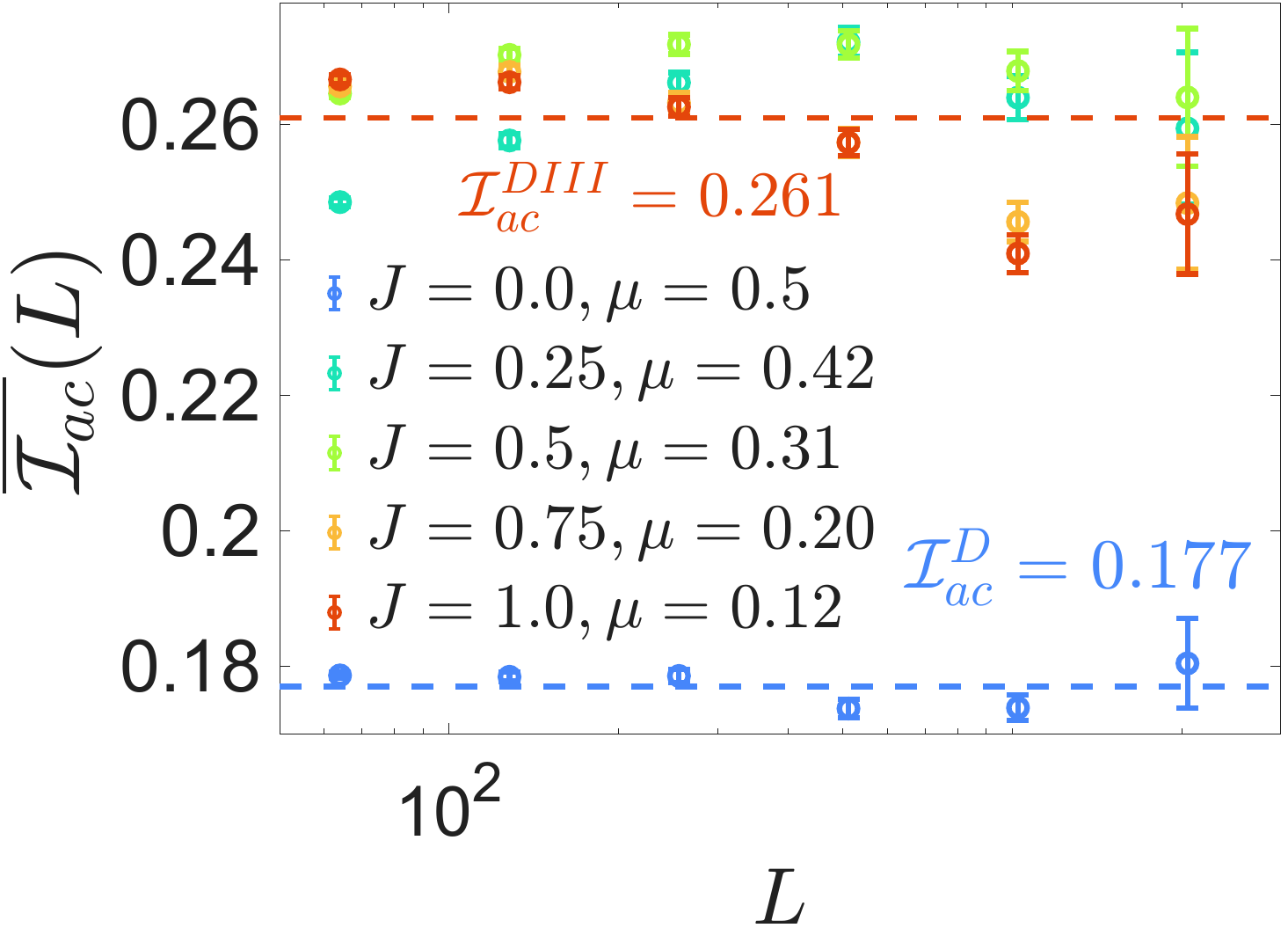}}
		\subfigure[]{\label{fig:Iac_vs_L_area_law}
        \includegraphics[width=5.5cm]{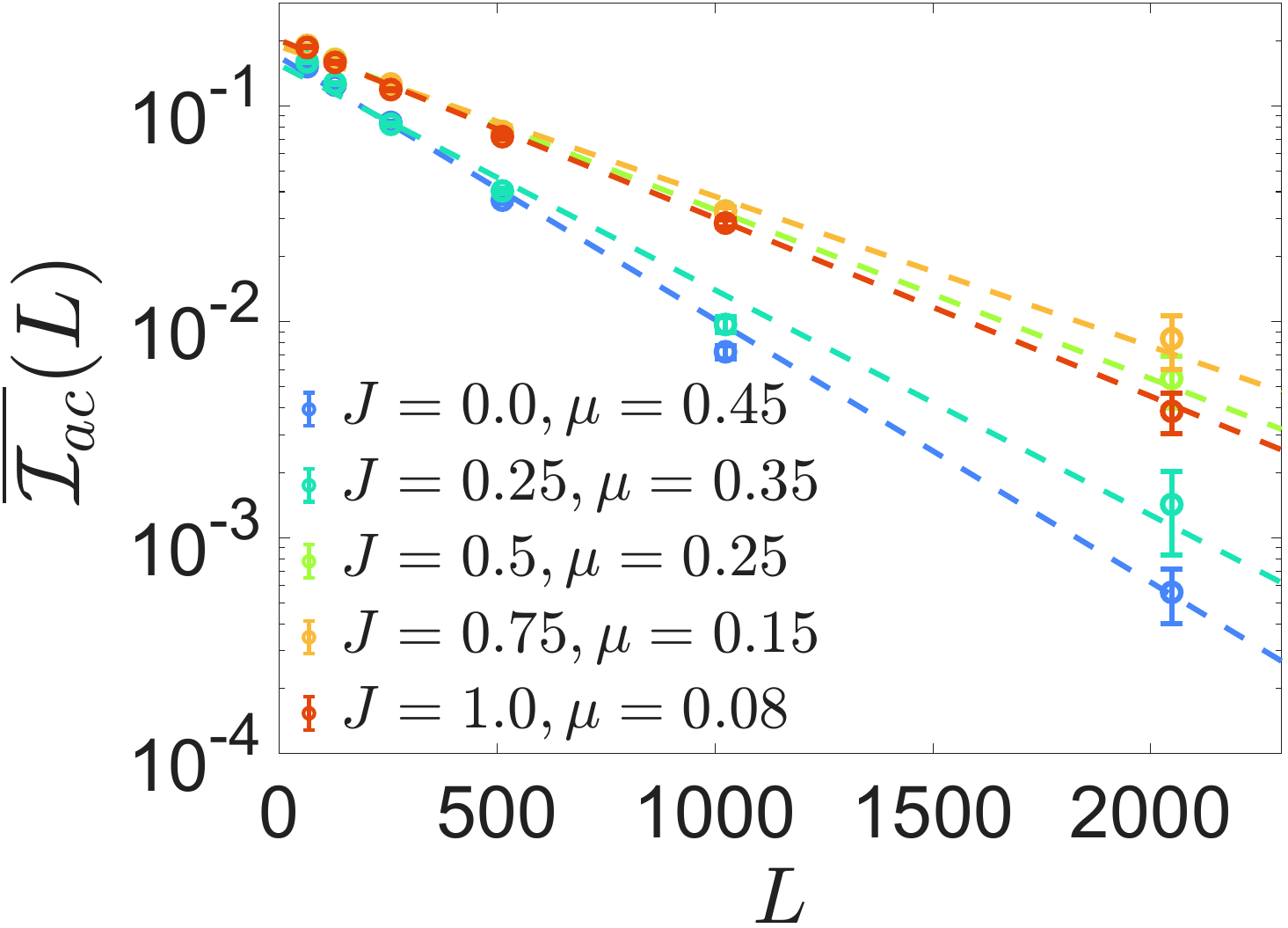}}
		\caption{ Mutual information $\overline{\mathcal{I}_{ac}}$ as a function of system size $L$. \subref{fig:Iac_vs_L_logfit_com} Scaling of $\overline{\mathcal{I}_{ac}}$ with $L$ in the delocalized phase of the $J >0$ (class-DIII) model. Dashed lines are the fits to $\overline{\mathcal{I}_{ac}} = a_2\ln L + b_2$, with values of $a_2$ shown above each line.  \subref{fig:Iac_vs_L_critical_com} Dependence of $\overline{\mathcal{I}_{ac}}$ on $L$ at MIPT critical points. It is seen that, at criticality, the mutual information acquires a universal value, independent on system size and (for class DIII) on the position on the critical line, and which depends only on the universality class.  
       \subref{fig:Iac_vs_L_area_law} 
       In the localized (area-law) phases, $\overline{\mathcal{I}_{ac}}$ decays exponentially with system size. 
		}\label{Fig:Iac_vs_L}
	\end{figure*}

	The scaling of the mutual information $\overline{\mathcal{I}_{ac}}$ provides a complementary characterization of the phases of the system and of the critical points. In Fig.~\ref{fig:Iac_vs_L_logfit_com}, we show the data for the $L$-dependence of $\overline{\mathcal{I}_{ac}}$ in the delocalized phase of the $J>0$ (i.e., class-DIII) model. In agreement with analytical predictions, $\overline{\mathcal{I}_{ac}}$ grows logarithmically with system size, as demonstrated by fits $\mathcal{I}_{ac} = a_2\ln L + b_2$.
    This logarithmic growth is due to RG renormalization of the NLSM coupling (``weak antilocalization''). The analytical prediction of Eq.~\eqref{eq:mutual-information:log}, $a_2 = \ln2 / 12 \approx 5.776 \cdot 10^{-2}$, agrees well with the values obtained from fits.

   Figure~\ref{fig:Iac_vs_L_critical_com}
   presents the data for 
     $\overline{\mathcal{I}_{ac}}$ as a function of $L$ at MIPT critical points, for both classes D ($J=0$) and DIII ($J>0$). One observes that 
      the mutual information takes  a universal value at criticality, which does not depend on system size. Furthermore, for class DIII, the data also demonstrate independence of this value on $J$. In other words, $\overline{\mathcal{I}_{ac}}$ at MIPT is a universal constant that only depends on the universality class of the transition (for a fixed geometry). At the same time, this constant is different for classes D and DIII (where it is found to be $\approx 0.18$ and $\approx 0.26$, respectively), which is another confirmation of the fact that these two transitions belong to different universality classes. 
      
   Finally, we show in 
  Fig.~\ref{fig:Iac_vs_L_area_law}
the $L$-dependence of the mutual information $\overline{\mathcal{I}_{ac}}$ in the localized phases, for both classes D and DIII. An exponential decrease of $\overline{\mathcal{I}_{ac}}$ in the localized phases is manifestly seen.

   %%%%%%%%%%%%%%%%%%%%%%%% 
    %%%%%%%%%%%%%%%%%%%%%%%%

	\subsection{Majorana correlation function and its multifractality at MIPT criticality}
	\label{sec:numerical_correlations}

    We turn now to the numerical analysis of properties of the Majorana correlation function $C(r)$, Eq.~\eqref{eq.Cr}, which is one of the key characteristics of the system. We will study the scaling of average and typical values of $C(r)$ across the phase diagram, as well as its multifractality at MIPT. 
    It is worth noting that, in view of  Eqs.~\eqref{eq:S-C2-approx}, \eqref{eq.C2}, and \eqref{eq.Gac}, the scaling of average $C(r)$ is closely connected to the behavior of average entropy $S_A$ and mutual information 
$\mathcal{I}_{ac}$ studied above.

\begin{figure*}[!htbp]
		\centering 
        \includegraphics[width=5.5cm]{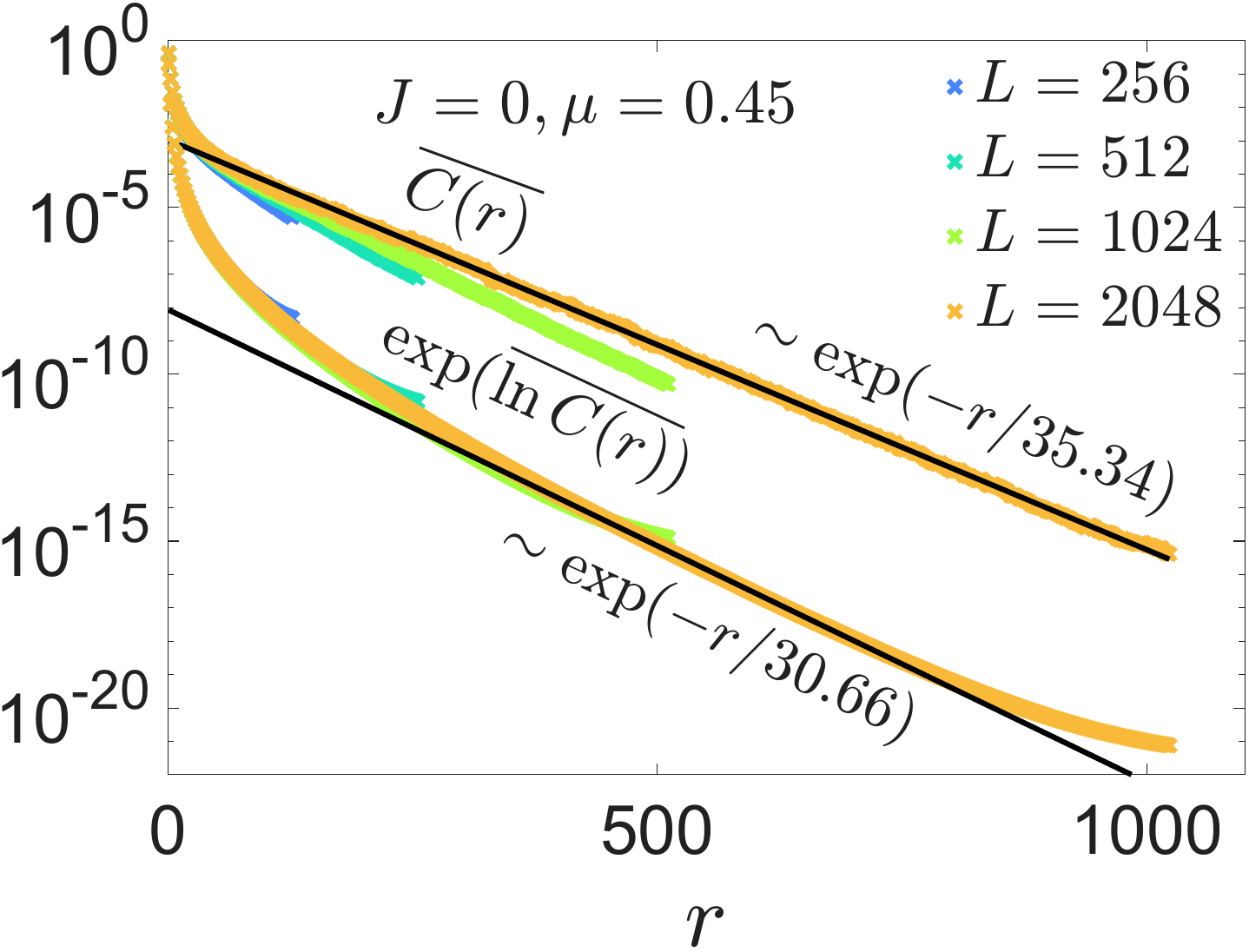} 
		\includegraphics[width=5.5cm]{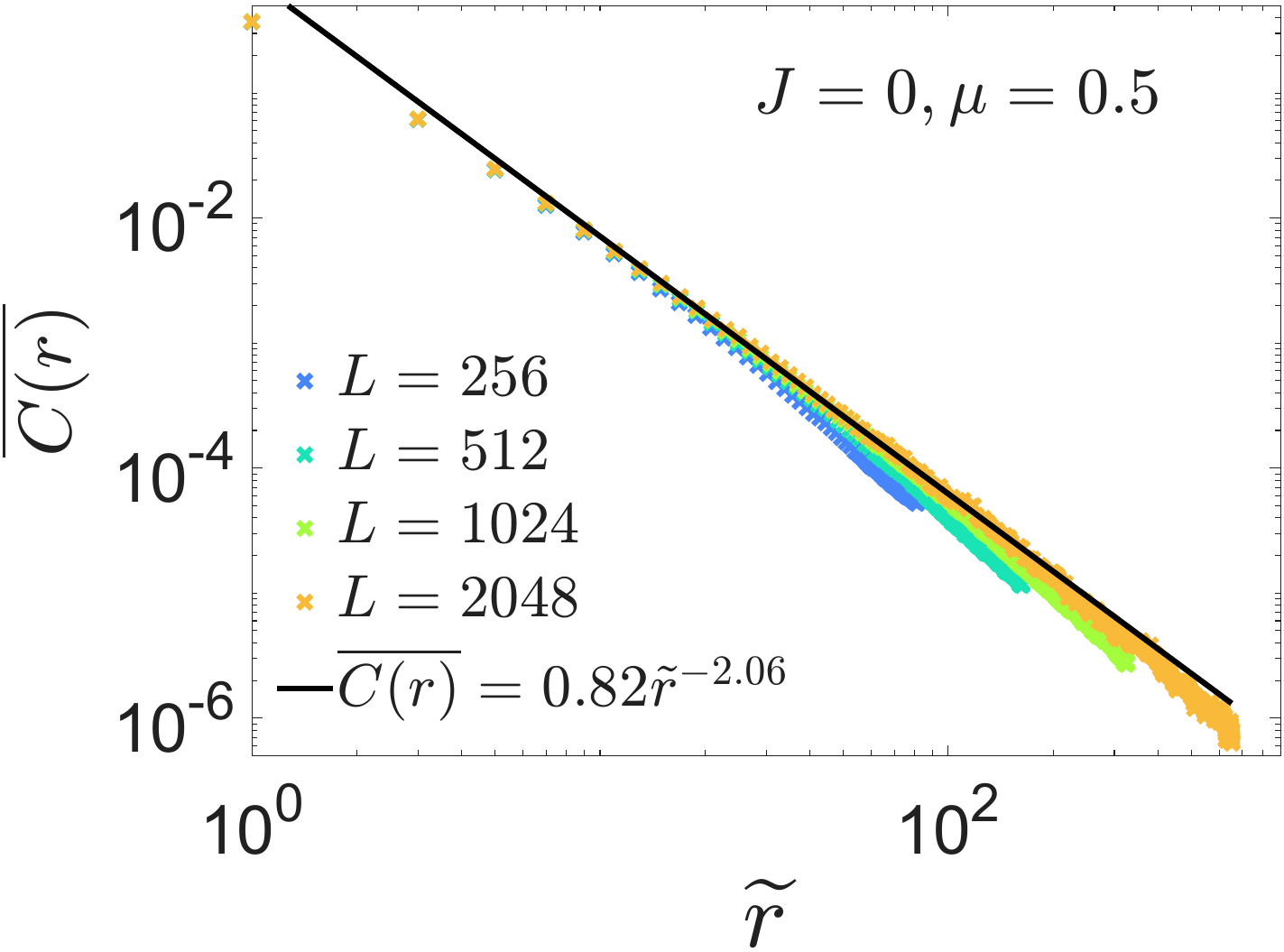} 
		\includegraphics[width=5.5cm]{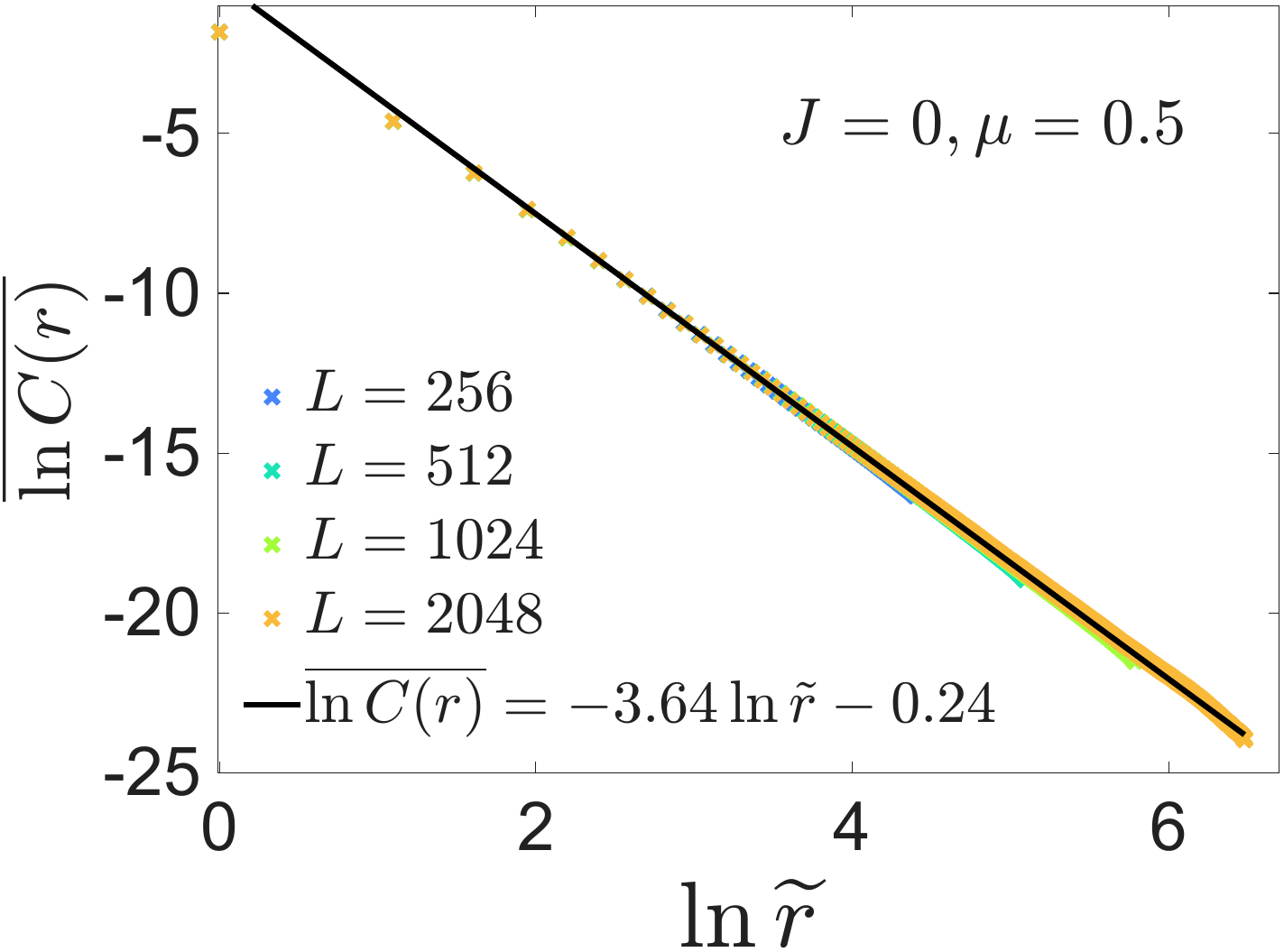}
		\caption{ Correlation function $C(r)$ in class D ($J=0$). {\it Left: } Average 
        $\overline{C(r)}$ and typical $\exp(\overline{\ln C(r)})$ values of the correlation function as functions of $r$ in the localized phase, for system sizes from $L=256$ to $L=2048$. The fits correspond to the exponential decay. {\it Middle:} Average correlation function $\overline{C(r)}$ at criticality ($\mu=0.5$), 
        plotted as a function of $\tilde{r} = (L/\pi) \sin(\pi r / L)$ to account for periodic boundary conditions. A power-law decay with the analytically predicted exponent, $\overline{C(r)} \sim \tilde{r}^{-2}$, is observed. {\it Right:} Logarithm of the typical correlation function, 
        $\overline{\ln C(r)}$, at criticality. The typical correlation function shows a considerably faster power-law decay than the average one, $\exp(\overline{\ln C(r)}) \sim \tilde{r}^{-3.64}$, which is a manifestation of multifractality. 
		}\label{Fig:Cr_J0}
	\end{figure*}

In Fig.~\ref{Fig:Cr_J0}, the results for class D ($J=0$) are presented. In the left panel, we show representative data for the behavior of the average 
$\overline{C(r)}$ and typical $C^{\rm (typ)}(r) \equiv \exp(\overline{\ln C(r)})$ values of the correlation function as functions of $r$ in the localized phase ($\mu=0.45$), for various system sizes. The results demonstrate an exponential decay $\sim \exp(-r/\xi)$ of both $\overline{C(r)}$ and $C^{\rm (typ)}(r)$. While the fits to both quantities give slightly different values of $\xi$ (indicated in the figure), we expect that this is a consequence of finite-size effects related to subleading factors in the large-$r$ asymptotics. 

The middle and right panels of Fig.~\ref{Fig:Cr_J0} present the results for $\overline{C(r)}$ and $C^{\rm (typ)}(r)$ at the critical point, $\mu=0.5$, plotted as functions of $\tilde{r} = (L/\pi) \sin(\pi r / L)$ to account for periodic boundary conditions. As expected, both of them exhibit a power-law scaling at criticality. Furthermore, the numerical data confirm the analytical prediction for the exponent governing the decay of the average correlation function: $\overline{C(r)} \sim \tilde{r}^{-2}$.
At the same time, the typical correlation function exhibits a considerably faster decay, $\exp(\overline{\ln C(r)}) \sim \tilde{r}^{-3.64}$.  
This is a consequence of multifractality characterizing fluctuations of $C(r)$, which is discussed in detail below. 

\begin{figure*}[!htbp]
		\centering
		\includegraphics[width=5.5cm]{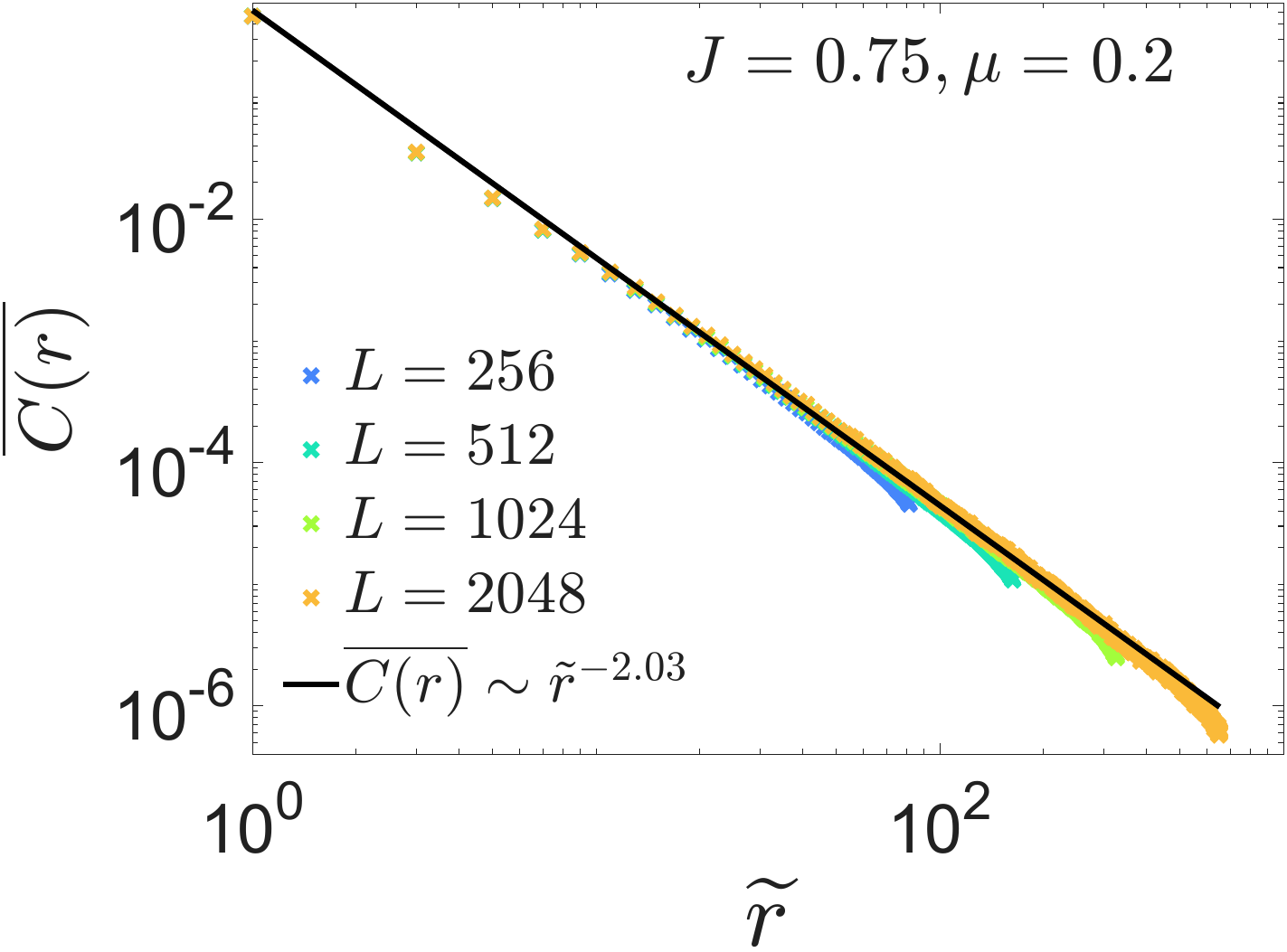} 
		\includegraphics[width=5.5cm]{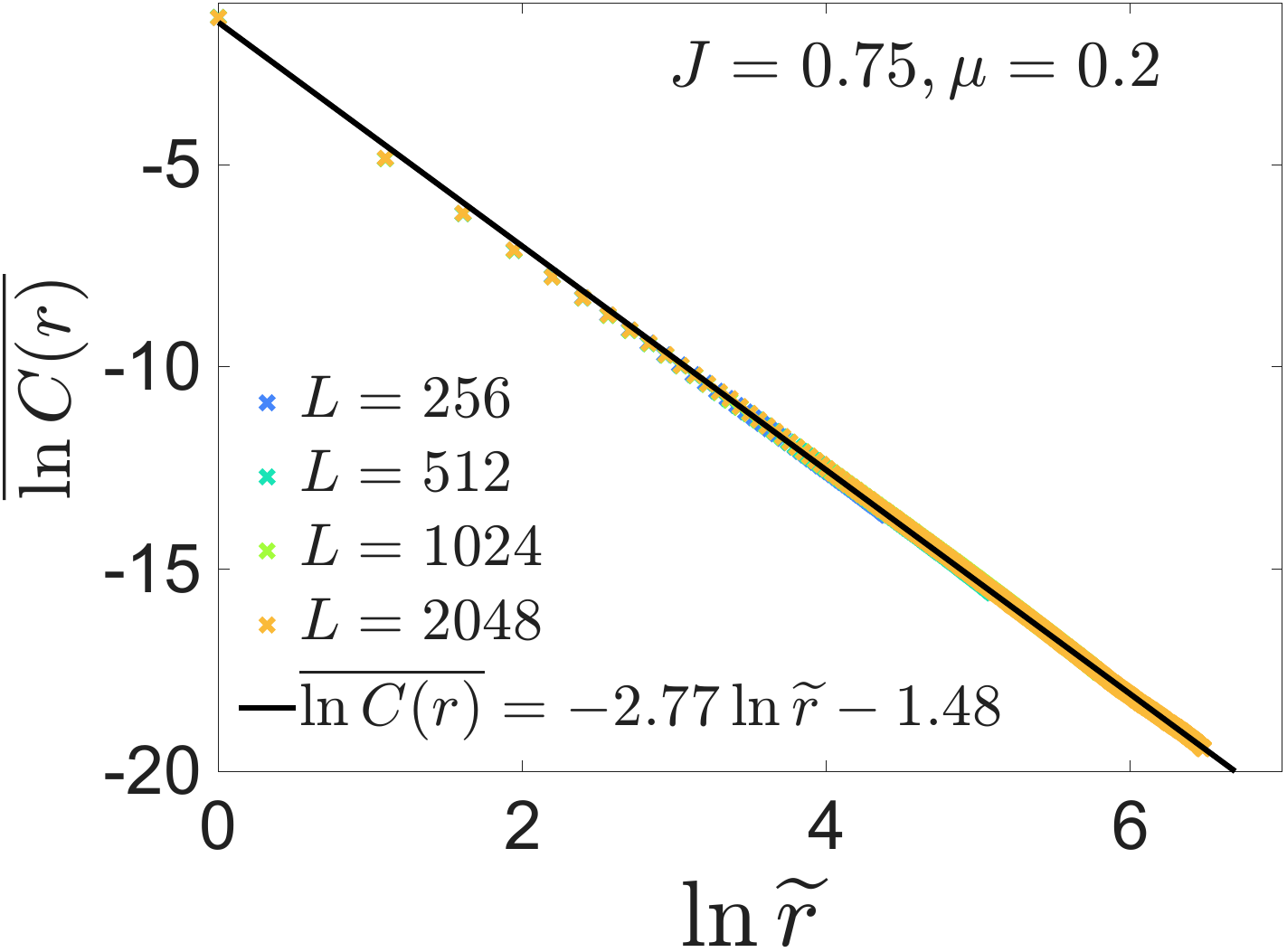}
		\includegraphics[width=5.5cm]{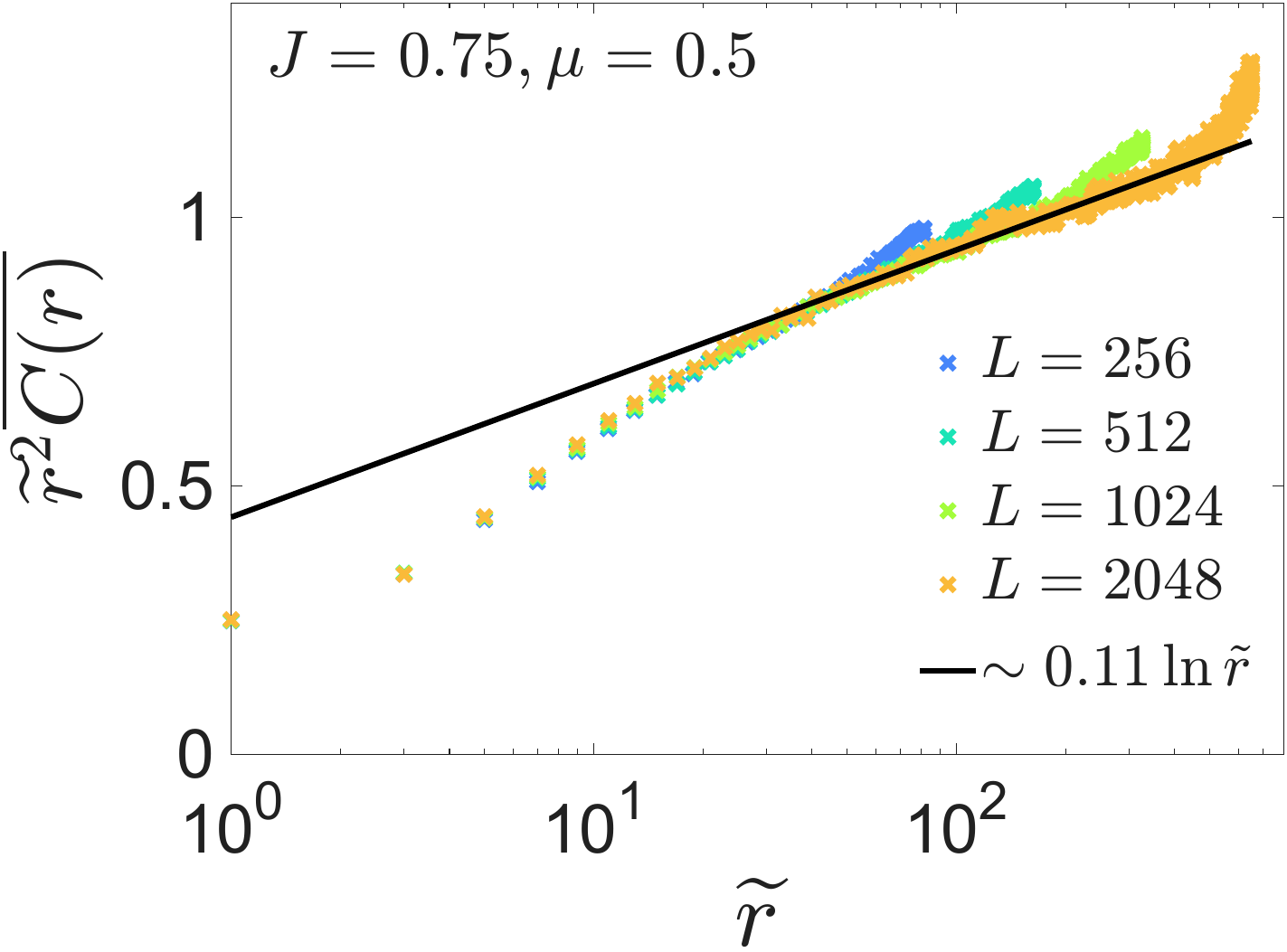} \vspace{0.2cm}
		\caption{Correlation function $C(r)$ in class DIII ($J=0.75$). 
        {\it Left:} Average correlation function $\overline{C(r)}$ at criticality, 
        plotted as a function of $\tilde{r} = (L/\pi)\sin(\pi r / L)$ to account for periodic boundary conditions. A power-law decay with the analytically predicted exponent, $\overline{C(r)} \sim \tilde{r}^{-2}$, is observed. {\it Middle:} Logarithm of the typical correlation function, 
        $\overline{\ln C(r)}$, at criticality. The typical correlation function shows a considerably faster power-law decay than the average one, $\exp(\overline{\ln C(r)}) \sim \tilde{r}^{-2.77}$, which is a manifestation of multifractality. {\it Right:} In the delocalized phase, the average correlation function $\overline{C(r)}$ multiplied by $\tilde{r}^{2}$  shows a logarithmic increase with
        $\tilde{r}$.
        The fit corresponds to the behavior  $\overline{C(r)} = \tilde{r}^{-2}(a_1 \ln \tilde{r} + b_1)$ with $a_1 = 0.11$.  
		}\label{Fig:Cr_J0p75}
    \end{figure*}

In Fig.~\ref{Fig:Cr_J0p75}, results for $C(r)$ in class DIII are presented; we choose $J=0.75$ here. In the localized phase, the behavior of $\overline{C(r)}$ and $C^{\rm (typ)}(r)$ is very similar to that in class D (left panel of Fig.~\ref{Fig:Cr_J0}); representative data can be found in Fig.~S2 of Supplemental Material \cite{suppl}. 

The first two panels of Fig.~\ref{Fig:Cr_J0p75} show the scaling of $\overline{C(r)}$ and $C^{\rm (typ)}(r)$ at the MIPT critical point. The results confirm the analytical prediction
for the average correlation function, 
$\overline{C(r)} \sim \tilde{r}^{-2}$, and yield 
$C^{\rm (typ)}(r) \sim \tilde{r}^{-2.77}$ for the typical one. We thus see clear evidence of multifractality also for class-DIII MIPT, see below for its detailed analysis. The significant difference between the scaling exponents for $C^{\rm (typ)}(r)$ (3.64 vs. 2.77) is one more manifestation  of different universality classes of the two MIPTs.  

In the right panel of Fig.~\ref{Fig:Cr_J0p75}, data for the delocalized phase are presented. They confirm the analytically expected behavior
  $\overline{C(r)} = \tilde{r}^{-2}(a_1 \ln \tilde{r} + b_1)$, with the logarithmic increase due to ``weak antilocalization''.  
The fit  yields $a_1 \simeq 0.11$, in good agreement with the analytically predicted value $a_1 = 1/\pi^2 \approx 0.101$, see Eq.~\eqref{eq:Cr:log}.

%%%%%%%%%%%%%%%%%%%%%%%%%%%%
    %%%%%%%%%%%%%%%%%%%%%

    %%%%%%%%%%%%%%%%%%%%%
    %%%%%%%%%%%%%%%%%%%%

As noted above, a difference in the power-law scaling exponents of 
$\overline{C(r)}$ and $C^{\rm (typ)}(r)$ points to multifractal properties of the correlation function. We turn now to its more detailed study for the considered MIPTs of classes D and DIII. 

The multifractality of wavefunctions represents one of the most prominent hallmarks of
Anderson-localization transitions \cite{evers08}, where it was explored systematically for transitions of various spatial dimensionality and symmetry classes, including metal-insulator transitions and those between topologically distinct insulators
\cite{Mirlin2000multifractality,Mildenberger2002dimensionality,Mirlin2003wavefunction,Obuse2007multifractality,Evers2008multifractality,Obuse2008boundary,Obuse2010confromal,Puschmann2021quartic}. For the MIPT problem, we deal with highly excited many-body states, so that single-particle states are not unambiguously defined. In other words, there is no obvious single-point quantity characterizing the state (analogous to wave-function intensity in the Anderson-localization problem) that would exhibit multifractal fluctuations. On the other hand, the two-point correlation function $C(r)$ does exhibit multifractality at free-fermion MIPTs \cite{Jian2023,poboiko2025,fan2026entanglement}. We also note that Ref.~\cite{zabalo2022operator} reported multifractality for an MIPT in non-Gaussian (i.e., interacting) random quantum circuits, which was, however, defined in a different way, namely, via fluctuations of Lyapunov exponents characterizing the long-time dynamics.  As a remark of a  more general character, we mention that multifractality characterizes broad, self-similar distributions also in other areas of physics, with turbulence being a prominent example, see, e.g., Ref.~\cite{chhabra1989direct} and references therein.

	To quantify multifractal properties of the two-point correlation function $C(r)$ at the MIPT critical points of classes D and DIII,  
    we determine the corresponding multifractality spectra. 
    The multifractality is characterized by the set of exponents $\tau(q)$ governing the scaling of moments of the correlation function \cite{Jian2023,poboiko2025},
$\overline{C^q(r)} \sim r^{-\tau(q)}$. The exponent $\tau(q)$ can be split as $\tau(q) = q(d+1) + \Delta_q$, where the first term corresponds to the engineering dimension (i.e., describes the diffusive scaling that would take place in the absence of any loop contributions in the RG for the NLSM coupling), while
$\Delta_q$ is the anomalous dimension. Here we keep the spatial dimensionality $d$ to be arbitrary for generality; in our case, $d=1$. 
For $q=0$, we obviously have $\tau(0)=0$ and $\Delta_0 = 0$. Further,  $\overline{C(r)}$ is a correlation function of conserved currents in the NLSM formalism, which fixes $\tau(1) = 2d$ and thus $\Delta_1=d-1$ \cite{poboiko2023a,poboiko2025}. Therefore, $\Delta_1$ should be equal to zero in our case. We have indeed verified this numerically above (Figs.~\ref{Fig:Cr_J0} and \ref{Fig:Cr_J0p75}). 

\begin{figure*}[!htbp]
  	\centering
  	\includegraphics[width=5cm]{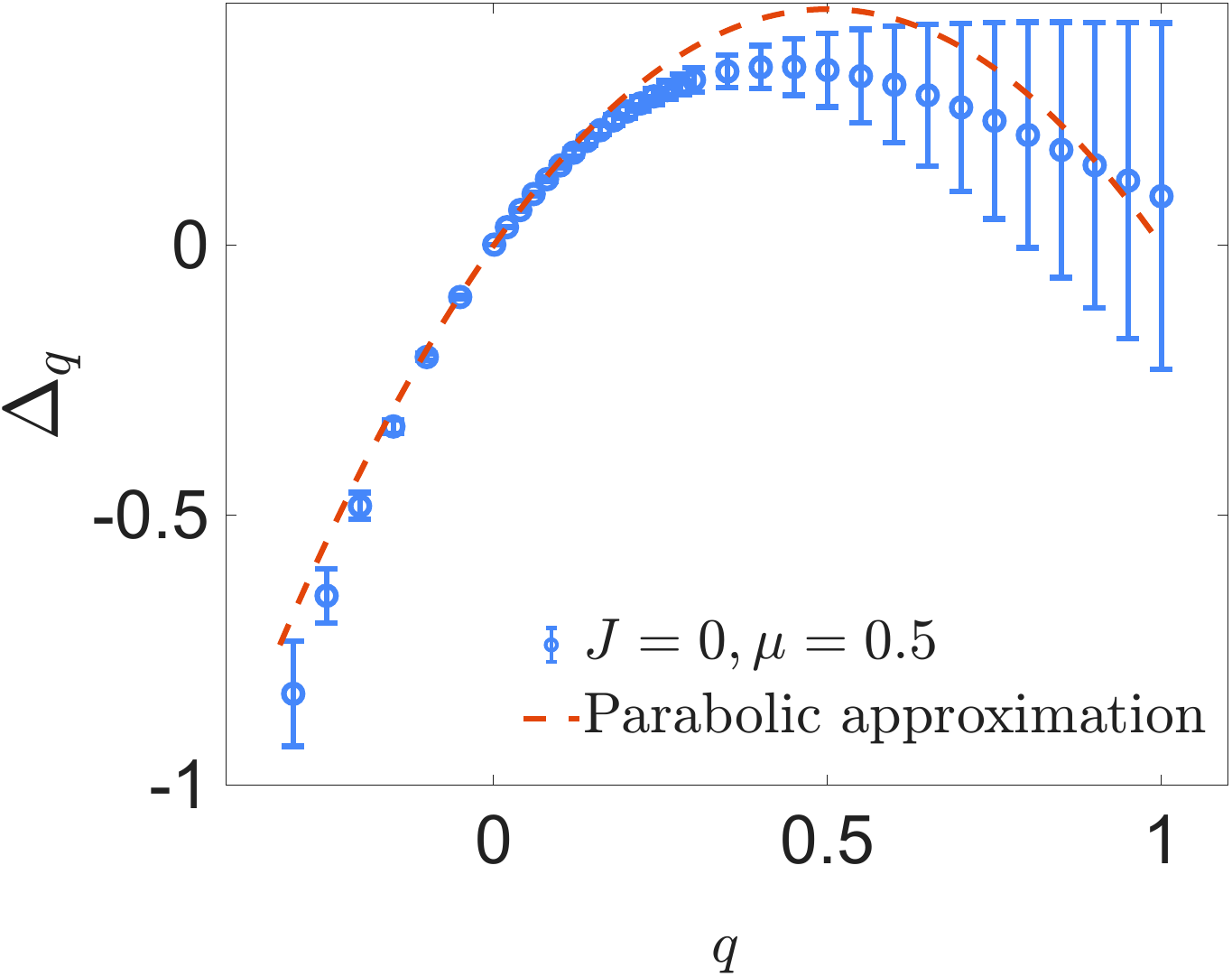} \vspace{0.1cm}\hspace{0.2cm}
  	\includegraphics[width=5cm]{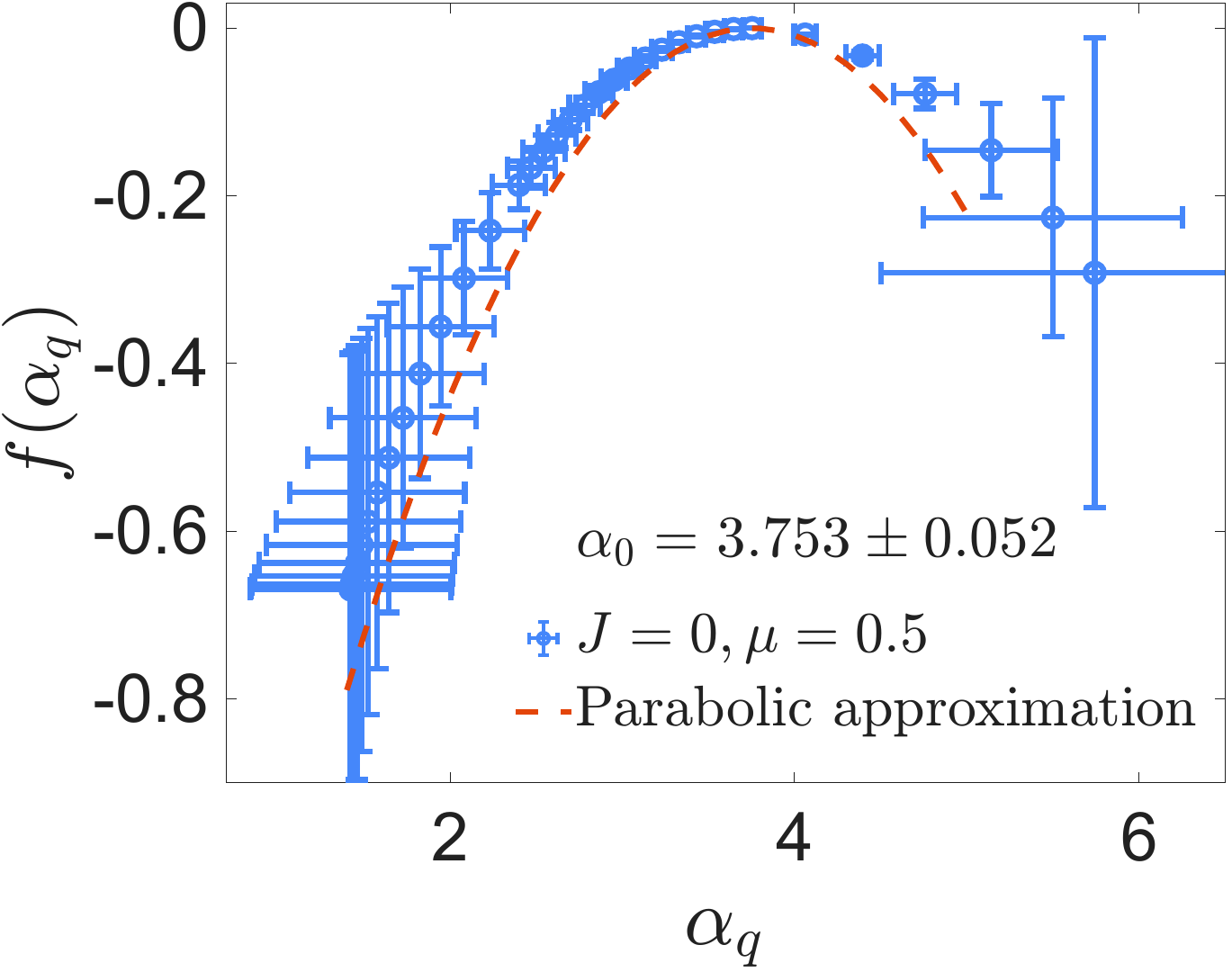} \vspace{0.1cm}\\
  	\includegraphics[width=5cm]{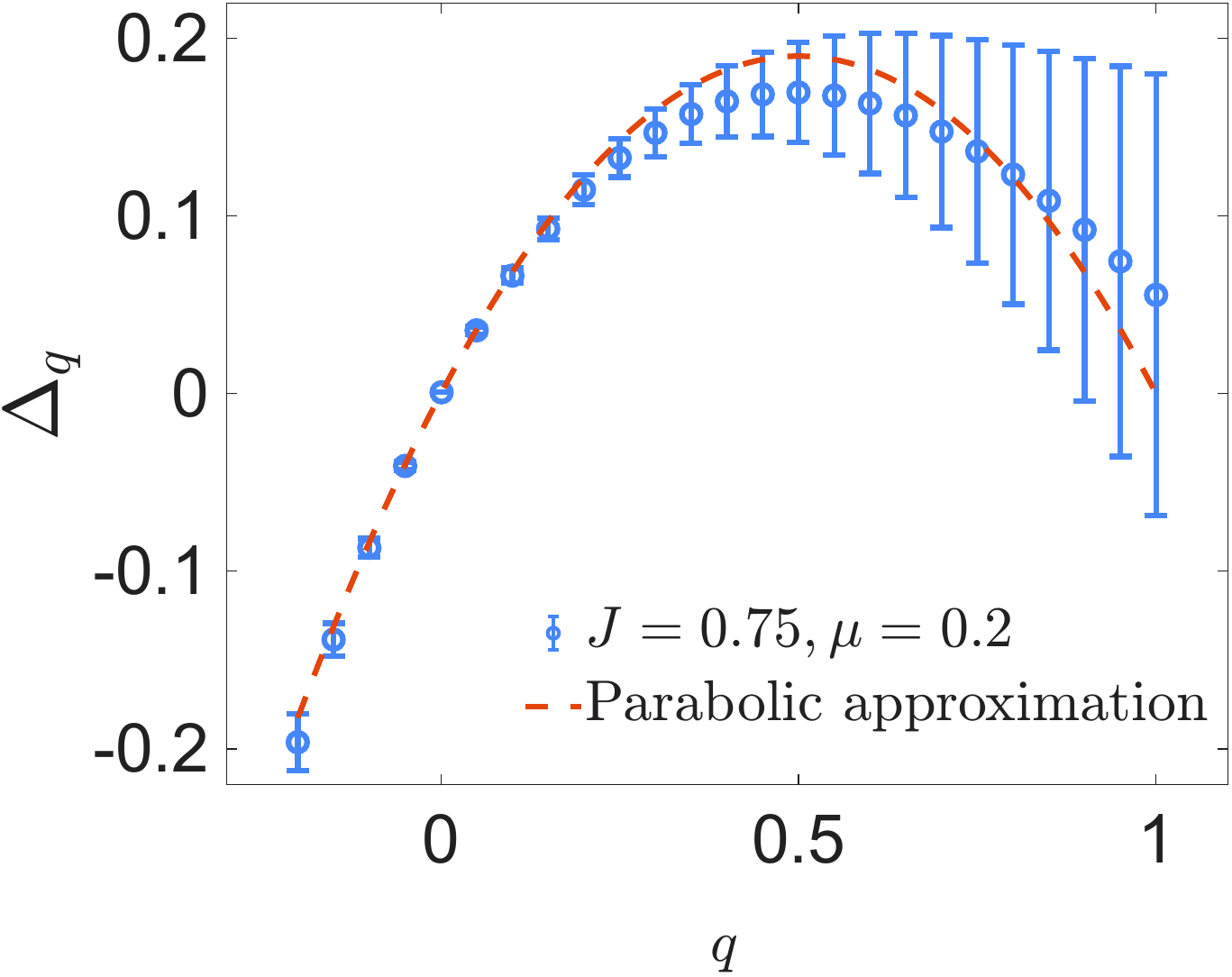} \hspace{0.2cm}
  	\includegraphics[width=5cm]{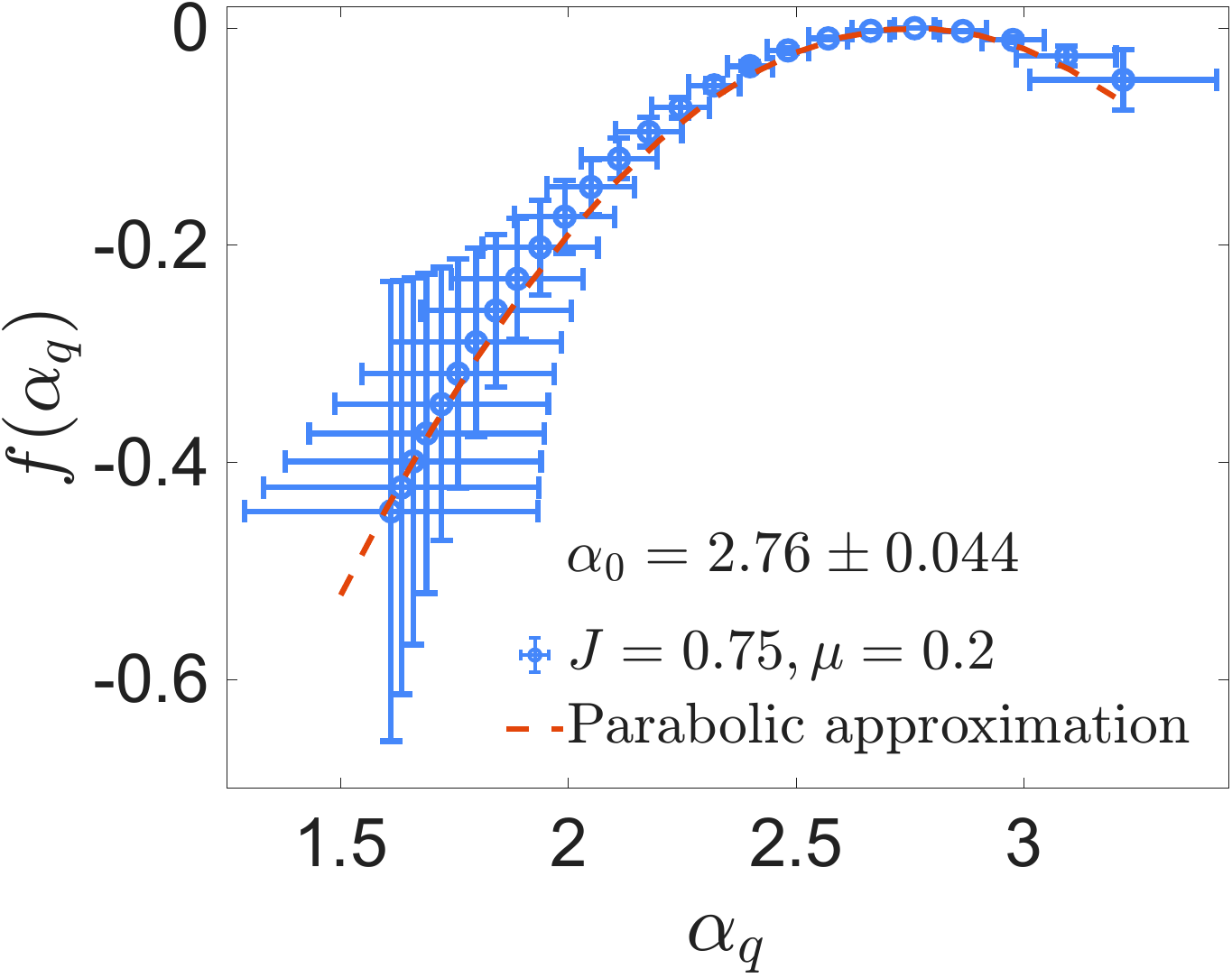}
  	\caption{Multifractality spectra for MIPTs of class D ($J=0,\mu=0.5$; top panels) and DIII ($J=0.75,\mu=0.2$; bottom panels). {\it Left panels:} Anomalous dimensions $\Delta_q$ characterizing the scaling of the moments $\overline{C^q(r)}$. 
  		{\it Right panels:} Singularity spectra $f(\alpha)$. 
  		The positions of the maxima,
  		$\alpha_0=3.75$ for class D and $\alpha_0=2.76$ for class DIII, determine the power-law scaling of the typical correlation function,
  		$C^{\rm typ}(r) \sim r^{-\alpha_0}$. 
  		Dashed lines in all panels correspond to parabolic approximation, $f(\alpha)=-(\alpha-\alpha_0)^2/4(\alpha_0-2d)$ and $\Delta_q=cq(1-q)$, with $c=\alpha_0-2$. While this approximation is not expected to be exact for either of the two MIPTs, it approximates rather well the data in the case of class DIII, with larger deviations for the class-D MIPT. 
  	}
  	\label{Fig:f_alpha_critical}
  \end{figure*}

Left panels of Fig.~\ref{Fig:f_alpha_critical} display the numerically obtained spectra of the anomalous dimensions $\Delta_q$ for the class-D (top) and class-DIII (bottom) MIPTs. The curvature of the $\Delta_q$ spectra is a manifestation of multifractality. An alternative characterization of the multifractality is provided by the singularity spectrum $f(\alpha)$, defined as the Legendre transform of $\tau_q$, i.e., $f(\alpha_q) = q\alpha_q - \tau_q$, where $\alpha_q = d\tau_q/dq$. The location $\alpha_0$ of the maximum of the $f(\alpha)$ curve governs the scaling of the typical correlation function, $C^{\rm (typ)}(r) \equiv \exp(\overline{\ln C(r)}) \sim r^{-\alpha_0}$. The numerical results for $f(\alpha)$ for both MIPTs are shown in right panels of Fig.~\ref{Fig:f_alpha_critical}. 
Technical details of extracting $\Delta_q$ and $f(\alpha)$ are presented in Appendix \ref{app:multifractal}.

We find $\alpha_0= 3.75 \pm 0.05$ for the class-D transition ($J=0$) and  $\alpha_0= 2.76 \pm 0.04$ for class DIII ($J=0.75$). These values are in agreement with those (3.64 and 2.77, respectively) obtained from the scaling of  $C^{\rm (typ)}(r)$ above (Figs.~\ref{Fig:Cr_J0} and \ref{Fig:Cr_J0p75}). A small difference in the case of class-D transition is because of different numerical procedures used: scaling as a function of $\tilde{r}$ above and as a function of $r=L/2$
 here (see Appendix \ref{app:multifractal}). While for $L\to \infty$ these two procedures should give identical values, finite-size corrections may be slightly different. 

If the spectra $\Delta_q$ and $f(\alpha)$ were exactly parabolic, they would have the form
 $f(\alpha)=-(\alpha-\alpha_0)^2/4(\alpha_0-2d)$ and $\Delta_q=cq(1-q)$, with $c=\alpha_0-2$. It is known that multifractality spectra at Anderson-localization transitions are in general not parabolic, and we do not expect strict parabolicity also for MIPTs studied here. We find it, however, instructive, to include the parabolic-approximation lines in Fig.~\ref{Fig:f_alpha_critical} for comparison. It is seen that this approximation works quite well for the class-DIII transition,  whereas deviations from it are substantially larger for class D.

  %%%%%%%%%%%%%%%%%%%%%%%%
  %%%%%%%%%%%%%%%%%%%%%%%%%

	\subsection{Fluctuations of  mutual information \texorpdfstring{$\mathcal{I}_{ac}$}{I\_ac}}
	\label{sec:numerical_statistics}

%%%%%%%%%%%%%%%%%%%%
	\begin{figure*}[!htbp]
		\centering
        \subfigure[]{\label{fig:Pro_lnIac_vs_L_mu0p45_J0}
		      \includegraphics[width=5.5cm]{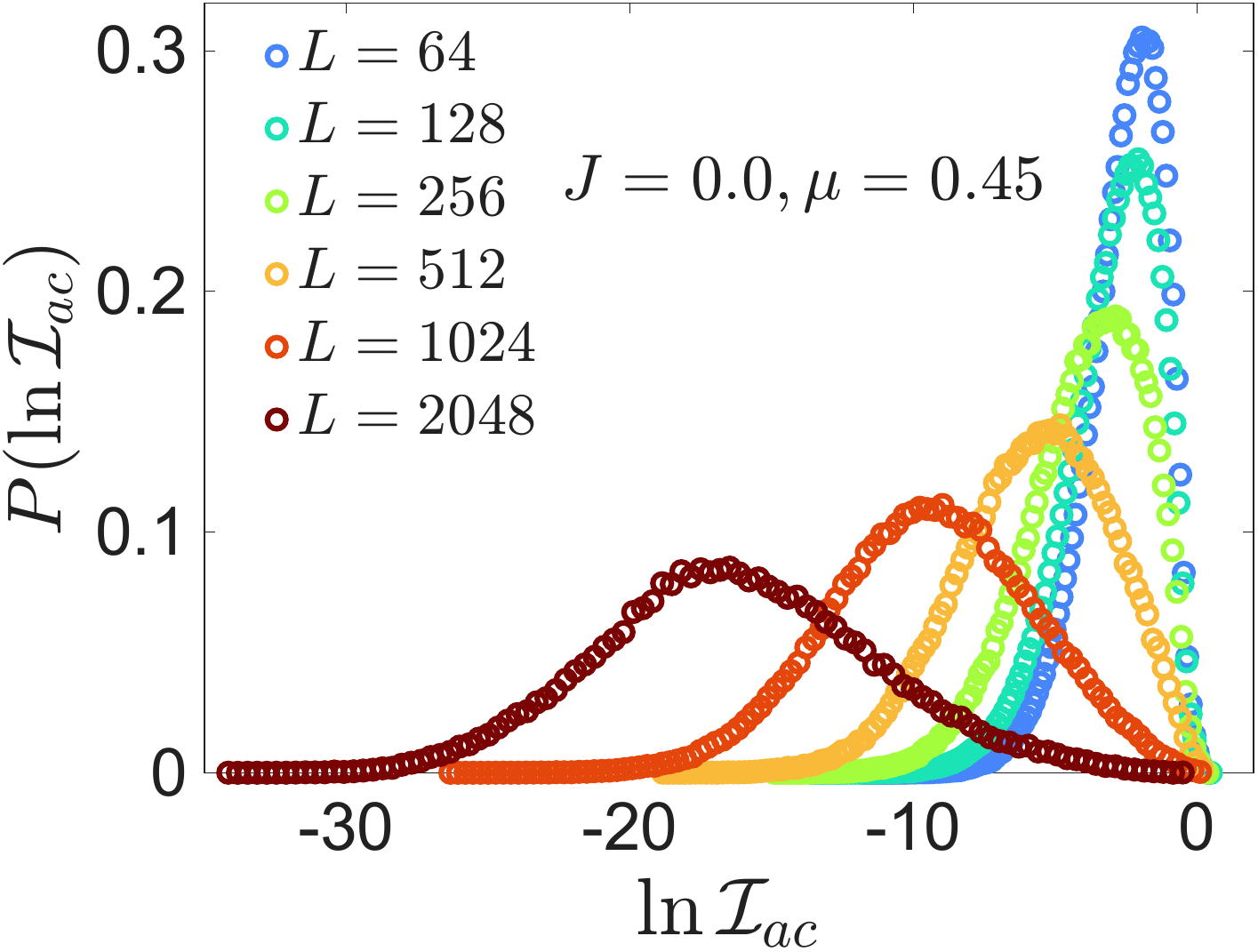} \hspace{0.2cm}}
        \subfigure[]{\label{fig:Pro_lnIac_vs_L_mu0p5_J0}
		      \includegraphics[width=5.5cm]{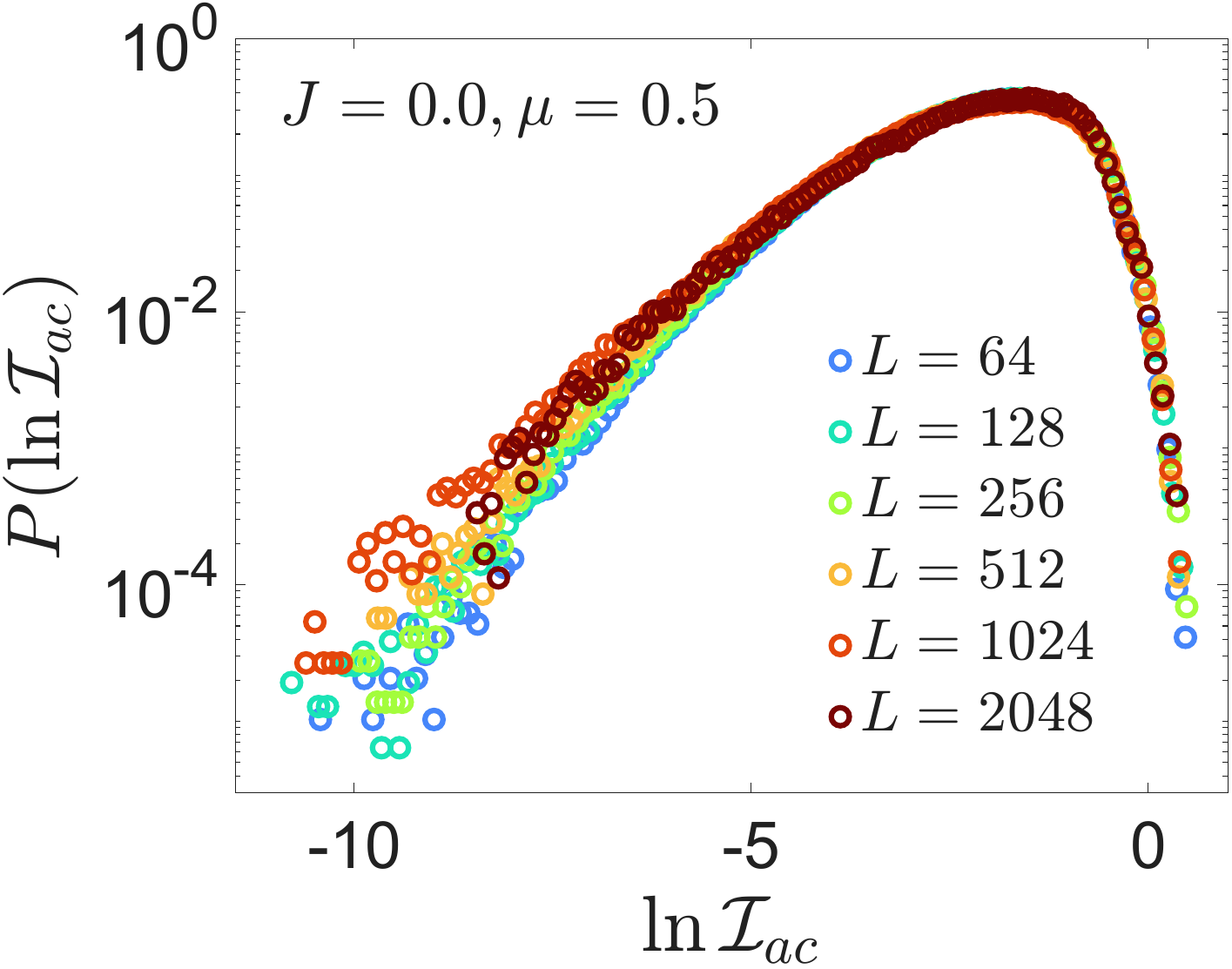}}
		\caption{Statistics of mutual information $\mathcal{I}_{ac}$ in class D ($J=0$). (a): Probability distribution of $\ln \mathcal{I}_{ac}$ in the localized phase ($\mu = 0.45$). The position of the maximum of $P(\ln \mathcal{I}_{ac})$ moves to the left linearly with $L$, which corresponds to exponential localization, and the distribution broadens. See Fig.~\ref{Fig:var_Iac_vs_L_mu0p45_J0} and associated text for the analysis of scaling of average value of this distribution, $\overline{\ln \mathcal{I}_{ac}}$, and of its variance. (b): Distribution $P(\ln \mathcal{I}_{ac})$ at the MIPT point ($\mu=0.5$) is system-size independent, which is a manifestation of scale invariance at criticality.
	}\label{Fig:Pro_Iac_vs_L_J0_com}
	\end{figure*}
 %%%%%%%%%%%%%%%%%%%%

%%%%%%%%%%%%%%%%%%%%%%%%%	
	\begin{figure*}[!htbp]
		\centering
		\subfigure[]{\label{fig:Pro_Iac_vs_L_mu0p15_J0p75}
			\includegraphics[width=5cm]{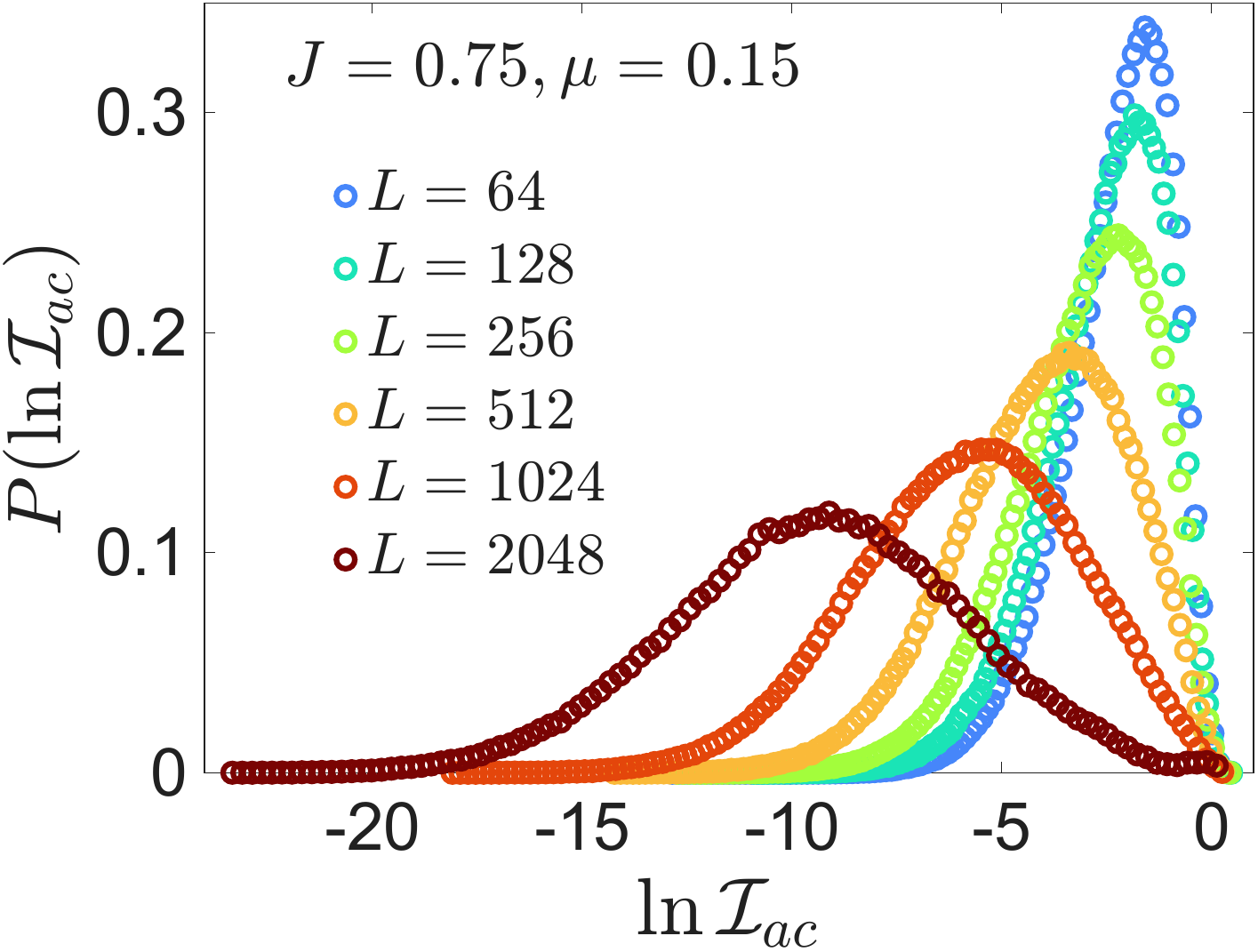} }
		\subfigure[]{\label{fig:Pro_Iac_vs_L_mu0p2_J0p75}
			\includegraphics[width=5cm]{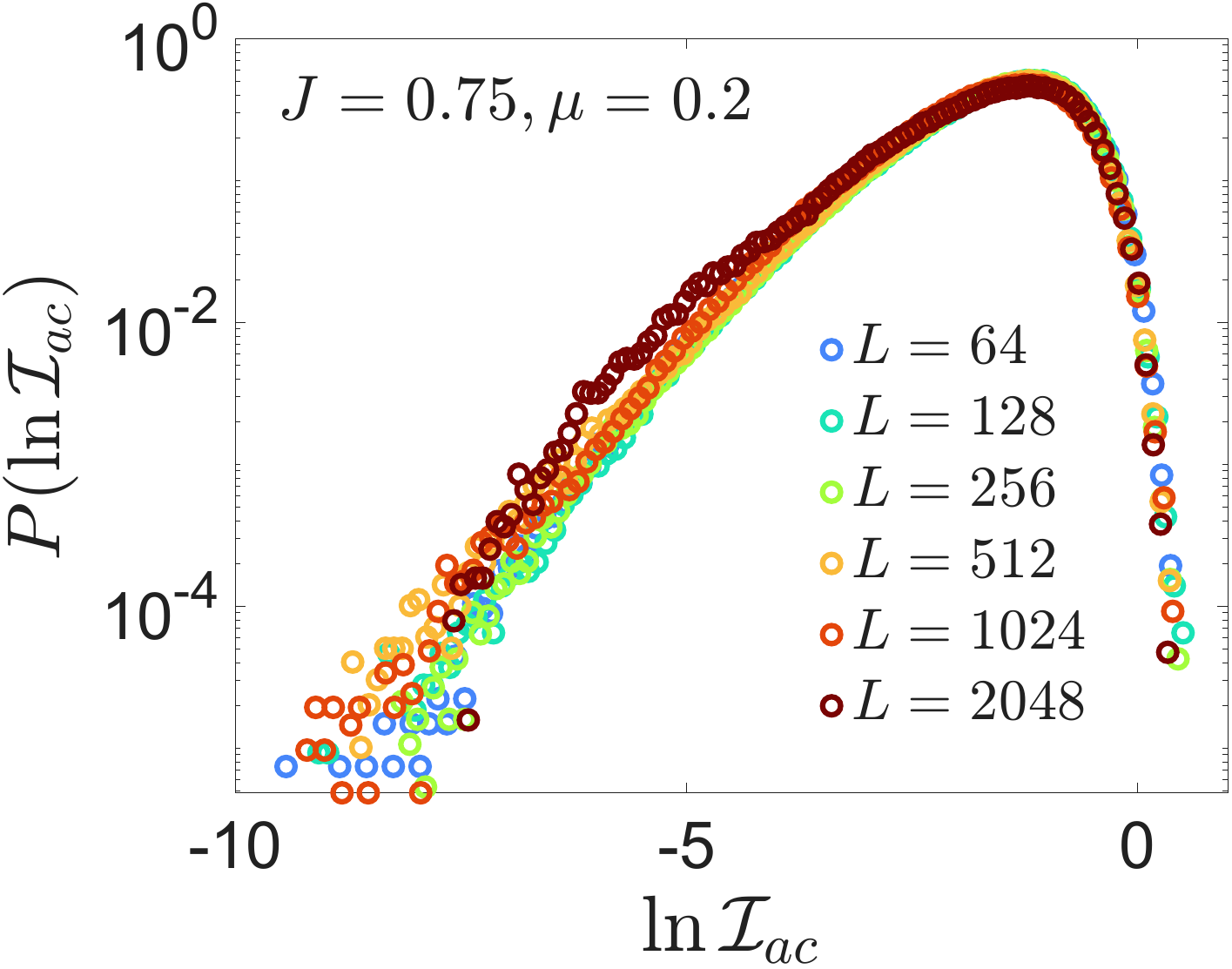} }
		\subfigure[]{\label{fig:Pro_Iac_vs_L_mu0p5_J0p75}
			\includegraphics[width=5cm]{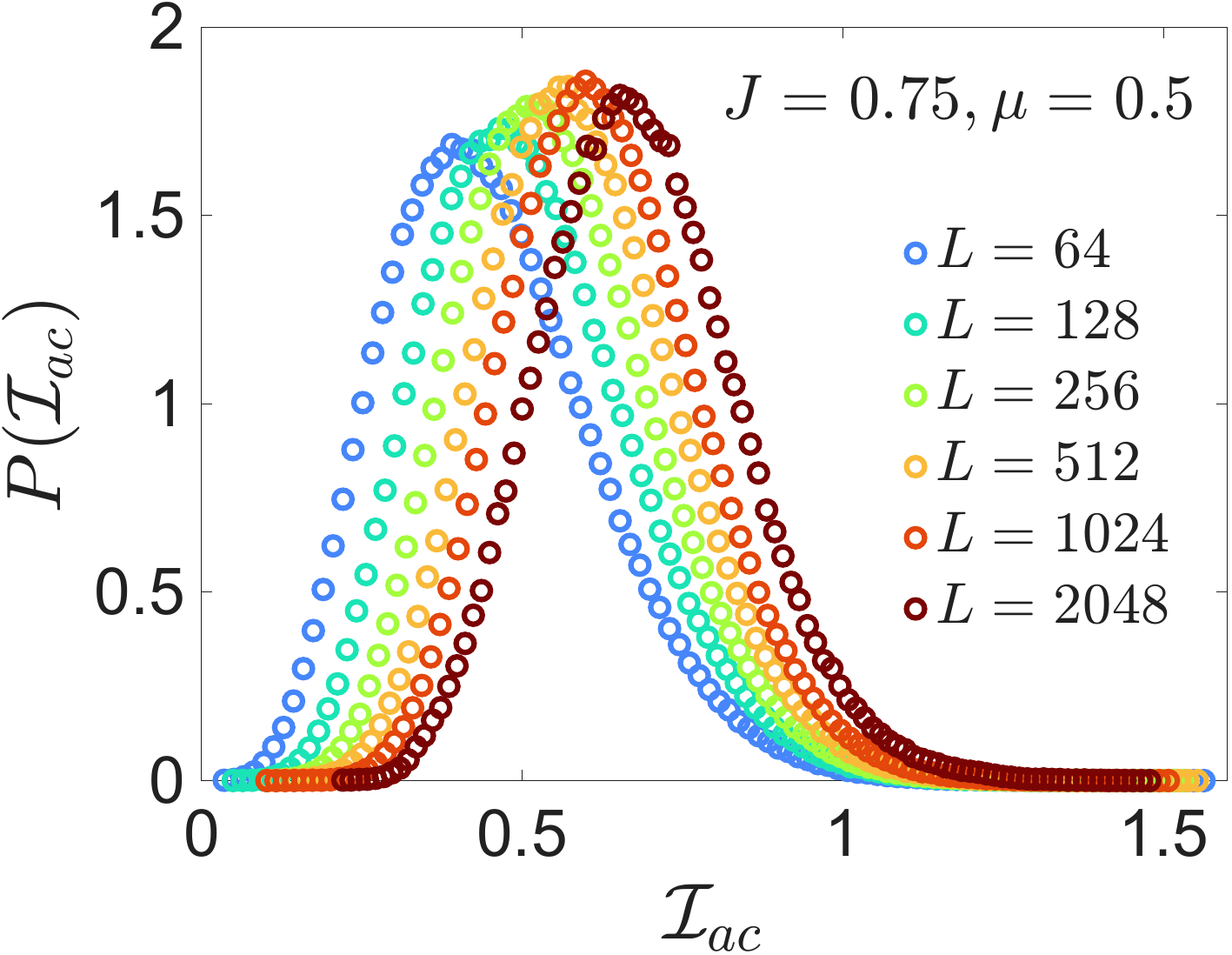}}
		\caption{
   Statistics of mutual information $\mathcal{I}_{ac}$ in class DIII ($J=0.75$). (a): Probability distribution of $\ln \mathcal{I}_{ac}$ in the localized phase ($\mu = 0.15$). The position of the maximum of $P(\ln \mathcal{I}_{ac})$ moves to the left linearly with $L$, which corresponds to exponential localization, and the distribution broadens, in analogy with the localized phase of class D, Fig.~\ref{fig:Pro_lnIac_vs_L_mu0p45_J0}. See Fig.~S7 and the related text in
Supplemental Material \cite{suppl}
 for the analysis of scaling of average value of this distribution, $\overline{\ln \mathcal{I}_{ac}}$, and of its variance. (b): Distribution $P(\ln \mathcal{I}_{ac})$ at the MIPT point ($\mu=0.20$) is system-size independent, which is a manifestation of scale invariance at criticality. (c) In the delocalized regime, the distribution  $P(\mathcal{I}_{ac})$ is nearly Gaussian, with a variance that is approximately independent of system size $L$, in analogy with universal conductance fluctuations. The position of the maximum shifts to the right linearly in $\ln L$ due to ``weak antilocalization'' renormalization. 
}\label{Fig:Pro_Iac_vs_L_J0p75_com}
	\end{figure*}
%%%%%%%%%%%%%%%%%%%%%%%%%

In sections \ref{sec:numerical_fss} and
\ref{sec:numerical_entanglement}, we analyzed the scaling of the ensemble-averaged mutual information $\overline{\mathcal{I}_{ac}}$ and used it to determine the phase diagram and the critical exponents $\nu$. Here, we will explore fluctuations of $\mathcal{I}_{ac}$. These fluctuations bear analogy  with mesoscopic conductance fluctuations in disordered systems (in $d+1$ dimensions).  Indeed, the mutual information is related to the covariance $G_{ac}$, see Eq.~\eqref{eq.Gac}, and the latter is a counterpart of the two-terminal conductance \cite{poboiko2025}.

\begin{figure}[!htbp]
	\centering
    	\includegraphics[width=4cm]{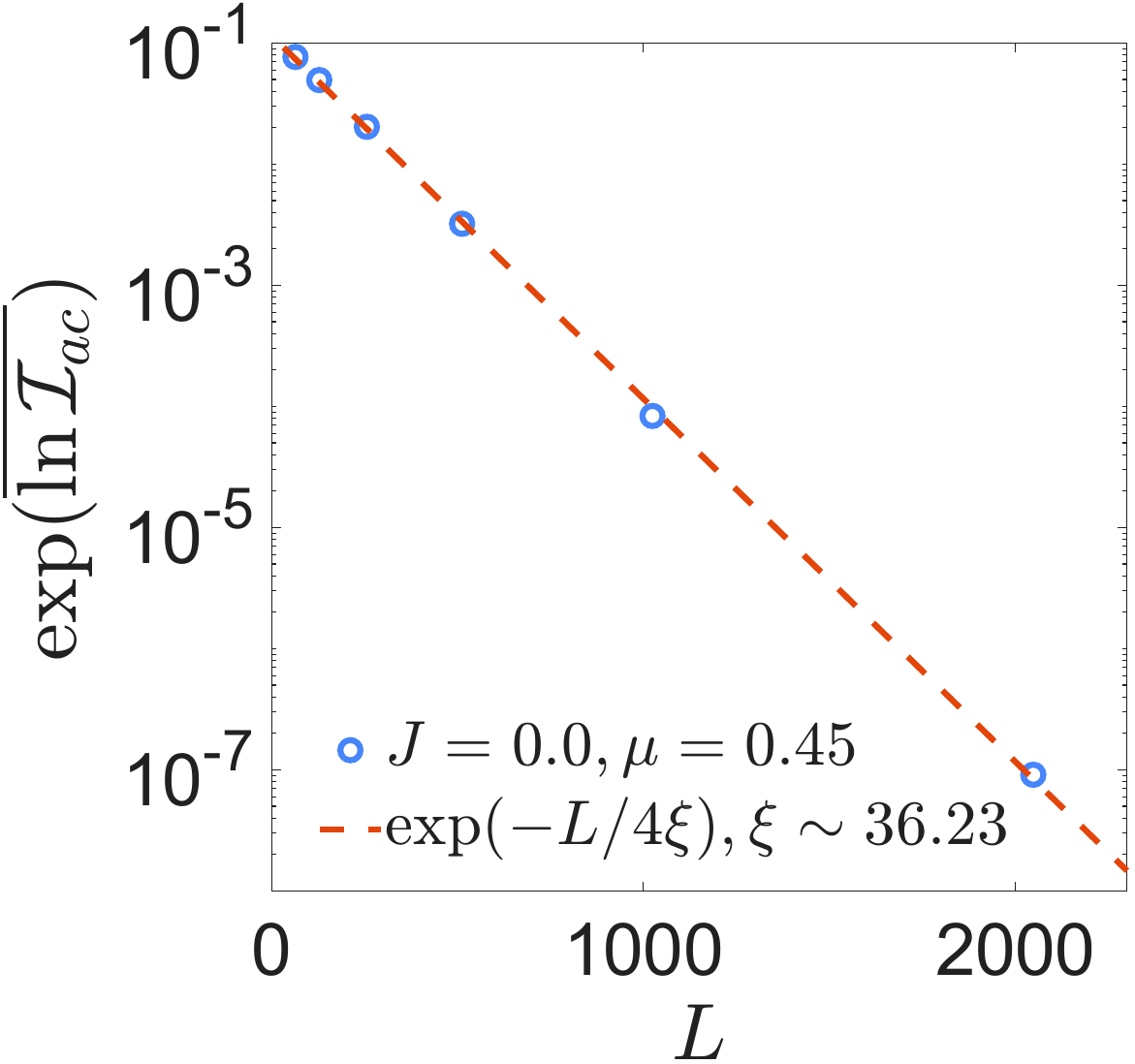} 
		\includegraphics[width=4cm]{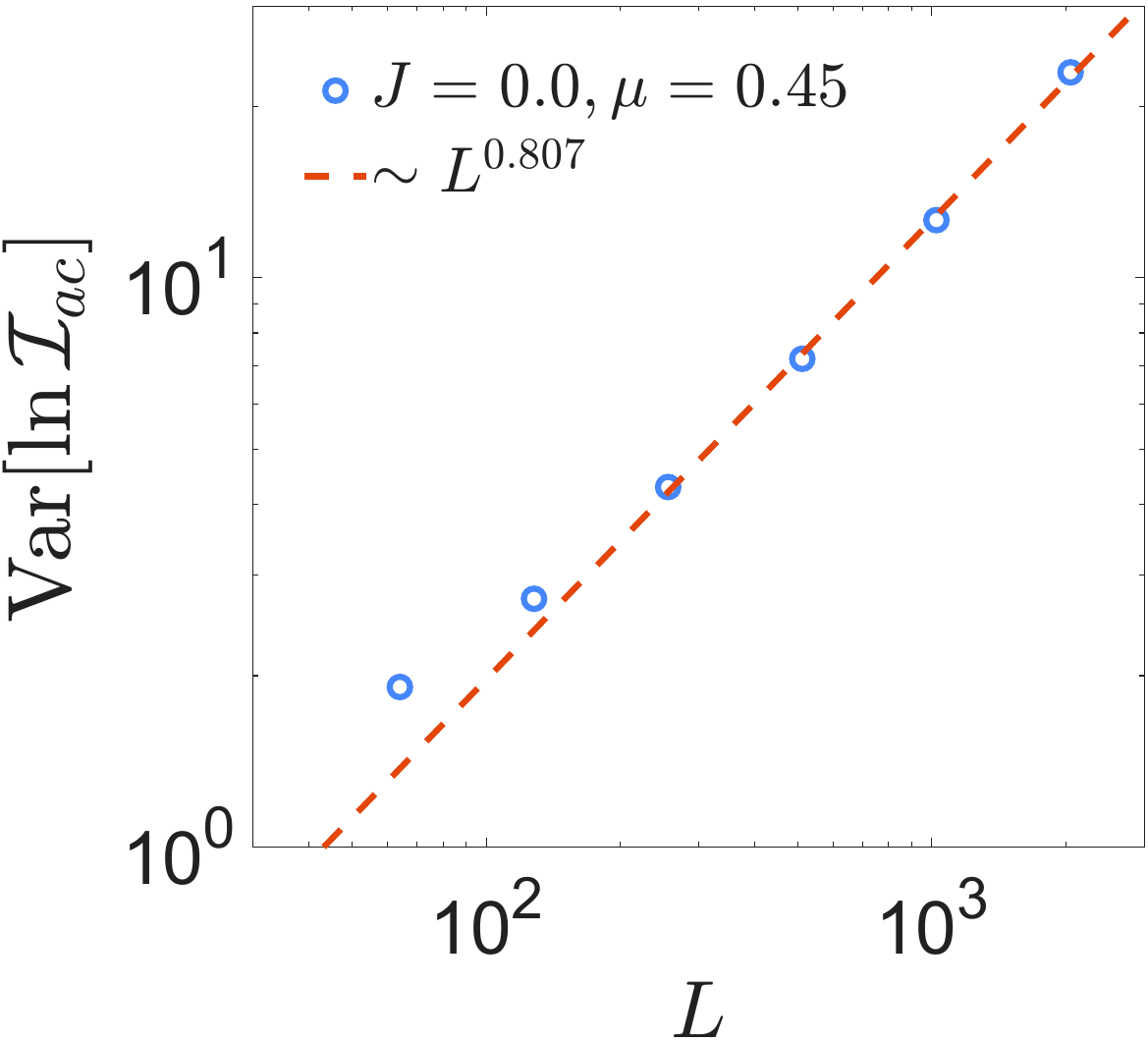} 
    \caption{Characteristics of the distribution of the logarithm of mutual information, $P(\ln \mathcal{I}_{ac})$, in the localized phase of class D ($J=0$, $\mu=0.45$) shown in 
Fig.~\ref{fig:Pro_lnIac_vs_L_mu0p45_J0}.     {\it Left:} Typical value of 
$\mathcal{I}_{ac}$ determined by the average of this distribution,
$\mathcal{I}_{ac}^{\rm (typ)}=\exp(\overline{\ln \mathcal{I}_{ac}})$. 
An exponential decay with $L$ is evident. The dashed line is a fit to
$\mathcal{I}_{ac}^{\rm (typ)} \sim \exp(-L/4\xi)$, yielding $\xi \simeq 36$. 
{\it Right:} Variance of $\ln \mathcal{I}_{ac}$. The dashed line is a power-law fit Var$[\ln \mathcal{I}_{ac}] \sim  L^{\eta}$, yielding $\eta = 0.81$. 
}\label{Fig:var_Iac_vs_L_mu0p45_J0}
\end{figure}

We discuss first the results for the localized phase; the corresponding distributions of the logarithm of mutual information, $P(\ln \mathcal{I}_{ac})$, are shown in Fig.~\ref{fig:Pro_lnIac_vs_L_mu0p45_J0} for class D and in Fig.~\ref{fig:Pro_Iac_vs_L_mu0p15_J0p75} for class DIII. The observed behavior is very similar for both symmetry classes. The position of the maximum moves to the negative direction linearly with $L$, which is one more manifestation of exponential localization. This is confirmed by calculation of the typical value of the mutual information, $\mathcal{I}_{ac}^{\rm (typ)}=\exp(\overline{\ln \mathcal{I}_{ac}})$, as shown in the left panel of 
Fig.~\ref{Fig:var_Iac_vs_L_mu0p45_J0}
 for the class-D data. 
The data presented there are very well fitted to
$\mathcal{I}_{ac}^{\rm (typ)} \sim \exp(-L/4\xi)$. The obtained value of the localization length, $\xi \simeq 36$, is close to those found (for the same point in the localized phase) from the exponential decay of the average and typical correlation functions, see left panel of Fig.~\ref{Fig:Cr_J0}. The difference can be attributed to finite-site effects (subleading
 corrections to the asymptotic scaling). 

 %%%%%%%%%%%%%%%%%%%%%%%%
%%%%%%%%%%%%%%%%%%%%%%

The localized-phase distributions $P(\ln \mathcal{I}_{ac})$ exhibit clear broadening with increasing $L$. It can be characterized by the variance $\text{Var}[\ln \mathcal{I}_{ac}]$, which is found to scale as power law of system size, $\text{Var}[\ln \mathcal{I}_{ac}] \sim  L^{\eta}$. For the class-D data of Fig.~\ref{fig:Pro_lnIac_vs_L_mu0p45_J0}, we get $\eta\simeq 0.81$, see 
right panel of Fig.~\ref{Fig:var_Iac_vs_L_mu0p45_J0}. 
We performed a similar analysis for several points in the localized phase of the class-DIII model and obtained values of $\eta$ in the range from 0.65 to 0.73, see Fig.~S7
in Supplemental Material \cite{suppl}. 
It is plausible that the value of $\eta$ characterizing the localized phase is universal for systems of given dimensionality, i.e., does not depend on the symmetry class and on the specific point of the phase diagram. We thus get a numerical estimate $\eta = 0.7 \pm 0.1$. It was conjectured in Ref.~\cite{poboiko2025} that the exponent $\eta$ for a free-fermion monitored system in $d$ spatial dimensions is given by twice the growth exponent $\delta$ of the Kardar-Parisi-Zhang (KPZ) problem \cite{kardar1986dynamic} in $d+1$ dimensions. This conjecture is based on an analogy with the Anderson localized phase in $d+1$ spatial dimensions, for which a connection to the KPZ universality has been established  \cite{prior2005conductance,mu2024kardar,swain2026two,lemarie2019glassy}. 
If this conjecture holds, the value of $\eta$ for $d=1$ monitored free-fermion systems should be equal to 2/3. Our numerical result $\eta = 0.7 \pm 0.1$ is in good agreement with this value, thus supporting the conjecture.

The distributions $P(\ln \mathcal{I}_{ac})$ at the MIPT points
are shown in Figs.~\ref{fig:Pro_lnIac_vs_L_mu0p5_J0} and \ref{fig:Pro_Iac_vs_L_mu0p2_J0p75} for classes D and DIII, respectively. It is evident that $P(\ln \mathcal{I}_{ac})$ is $L$-independent, which reflects the scale invariance of the critical theory. This property of the distribution of mutual information at MIPT criticality is a counterpart of the scale invariance of the conductance distributions at Anderson transitions \cite{evers08}. 

Finally, Fig.~\ref{fig:Pro_Iac_vs_L_mu0p5_J0p75}
presents the distribution $P(\mathcal{I}_{ac})$ in the delocalized phase of the class-DIII model. 
In this case, it is expected \cite{poboiko2025} that $P(\mathcal{I}_{ac})$ takes a Gaussian form for large $L$, with an $L$-independent variance, in analogy with celebrated universal conductance fluctuations. This is indeed the behavior that we observe. The position of the maximum of the distribution moves linearly in $\ln L$ towards larger values of $\mathcal{I}_{ac}$. This is 
due to the RG flow of the coupling constant of the class-DIII NLSM (``weak antilocalization'')
and is in direct correspondence with the logarithmic increase of the average value $\overline{\mathcal{I}_{ac}}$ discussed in 
Sec.~\ref{sec:numerical_entanglement} above, see
Fig.~\ref{fig:Iac_vs_L_logfit_com}.

   While the data for the distribution of mutual information in Fig.~\ref{Fig:Pro_Iac_vs_L_J0p75_com} corresponded to $J=0.75$, we have performed analogous study also for other values of $J$ in class DIII. The results collected in Supplemental Material
    (see Figs.~S6 and S7) confirm the universality of the physics of the statistics of $P(\mathcal{I}_{ac})$ discussed above.

	\section{Summary and outlook} \label{sec:summary}

In this paper, we have explored the model of a Majorana chain with a time-independent Hamiltonian   \eqref{eq:Hamiltonian} subjected to continuum monitoring implemented via quantum state diffusion, with a particular focus on MIPTs. We have combined the analytical study employing the NLSM framework with a detailed numerical investigation of systems with length up to $L=2048$. The key observables that we considered to characterize the phases of the system and the MIPTs include the Majorana correlation function $C(r)$, the mutual information $\mathcal{I}_{ac}$ between two disjoint regions $a$ and $c$, and the half-chain entanglement entropy $S_A$.
Whenever a comparison is possible, our numerical results are in a very good agreement with analytical predictions. 

Our key results are summarized as follows:

\begin{enumerate}

\item  We have carried out a derivation of the NLSM field theory starting from the considered microscopic model. The theory belongs to symmetry class D for the special case of measurement-only dynamics ($J=0$) and to class DIII otherwise. The NLSM leads to many analytical predictions, including the expected structure of the phase diagram and behavior of various observables.

\item We have used the finite-size scaling analysis, with mutual information as the main scaling observable, to map the phase diagram of the model, which is shown in the left panel of Fig.~\ref{Fig:phase_diagram_Majorana}.

\item The central result of the finite-size scaling analysis is the determination of the critical exponents $\nu$ characterizing the MIPTs.  We find $\nu = 1.80 \pm 0.02$ for the class-D transition between two topologically distinct localized phases  and $\nu = 2.4 \pm 0.1$ for the class-DIII MIPT of ``metal-insulator'' type. 

\item We have studied the behavior of  $C(r)$,  $\mathcal{I}_{ac}$, and $S_A$ across the phase diagram. In the localized phase, the ensemble-averaged and typical values of
$C(r)$ and $\mathcal{I}_{ac}$ decay exponentially, while $S_A$ exhibits the area-law (saturation) behavior. In the delocalized phase (that exists for class DIII), $r^2C(r)$, $\mathcal{I}_{ac}$, and 
$S_A$ increase asymptotically as $\ln r$, $\ln L$, and $\ln^2 L$, respectively, due to the one-loop RG flow of the NLSM coupling (analog of weak antilocalization in the physics of disordered systems). 

\item At the MIPT, all observables demonstrate the behavior characteristic of a critical point. In particular, the average correlation function $\overline{C(r)}$ decays as $1/r^2$, the average mutual information becomes $L$-independent, and the entropy  grows logarithmically, $\overline{S_A}(L) \simeq \chi \ln L$ with $\chi$ being a universal number for an MIPT of a given universality class. We find numerically
$\chi \simeq 0.26$ and $\chi \simeq 0.38$ for MIPTs of class D and class DIII, respectively.

\item  We have explored the multifractality of $C(r)$ at the MIPTs of both symmetry classes and determined the corresponding spectra of anomalous dimensions $\Delta_q$ and singularity spectra $f(\alpha)$, Fig.~\ref{Fig:f_alpha_critical}. These spectra are universal characteristics of an MIPT of a given universality class. 
The position $\alpha_0$ of the maximum of $f(\alpha)$ governs the scaling of the typical correlation function, 
$C^{\rm (typ)}(r) \equiv \exp(\overline{\ln C(r)}) \sim r^{-\alpha_0}$. 
We have obtained $\alpha_0= 3.75 \pm 0.05$ for the class-D transition and  $\alpha_0= 2.76 \pm 0.04$ for the MIPT of class DIII. 

\item   We have also studied fluctuations of the mutual information $\mathcal{I}_{ac}$, which have much in common with mesoscopic conductance fluctuations in disordered systems. In the localized phase, the distribution of 
$-\ln \mathcal{I}_{ac}$ is characterized by the average that grows linearly with $L$, which is a manifestation of exponential localization, and by the variance that scales as $L^{\eta}$. We find numerically $\eta \simeq 0.7 \pm 0.1$, which supports a conjecture that $\eta = 2 \delta$, where $\delta$ is the KPZ growth exponent equal to 1/3 for 1+1 dimensions. In the delocalized phase (in class DIII), the distribution of $\mathcal{I}_{ac}$ becomes Gaussian with an approximately $L$-independent variance, in analogy with universal conductance fluctuations. 

\item Many of the characteristics that we studied are predicted to be universal at the MIPT (for a given spatial dimensionality, symmetry class and topology). This includes in particular the critical index $\nu$, the prefactor $\chi$ of the logarithmic growth of the entropy $S_A$ at criticality, the average value of the mutual information $\mathcal{I}_{ac}$ and its full distribution function, as well as the multifractality spectra $\Delta_q$ and $f(\alpha)$ characterizing critical fluctuations of the correlation function $C(r)$. On the analytical side, the universality is supported by mapping of different microscopic models onto the same NLSM field theory. We have numerically corroborated the universality by analyzing properties at different critical points on the MIPT line (in class DIII). Furthermore, a comparison with previous results obtained within distinctly different microscopic models---for those observables for which such results are available---provided additional support for the expected universality. 

At the same time, our results for the exponents $\nu$ are significantly different from those found for the corresponding 2D Anderson transitions: the thermal quantum Hall transition (class D) and the transition between the thermal metal and insulator in class DIII.
This is a clear demonstration of a difference in universality classes due to different replica limits ($R\to 0$ for Anderson transitions and $R\to 1$ for the MIPTs).  

\end{enumerate}

Our work paves the way for further investigations of monitored systems in a variety of interesting and important directions. We briefly mention several of them.

First, it will be interesting to extend this analysis to MIPTs in other symmetry classes, in particular, those that should host MIPTs in $d=1$ spatial dimensionality (like classes D and DIII studied here). 

Second, we studied here the model of a monitored Majorana chain by exploring properties of the steady ensemble in the limit of a very long time $t$. One can also investigate the finite-$t$ dynamics, as was done in Ref.~\cite{poboiko2026quantum} for the case of complex fermions. This includes, in particular, a complementary approach to finite-size scaling analysis, which would provide an additional verification of the obtained values of the critical exponent $\nu$. 

Third, it will be interesting to explore in detail various manifestations of the physics of topological edge states \cite{pan2025topological} in both classes D and DIII. 

Last but not least, the effect of including interaction in the problem is of much interest. Recent works \cite{poboiko2024,foster2025field} addressed this problem for the case of 1D monitored complex fermions. There, it was found that, while in the absence of interaction the system is always  localized in the thermodynamic limit, switching on interaction creates two MIPTs: one for charge degrees of freedom and another for information. The effect of interaction on monitored Majorana fermions in class DIII was considered very recently in Ref.~\cite{foster2026free}, where it was argued that the MIPT critical point is not affected by interaction in this case. It would be interesting to explore the status of this conjecture (i.e., to investigate the RG relevance of the interaction-induced term in the NLSM at the non-interacting fixed point) by means of analytical and numerical approaches. The case of class D, in which it may be expected that a weak interaction will lead to emergence 
of a phase with long-range entanglement between two topologically distinct localized phases, thus splitting the MIPT into two transitions, is also very interesting.

\acknowledgments

We acknowledge support by the Deutsche Forschungsgemeinschaft (DFG, German Research Foundation) -- 553096561. The authors acknowledge support by the state of Baden-W{\"u}rttemberg through bwHPC, which was used for the numerical computations presented in this work. 

\section*{AI Use Disclosure}
The authors acknowledge the use of ChatGPT 6.2 for assistance of the derivation of the gradient expansion of the NLSM presented in Appendix~\ref{app:NLSM}.

\section*{Data Availability}
The data that support the findings of this article are openly available \cite{Data}.

	\appendix

\section{Numerical implementation of the system evolution}
\label{app:implementation}

In this appendix, we present details of the computational method for implementing the evolution of the system as defined by the microscopic model in Sec.~\ref{sec:implementation}. 
Our approach for the numerical implementation essentially follows that of Refs.~\cite{turkeshi2021,fava2023,Kells2023}. We thus restrict ourselves to a relatively brief description of the method.

	Since both the Hamiltonian and measurement operators are quadratic, the many-body state remains Gaussian throughout the evolution. Consequently, the many-body wavefunction can be efficiently written in terms of single-particle Bogoliubov modes, avoiding the numerical complexity related to the exponentially large many-body Hilbert space. For convenience of numerical implementation, we introduce the Nambu spinor operator
	\begin{equation}
		\hat{\Psi} = (\hat{c}_1, \dots, \hat{c}_N, \hat{c}_1^\dagger, \dots, \hat{c}_N^\dagger)^T,
	\end{equation}
    which is related to the Majorana operators via $\hat{\gamma}_i = R_{ij} \hat{\Psi}_j$ with the transformation matrix defined in Eq.~\eqref{eq.mat_R}.
    
    Any Gaussian state can be characterized by a set of canonical Bogoliubov annihilation operators,
    \begin{equation}
		\hat{a}_m = \sum_{i=1}^N \left( U_{i,m} \hat{c}_i + V_{i,m} \hat{c}_i^\dagger \right),
	\end{equation}
    which satisfy $\hat{a}_m |\psi\rangle = 0$, where $m = 1, \cdots,N$. In matrix form, the Bogoliubov quasiparticle operators are given by
    \begin{equation}
		\hat{\Omega} = \begin{pmatrix}
		    U^T & V^T \\
            V^\dagger & U^\dagger
		\end{pmatrix} \hat{\Psi},
	\end{equation}
    with	
    \begin{equation}
		\Omega = (\hat{a}_1, \dots, \hat{a}_N, \hat{a}_1^\dagger, \dots, \hat{a}_N^\dagger)^T.
        \label{eq:Bogoliubov-operators-matrix}
	\end{equation}
    To ensure the canonical anticommutation relations between the Bogoliubov-quasiparticle creation and annihilation operators, the $2N\times 2N$ matrix in Eq.~\eqref{eq:Bogoliubov-operators-matrix} must be unitary, i.e., the matrices $U$ and $V$ should satisfy the constraints
    \begin{equation}
		U^\dagger U + V^\dagger V = \mathbb{I}_{N}, \quad
        V^\dagger U^* + U^\dagger V^* = 0,
        \label{eq:U_V_constraints}
	\end{equation}
    where $\mathbb{I}_{N}$ is the $N\times N$ identity matrix.
    For numerical purposes, it is convenient to introduce the $L\times N$ matrix  
    \begin{equation}
		\mathcal{U} = \begin{pmatrix}
		    U  \\
            V
		\end{pmatrix}.
        \label{eq:matrix-cal-U}
	\end{equation}
    The first of the constraints \eqref{eq:U_V_constraints} then becomes 
    \begin{equation}
    \mathcal{U}^\dagger \mathcal{U}=\mathbb{I}_N
    \label{eq:cal_U_orthonorm}
    \end{equation}
    
    We define the two-point correlation matrix in the Nambu basis by 
    \begin{equation}
		D_{ij}  = \begin{pmatrix}
		    \langle \hat{c}_i^\dagger \hat{c}_j\rangle &  \langle \hat{c}_i^\dagger \hat{c}_j^\dagger \rangle \\
            \langle \hat{c}_i \hat{c}_j\rangle &  \langle \hat{c}_i \hat{c}_j^\dagger\rangle 
		\end{pmatrix}.
    \end{equation}
    This correlation matrix can be expressed as 
    \begin{equation}
        D = \mathcal{U} \mathcal{U}^\dagger = \begin{pmatrix}
		    U U^\dagger &  U V^\dagger \\
            V U^\dagger &  V V^\dagger
		\end{pmatrix}
        \label{eq:D-matrix_in_terms_of_U_V}
	\end{equation}

    Thus, a Gaussian state and the associated correlation matrix are fully determined by the matrix $\mathcal{U}$, Eq.~\eqref{eq:matrix-cal-U}. 
    Therefore, the stochastic evolution of the state in Eq.~\eqref{eq:stochastic} can be reformulated as evolution of the matrix $\mathcal{U}$, which allows one to simplify the computational protocol. We initialize the system in a Gaussian state corresponding to the matrix $\mathcal{U}$ of the form
	\begin{equation}
		\mathcal{U}_0 =   \begin{pmatrix}
			\mathbb{I}_N \\
			0
		\end{pmatrix}.
	\end{equation}
We have verified, by taking random initial states, that the choice of the initial state does not affect the final steady state (or, more accurately, a steady ensemble) resulting from long-time monitored dynamics. 
    
In terms of the matrix $\mathcal{U}$, the stochastic evolution including the unitary dynamics and the effect of measurements is implemented as:
	\begin{equation}
		\begin{aligned}
			\mathcal{U}(t+dt) \propto \exp\biggl(- i \mathcal{H} dt + \mathcal{M}^o + \mathcal{M}^e \biggl) \mathcal{U}(t) \,,
		\end{aligned}
		\label{eq:QSD_evo}
	\end{equation}
	where $\mathcal{H}$ is the $L\times L$ coefficient matrix of the Hamiltonian $\hat{H}_{\rm Kitaev}$ in Eq.~\eqref{eq.H_kitaev}, while $\mathcal{M}^o$ and $\mathcal{M}^e$ denote the stochastic measurement contributions on odd and even bonds, respectively. We discretize the stochastic evolution into small time steps $dt$, and implement the dynamics using a z decomposition. Within each time step, the evolution of $\mathcal{U}(t)$ is split into four successive steps:
	\begin{enumerate}
		\item \textit{Unitary evolution}:
		\begin{equation}
	\mathcal{U}(t) \mapsto		 e^{-i \mathcal{H} dt} ~ \mathcal{U}(t),
		\end{equation}
		where $\mathcal{H}$ is the Hermitian Hamiltonian matrix in Eq~\eqref{eq.H_kitaev}.
		
		\item \textit{Odd-bond measurements}, which yield (in combination with the previous step)
		\begin{equation}
	\mathcal{U}(t) \mapsto		 e^{\mathcal{M}^o} ~ e^{-i \mathcal{H} dt}~ \mathcal{U}(t),
		\end{equation}
		where the measurement operator is diagonal in the complex fermion basis,
    \begin{equation}
		\mathcal{M}^o =   \begin{pmatrix}
			M^o & 0 \\
			0 &  -M^o
		\end{pmatrix},
	\end{equation}
    with
		\begin{equation}
			M^o_{jk} = \delta_{jk} \left[
			d\xi_j + \Gamma_j dt \left( 2 \langle \hat{c}_j^\dagger \hat{c}_j \rangle - 1 \right)
			\right].
		\end{equation}
		Here $d\xi_j$ are independent Gaussian random variables with zero mean and variance $\mathbb{E}[d\xi_j^2] = \Gamma_j dt$.
		
		\item \textit{Even-bond measurements}:
		\begin{equation}
	\mathcal{U}(t) \mapsto		e^{\mathcal{M}^e}~ e^{\mathcal{M}^o} ~ e^{-i \mathcal{H} dt}~ \mathcal{U}(t).
		\end{equation}
	For numerical convenience, it is practical to map the even-bond measurement to the odd-bond one via a lattice translation. (Note that this mapping employs the fact that we use periodic boundary conditions.) For this purpose, we introduce a translation operator $\hat{T}$ acting in the Majorana basis, defined by
	\begin{equation}
		\hat{T} \hat{\gamma}_j \hat{T}^{-1} = \hat{\gamma}_{j+1},
	\end{equation}
	which shifts Majorana operators by one site with periodic boundary conditions. The matrix $T$ is a $2N\times 2N$ cyclic permutation matrix, that satisfy $T^{2N}=\mathbb{I}_{2N}$ and $T^\dagger T=\mathbb{I}_{2N}$. Therefore, the translation matrix in the Nambu basis is given by $\tilde{T} =  R^{-1} T R$, with $R$ in Eq.~\eqref{eq.mat_R}.
    The even-bond measurements are then implemented as $e^{\mathcal{M}^e} =  \tilde{T}^{-1}e^{\mathcal{M}^o} \tilde{T}$, so that a combination of all three steps reads
    \begin{equation}
		\tilde{\mathcal{U}}(t+dt) = \tilde{T}^{-1} e^{\mathcal{M}^o} \tilde{T} ~e^{\mathcal{M}^o} ~ e^{-i \mathcal{H} dt}~ \mathcal{U}(t).
    \end{equation}

    \item \textit{Restoring orthonormality, Eq.~\eqref{eq:cal_U_orthonorm}.}

The non-unitary part of the evolution due to measurements violates the  orthonormality condition \eqref{eq:cal_U_orthonorm}.
(At the same time, the second of the constraints \eqref{eq:U_V_constraints} is preserved due to the particle-hole structure of the measurement operators.)
To restore the condition \eqref{eq:cal_U_orthonorm},  a final step is performed, which uses a thin QR decomposition of the matrix $\tilde{\mathcal{U}}(t+dt)$, which has the form $\tilde{\mathcal{U}}(t+dt) = QR$, where $Q$ is a $L\times N$ matrix satisfying $Q^\dagger Q = \mathbb{I}_N$ and $R$ is an upper triangular matrix. 
The obtained matrix $Q$ then yields the sought matrix
$\mathcal{U}(t+dt)$ after the complete time step $dt$ of the evolution. 

  \end{enumerate}

	The procedure is repeated to generate  the time evolution of the system. For a final state at time $t$, the equal-time correlation matrix is then obtained  according to Eq.~\eqref{eq:D-matrix_in_terms_of_U_V}. 
    
To balance the computational efficiency and numerical accuracy, we use a time step $dt=0.02$ throughout this work. We have checked the convergence of the numerical results at small $dt$, which showed that the results for time evolution of observables become essentially insensitive to the choice of $dt$ for $dt\leq 0.05$, as illustrated in the Supplemental Material (Fig.~S8) \cite{suppl}.

 %%%%%%%%%%

\section{Klich-Levitov relation: Generalization to the case of Majorana fermions}
    \label{app:Klich_Levitov}

    \subsection{Derivation of the relation}

    This Appendix is devoted to the derivation and analysis of an analog of the Klich-Levitov relation for the case of Majorana fermions (i.e., in the absence of charge conservation) presented in Sec.~\ref{sec:observables} of the main text.
    To derive this generalized relation, we use the following trick. We consider two disentangled identical replicas of a Majorana system, which are thus described by the same correlation matrix $G_{ij} = i \left\langle \hat{\gamma}_i \hat{\gamma}_j\right\rangle$. 
    Let $\hat{\gamma}^\prime$ be Majorana operators corresponding to the additional replica. We can introduce then complex fermions built from the Majoranas $\hat{\gamma}$ and $\hat{\gamma}^\prime$:
\begin{equation}
\hat{\psi}_n=\frac{1}{2}\left(\hat{\gamma}_n+i\hat{\gamma}_n^\prime\right),\quad\psi^{\dagger}_n=\frac{1}{2}\left(\hat{\gamma}_n-i\hat{\gamma}_n^\prime\right).
\end{equation}
    One can easily check that, from the point of view of these complex fermions, the anomalous averages are absent:
\begin{equation}
\left\langle \hat{\psi}_{i}\hat{\psi}_{j}\right\rangle =\frac{1}{4}\left\langle \hat{\gamma}_{i}\hat{\gamma}_{j}-\hat{\gamma}^\prime_{i}\hat{\gamma}^\prime_{j}\right\rangle =0 \,.
\end{equation}
    Thus, the replicated system can be seen as a charge-conserving system of complex fermions described by the correlation matrix
\begin{equation}
\tilde{G}_{ij}=\left\langle \hat{\psi}^{\dagger}_{i}\hat{\psi}_{j}\right\rangle =\frac{1}{4}\left\langle \left(\hat{\gamma}_{i}-i\hat{\gamma}^\prime_{i}\right)\left(\hat{\gamma}_{j}+i\hat{\gamma}^\prime_{j}\right)\right\rangle = -\frac{i}{2}G_{ij}.
\label{eq:corr-func-G-Gamma}
\end{equation}
It is easy to see that the average density of these effective complex fermions is fixed to $n_i = \tilde{G}_{ii} = 1/2$.
We can now apply the ordinary Klich-Levitov relation to the replicated system, for which we can introduce the ``quasi-charge'' operator of an arbitrary subsystem $X$, $\hat{N}_X = \sum_{i \in X} \hat{\psi}_i^\dagger \hat{\psi}_i = \sum_{i \in X} (1 + i \hat{\gamma}_i \hat{\gamma}_i^\prime) / 2$ and define its cumulants. Noting that the entanglement entropy $S_A$ of the original system is exactly one half of the entropy of the replicated (doubled) system, we obtain
\begin{equation}
S_X=\sum_{q=1}^\infty \zeta(2q) \tilde{C}_X^{(2q)}=\sum^{\infty}_{q=1}\frac{\zeta(2q)}{2^{2q}}C^{(2q)}_{X},
\label{eq:app-S-expansion-C_2q}
\end{equation}
with
\begin{equation}
C^{(2q)}_{X}=2^{2q} \tilde{C}^{(2q)}_{X} =2^{2q} \left\llangle \hat{N}^{2q}_{X} \right\rrangle,
\label{eq:cumulants-C_A_2q}
\end{equation}
For convenience, we have introduced here an additional factor $2^{2q}$ in the definition of the cumulants \eqref{eq:cumulants-C_A_2q}.

The quasi-charge cumulants \eqref{eq:cumulants-C_A_2q} can be expressed, using the Wick theorem, in terms of the complex-fermion correlation matrix $\tilde{G}_X$ restricted to the subsystem $X$, which can be transformed, by virtue of Eq.~\eqref{eq:corr-func-G-Gamma}, to expressions in terms of the Majorana correlation matrix $G_X$:
\begin{align}
C^{(2)}_{X}&=4\Tr\left(\tilde{G}_{X}(1-\tilde{G}_{X})\right)=\Tr\left(-2iG_{X}+G^{2}_{X}\right)\\
C^{(4)}_{X}&=16\Tr\left(\tilde{G}_{X}(1-\tilde{G}_{X})(1-6\tilde{G}_{X}+6\tilde{G}^{2}_{X})\right)\notag\\&=\Tr\left(\left(-2iG_{X}\right)\left(2+iG_{X}\right)\left(2+6iG_{X}-3G^{2}_{X}\right)\right)
\end{align}

The derivation can be straightforwardly extended to the mutual information
\begin{equation}
{\cal I}_{ac}=S_{a}+S_{c}-S_{ac}
\label{eq:app-Iac-def}
\end{equation}
by applying the above result to each of the terms in Eq.~\eqref{eq:app-Iac-def}. 
The first term of the resulting expansion then reads:
\begin{equation}
{\cal I}_{ac} \approx\frac{\pi^{2}}{12}\sum_{i\in a,j\in c}|G_{ij}|^2 \equiv \frac{\pi^2}{12}G_{ac}\,.
\label{eq:app-Iac-approx-Gac}
\end{equation}

\subsection{Numerical verification of the approximation of \texorpdfstring{$S_A$}{S\_A} and \texorpdfstring{${\cal I}_{ac}$}{I\_ac} by leading-order cumulants}

%%%%%%%%%%%%%%%%%%%%%%%%%%
	\begin{figure*}[!htbp]
		\centering
		\includegraphics[width=5cm]{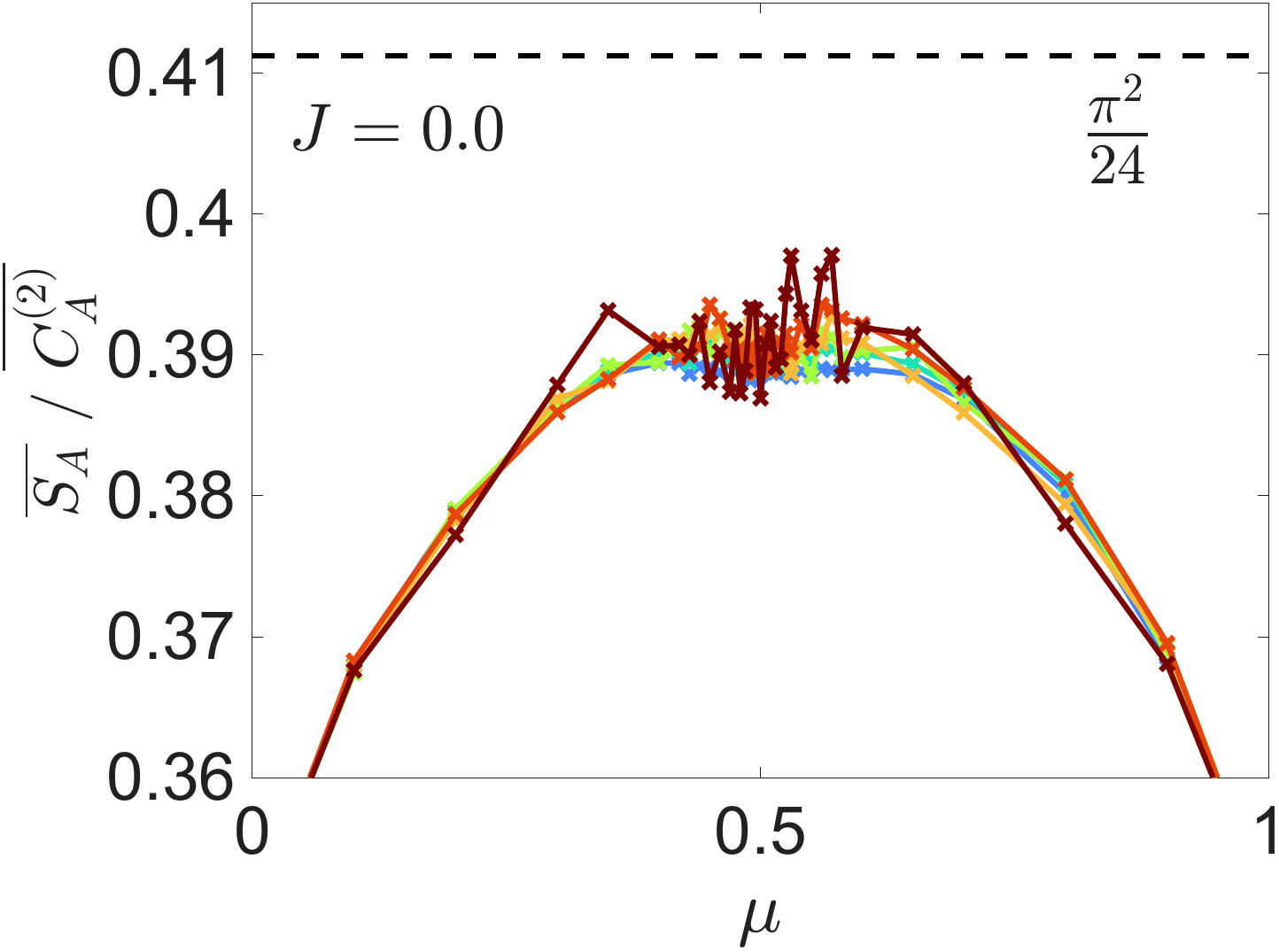} \hspace{0.5cm}
		\includegraphics[width=5cm]{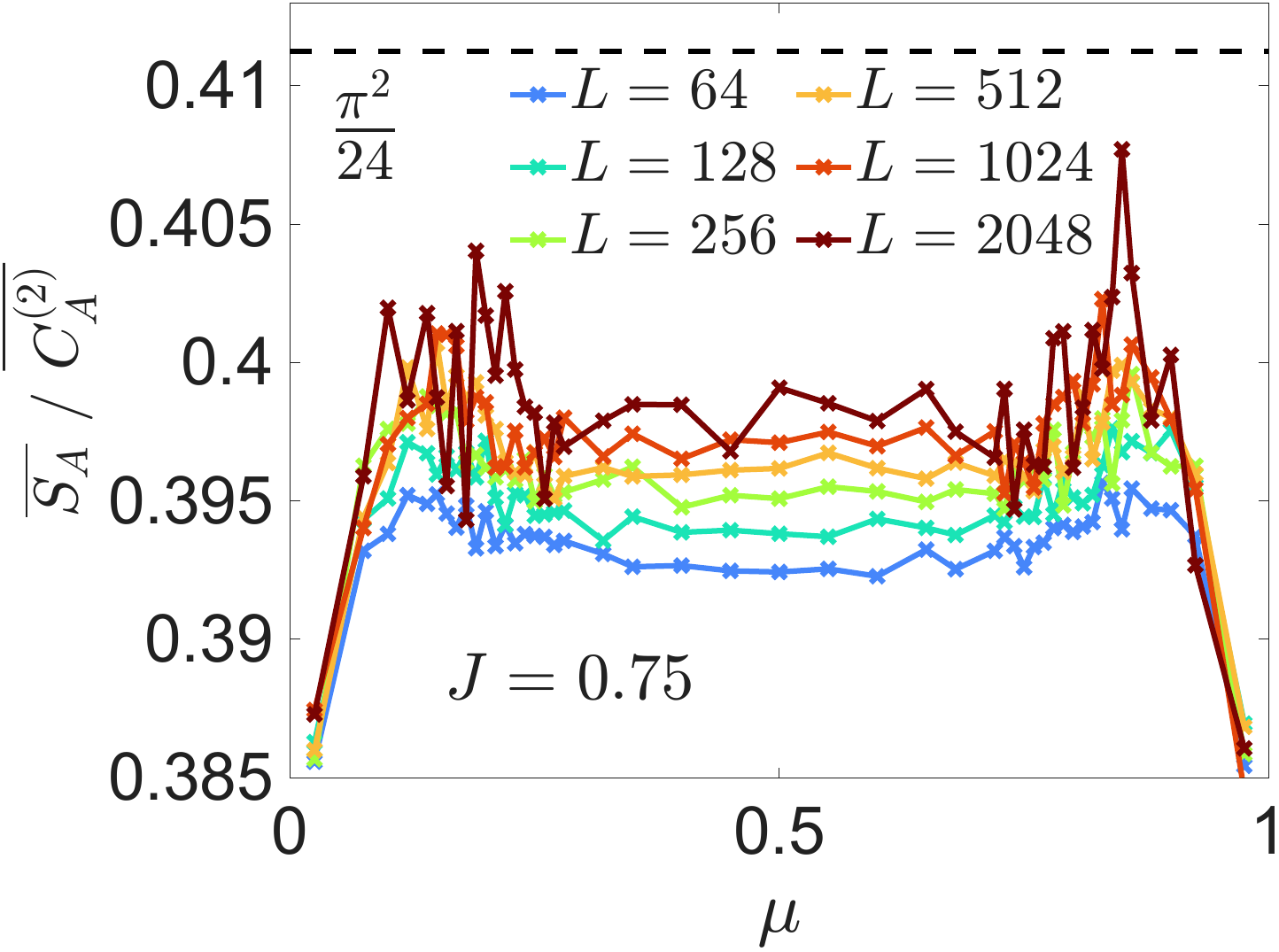} \\ \vspace{0.2cm}
		\includegraphics[width=5cm]{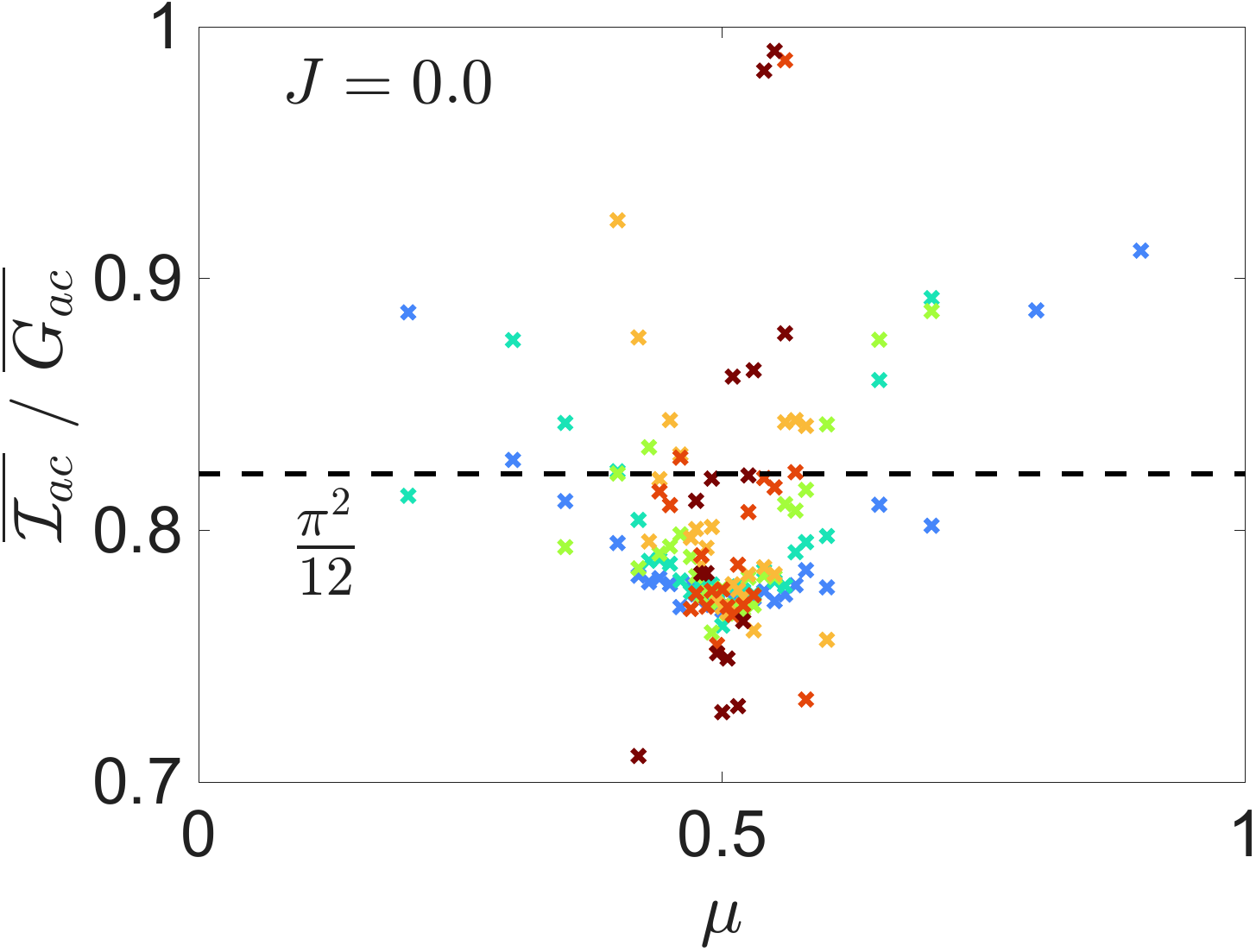} \hspace{0.5cm}
		\includegraphics[width=5cm]{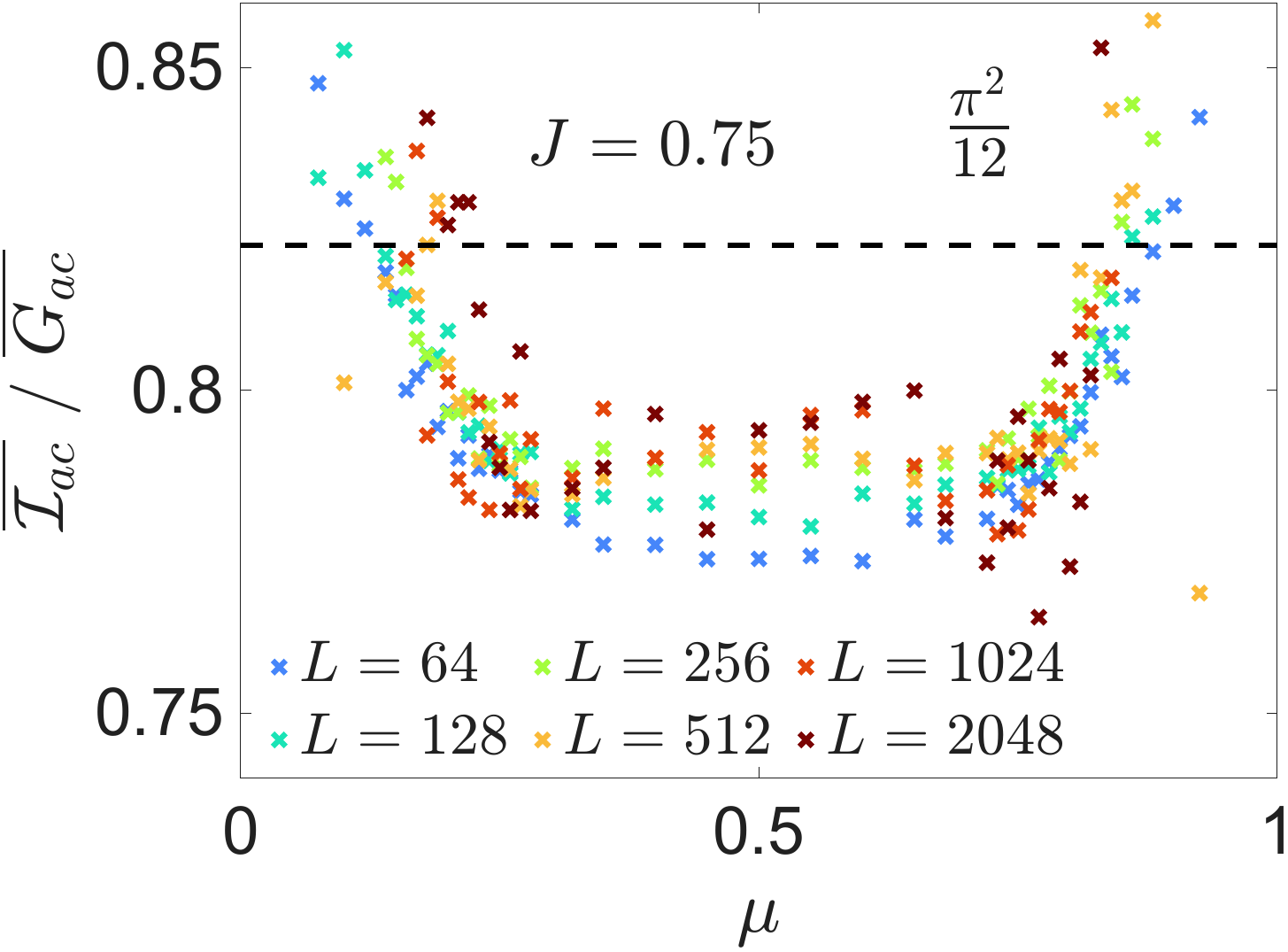}
\caption{Numerical verification of the approximation of $S_A$ and ${\cal I}_{ac}$ by leading-order cumulants.
{\it Top panels:} The ratio $\overline{S_A}/\overline{C_A^{(2)}}$ of the half-chain entropy to the second cumulant for $J = 0$ (left) and $J = 0.75$ (right).
The dashed line represents the approximation $S_A/C_A^{(2)}\simeq \pi^2 / 24$,  corresponding to keeping only the leading term in the expansion \eqref{eq:app-S-expansion-C_2q}.
{\it Bottom panels}:
The ratio $\overline{\mathcal{I}_{ac}}/\overline{G_{ac}}$ of the mutual information to the covariance of two disjoint regions  for $J = 0$ (left) and $J = 0.75$ (right). 
The dashed line represents the approximation $\mathcal{I}_{ac}/G_{ac} \simeq \pi^2 / 12$, Eq.~\eqref{eq:app-Iac-approx-Gac}, corresponding to keeping only the leading term in the expansion.
}\label{Fig:Iac_div_Gac_vs_mu_J_com}
	\end{figure*}
%%%%%%%%%%%%%%%%%%%%%%%%%%%%%%%

We have performed a numerical check of the accuracy of the approximation of the entropy $S_A$ and of the mutual information $\mathcal{I}_{ac}$ by the first terms of the corresponding expansions. The results are presented in
Fig.~\ref{Fig:Iac_div_Gac_vs_mu_J_com}.
The upper panels of this figure show the ratio $\overline{S_A}/\overline{C_A^{(2)}}$. Within the approximation of the series \eqref{eq:app-S-expansion-C_2q} by its leading term, this ratio would be equal to $\pi^2/24$. It is seen that deviations from this value are relatively small: within $\approx 10\%$ for $J=0$ and within  
$\approx 5\%$ for $J=0.75$. In the lower panels, analogous data for the ratio $\overline{\mathcal{I}_{ac}}/\overline{G_{ac}}$ are presented. They demonstrate that, also in the case of $\mathcal{I}_{ac}$, keeping only the leading term of the expansion, Eq.~\eqref{eq:app-Iac-approx-Gac}, yields a good approximation (of roughly the same accuracy as for $S_A$).

\section{Derivation of the nonlinear sigma model}
\label{app:NLSM}

The derivation of the NLSM effective field theory (results of which are presented in Sec.~\ref{sec:NLSM}) follows the standard route \cite{poboiko2023}. Starting from the fermionic path integral representation for $R$ copies of the density matrix Eq.~\eqref{eq:Majorana:PathIntegral}, with the action given by the replicated version of Eq.~\eqref{eq:MajoranaLagrangian}, we (i) average over the measurement trajectories, (ii) decouple the obtained nonlinear terms in the replica-nontrivial channel using the Hubbard-Stratonovich transformation via the collective matrix field $\mathcal{Q}$, (iii) identify the self-consistent Born approximation saddle point manifold, and (iv) perform a gradient expansion on this manifold, taking into account the relevant massive modes. Below we provide technical details for these consecutive steps.

\subsection{Keldysh-replica matrix field theory}

For the NLSM derivation, and to incorporate the auxiliary chiral structure, it is convenient to make the following coordinate transformation:
\begin{equation}
\chi={\cal U}\eta,\quad{\cal U}=\begin{pmatrix}1 & 0\\
0 & i\sigma_{z}
\end{pmatrix}_{\text{K}},
\end{equation}
where $\sigma_z = (-1)^n$ is the Pauli matrix acting on a sublattice space. Because $\left\{H, \sigma_z\right\} = \left\{M_{\mathcal{T}}(t), \sigma_z\right\} = 0$, the action then acquires the following form:
\begin{equation}
S[\eta]=\frac{1}{2}\int dt\,\eta^{T}{\cal L}_{\eta}\eta,\quad{\cal L}_{\eta}=i\partial_{t}-H\tau_{z}-iM_{\mathcal{T}}(t).
\end{equation}
Gaussian integration over the white noise then yields:
\begin{multline}
\left\langle \exp\left(\frac{1}{2}\int dt\sum_{i}\xi_{i}(t)\eta^{T}{\cal O}_{i}\eta\right)\right\rangle_\xi\\
=\exp\left(-\int dt\sum_{nm}\Gamma_{nm}\Tr\left(\left[\eta_{n}\eta^{T}_{n}\right]\left[\eta_{m}\eta^{T}_{m}\right]\right)\right),
\end{multline}
with the coupling matrix
\begin{equation}
\Gamma_{nm}=\frac{1}{4}\sum_{i}\Gamma_{i}|\left({\cal O}_{i}\right)_{nm}|^2
\end{equation}
having the non-zero matrix elements $\Gamma_{n,n+1} = \Gamma_{n+1,n} = \Gamma_n$.

The next step is the Hubbard-Stratonovich transformation, which we use to decouple the obtained quartic term in a replica channel with the help of matrix $\mathcal{Q}$ of size $2R \times 2R$ satisfying $\mathcal{Q}^\dagger = \mathcal{Q}$ and $\mathcal{Q}^T = -\mathcal{Q}$:
\begin{multline}
\exp\left(-\int dt\sum_{nm}\Gamma_{nm}\Tr\left(\left[\eta_{n}\eta^{T}_{n}\right]\left[\eta_{m}\eta^{T}_{m}\right]\right)\right)\\
=\int{\cal D}\mathcal{Q}\exp\Bigg(-\frac{\gamma^{2}}{16}\int dt\sum_{nm}\Tr\left(\mathcal{Q}_{n}\Gamma^{-1}_{nm}\mathcal{Q}_{m}\right)\\
+\frac{\gamma}{2}\int dt\sum_{n}\eta^{T}_{n}\sigma_{z}\mathcal{Q}_{n}\eta_{n}\Bigg).
\label{eq:app:FermionQAction}
\end{multline}
Here we have utilized the chirality of measurement operators, implying $\{\Gamma,\sigma_z\} = 0$, which allowed us to insert $\sigma_z$ in the quadratic term.
Formally, matrix $\Gamma$ has both positive and negative eigenvalues, so the momentum cutoff for the modes of matrix $\mathcal{Q}$ is implied to make the integral convergent.
Alternatively, one can adjust the integration contour such that the integral converges both for large and small momenta.
This transformation is defined for an arbitrary parameter $\gamma$; below we will see that the most convenient definition is 
\begin{equation}
\gamma := 2 \sum_{m} \Gamma_{nm} = 2(\Gamma_e + \Gamma_o).
\label{eq:DecayRate}
\end{equation}

After the Hubbard-Stratonovich transformation, the integral over fermionic degrees of freedom becomes Gaussian and can be calculated (yielding the Pfaffian, because we are dealing with the real fermions). We then arrive at the following effective action (now in Euclidian notation) for the $\mathcal{Q}$-matrix:
\begin{multline}
S[\mathcal{Q}]=\frac{\gamma^{2}}{16}\int dt\sum_{nm}\Tr\left(\mathcal{Q}_{n}\Gamma^{-1}_{nm}\mathcal{Q}_{m}\right)\\
-\frac{1}{2}\Tr\ln\left(i\partial_{t}-H\tau_{z}-i\gamma\sigma_{z}\mathcal{Q}\right).
\label{eq:Qmatrix:TraceLogAction}
\end{multline}

We proceed with the self-consistent Born approximation (SCBA). Performing variation of the action with respect to $\mathcal{Q}$, we get the saddle point equations:
\begin{equation}
\mathcal{Q}_{n}(t)=-\frac{4i}{\gamma}\sum_{m}\Gamma_{nm}\left(\sigma_{z}G^{(\eta)}_{mm}(t,t)\right),
\end{equation}
where $G^{(\eta)-1} = i \partial_t - H \tau_z - i \gamma \sigma_z \mathcal{Q}$ is the Green's function of $\eta$-fermions in the presence of $\mathcal{Q}$-field. To correctly identify the SCBA saddle point, we need to return a step back and consider the proper causal structure of the Majorana fermions Green's function. For the original $\chi$ fermions, the equal-time Green's function (in the Stratonovich principal-value regularization) is $G^{(\chi)}_{nm}(t,t)=-\hat{\tau}_{y}\delta_{nm} / 2$; after the rotation to $\eta$-fermions, it thus gives $G^{(\eta)}_{nm}(t,t) = {\cal U}^{-1}_nG^{(\chi)}_{nm}(t,t){\cal U}^{-1}_m = i \tau_y \sigma_z/2$. As a consequence, utilizing the definition \eqref{eq:DecayRate} introduced earlier, the spatially homogeneous SCBA saddle point reads:
\begin{equation}
\mathcal{Q}=\Lambda:=\tau_{y}    
\end{equation}

We now turn to the saddle-point manifold. In the presence of the unitary evolution, the action \eqref{eq:Qmatrix:TraceLogAction} is invariant under spatially homogeneous rotations $\mathcal{Q}=Q:={\cal R}\Lambda{\cal R}^{-1}$, with $\left[{\cal R},\tau_{z}\right]=0$ (note that spatially homogeneous rotations automatically commute with $\sigma_z$). Such rotations form a group $\mathrm{SO}(R) \times \mathrm{SO}(R)$. The stabilizer subgroup of $\Lambda$ is $\mathrm{SO}(R)$. Thus we conclude:
\begin{equation}
J\neq0 \quad \Rightarrow \quad Q\in\frac{\mathrm{SO}(R)\times\mathrm{SO}(R)}{\mathrm{SO}(R)}\quad(\text{class DIII}).
\end{equation}
In the absence of unitary evolution, we have $H = 0$ and the requirement $\left[{\cal R},\tau_{z}\right]=0$ is absent; all orthogonal rotations are allowed, ${\cal R}\in\mathrm{SO}(2R)$. The stabilizer of $\Lambda$ in this case is simply $\mathrm{U}(R)$, thus:
\begin{equation}
J=0 \quad \Rightarrow \quad Q\in\frac{\mathrm{SO}(2R)}{\mathrm{U}(R)}\quad(\text{class D}).
\end{equation}
These are exactly the same NLSM target spaces that were identified in Ref.~\cite{fava2023}. Note that the derived action, Eq.~\eqref{eq:Qmatrix:TraceLogAction}, is exact, and no approximations have been utilized so far.

\subsection{Gradient expansion}

Before switching to the gradient expansion of the action \eqref{eq:Qmatrix:TraceLogAction}, we discuss the massive modes that need to be retained. The matrix $\mathcal{Q}$ has a structure in a sublattice space, and there exists a massive ``longitudinal'' mode $W$ which corresponds to the difference of $\mathcal{Q}$ on even and odd sites. This mode couples to gradients of the soft mode and thus contributes to the gradient expansion. To take it into account, we use the following parametrization of the $\cal Q$ field:
\begin{equation}
{\cal Q}=\begin{pmatrix}{\cal Q}_{e} & 0\\
0 & {\cal Q}_{o}
\end{pmatrix}=\begin{pmatrix}e^{-W/2}Qe^{W/2} & 0\\
0 & e^{W/2}Qe^{-W/2}
\end{pmatrix}
\end{equation}
where $Q = \mathcal{R} \Lambda \mathcal{R}^{-1}$ is a true soft mode, and the longitudinal mode satisfies $\left\{Q, W\right\} = 0$.

We are now ready to perform the gradient expansion. We start with the measurement-coupling term, whose Lagrangian in $k$-space has the following form:
\begin{equation}
L_{\Gamma}\simeq\frac{\gamma^{2}}{16}\sum_{k}\Tr_{\text{R,K}}\left(\begin{pmatrix}{\cal Q}_{e} & {\cal Q}_{o}\end{pmatrix}_{-k}\hat{\Gamma}^{-1}_{k}\begin{pmatrix}{\cal Q}_{e}\\
{\cal Q}_{o}
\end{pmatrix}_{k}\right),
\end{equation}
where the trace is taken over replica (R) and Keldysh (K) spaces. The coupling matrix $\Gamma_k$ has the following spatial structure:
\begin{equation}
\hat{\Gamma}_k=\begin{pmatrix}0 & \Gamma_{e}e^{ik}+\Gamma_{o}e^{-ik}\\
\Gamma_{e}e^{-ik}+\Gamma_{o}e^{ik} & 0
\end{pmatrix}_{\text{s}},
\end{equation}
We expand it to the orders $O(k^2,k W,W^2)$, which yields:
\begin{multline}
    L_{\Gamma}\approx\sum_{k}\Tr_{\text{R,K}}\Bigg(\frac{\gamma}{4}\left((QW^{2})_{-k}Q_{k}-\left(QW\right)_{-k}(QW)_{k}\right)\\-\frac{1}{2}ik\Delta(QW)_{-k}Q_{k}+\frac{\gamma^{2}-2\Delta^{2}}{8\gamma}k^{2}Q_{-k}Q_{k}\Bigg),
\end{multline}
where
\begin{equation}
\Delta:=2\left(\Gamma_{o}-\Gamma_{e}\right).
\end{equation}
Note that summation over all lattice cells translates to $\sum_n \mapsto \int (dx/2)$. In the continuum limit we then obtain the following Lagrangian density
\begin{equation}
{\cal L}_{\Gamma}=\frac{1}{4}\Tr_{\text{R,K}}\left(\frac{\gamma^{2}-2\Delta^{2}}{4\gamma}\left(\partial_{x}Q\right)^{2}-\Delta W\partial_{x}QQ+\gamma W^{2}\right).
\label{eq:app:LGamma}
\end{equation}

The trace-log term can be identically written in a standard form:
\begin{equation}
S_{\text{F}}=-\frac{1}{2}\Tr\ln\left(\hat{G}^{-1}+iX\right),
\label{eq:trace-log-SF}
\end{equation}
with the SCBA Green's function:
\begin{equation}
\hat{G}^{-1}:=i\partial_{t}-H\tau_{z}-i\gamma\sigma_{z}\Lambda,
\end{equation}
and a matrix $X$ containing gradients and the longitudinal mode:
\begin{multline}
\label{eq:trace-log-X}
X:={\cal R}^{-1}\partial_{t}{\cal R}+i{\cal R}^{-1}\left[H\tau_{z},{\cal R}\right]\\
-\gamma\Lambda\left({\cal R}^{-1}W{\cal R}+\sigma_{z}{\cal R}^{-1}W^{2}{\cal R}/2\right).
\end{multline}
In the sublattice space, the Hamiltonian has the following explicit structure:
\begin{equation}
H=\varepsilon_{k}\sigma_{x},\quad \varepsilon_{k}=-4J\sin k.
\end{equation}
Since both matrices which enter the SCBA Green's function commute and square to unity, one can utilize the following projector expansion 
\begin{equation}
\hat{G}=\sum_{s = \pm1}\left(\mathbb{P}^{\text{R}}_{s}G^{\text{R}}_{s}+\mathbb{P}^{\text{A}}_{s}G^{\text{A}}_{s}\right),
\end{equation}
with the projectors
\begin{equation}
\mathbb{P}^{\text{R}/\text{A}}_{s}=\frac{\left(1\mp\sigma_{z}\tau_{y}\right)\left(1+s\sigma_{x}\tau_{z}\right)}{4},
\end{equation}
and Green's functions
\begin{equation}
G^{\text{R}/\text{A}}_{s}(\varepsilon,k)=\frac{1}{\varepsilon-sH_{k}\pm i\gamma}\,.
\end{equation}
At coinciding times, the Green's function gives:
\begin{equation}
G(t,t)=\frac{i}{2}\sigma_{z}\Lambda
\end{equation}
Further details of the expansion depend on the symmetry class.

\subsubsection{Class D}

The order $O(X)$ term in the expansion of Eq.~\eqref{eq:trace-log-SF} has two non-vanishing contributions. The first one is an $O(W^2)$ contribution to the mass of the longitudinal mode. It is straightforwardly calculated, yielding
\begin{equation}
{\cal L}^{(1,1)}_{\text{F}}=-\frac{\gamma}{8}\Tr_{\text{R,K}}\left(W^{2}\right).
\label{eq:app:L11F}
\end{equation}
The second one is more subtle and originates from the Berry phase:
\begin{equation}
S^{(1,2)}_{\text{F}}=-\frac{1}{4}\Tr_{\text{r,s,K,R}}\left(\sigma_{z}\Lambda{\cal R}^{-1}\partial_{t}{\cal R}\right),
\end{equation}
where the trace includes also real space-time (r) and sublattice (s) spaces.
Naively, this term is zero due to trace over the sublattice space.
In discrete representation, however, it can be seen to contribute to the topological term. Indeed, we can write it in terms of the Berry curvatures $a_{t}=\Tr_{\text{K,R}}\left(\Lambda{\cal R}^{-1}\partial_{t}{\cal R}\right)$:
\begin{equation}
\begin{aligned}
S^{(1,2)}_{\text{F}}&=-\frac{1}{4}\int dt\sum_{n}\left(a_{t}(2n,t)-a_{t}(2n-1,t)\right)\\
&\simeq-\frac{1}{8}\int dtdx\,\partial_{x}a_{t},
\end{aligned}
\end{equation}
Up to temporal boundary terms (which are fixed by initial and final boundary conditions), we get:
\begin{equation}
S^{(1,2)}_{\text{F}}\simeq i\pi\nu[Q],
\label{eq:SF-12}
\end{equation}
with 
\begin{align}
\nu[Q]&=\frac{1}{16\pi i}\int dtdx\,\Tr\left(Q\partial_{t}Q\partial_{x}Q\right)\\
&=\frac{1}{8\pi i}\int dtdx\,\left(\partial_{t}a_{x}-\partial_{x}a_{t}\right).
\end{align}

Next we go to the terms $O(X^2)$. 
Because the Hamiltonian is absent, the index $s$ in Green's function plays no role here and can be trivially summed over, yielding $\mathbb{P}^{\text{R/A}} = (1 \mp \sigma_z \Lambda)/2$. We then introduce the diffuson block
\begin{equation}
{\cal B}(\omega)=\int\frac{d\varepsilon}{2\pi}G^{\text{R}}\left(\varepsilon+\frac{\omega}{2}\right)G^{\text{A}}\left(\varepsilon-\frac{\omega}{2}\right) = \frac{1}{2\gamma - i \omega},
\end{equation}
and then the term $O(X^2)$ reads:
\begin{equation}
{\cal L}^{(2)}_{\text{F}}\approx-\frac{{\cal B}(0)}{4}\Tr_{\text{s,K,R}}\left(\mathbb{P}^{\text{R}}X\mathbb{P}^{\text{A}}X\right).
\end{equation}
Substituting here Eq.~\eqref{eq:trace-log-X} for $X$ and taking the trace over the sublattice space, we obtain
\begin{equation}
{\cal L}^{(2)}_{\text{F}}=\frac{1}{8}\Tr_{\text{K,R}}\left(\frac{1}{4\gamma}(\partial_{t}Q)^{2}+W\partial_{t}Q+\gamma W^{2}\right).
\label{eq:LF-2}
\end{equation}

Combining all the terms in the action [Eqs.~\eqref{eq:app:L11F}, \eqref{eq:SF-12}, and \eqref{eq:LF-2}], we see that $W$ couples linearly to the combination $\partial_{t}Q-2\Delta\partial_{x}QQ$. Performing the Gaussian integration over $W$, we finally obtain the action of the NLSM of class D:
\begin{equation}
S=\frac{1}{8}\int dx\,dt\,\Tr\left(D_{t}\left(\partial_{t}Q\right)^{2}+D_{x}\left(\partial_{x}Q\right)^{2}\right)+i\theta\nu[Q],
\label{eq:app-NLSM-action-D}
\end{equation}
with
\begin{equation}
D_{t}=\frac{1}{8\gamma},\quad D_{x}=\frac{\gamma^2 - \Delta^2}{2\gamma},\quad \theta=\pi\left(1 + \frac{\Delta}{\gamma}\right).
\label{eq:app-NLSM-D-couplings}
\end{equation}
Equation \eqref{eq:app-NLSM-action-D} is Eq.~\eqref{eq:action:D} of the main text, and 
the formulas \eqref{eq:app-NLSM-D-couplings}
are Eqs.~(\ref{eq:Dt}), \eqref{eq:Dx-classD}, and (\ref{eq:theta}) of the main text. The dimensionless conductance is
\begin{equation}
g=\sqrt{D_{t}D_{x}}=\frac{1}{4}\sqrt{1-\frac{\Delta^{2}}{\gamma^{2}}}\,.
\end{equation}

\subsubsection{Class DIII}

For class DIII, the soft modes are spanned by rotation matrices which commute with $\tau_z$:
\begin{equation}
{\cal R}=\begin{pmatrix}{\cal V}_{+} & 0\\
0 & {\cal V}_{-}
\end{pmatrix}_{\text{K}}\Rightarrow Q=\begin{pmatrix}0 & -iO\\
iO^{T} & 0
\end{pmatrix},
\end{equation}
with ${\cal V}_{\pm} \in \mathrm{SO}(R)$ and $O = {\cal V}_{+}{\cal V}^{T}_{-} \in \mathrm{SO}(R)$.
It will also be convenient to parametrize $W$ via skew-symmetric matrices $w_{x,t}=-w_{x,t}^T$ living only in the replica space:
\begin{equation}
W=\begin{pmatrix}w_{x} & w_{t}O\\
O^{T}w_{t} & -O^{T}w_{x}O
\end{pmatrix}_{\text{K}}.
\end{equation}
Such form is required by $\{Q,W\}=0$ and $W^T = -W$. The term \eqref{eq:app:LGamma} in the Lagrangian then reads:
\begin{multline}
{\cal L}_{\Gamma}=\frac{1}{2}\Tr\Bigg(\frac{\gamma^{2}-2\Delta^{2}}{4\gamma}\partial_{x}O^{T}\partial_{x}O\\
-\Delta w_{x}\partial_{x}OO^{T}+\gamma(w^{2}_{x}+w^{2}_{t})\Bigg)
\end{multline}
with the trace taken over the replica space only.

We turn now to the expansion of the trace-log term
\eqref{eq:trace-log-SF}.
Since the topological $\theta$-term is not allowed by symmetry in class DIII, in the leading order $O(X)$ we only get the mass term, Eq.~\eqref{eq:app:L11F}:
\begin{equation}
{\cal L}^{(1,1)}_{\text{F}}=-\frac{\gamma}{8}\Tr_{\text{K,R}}\left(W^{2}\right)=-\frac{\gamma}{4}\Tr\left(w^{2}_{x}+w^{2}_{t}\right)
\label{eq:app-NLSM-class_D-term_L12}
\end{equation}
In the second order $O(X^2)$, retaining only non-vanishing RA contribution, we get:
\begin{multline}
S_{\text{F}}^{(2)}=-\frac{1}{8}\sum_{ss^{\prime}}\int d\boldsymbol{r}_{1}d\boldsymbol{r}_{2}{\cal B}_{ss^{\prime}}(\boldsymbol{r}_1-\boldsymbol{r}_2)\\
\times\Tr_{\text{s,K,R}}\left(\mathbb{P}^{\text{R}}_{s}X(\boldsymbol{r}_{2})\mathbb{P}^{\text{A}}_{s^{\prime}}X(\boldsymbol{r}_{1})\right),
\end{multline}
with 
\begin{equation}
{\cal B}_{ss^{\prime}}(\boldsymbol{r}):=G^{\text{R}}_{s}(\boldsymbol{r})G^{\text{A}}_{s^{\prime}}(-\boldsymbol{r})
\end{equation}

This term generates the following contributions. The first two terms are those of order $O(\partial_t^2)$ and $O(\partial_x^2)$.
The traces over the sublattice and Keldysh spaces then are nonzero only for $s = s^\prime$. For the temporal gradient term we obtain:
\begin{equation}
{\cal L}^{(2,1)}_{\text{F}}=\frac{1}{16}\sum_{s}{\cal B}_{ss}(\omega=0,q=0)\Tr_{\text{R}}\left(\partial_{t}O^{T}\partial_{t}O\right),
\label{eq:app-NLSM-class_D-term_L21}
\end{equation}
with
\begin{equation}
\sum_{s}{\cal B}_{ss}(\omega=0,q=0)=\frac{1}{\gamma}.
\end{equation}
The spatial gradient term is obtained by using the standard gradient expansion $i{\cal R}^{-1}\left[H\tau_{z},{\cal R}\right]\approx\ensuremath{v \mathcal{R}^{-1} \partial_x \mathcal{R} \sigma_{x}\tau_{z}}$, with the group velocity vertex $v_k = H^\prime_k$, which yields:
\begin{equation}
{\cal L}^{(2,2)}_{\text{F}}\approx\frac{1}{16}\sum_{s}\tilde{{\cal B}}_{ss}(\omega=0,q=0)\Tr_{\text{R}}\left(\partial_{x}O^{T}\partial_{x}O\right),
\label{eq:app-NLSM-class_D-term_L22}
\end{equation}
with
\begin{equation}
\tilde{{\cal B}}_{ss^{\prime}}(\boldsymbol{r})=\hat{v}G^{\text{R}}_{s}(\boldsymbol{r})\hat{v}G^{\text{A}}_{s^{\prime}}(-\boldsymbol{r}),
\end{equation}
and thus:
\begin{equation}
\sum_{s}\tilde{{\cal B}}_{ss}(0,0)=\frac{8J^{2}}{\gamma}
\end{equation}
The third term is the mass contribution. The trace dictates that $s = s^\prime$ contributes to $w_t^2$ mass term, and $s = -s^\prime$ contributes to $w_x^2$. We thus get:
\begin{equation}
S^{(2,3)}_{\text{F}}=\frac{\gamma^{2}}{4}\sum_{s}\Tr_{\text{R}}\left({\cal B}_{ss}(0,0)w^{2}_{t}+{\cal B}_{s,-s}(0,0)w^{2}_{x}\right),
\label{eq:app-NLSM-class_D-term_L23}
\end{equation}
with
\begin{equation}
\sum_{s}{\cal B}_{s,-s}(0,0)=\frac{1}{\sqrt{\gamma^{2}+16J^{2}}}
\end{equation}
The fourth term is the coupling of the longitudinal mode to the temporal gradient term. Again, only $s = s^\prime$ contributes and we get:
\begin{equation}
{\cal L}^{(2,4)}_{\text{F}}=-\frac{i\gamma}{4}\sum_{s}{\cal B}_{ss}(0,0)\Tr_{\text{R}}\left(w_{t}\partial_{t}OO^{T}\right).
\label{eq:app-NLSM-class_D-term_L24}
\end{equation}
Finally, there is a coupling of the longitudinal mode to the spatial gradient term. There again, only $s = s^\prime$ contributes, but the contribution is itself proportional to $s$ and thus vanishes upon summation over $s$.

Collecting all the obtained terms,
Eqs.~\eqref{eq:app-NLSM-class_D-term_L12}, \eqref{eq:app-NLSM-class_D-term_L21}, \eqref{eq:app-NLSM-class_D-term_L22}, \eqref{eq:app-NLSM-class_D-term_L23}, and \eqref{eq:app-NLSM-class_D-term_L24}, we get
\begin{multline}
{\cal L}=\Tr_{\text{R}}\Bigg(\frac{1}{16\gamma}\partial_{t}O^{T}\partial_{t}O+\frac{\gamma^{2}-2\Delta^{2}+4J^{2}}{8\gamma}\partial_{x}O^{T}\partial_{x}O\\+\frac{\gamma}{2}w^{2}_{t}+\frac{\gamma}{4}\left(\frac{\gamma}{\sqrt{\gamma^{2}+16J^{2}}}+1\right)w^{2}_{x}\\-\frac{i}{4}w_{t}\partial_{t}OO^{T}-\frac{\Delta}{2}w_{x}\partial_{x}OO^{T}\Bigg).
\end{multline}
The Gaussian integration over $w_{t}$ and $w_x$ yields the final result for the action of the NLSM in class DIII:
\begin{equation}
S[O]=\frac{1}{4}\int dtdx\Tr\left(D_{t}\partial_{t}O^{T}\partial_{t}O+D_{x}\partial_{x}O^{T}\partial_{x}O\right),
\label{eq:app-NLSM-action-class_DIII}
\end{equation}
with the diffusion coefficients 
\begin{equation}
D_{t}=\frac{1}{8\gamma},\quad D_{x}=\frac{\gamma}{2}+\frac{2J^{2}}{\gamma}-\frac{\Delta^{2}}{\gamma+\sqrt{\gamma^{2}+16J^{2}}}\,.
\label{eq:app-NLSM-classDIII-Dt-Dx}
\end{equation}
Equation \eqref{eq:app-NLSM-action-class_DIII} is Eq.~\eqref{eq:action:DIII} of the main text, with the results
\eqref{eq:app-NLSM-classDIII-Dt-Dx}
for the diffusion coefficients given in Eqs.~\eqref{eq:Dt} and \eqref{eq:Dx}. We note that $D_t$ is $J$-independent and equal to its value in class D, while $D_x$ becomes equal to its value in class D [Eq.~\eqref{eq:app-NLSM-D-couplings}] if the limit $J \to 0$ is taken.

\subsection{Boundary conditions}
\label{app:boundary}

Let us now discuss the boundary conditions for the NLSM. We start with the full counting statistics of the ``quasi-charge'', Eq.~\eqref{eq:FCS:def}. When expressed as a Keldysh path integral over the complex fermions $\psi_a = (\eta_{2a-1} + i \eta_{2a})/2$, it corresponds to the conventional twisted boundary conditions, $\psi_a^{-}(x) = \exp(i \lambda_a(x))\psi_a^+(x)$, which  yields for Majorana fermions:
\begin{equation}
\eta^{+}(x)={\cal T}[\lambda(x)]\eta^{-}(x),
\end{equation}
with the twist matrix $\mathcal{T}[\lambda]$ defined in Eq.~\eqref{eq:TwistMatrix} of the main text. In the mixed representation which involves fermions and $\mathcal{Q}$-matrix, Eq.~\eqref{eq:app:FermionQAction}, one can see that rotations $\mathcal{R}$, which generate the symmetry by acting $\mathcal{Q} \mapsto \mathcal{R} \mathcal{Q} \mathcal{R}^{-1}$, should also act on the fermionic fields as $\eta \mapsto \mathcal{R} \eta$. The twisted boundary conditions then fix the rotation (up to gauge transformations) to be:
\begin{equation}
\mathcal{R}_{f}(x)=\begin{pmatrix}{\cal T}[\lambda(x)] & 0\\
0 & 1
\end{pmatrix}_{\text{K}},
\end{equation}
implying that:
\begin{equation}
iQ_{+-}(x,t_f) = O(x,t_{f})={\cal T}[\lambda(x)],
\end{equation}
and yielding the boundary conditions given by Eqs.~(\ref{eq:BC:D}) and (\ref{eq:BC:DIII}) of the main text.

An analogous argument can be applied to the calculation of the entanglement entropy. In that case,  the cyclic coupling of the replicas, which naturally arises from the calculation of the purity $\Tr(\hat{\rho}_A^N)$, yields the corresponding type of boundary conditions with the twist matrix given by the cyclic replica permutation matrix, which is Eq.~\eqref{eq:TwistMatrix:ent} of the main text.
    
\section{Finite-size scaling analysis} \label{app:scaling_analysis}
	
In this appendix, we describe in detail the finite-size scaling procedure used to extract the critical measurement strength $\mu$ and the critical exponent $\nu$. We follow the data-collapse approach introduced in Ref.~\cite{Skinner2019a} which allows one to determine the critical parameters and to estimate their statistical uncertainties
without assuming an explicit functional form for the scaling function. The algorithm objective is to minimize a cost function $R(\mu_c,\nu)$ which essentially measures the deviation from a data collapse to a universal (unknown) curve. The corresponding optimal values provide our estimates for the position $\mu_c$ of the critical point and the correlation-length exponent $\nu$. First, we rescale the data according to the finite-size scaling ansatz, $x= (\mu -\mu_c)L^{1 / \nu}$ and $y=\mathcal{I}_{ac}(\mu,L)$, yielding the rescaled coordinates $x$ and $y$ that we want to collapse on a single curve $y(x)$. Because the data are available only at a discrete set of $\mu$, the rescaled data sets do not in general contain data at identical values of $x$. We therefore use piecewise linear interpolation to produce a set of curves $y(x_i,L)$.
	Next, we sample from these curves at a discrete set of points $x_i$ and define the cost function:
	\begin{equation}
		R = \sum_{i,L} [y(x_i,L) - \bar{y}(x_i)]^2 \,, \label{eq.cost_function}
	\end{equation}
	where $\bar{y}(x_i)$ is the average of $y(x_i,L)$ over all system sizes $L$ at each grid point $x_i$. A perfect data collapse would mean $R=0$. In practice, we consider $\ln R$ (that is equal to $-\infty$ for a perfect collapse) as a cost function.

\begin{figure}[!htbp]
	\centering
	\includegraphics[width=4cm]{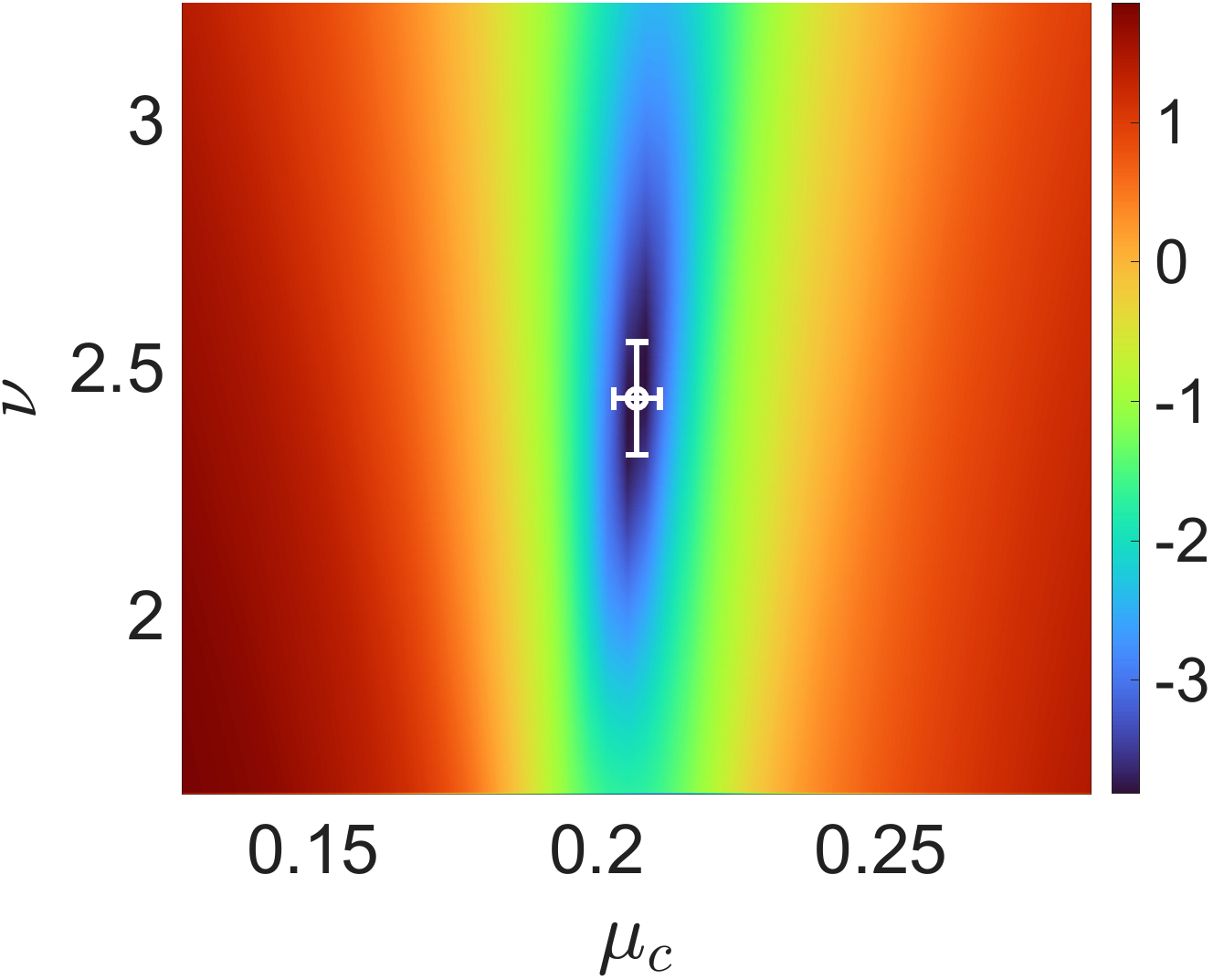} \hspace{0.1cm}
	\includegraphics[width=4cm]{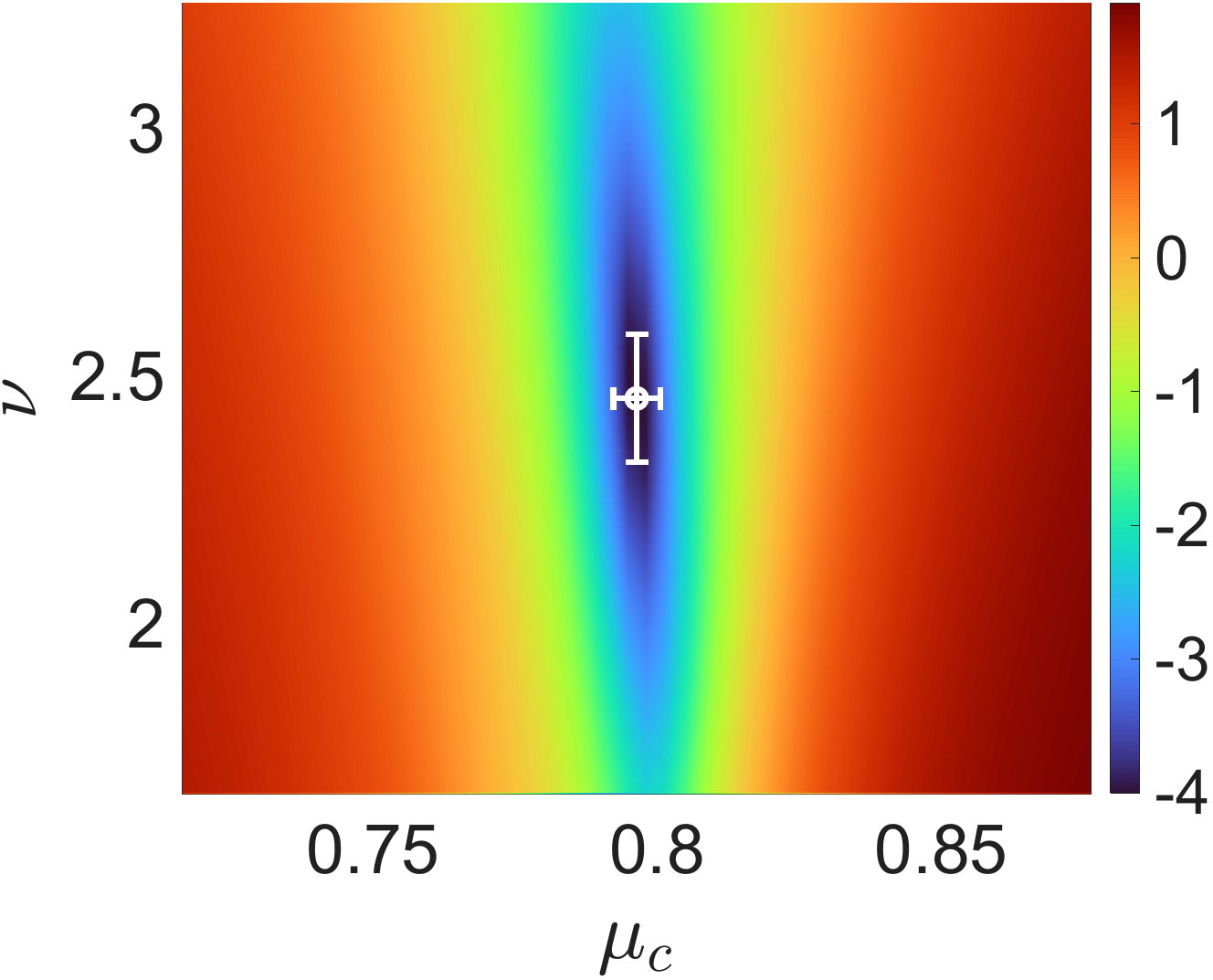} 
	\caption{Heatmap of the cost function $\ln{R(\mu_c,\nu)}$, Eq.~\eqref{eq.cost_function}, for $J = 0.75$ (class DIII). The left and right plots correspond to two MIPTs on the left and right sides of the phase diagram in
		Fig.~\ref{Fig:phase_diagram_Majorana}.
		The white circles and the error bars correspond to the exponent $\nu$ and the location $\mu_c$ of the transition, with the corresponding statistical errors.  
	}\label{Fig:cost_function}
\end{figure}

To obtain $\mu_c$ and $\nu$ with their statistical errors (originating from statistical fluctuations in the original data), we employ the Monte Carlo sampling. We generate $1\times10^4$ synthetic data sets by adding independent Gaussian noise to each $\mathcal{I}_{ac}(\mu,L)$, with variance equal to the corresponding variance of the original data. For each synthetic data set, we repeat the previous procedures to find the minimum of the cost function $\ln R(\mu_c,\nu)$, which yields a distribution of estimates $(\mu_c(k),\nu(k))$, $k=1,2,\ldots, 1\times10^4$. The statistical errors of $\mu_c$ and $\nu$ is therefore obtained from the standard deviations of the corresponding data $\mu_c(k)$ and $\nu(k)$. A representative cost function for the class-DIII MIPT at $J = 0.75$ is shown in Fig.~\ref{Fig:cost_function}. 
We also show in this figure the obtained MIPT locations and critical indices $\nu$, with their statistical errors. 

%%%%%%%%%%%%%%%%%%%%%%%%%%%
%%%%%%%%%%%%%%%%%%%%%%%%%%

\section{Scaling analysis using the covariance \texorpdfstring{$G_{ac}$}{G\_ac}}
\label{app:scaling_analysis_G_ac}

%%%%%%%%%%%%%%%%%%%%%%%%%%%%%%%%%
    \begin{figure*}[!htbp]
		\centering
		\subfigure[]{\label{fig:Gac_vs_mu_J0}
			\includegraphics[width=5cm]{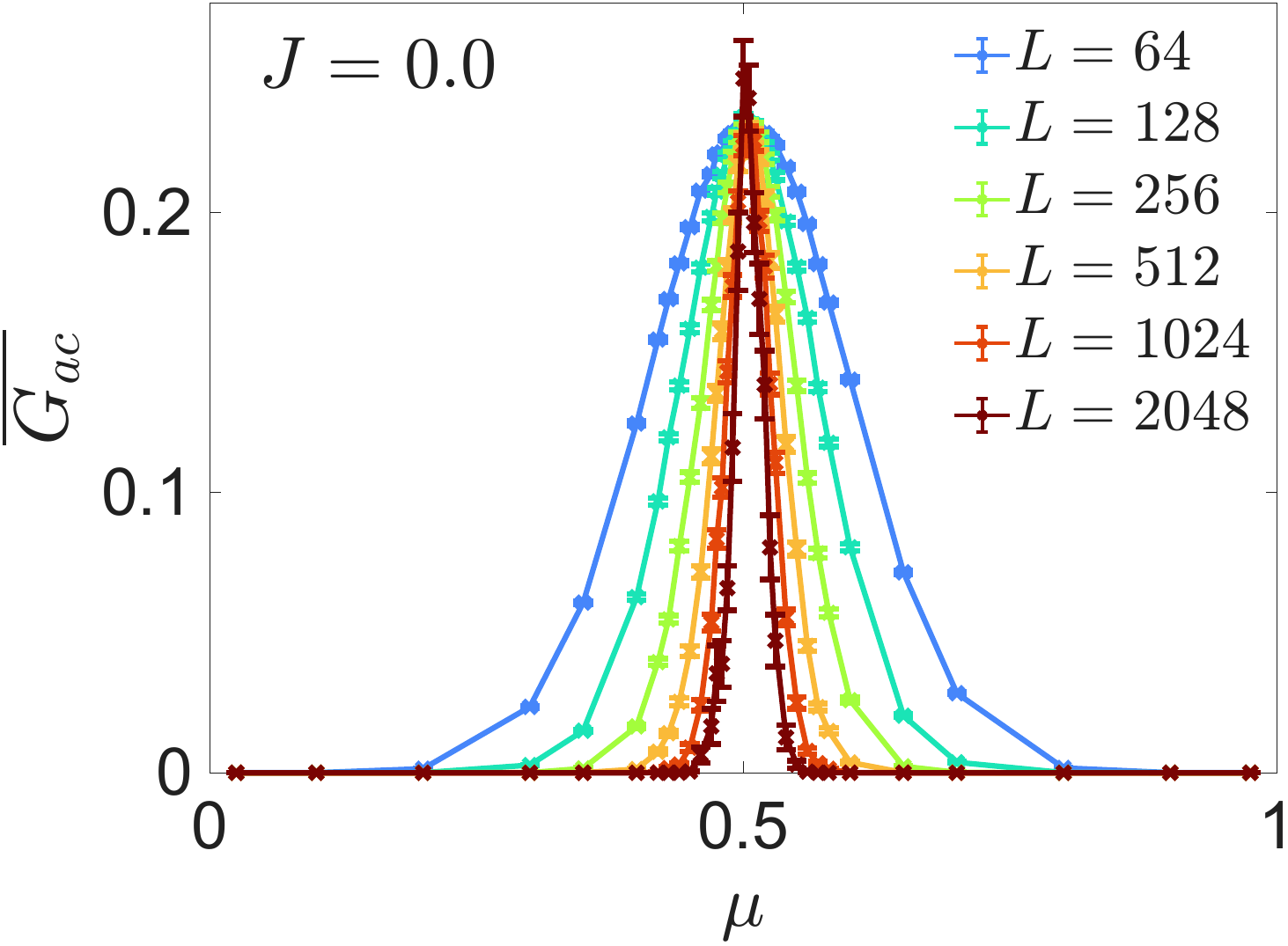}} \hspace{0.25cm}
		\subfigure[]{\label{fig:collapse_Gac_vs_mu_J0_abs}
			\includegraphics[width=5cm]{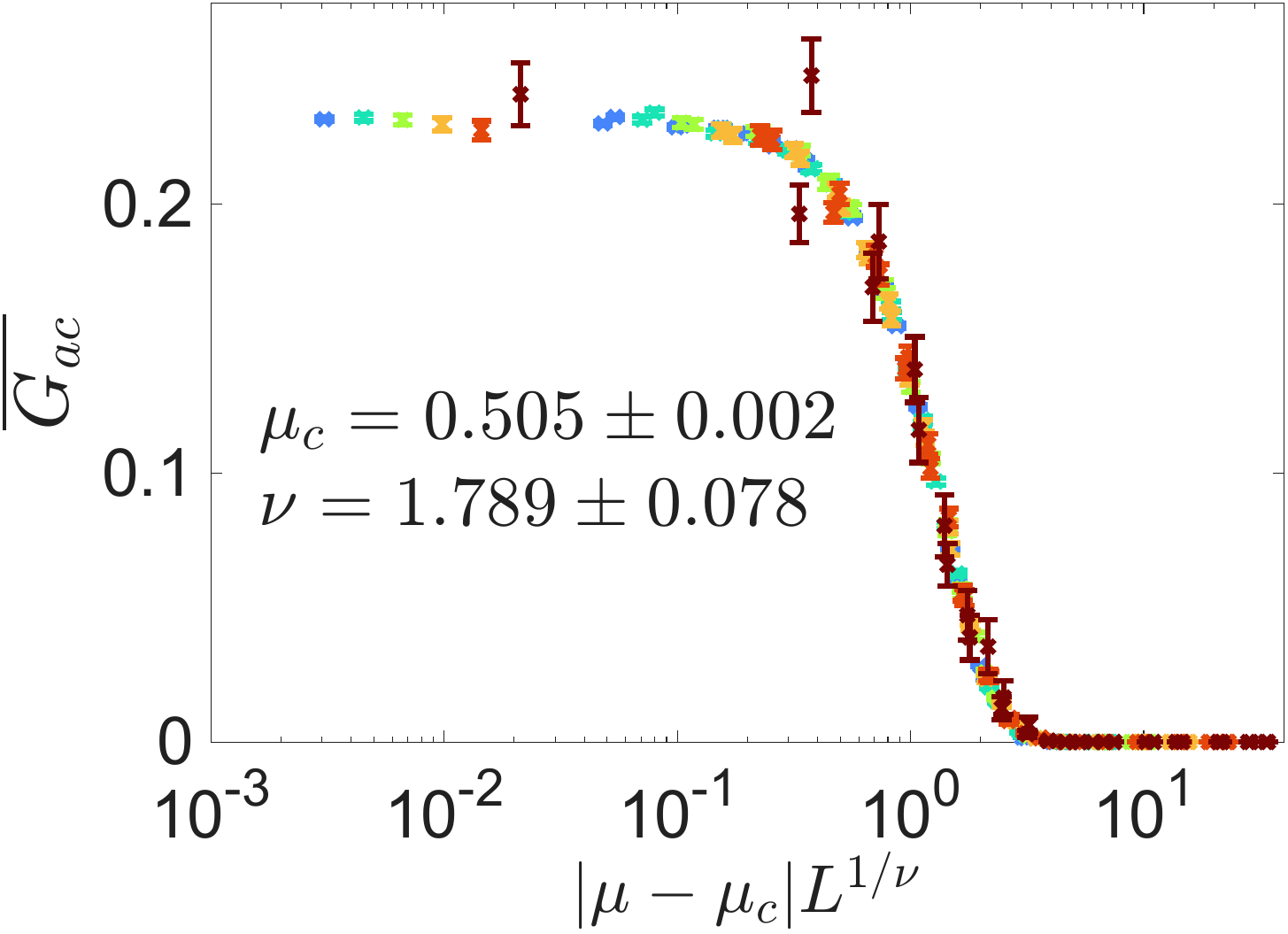}}\\
        \subfigure[]{\label{fig:Gac_vs_mu_J0p75}
			\includegraphics[width=5cm]{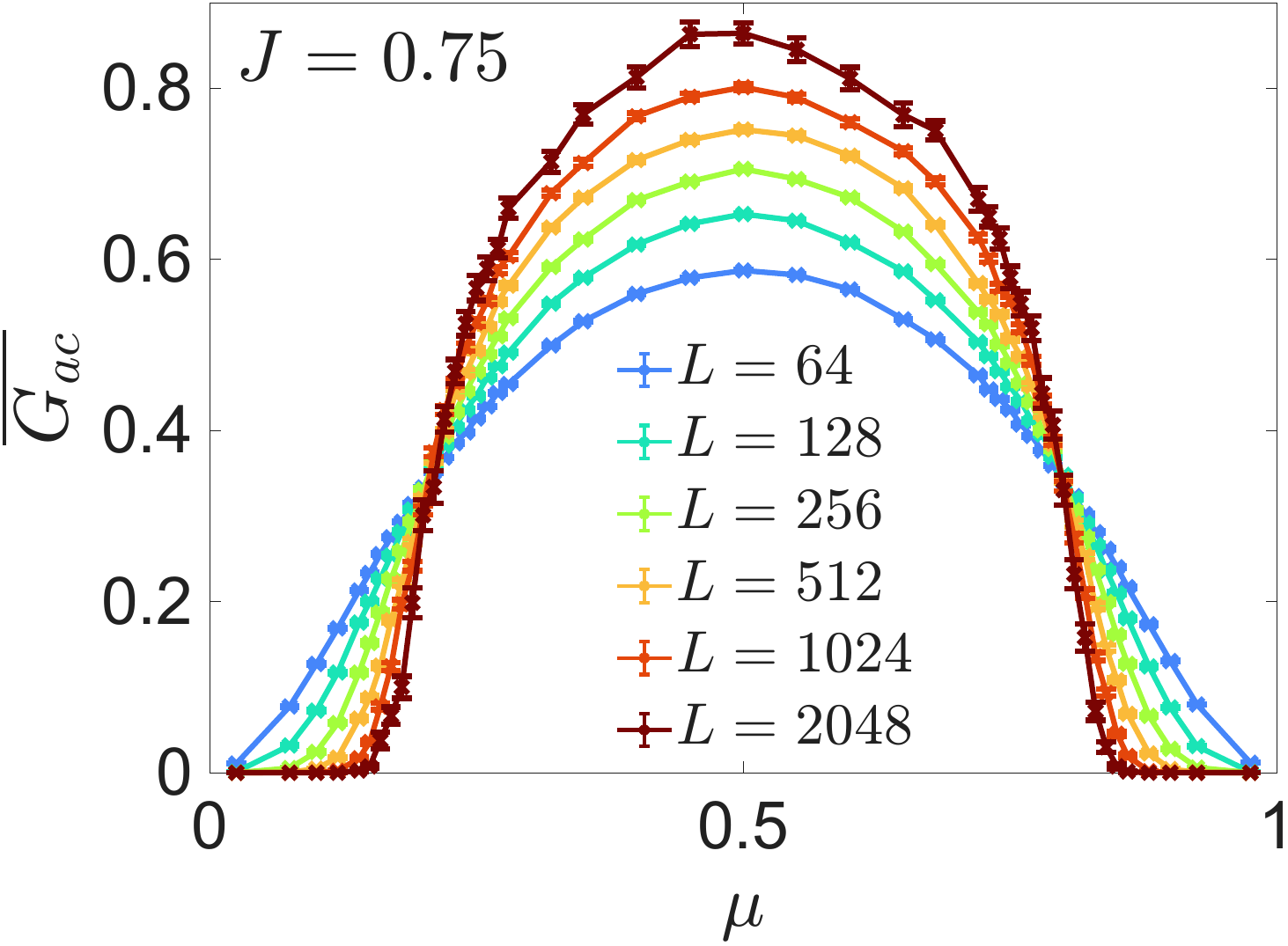}} \hspace{0.25cm}
		\subfigure[]{\label{fig:collapse_Gac_vs_mu_J0p75_abs}
			\includegraphics[width=5cm]{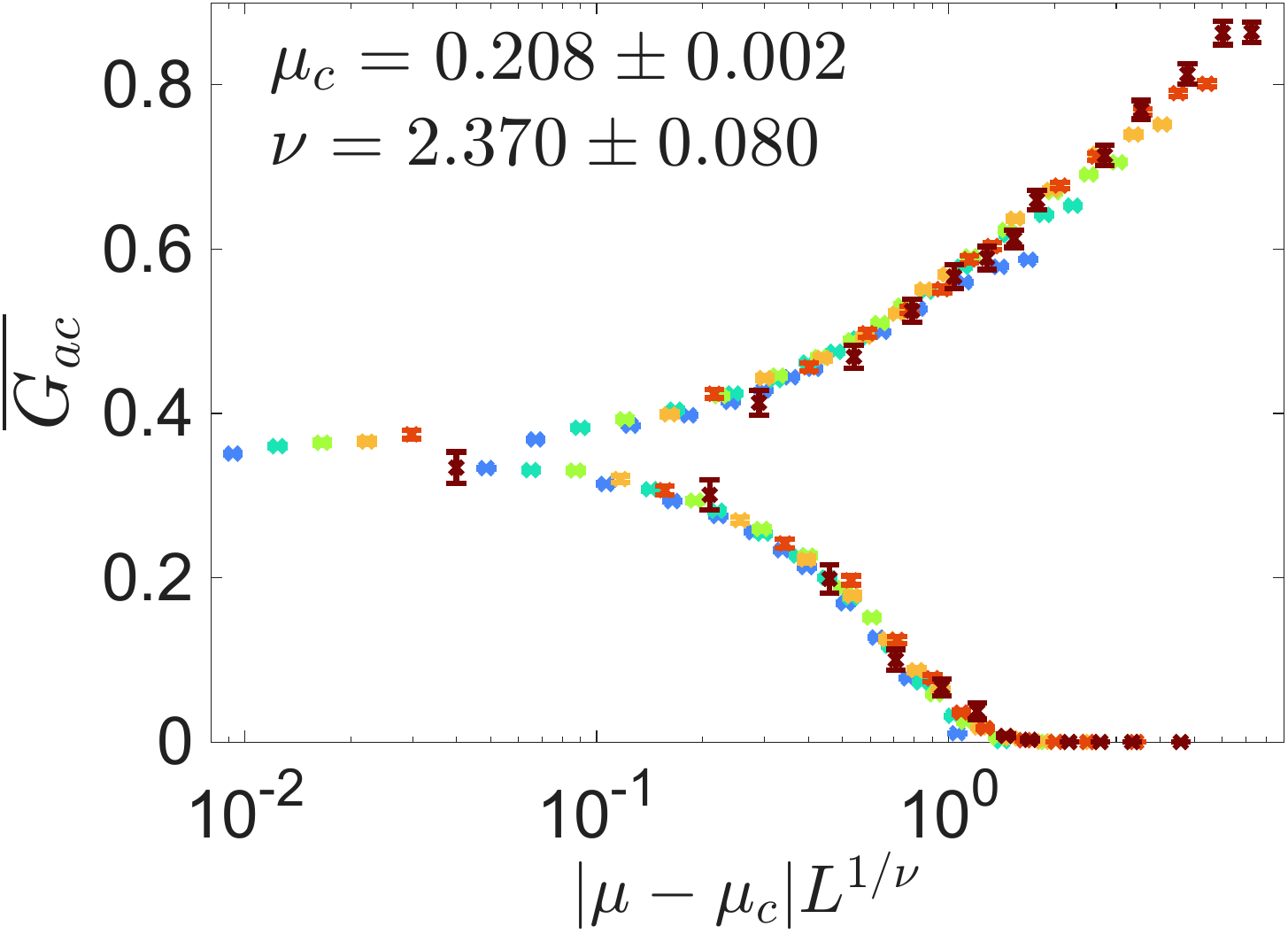}}
\caption{Determination of MIPT points and of the correlation-length critical index $\nu$ by scaling analysis of the
covariance of two disjoint regions $G_{ac}$ (defined in Eq~\eqref{eq.Gac}). 
(a) $\overline{G_{ac}}$  as a function of $\mu$ for the measurement-only model ($J = 0$) that belongs to the symmetry class D.
(b) The same data collapsed to
a function of $|\mu-\mu_c|L^{1/\nu}$, in analogy with the scaling ansatz
\eqref{eq:I_ac-scaling-ansatz}. 
(c), (d) Analogous results for $J=0.75$ (class DIII). For MIPTs of both symmetry classes, the extracted critical measurement strength $\mu_c$ and  critical exponent $\nu$ agree well with those obtained from the finite-size scaling of the mutual information, Fig.~\ref{Fig:Iac_vs_mu_J_com}.    
		}\label{Fig:Gac_vs_mu_com}
	\end{figure*}
%%%%%%%%%%%%%%%%%%%%%%%%%%%%%%%%%	

In this appendix, we demonstrate the scaling analysis that uses the covariance $G_{ac}$ between two disjoint regions. We show that it leads to results for the location of the transition $\mu_c$ and the critical exponent $\nu$ fully consistent with those obtained by using the mutual information as a scaling variable (Sec.~\ref{sec:numerical_fss}).

The data for the finite-size scaling analysis using the ensemble-averaged covariance $\overline{G_{ac}}$ are presented in 
Fig.~\ref{Fig:Gac_vs_mu_com}, where the panels (a) and (b)  correspond to the class-D case ($J=0$), while the panels (c) and (d) correspond to class DIII ($J=0.75$). A comparison with Fig.~\ref{Fig:Iac_vs_mu_J_com} demonstrates the consistency of results obtained by using two different scaling observables.

	\section{Multifractal analysis of the correlation function \texorpdfstring{$C(r)$}{C(r)} at criticality} 
    \label{app:multifractal}

    In this appendix, we present details  
    of the analysis of multifractal properties of the Majorana correlation function $C(r) = \langle i \hat{\gamma}_i \hat{\gamma}_{i+r}\rangle^2$ at the critical point, Sec.~\ref{sec:numerical_correlations}.  We follow the approach of Ref.~\cite{poboiko2025} and analyze the scaling of the moments of the distribution of $C_L \equiv C(r = L/2)$ over the ensemble of quantum trajectories, $\overline{C^q_L} \equiv \overline{C^q(r = L/2)}$.
	
	At criticality, the moments are expected to obey the multifractal scaling ansatz \cite{poboiko2025},
	\begin{equation}
		\overline{C^q_L} \sim L^{-\tau(q)},
		\label{eq:scaling_ansatz}
	\end{equation}
	where $\tau(q) = q(d+1) + \Delta_q$ and $\Delta_q$ is the anomalous exponent. Therefore, we can obtain $\Delta_q = \tau_q - q(d+1)$ through the linear fitting 
	\begin{equation}
		\ln{\overline{C^q_L}} = -\tau_q\ln{L} + a_q.
		\label{eq:delta_q_fit}
	\end{equation} 
	
	%%%%%%%%%%%%%%%%%%%%%%%%%%
	\begin{figure*}[!htbp]
		\centering
		\includegraphics[width=5cm]{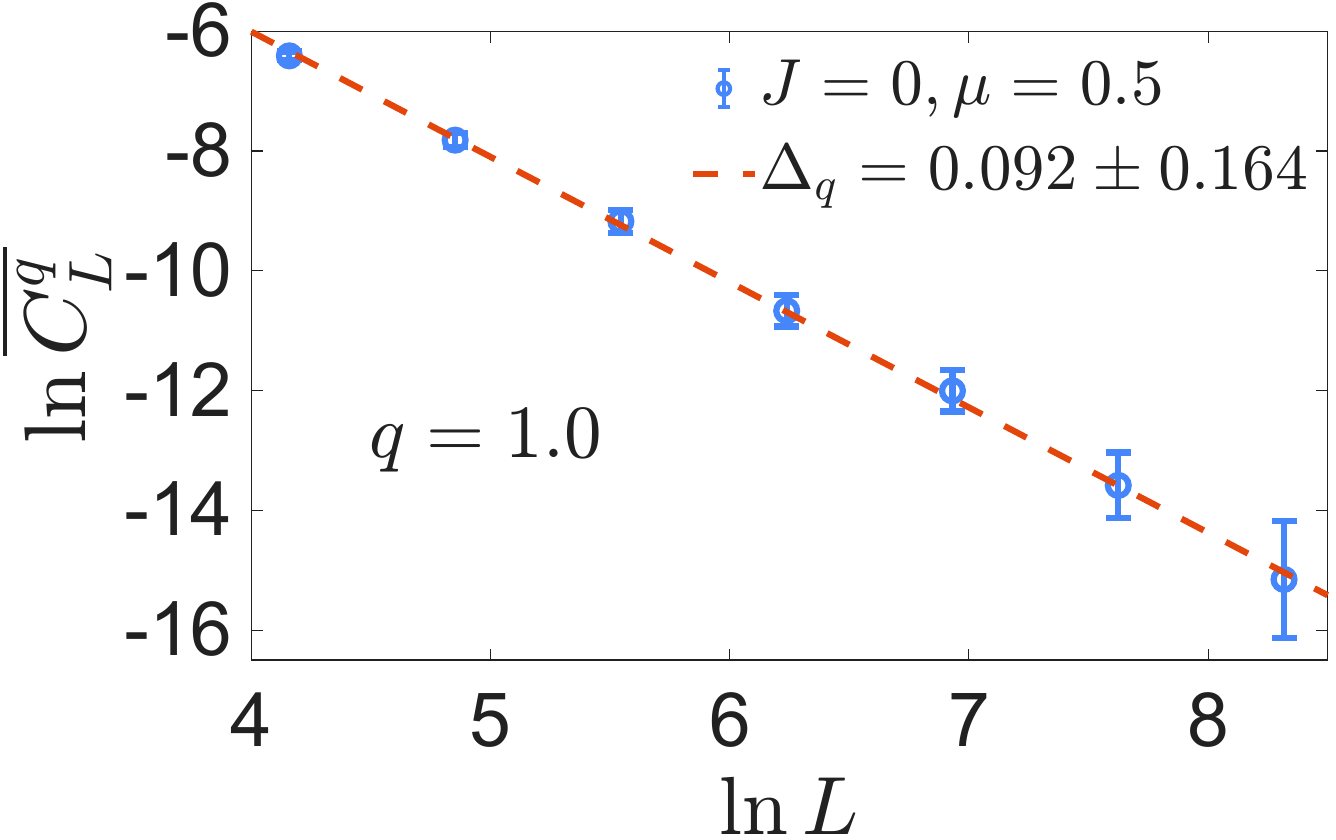} \hspace{0.5cm}
		\includegraphics[width=5cm]{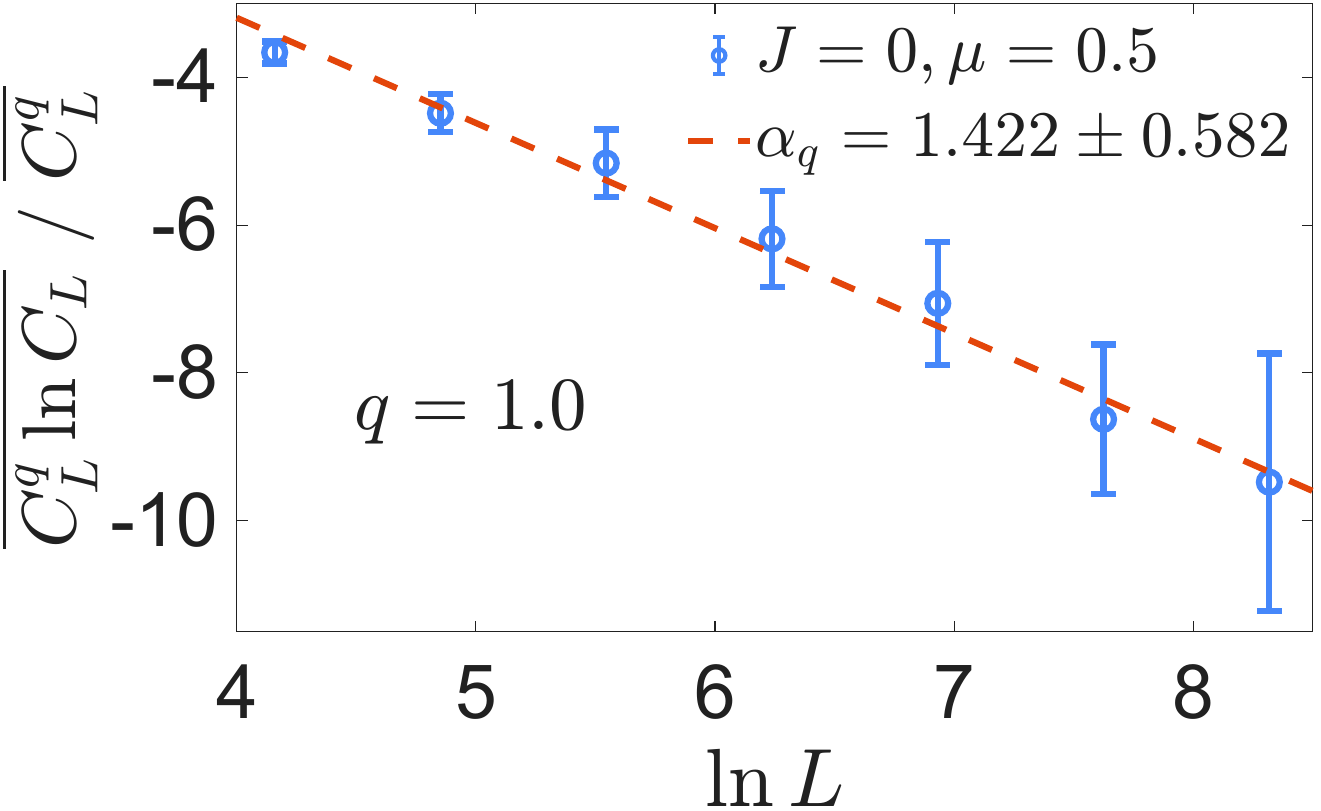} \\ \vspace{0.2cm}
		\includegraphics[width=5cm]{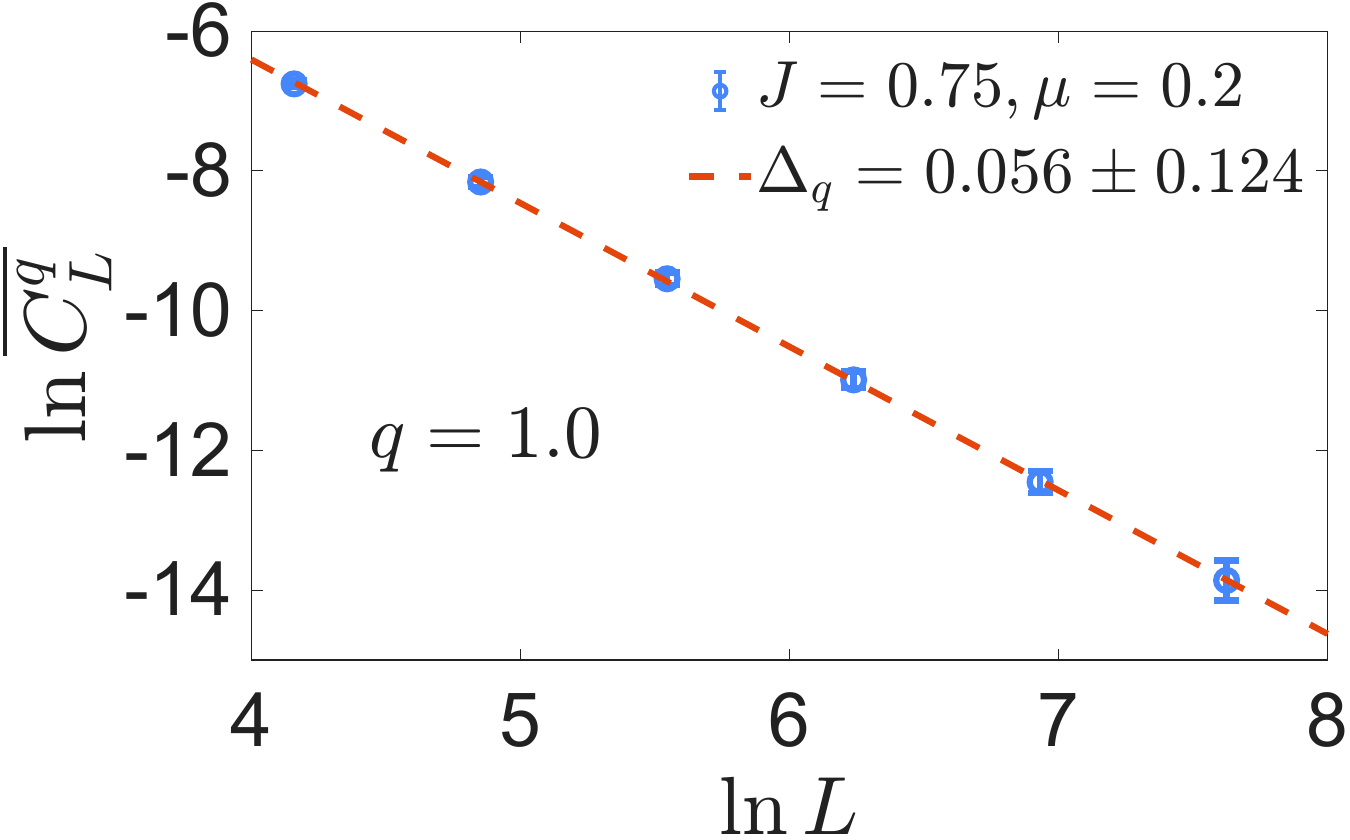} \hspace{0.5cm}
		\includegraphics[width=5cm]{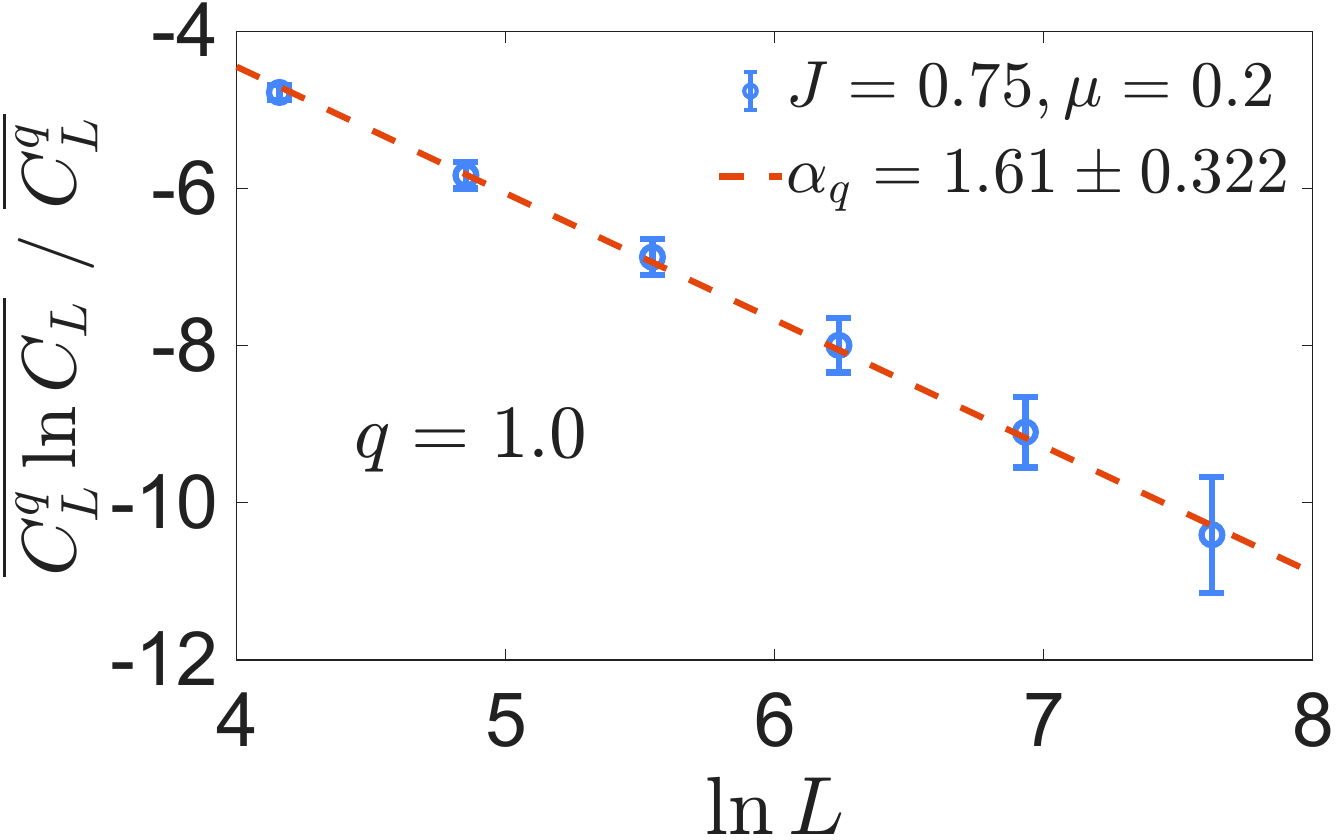}
		\caption{Examples of linear fits used to extract $\Delta_q$ and $\alpha_q$ in the multifractal analysis of fluctuations of the correlation function at critical points. Following Ref.~\cite{poboiko2025}, we employed the random subsampling method to estimate the error.
		}\label{Fig:fit_delta_q_alpha_q}
	\end{figure*}
	%%%%%%%%%%%%%%%%%%%%%%%%%%%%%	
	
	As a consistency check, the analytically expected critical scaling of the average correlation function $\overline{C(r)} \sim r^{-2d} = r^{-2}$ \cite{poboiko2023}, which has also been verified for the present model in the main text (Sec.~\ref{sec:numerical_correlations}), implies $\overline{C_L} \sim L^{-2d} = L^{-2}$, and hence $\Delta_{q=1} = 0$. The fitting results shown in Fig.~\ref{Fig:fit_delta_q_alpha_q} confirm this expectation.
	
	To extract the singularity spectrum $f(\alpha_q)$, we differentiate Eq.~\eqref{eq:delta_q_fit} with respect to $q$, which yields 
	\begin{equation}
		\frac{\overline{C^q_L\ln{C_L}}}{\overline{C^q_L}} = -\alpha_q \ln{L} - b_q
		\label{eq:alpha_q_fit}
	\end{equation}
	from which $\alpha_q$ is obtained by linear fitting. This quantity is related to the anomalous dimensions through
	\begin{equation}
		\Delta'_q \equiv \frac{d\Delta_q}{dq} = \alpha_q - (d+1).
	\end{equation}
	The singularity spectrum is then obtained as the Legendre transform of $\tau_q$:
	\begin{equation}
		f(\alpha_q) = q\alpha_q - \tau(q) = q\Delta'_q - \Delta_q.
	\end{equation}
Fitting the data according to
Eqs.~\eqref{eq:delta_q_fit} and 
\eqref{eq:alpha_q_fit} independently
    for each value of $q$, we extract the values of
    $\Delta_q$ and $\alpha_q$, and thus determine the corresponding singularity spectrum $f(\alpha_q)$. 
The obtained results are shown in 
Fig.~\ref{Fig:f_alpha_critical}
of the main text.
    
 To estimate statistical errors, we employ the random subsample method \cite{politis2012subsampling,poboiko2025}. Out of the total number $n$ of values of $C_L$ for any given size $L$, we draw $4096$ subsamples of smaller size $m=n^{0.7}$. We then calculate the averages for each subsample, and obtain $4096$ sets of the data, which allows us to estimate the error bar for each data point. Examples of power-law fits for $q = 1.0$ are presented in Fig.~\ref{Fig:fit_delta_q_alpha_q}. Analogous data for $q=0.5$  are provided  in Supplemental Material (Fig.~S5) \cite{suppl}; they illustrate a smaller statistical error for $q=0.5$ in comparison with $q=1$.

	%\bibliographystyle{plain}
	%\bibliography{monitoring.bib}

\let\oldaddcontentsline\addcontentsline
\renewcommand{\addcontentsline}[3]{}
\bibliography{monitoring}

\begin{thebibliography}{105}%
\makeatletter
\providecommand \@ifxundefined [1]{%
 \@ifx{#1\undefined}
}%
\providecommand \@ifnum [1]{%
 \ifnum #1\expandafter \@firstoftwo
 \else \expandafter \@secondoftwo
 \fi
}%
\providecommand \@ifx [1]{%
 \ifx #1\expandafter \@firstoftwo
 \else \expandafter \@secondoftwo
 \fi
}%
\providecommand \natexlab [1]{#1}%
\providecommand \enquote  [1]{``#1''}%
\providecommand \bibnamefont  [1]{#1}%
\providecommand \bibfnamefont [1]{#1}%
\providecommand \citenamefont [1]{#1}%
\providecommand \href@noop [0]{\@secondoftwo}%
\providecommand \href [0]{\begingroup \@sanitize@url \@href}%
\providecommand \@href[1]{\@@startlink{#1}\@@href}%
\providecommand \@@href[1]{\endgroup#1\@@endlink}%
\providecommand \@sanitize@url [0]{\catcode `\\12\catcode `\$12\catcode
  `\&12\catcode `\#12\catcode `\^12\catcode `\_12\catcode `\%12\relax}%
\providecommand \@@startlink[1]{}%
\providecommand \@@endlink[0]{}%
\providecommand \url  [0]{\begingroup\@sanitize@url \@url }%
\providecommand \@url [1]{\endgroup\@href {#1}{\urlprefix }}%
\providecommand \urlprefix  [0]{URL }%
\providecommand \Eprint [0]{\href }%
\providecommand \doibase [0]{https://doi.org/}%
\providecommand \selectlanguage [0]{\@gobble}%
\providecommand \bibinfo  [0]{\@secondoftwo}%
\providecommand \bibfield  [0]{\@secondoftwo}%
\providecommand \translation [1]{[#1]}%
\providecommand \BibitemOpen [0]{}%
\providecommand \bibitemStop [0]{}%
\providecommand \bibitemNoStop [0]{.\EOS\space}%
\providecommand \EOS [0]{\spacefactor3000\relax}%
\providecommand \BibitemShut  [1]{\csname bibitem#1\endcsname}%
\let\auto@bib@innerbib\@empty
%</preamble>
\bibitem [{\citenamefont {Li}\ \emph {et~al.}(2018)\citenamefont {Li},
  \citenamefont {Chen},\ and\ \citenamefont {Fisher}}]{Li2018a}%
  \BibitemOpen
  \bibfield  {author} {\bibinfo {author} {\bibfnamefont {Y.}~\bibnamefont
  {Li}}, \bibinfo {author} {\bibfnamefont {X.}~\bibnamefont {Chen}},\ and\
  \bibinfo {author} {\bibfnamefont {M.~P.~A.}\ \bibnamefont {Fisher}},\ }\href
  {https://doi.org/10.1103/PhysRevB.98.205136} {\bibfield  {journal} {\bibinfo
  {journal} {Phys. Rev. B}\ }\textbf {\bibinfo {volume} {98}},\ \bibinfo
  {pages} {205136} (\bibinfo {year} {2018})}\BibitemShut {NoStop}%
\bibitem [{\citenamefont {Skinner}\ \emph {et~al.}(2019)\citenamefont
  {Skinner}, \citenamefont {Ruhman},\ and\ \citenamefont
  {Nahum}}]{Skinner2019a}%
  \BibitemOpen
  \bibfield  {author} {\bibinfo {author} {\bibfnamefont {B.}~\bibnamefont
  {Skinner}}, \bibinfo {author} {\bibfnamefont {J.}~\bibnamefont {Ruhman}},\
  and\ \bibinfo {author} {\bibfnamefont {A.}~\bibnamefont {Nahum}},\ }\href
  {https://doi.org/10.1103/PhysRevX.9.031009} {\bibfield  {journal} {\bibinfo
  {journal} {Phys. Rev. X}\ }\textbf {\bibinfo {volume} {9}},\ \bibinfo {pages}
  {031009} (\bibinfo {year} {2019})}\BibitemShut {NoStop}%
\bibitem [{\citenamefont {Li}\ \emph {et~al.}(2019)\citenamefont {Li},
  \citenamefont {Chen},\ and\ \citenamefont {Fisher}}]{Li2019a}%
  \BibitemOpen
  \bibfield  {author} {\bibinfo {author} {\bibfnamefont {Y.}~\bibnamefont
  {Li}}, \bibinfo {author} {\bibfnamefont {X.}~\bibnamefont {Chen}},\ and\
  \bibinfo {author} {\bibfnamefont {M.~P.~A.}\ \bibnamefont {Fisher}},\ }\href
  {https://doi.org/10.1103/PhysRevB.100.134306} {\bibfield  {journal} {\bibinfo
   {journal} {Phys. Rev. B}\ }\textbf {\bibinfo {volume} {100}},\ \bibinfo
  {pages} {134306} (\bibinfo {year} {2019})}\BibitemShut {NoStop}%
\bibitem [{\citenamefont {Sachdev}(2011)}]{Sachdev2011}%
  \BibitemOpen
  \bibfield  {author} {\bibinfo {author} {\bibfnamefont {S.}~\bibnamefont
  {Sachdev}},\ }\href@noop {} {\emph {\bibinfo {title} {Quantum Phase
  Transitions}}},\ \bibinfo {edition} {2nd}\ ed.\ (\bibinfo  {publisher}
  {Cambridge University Press},\ \bibinfo {year} {2011})\BibitemShut {NoStop}%
\bibitem [{\citenamefont {Choi}\ \emph {et~al.}(2020)\citenamefont {Choi},
  \citenamefont {Bao}, \citenamefont {Qi},\ and\ \citenamefont
  {Altman}}]{Choi2020a}%
  \BibitemOpen
  \bibfield  {author} {\bibinfo {author} {\bibfnamefont {S.}~\bibnamefont
  {Choi}}, \bibinfo {author} {\bibfnamefont {Y.}~\bibnamefont {Bao}}, \bibinfo
  {author} {\bibfnamefont {X.-L.}\ \bibnamefont {Qi}},\ and\ \bibinfo {author}
  {\bibfnamefont {E.}~\bibnamefont {Altman}},\ }\href
  {https://doi.org/10.1103/PhysRevLett.125.030505} {\bibfield  {journal}
  {\bibinfo  {journal} {Phys. Rev. Lett.}\ }\textbf {\bibinfo {volume} {125}},\
  \bibinfo {pages} {030505} (\bibinfo {year} {2020})}\BibitemShut {NoStop}%
\bibitem [{\citenamefont {Carisch}\ \emph {et~al.}(2023)\citenamefont
  {Carisch}, \citenamefont {Romito},\ and\ \citenamefont
  {Zilberberg}}]{carisch2023}%
  \BibitemOpen
  \bibfield  {author} {\bibinfo {author} {\bibfnamefont {C.}~\bibnamefont
  {Carisch}}, \bibinfo {author} {\bibfnamefont {A.}~\bibnamefont {Romito}},\
  and\ \bibinfo {author} {\bibfnamefont {O.}~\bibnamefont {Zilberberg}},\
  }\href {https://doi.org/10.1103/PhysRevResearch.5.L042031} {\bibfield
  {journal} {\bibinfo  {journal} {Phys. Rev. Res.}\ }\textbf {\bibinfo {volume}
  {5}},\ \bibinfo {pages} {L042031} (\bibinfo {year} {2023})}\BibitemShut
  {NoStop}%
\bibitem [{\citenamefont {Hamazaki}\ \emph {et~al.}(2026)\citenamefont
  {Hamazaki}, \citenamefont {Mochizuki}, \citenamefont {Oshima},\ and\
  \citenamefont {Fuji}}]{hamazaki2026introduction}%
  \BibitemOpen
  \bibfield  {author} {\bibinfo {author} {\bibfnamefont {R.}~\bibnamefont
  {Hamazaki}}, \bibinfo {author} {\bibfnamefont {K.}~\bibnamefont {Mochizuki}},
  \bibinfo {author} {\bibfnamefont {H.}~\bibnamefont {Oshima}},\ and\ \bibinfo
  {author} {\bibfnamefont {Y.}~\bibnamefont {Fuji}},\ }\href@noop {} {\bibfield
   {journal} {\bibinfo  {journal} {Progress of Theoretical and Experimental
  Physics}\ }\textbf {\bibinfo {volume} {2026}},\ \bibinfo {pages} {052A01}
  (\bibinfo {year} {2026})}\BibitemShut {NoStop}%
\bibitem [{\citenamefont {Bao}\ \emph {et~al.}(2020)\citenamefont {Bao},
  \citenamefont {Choi},\ and\ \citenamefont {Altman}}]{Bao2020a}%
  \BibitemOpen
  \bibfield  {author} {\bibinfo {author} {\bibfnamefont {Y.}~\bibnamefont
  {Bao}}, \bibinfo {author} {\bibfnamefont {S.}~\bibnamefont {Choi}},\ and\
  \bibinfo {author} {\bibfnamefont {E.}~\bibnamefont {Altman}},\ }\href
  {https://doi.org/10.1103/PhysRevB.101.104301} {\bibfield  {journal} {\bibinfo
   {journal} {Phys. Rev. B}\ }\textbf {\bibinfo {volume} {101}},\ \bibinfo
  {pages} {104301} (\bibinfo {year} {2020})}\BibitemShut {NoStop}%
\bibitem [{\citenamefont {Jian}\ \emph {et~al.}(2020)\citenamefont {Jian},
  \citenamefont {You}, \citenamefont {Vasseur},\ and\ \citenamefont
  {Ludwig}}]{Jian2020a}%
  \BibitemOpen
  \bibfield  {author} {\bibinfo {author} {\bibfnamefont {C.-M.}\ \bibnamefont
  {Jian}}, \bibinfo {author} {\bibfnamefont {Y.-Z.}\ \bibnamefont {You}},
  \bibinfo {author} {\bibfnamefont {R.}~\bibnamefont {Vasseur}},\ and\ \bibinfo
  {author} {\bibfnamefont {A.~W.~W.}\ \bibnamefont {Ludwig}},\ }\href
  {https://doi.org/10.1103/PhysRevB.101.104302} {\bibfield  {journal} {\bibinfo
   {journal} {Phys. Rev. B}\ }\textbf {\bibinfo {volume} {101}},\ \bibinfo
  {pages} {104302} (\bibinfo {year} {2020})}\BibitemShut {NoStop}%
\bibitem [{\citenamefont {Zabalo}\ \emph {et~al.}(2020)\citenamefont {Zabalo},
  \citenamefont {Gullans}, \citenamefont {Wilson}, \citenamefont
  {Gopalakrishnan}, \citenamefont {Huse},\ and\ \citenamefont
  {Pixley}}]{Zabalo2020a}%
  \BibitemOpen
  \bibfield  {author} {\bibinfo {author} {\bibfnamefont {A.}~\bibnamefont
  {Zabalo}}, \bibinfo {author} {\bibfnamefont {M.~J.}\ \bibnamefont {Gullans}},
  \bibinfo {author} {\bibfnamefont {J.~H.}\ \bibnamefont {Wilson}}, \bibinfo
  {author} {\bibfnamefont {S.}~\bibnamefont {Gopalakrishnan}}, \bibinfo
  {author} {\bibfnamefont {D.~A.}\ \bibnamefont {Huse}},\ and\ \bibinfo
  {author} {\bibfnamefont {J.~H.}\ \bibnamefont {Pixley}},\ }\href
  {https://doi.org/10.1103/PhysRevB.101.060301} {\bibfield  {journal} {\bibinfo
   {journal} {Phys. Rev. B}\ }\textbf {\bibinfo {volume} {101}},\ \bibinfo
  {pages} {060301(R)} (\bibinfo {year} {2020})}\BibitemShut {NoStop}%
\bibitem [{\citenamefont {Iaconis}\ \emph {et~al.}(2020)\citenamefont
  {Iaconis}, \citenamefont {Lucas},\ and\ \citenamefont {Chen}}]{Iaconis2020a}%
  \BibitemOpen
  \bibfield  {author} {\bibinfo {author} {\bibfnamefont {J.}~\bibnamefont
  {Iaconis}}, \bibinfo {author} {\bibfnamefont {A.}~\bibnamefont {Lucas}},\
  and\ \bibinfo {author} {\bibfnamefont {X.}~\bibnamefont {Chen}},\ }\href
  {https://doi.org/10.1103/PhysRevB.102.224311} {\bibfield  {journal} {\bibinfo
   {journal} {Phys. Rev. B}\ }\textbf {\bibinfo {volume} {102}},\ \bibinfo
  {pages} {224311} (\bibinfo {year} {2020})}\BibitemShut {NoStop}%
\bibitem [{\citenamefont {Turkeshi}\ \emph {et~al.}(2020)\citenamefont
  {Turkeshi}, \citenamefont {Fazio},\ and\ \citenamefont
  {Dalmonte}}]{Turkeshi2020a}%
  \BibitemOpen
  \bibfield  {author} {\bibinfo {author} {\bibfnamefont {X.}~\bibnamefont
  {Turkeshi}}, \bibinfo {author} {\bibfnamefont {R.}~\bibnamefont {Fazio}},\
  and\ \bibinfo {author} {\bibfnamefont {M.}~\bibnamefont {Dalmonte}},\ }\href
  {https://doi.org/10.1103/PhysRevB.102.014315} {\bibfield  {journal} {\bibinfo
   {journal} {Phys. Rev. B}\ }\textbf {\bibinfo {volume} {102}},\ \bibinfo
  {pages} {014315} (\bibinfo {year} {2020})}\BibitemShut {NoStop}%
\bibitem [{\citenamefont {Zhang}\ \emph {et~al.}(2020)\citenamefont {Zhang},
  \citenamefont {Reyes}, \citenamefont {Kourtis}, \citenamefont {Chamon},
  \citenamefont {Mucciolo},\ and\ \citenamefont {Ruckenstein}}]{zhang2020c}%
  \BibitemOpen
  \bibfield  {author} {\bibinfo {author} {\bibfnamefont {L.}~\bibnamefont
  {Zhang}}, \bibinfo {author} {\bibfnamefont {J.~A.}\ \bibnamefont {Reyes}},
  \bibinfo {author} {\bibfnamefont {S.}~\bibnamefont {Kourtis}}, \bibinfo
  {author} {\bibfnamefont {C.}~\bibnamefont {Chamon}}, \bibinfo {author}
  {\bibfnamefont {E.~R.}\ \bibnamefont {Mucciolo}},\ and\ \bibinfo {author}
  {\bibfnamefont {A.~E.}\ \bibnamefont {Ruckenstein}},\ }\href
  {https://doi.org/10.1103/PhysRevB.101.235104} {\bibfield  {journal} {\bibinfo
   {journal} {Phys. Rev. B}\ }\textbf {\bibinfo {volume} {101}},\ \bibinfo
  {pages} {235104} (\bibinfo {year} {2020})}\BibitemShut {NoStop}%
\bibitem [{\citenamefont {Szyniszewski}\ \emph {et~al.}(2020)\citenamefont
  {Szyniszewski}, \citenamefont {Romito},\ and\ \citenamefont
  {Schomerus}}]{Szyniszewski2020}%
  \BibitemOpen
  \bibfield  {author} {\bibinfo {author} {\bibfnamefont {M.}~\bibnamefont
  {Szyniszewski}}, \bibinfo {author} {\bibfnamefont {A.}~\bibnamefont
  {Romito}},\ and\ \bibinfo {author} {\bibfnamefont {H.}~\bibnamefont
  {Schomerus}},\ }\href {https://doi.org/10.1103/PhysRevLett.125.210602}
  {\bibfield  {journal} {\bibinfo  {journal} {Phys. Rev. Lett.}\ }\textbf
  {\bibinfo {volume} {125}},\ \bibinfo {pages} {210602} (\bibinfo {year}
  {2020})}\BibitemShut {NoStop}%
\bibitem [{\citenamefont {Nahum}\ \emph {et~al.}(2021)\citenamefont {Nahum},
  \citenamefont {Roy}, \citenamefont {Skinner},\ and\ \citenamefont
  {Ruhman}}]{nahum2021a}%
  \BibitemOpen
  \bibfield  {author} {\bibinfo {author} {\bibfnamefont {A.}~\bibnamefont
  {Nahum}}, \bibinfo {author} {\bibfnamefont {S.}~\bibnamefont {Roy}}, \bibinfo
  {author} {\bibfnamefont {B.}~\bibnamefont {Skinner}},\ and\ \bibinfo {author}
  {\bibfnamefont {J.}~\bibnamefont {Ruhman}},\ }\href
  {https://doi.org/10.1103/PRXQuantum.2.010352} {\bibfield  {journal} {\bibinfo
   {journal} {PRX Quantum}\ }\textbf {\bibinfo {volume} {2}},\ \bibinfo {pages}
  {010352} (\bibinfo {year} {2021})}\BibitemShut {NoStop}%
\bibitem [{\citenamefont {Agrawal}\ \emph {et~al.}(2022)\citenamefont
  {Agrawal}, \citenamefont {Zabalo}, \citenamefont {Chen}, \citenamefont
  {Wilson}, \citenamefont {Potter}, \citenamefont {Pixley}, \citenamefont
  {Gopalakrishnan},\ and\ \citenamefont {Vasseur}}]{Agrawal2022}%
  \BibitemOpen
  \bibfield  {author} {\bibinfo {author} {\bibfnamefont {U.}~\bibnamefont
  {Agrawal}}, \bibinfo {author} {\bibfnamefont {A.}~\bibnamefont {Zabalo}},
  \bibinfo {author} {\bibfnamefont {K.}~\bibnamefont {Chen}}, \bibinfo {author}
  {\bibfnamefont {J.~H.}\ \bibnamefont {Wilson}}, \bibinfo {author}
  {\bibfnamefont {A.~C.}\ \bibnamefont {Potter}}, \bibinfo {author}
  {\bibfnamefont {J.~H.}\ \bibnamefont {Pixley}}, \bibinfo {author}
  {\bibfnamefont {S.}~\bibnamefont {Gopalakrishnan}},\ and\ \bibinfo {author}
  {\bibfnamefont {R.}~\bibnamefont {Vasseur}},\ }\href
  {https://doi.org/10.1103/PhysRevX.12.041002} {\bibfield  {journal} {\bibinfo
  {journal} {Phys. Rev. X}\ }\textbf {\bibinfo {volume} {12}},\ \bibinfo
  {pages} {041002} (\bibinfo {year} {2022})}\BibitemShut {NoStop}%
\bibitem [{\citenamefont {Barratt}\ \emph {et~al.}(2022)\citenamefont
  {Barratt}, \citenamefont {Agrawal}, \citenamefont {Gopalakrishnan},
  \citenamefont {Huse}, \citenamefont {Vasseur},\ and\ \citenamefont
  {Potter}}]{Barratt2022}%
  \BibitemOpen
  \bibfield  {author} {\bibinfo {author} {\bibfnamefont {F.}~\bibnamefont
  {Barratt}}, \bibinfo {author} {\bibfnamefont {U.}~\bibnamefont {Agrawal}},
  \bibinfo {author} {\bibfnamefont {S.}~\bibnamefont {Gopalakrishnan}},
  \bibinfo {author} {\bibfnamefont {D.~A.}\ \bibnamefont {Huse}}, \bibinfo
  {author} {\bibfnamefont {R.}~\bibnamefont {Vasseur}},\ and\ \bibinfo {author}
  {\bibfnamefont {A.~C.}\ \bibnamefont {Potter}},\ }\href
  {https://doi.org/10.1103/PhysRevLett.129.120604} {\bibfield  {journal}
  {\bibinfo  {journal} {Phys. Rev. Lett.}\ }\textbf {\bibinfo {volume} {129}},\
  \bibinfo {pages} {120604} (\bibinfo {year} {2022})}\BibitemShut {NoStop}%
\bibitem [{\citenamefont {Majidy}\ \emph {et~al.}(2023)\citenamefont {Majidy},
  \citenamefont {Agrawal}, \citenamefont {Gopalakrishnan}, \citenamefont
  {Potter}, \citenamefont {Vasseur},\ and\ \citenamefont
  {Halpern}}]{Halpern2023}%
  \BibitemOpen
  \bibfield  {author} {\bibinfo {author} {\bibfnamefont {S.}~\bibnamefont
  {Majidy}}, \bibinfo {author} {\bibfnamefont {U.}~\bibnamefont {Agrawal}},
  \bibinfo {author} {\bibfnamefont {S.}~\bibnamefont {Gopalakrishnan}},
  \bibinfo {author} {\bibfnamefont {A.~C.}\ \bibnamefont {Potter}}, \bibinfo
  {author} {\bibfnamefont {R.}~\bibnamefont {Vasseur}},\ and\ \bibinfo {author}
  {\bibfnamefont {N.~Y.}\ \bibnamefont {Halpern}},\ }\href
  {https://doi.org/10.1103/PhysRevB.108.054307} {\bibfield  {journal} {\bibinfo
   {journal} {Phys. Rev. B}\ }\textbf {\bibinfo {volume} {108}},\ \bibinfo
  {pages} {054307} (\bibinfo {year} {2023})}\BibitemShut {NoStop}%
\bibitem [{\citenamefont {Fisher}\ \emph {et~al.}(2023)\citenamefont {Fisher},
  \citenamefont {Khemani}, \citenamefont {Nahum},\ and\ \citenamefont
  {Vijay}}]{Fisher2023}%
  \BibitemOpen
  \bibfield  {author} {\bibinfo {author} {\bibfnamefont {M.~P.}\ \bibnamefont
  {Fisher}}, \bibinfo {author} {\bibfnamefont {V.}~\bibnamefont {Khemani}},
  \bibinfo {author} {\bibfnamefont {A.}~\bibnamefont {Nahum}},\ and\ \bibinfo
  {author} {\bibfnamefont {S.}~\bibnamefont {Vijay}},\ }\href
  {https://doi.org/10.1146/annurev-conmatphys-031720-030658} {\bibfield
  {journal} {\bibinfo  {journal} {Annual Review of Condensed Matter Physics}\
  }\textbf {\bibinfo {volume} {14}},\ \bibinfo {pages} {335} (\bibinfo {year}
  {2023})}\BibitemShut {NoStop}%
\bibitem [{\citenamefont {Arute}\ \emph {et~al.}(2019)\citenamefont {Arute},
  \citenamefont {Arya}, \citenamefont {Babbush}, \citenamefont {Bacon},
  \citenamefont {Bardin}, \citenamefont {Barends}, \citenamefont {Biswas},
  \citenamefont {Boixo}, \citenamefont {Brandao}, \citenamefont {Buell} \emph
  {et~al.}}]{arute2019quantum}%
  \BibitemOpen
  \bibfield  {author} {\bibinfo {author} {\bibfnamefont {F.}~\bibnamefont
  {Arute}}, \bibinfo {author} {\bibfnamefont {K.}~\bibnamefont {Arya}},
  \bibinfo {author} {\bibfnamefont {R.}~\bibnamefont {Babbush}}, \bibinfo
  {author} {\bibfnamefont {D.}~\bibnamefont {Bacon}}, \bibinfo {author}
  {\bibfnamefont {J.~C.}\ \bibnamefont {Bardin}}, \bibinfo {author}
  {\bibfnamefont {R.}~\bibnamefont {Barends}}, \bibinfo {author} {\bibfnamefont
  {R.}~\bibnamefont {Biswas}}, \bibinfo {author} {\bibfnamefont
  {S.}~\bibnamefont {Boixo}}, \bibinfo {author} {\bibfnamefont {F.~G. S.~L.}\
  \bibnamefont {Brandao}}, \bibinfo {author} {\bibfnamefont {D.~A.}\
  \bibnamefont {Buell}}, \emph {et~al.},\ }\href
  {https://doi.org/10.1038/s41586-019-1666-5} {\bibfield  {journal} {\bibinfo
  {journal} {Nature}\ }\textbf {\bibinfo {volume} {574}},\ \bibinfo {pages}
  {505} (\bibinfo {year} {2019})}\BibitemShut {NoStop}%
\bibitem [{\citenamefont {Daley}\ \emph {et~al.}(2022)\citenamefont {Daley},
  \citenamefont {Bloch}, \citenamefont {Kokail}, \citenamefont {Flannigan},
  \citenamefont {Pearson}, \citenamefont {Troyer},\ and\ \citenamefont
  {Zoller}}]{daley2022practical}%
  \BibitemOpen
  \bibfield  {author} {\bibinfo {author} {\bibfnamefont {A.~J.}\ \bibnamefont
  {Daley}}, \bibinfo {author} {\bibfnamefont {I.}~\bibnamefont {Bloch}},
  \bibinfo {author} {\bibfnamefont {C.}~\bibnamefont {Kokail}}, \bibinfo
  {author} {\bibfnamefont {S.}~\bibnamefont {Flannigan}}, \bibinfo {author}
  {\bibfnamefont {N.}~\bibnamefont {Pearson}}, \bibinfo {author} {\bibfnamefont
  {M.}~\bibnamefont {Troyer}},\ and\ \bibinfo {author} {\bibfnamefont
  {P.}~\bibnamefont {Zoller}},\ }\href
  {https://doi.org/10.1038/s41586-022-04940-6} {\bibfield  {journal} {\bibinfo
  {journal} {Nature}\ }\textbf {\bibinfo {volume} {607}},\ \bibinfo {pages}
  {667} (\bibinfo {year} {2022})}\BibitemShut {NoStop}%
\bibitem [{\citenamefont {Noel}\ \emph {et~al.}(2022)\citenamefont {Noel},
  \citenamefont {Niroula}, \citenamefont {Zhu}, \citenamefont {Risinger},
  \citenamefont {Egan}, \citenamefont {Biswas}, \citenamefont {Cetina},
  \citenamefont {Gorshkov}, \citenamefont {Gullans}, \citenamefont {Huse},\
  and\ \citenamefont {Monroe}}]{Noel2022a}%
  \BibitemOpen
  \bibfield  {author} {\bibinfo {author} {\bibfnamefont {C.}~\bibnamefont
  {Noel}}, \bibinfo {author} {\bibfnamefont {P.}~\bibnamefont {Niroula}},
  \bibinfo {author} {\bibfnamefont {D.}~\bibnamefont {Zhu}}, \bibinfo {author}
  {\bibfnamefont {A.}~\bibnamefont {Risinger}}, \bibinfo {author}
  {\bibfnamefont {L.}~\bibnamefont {Egan}}, \bibinfo {author} {\bibfnamefont
  {D.}~\bibnamefont {Biswas}}, \bibinfo {author} {\bibfnamefont
  {M.}~\bibnamefont {Cetina}}, \bibinfo {author} {\bibfnamefont {A.~V.}\
  \bibnamefont {Gorshkov}}, \bibinfo {author} {\bibfnamefont {M.~J.}\
  \bibnamefont {Gullans}}, \bibinfo {author} {\bibfnamefont {D.~A.}\
  \bibnamefont {Huse}},\ and\ \bibinfo {author} {\bibfnamefont
  {C.}~\bibnamefont {Monroe}},\ }\href
  {https://doi.org/10.1038/s41567-022-01619-7} {\bibfield  {journal} {\bibinfo
  {journal} {Nat. Phys.}\ }\textbf {\bibinfo {volume} {18}},\ \bibinfo {pages}
  {760} (\bibinfo {year} {2022})}\BibitemShut {NoStop}%
\bibitem [{\citenamefont {Koh}\ \emph {et~al.}(2023)\citenamefont {Koh},
  \citenamefont {Sun}, \citenamefont {Motta},\ and\ \citenamefont
  {Minnich}}]{Koh2022}%
  \BibitemOpen
  \bibfield  {author} {\bibinfo {author} {\bibfnamefont {J.~M.}\ \bibnamefont
  {Koh}}, \bibinfo {author} {\bibfnamefont {S.-N.}\ \bibnamefont {Sun}},
  \bibinfo {author} {\bibfnamefont {M.}~\bibnamefont {Motta}},\ and\ \bibinfo
  {author} {\bibfnamefont {A.~J.}\ \bibnamefont {Minnich}},\ }\href
  {https://doi.org/10.1038/s41567-023-02076-6} {\bibfield  {journal} {\bibinfo
  {journal} {Nat. Phys.}\ }\textbf {\bibinfo {volume} {19}},\ \bibinfo {pages}
  {1314} (\bibinfo {year} {2023})}\BibitemShut {NoStop}%
\bibitem [{\citenamefont {Poboiko}\ \emph
  {et~al.}(2025{\natexlab{a}})\citenamefont {Poboiko}, \citenamefont
  {P\"opperl}, \citenamefont {Gornyi},\ and\ \citenamefont
  {Mirlin}}]{poboiko2024}%
  \BibitemOpen
  \bibfield  {author} {\bibinfo {author} {\bibfnamefont {I.}~\bibnamefont
  {Poboiko}}, \bibinfo {author} {\bibfnamefont {P.}~\bibnamefont {P\"opperl}},
  \bibinfo {author} {\bibfnamefont {I.~V.}\ \bibnamefont {Gornyi}},\ and\
  \bibinfo {author} {\bibfnamefont {A.~D.}\ \bibnamefont {Mirlin}},\ }\href
  {https://doi.org/10.1103/PhysRevB.111.024204} {\bibfield  {journal} {\bibinfo
   {journal} {Phys. Rev. B}\ }\textbf {\bibinfo {volume} {111}},\ \bibinfo
  {pages} {024204} (\bibinfo {year} {2025}{\natexlab{a}})}\BibitemShut
  {NoStop}%
\bibitem [{\citenamefont {Cao}\ \emph {et~al.}(2019)\citenamefont {Cao},
  \citenamefont {Tilloy},\ and\ \citenamefont {{De~Luca}}}]{cao2019a}%
  \BibitemOpen
  \bibfield  {author} {\bibinfo {author} {\bibfnamefont {X.}~\bibnamefont
  {Cao}}, \bibinfo {author} {\bibfnamefont {A.}~\bibnamefont {Tilloy}},\ and\
  \bibinfo {author} {\bibfnamefont {A.}~\bibnamefont {{De~Luca}}},\ }\href
  {https://doi.org/10.21468/SciPostPhys.7.2.024} {\bibfield  {journal}
  {\bibinfo  {journal} {SciPost Phys.}\ }\textbf {\bibinfo {volume} {7}},\
  \bibinfo {pages} {024} (\bibinfo {year} {2019})}\BibitemShut {NoStop}%
\bibitem [{\citenamefont {Coppola}\ \emph {et~al.}(2022)\citenamefont
  {Coppola}, \citenamefont {Tirrito}, \citenamefont {Karevski},\ and\
  \citenamefont {Collura}}]{Coppola2022}%
  \BibitemOpen
  \bibfield  {author} {\bibinfo {author} {\bibfnamefont {M.}~\bibnamefont
  {Coppola}}, \bibinfo {author} {\bibfnamefont {E.}~\bibnamefont {Tirrito}},
  \bibinfo {author} {\bibfnamefont {D.}~\bibnamefont {Karevski}},\ and\
  \bibinfo {author} {\bibfnamefont {M.}~\bibnamefont {Collura}},\ }\href
  {https://doi.org/10.1103/PhysRevB.105.094303} {\bibfield  {journal} {\bibinfo
   {journal} {Phys. Rev. B}\ }\textbf {\bibinfo {volume} {105}},\ \bibinfo
  {pages} {094303} (\bibinfo {year} {2022})}\BibitemShut {NoStop}%
\bibitem [{\citenamefont {Alberton}\ \emph {et~al.}(2021)\citenamefont
  {Alberton}, \citenamefont {Buchhold},\ and\ \citenamefont
  {Diehl}}]{alberton2021a}%
  \BibitemOpen
  \bibfield  {author} {\bibinfo {author} {\bibfnamefont {O.}~\bibnamefont
  {Alberton}}, \bibinfo {author} {\bibfnamefont {M.}~\bibnamefont {Buchhold}},\
  and\ \bibinfo {author} {\bibfnamefont {S.}~\bibnamefont {Diehl}},\ }\href
  {https://doi.org/10.1103/PhysRevLett.126.170602} {\bibfield  {journal}
  {\bibinfo  {journal} {Phys. Rev. Lett.}\ }\textbf {\bibinfo {volume} {126}},\
  \bibinfo {pages} {170602} (\bibinfo {year} {2021})}\BibitemShut {NoStop}%
\bibitem [{\citenamefont {Jian}\ \emph {et~al.}(2022)\citenamefont {Jian},
  \citenamefont {Bauer}, \citenamefont {Keselman},\ and\ \citenamefont
  {Ludwig}}]{Jian2022}%
  \BibitemOpen
  \bibfield  {author} {\bibinfo {author} {\bibfnamefont {C.-M.}\ \bibnamefont
  {Jian}}, \bibinfo {author} {\bibfnamefont {B.}~\bibnamefont {Bauer}},
  \bibinfo {author} {\bibfnamefont {A.}~\bibnamefont {Keselman}},\ and\
  \bibinfo {author} {\bibfnamefont {A.~W.~W.}\ \bibnamefont {Ludwig}},\ }\href
  {https://doi.org/10.1103/PhysRevB.106.134206} {\bibfield  {journal} {\bibinfo
   {journal} {Phys. Rev. B}\ }\textbf {\bibinfo {volume} {106}},\ \bibinfo
  {pages} {134206} (\bibinfo {year} {2022})}\BibitemShut {NoStop}%
\bibitem [{\citenamefont {Szyniszewski}\ \emph {et~al.}(2023)\citenamefont
  {Szyniszewski}, \citenamefont {Lunt},\ and\ \citenamefont
  {Pal}}]{szyniszewski2023}%
  \BibitemOpen
  \bibfield  {author} {\bibinfo {author} {\bibfnamefont {M.}~\bibnamefont
  {Szyniszewski}}, \bibinfo {author} {\bibfnamefont {O.}~\bibnamefont {Lunt}},\
  and\ \bibinfo {author} {\bibfnamefont {A.}~\bibnamefont {Pal}},\ }\href
  {https://doi.org/10.1103/PhysRevB.108.165126} {\bibfield  {journal} {\bibinfo
   {journal} {Phys. Rev. B}\ }\textbf {\bibinfo {volume} {108}},\ \bibinfo
  {pages} {165126} (\bibinfo {year} {2023})}\BibitemShut {NoStop}%
\bibitem [{\citenamefont {Fava}\ \emph {et~al.}(2023)\citenamefont {Fava},
  \citenamefont {Piroli}, \citenamefont {Swann}, \citenamefont {Bernard},\ and\
  \citenamefont {Nahum}}]{fava2023}%
  \BibitemOpen
  \bibfield  {author} {\bibinfo {author} {\bibfnamefont {M.}~\bibnamefont
  {Fava}}, \bibinfo {author} {\bibfnamefont {L.}~\bibnamefont {Piroli}},
  \bibinfo {author} {\bibfnamefont {T.}~\bibnamefont {Swann}}, \bibinfo
  {author} {\bibfnamefont {D.}~\bibnamefont {Bernard}},\ and\ \bibinfo {author}
  {\bibfnamefont {A.}~\bibnamefont {Nahum}},\ }\href
  {https://doi.org/10.1103/PhysRevX.13.041045} {\bibfield  {journal} {\bibinfo
  {journal} {Phys. Rev. X}\ }\textbf {\bibinfo {volume} {13}},\ \bibinfo
  {pages} {041045} (\bibinfo {year} {2023})}\BibitemShut {NoStop}%
\bibitem [{\citenamefont {Kells}\ \emph {et~al.}(2023)\citenamefont {Kells},
  \citenamefont {Meidan},\ and\ \citenamefont {Romito}}]{Kells2023}%
  \BibitemOpen
  \bibfield  {author} {\bibinfo {author} {\bibfnamefont {G.}~\bibnamefont
  {Kells}}, \bibinfo {author} {\bibfnamefont {D.}~\bibnamefont {Meidan}},\ and\
  \bibinfo {author} {\bibfnamefont {A.}~\bibnamefont {Romito}},\ }\href
  {https://doi.org/10.21468/SciPostPhys.14.3.031} {\bibfield  {journal}
  {\bibinfo  {journal} {SciPost Phys.}\ }\textbf {\bibinfo {volume} {14}},\
  \bibinfo {pages} {031} (\bibinfo {year} {2023})}\BibitemShut {NoStop}%
\bibitem [{\citenamefont {Poboiko}\ \emph {et~al.}(2023)\citenamefont
  {Poboiko}, \citenamefont {P\"opperl}, \citenamefont {Gornyi},\ and\
  \citenamefont {Mirlin}}]{poboiko2023}%
  \BibitemOpen
  \bibfield  {author} {\bibinfo {author} {\bibfnamefont {I.}~\bibnamefont
  {Poboiko}}, \bibinfo {author} {\bibfnamefont {P.}~\bibnamefont {P\"opperl}},
  \bibinfo {author} {\bibfnamefont {I.~V.}\ \bibnamefont {Gornyi}},\ and\
  \bibinfo {author} {\bibfnamefont {A.~D.}\ \bibnamefont {Mirlin}},\ }\href
  {https://doi.org/10.1103/PhysRevX.13.041046} {\bibfield  {journal} {\bibinfo
  {journal} {Phys. Rev. X}\ }\textbf {\bibinfo {volume} {13}},\ \bibinfo
  {pages} {041046} (\bibinfo {year} {2023})}\BibitemShut {NoStop}%
\bibitem [{\citenamefont {Jian}\ \emph {et~al.}(2023)\citenamefont {Jian},
  \citenamefont {Shapourian}, \citenamefont {Bauer},\ and\ \citenamefont
  {Ludwig}}]{Jian2023}%
  \BibitemOpen
  \bibfield  {author} {\bibinfo {author} {\bibfnamefont {C.-M.}\ \bibnamefont
  {Jian}}, \bibinfo {author} {\bibfnamefont {H.}~\bibnamefont {Shapourian}},
  \bibinfo {author} {\bibfnamefont {B.}~\bibnamefont {Bauer}},\ and\ \bibinfo
  {author} {\bibfnamefont {A.~W.~W.}\ \bibnamefont {Ludwig}},\ }\href@noop {}
  {\bibinfo {title} {Measurement-induced entanglement transitions in quantum
  circuits of non-interacting fermions: Born-rule versus forced measurements}}
  (\bibinfo {year} {2023}),\ \Eprint {https://arxiv.org/abs/2302.09094}
  {arXiv:2302.09094 [cond-mat.stat-mech]} \BibitemShut {NoStop}%
\bibitem [{\citenamefont {Poboiko}\ \emph {et~al.}(2024)\citenamefont
  {Poboiko}, \citenamefont {Gornyi},\ and\ \citenamefont
  {Mirlin}}]{poboiko2023a}%
  \BibitemOpen
  \bibfield  {author} {\bibinfo {author} {\bibfnamefont {I.}~\bibnamefont
  {Poboiko}}, \bibinfo {author} {\bibfnamefont {I.~V.}\ \bibnamefont
  {Gornyi}},\ and\ \bibinfo {author} {\bibfnamefont {A.~D.}\ \bibnamefont
  {Mirlin}},\ }\href {https://doi.org/10.1103/PhysRevLett.132.110403}
  {\bibfield  {journal} {\bibinfo  {journal} {Phys. Rev. Lett.}\ }\textbf
  {\bibinfo {volume} {132}},\ \bibinfo {pages} {110403} (\bibinfo {year}
  {2024})}\BibitemShut {NoStop}%
\bibitem [{\citenamefont {Chahine}\ and\ \citenamefont
  {Buchhold}(2024)}]{chahine2024}%
  \BibitemOpen
  \bibfield  {author} {\bibinfo {author} {\bibfnamefont {K.}~\bibnamefont
  {Chahine}}\ and\ \bibinfo {author} {\bibfnamefont {M.}~\bibnamefont
  {Buchhold}},\ }\href {https://doi.org/10.1103/PhysRevB.110.054313} {\bibfield
   {journal} {\bibinfo  {journal} {Phys. Rev. B}\ }\textbf {\bibinfo {volume}
  {110}},\ \bibinfo {pages} {054313} (\bibinfo {year} {2024})}\BibitemShut
  {NoStop}%
\bibitem [{\citenamefont {Le~Gal}\ \emph {et~al.}(2024)\citenamefont {Le~Gal},
  \citenamefont {Turkeshi},\ and\ \citenamefont {Schir{\`o}}}]{schiro2024}%
  \BibitemOpen
  \bibfield  {author} {\bibinfo {author} {\bibfnamefont {Y.}~\bibnamefont
  {Le~Gal}}, \bibinfo {author} {\bibfnamefont {X.}~\bibnamefont {Turkeshi}},\
  and\ \bibinfo {author} {\bibfnamefont {M.}~\bibnamefont {Schir{\`o}}},\
  }\href {https://doi.org/10.1103/PRXQuantum.5.030329} {\bibfield  {journal}
  {\bibinfo  {journal} {PRX Quantum}\ }\textbf {\bibinfo {volume} {5}},\
  \bibinfo {pages} {030329} (\bibinfo {year} {2024})}\BibitemShut {NoStop}%
\bibitem [{\citenamefont {Fava}\ \emph {et~al.}(2024)\citenamefont {Fava},
  \citenamefont {Piroli}, \citenamefont {Bernard},\ and\ \citenamefont
  {Nahum}}]{fava2024}%
  \BibitemOpen
  \bibfield  {author} {\bibinfo {author} {\bibfnamefont {M.}~\bibnamefont
  {Fava}}, \bibinfo {author} {\bibfnamefont {L.}~\bibnamefont {Piroli}},
  \bibinfo {author} {\bibfnamefont {D.}~\bibnamefont {Bernard}},\ and\ \bibinfo
  {author} {\bibfnamefont {A.}~\bibnamefont {Nahum}},\ }\href
  {https://doi.org/10.1103/PhysRevResearch.6.043246} {\bibfield  {journal}
  {\bibinfo  {journal} {Phys. Rev. Res.}\ }\textbf {\bibinfo {volume} {6}},\
  \bibinfo {pages} {043246} (\bibinfo {year} {2024})}\BibitemShut {NoStop}%
\bibitem [{\citenamefont {Poboiko}\ \emph
  {et~al.}(2025{\natexlab{b}})\citenamefont {Poboiko}, \citenamefont
  {Szyniszewski}, \citenamefont {Turner}, \citenamefont {Gornyi}, \citenamefont
  {Mirlin},\ and\ \citenamefont {Pal}}]{poboiko2025measurement}%
  \BibitemOpen
  \bibfield  {author} {\bibinfo {author} {\bibfnamefont {I.}~\bibnamefont
  {Poboiko}}, \bibinfo {author} {\bibfnamefont {M.}~\bibnamefont
  {Szyniszewski}}, \bibinfo {author} {\bibfnamefont {C.~J.}\ \bibnamefont
  {Turner}}, \bibinfo {author} {\bibfnamefont {I.~V.}\ \bibnamefont {Gornyi}},
  \bibinfo {author} {\bibfnamefont {A.~D.}\ \bibnamefont {Mirlin}},\ and\
  \bibinfo {author} {\bibfnamefont {A.}~\bibnamefont {Pal}},\ }\href
  {https://doi.org/10.1103/tx71-1cd9} {\bibfield  {journal} {\bibinfo
  {journal} {Phys. Rev. Lett.}\ }\textbf {\bibinfo {volume} {135}},\ \bibinfo
  {pages} {170403} (\bibinfo {year} {2025}{\natexlab{b}})}\BibitemShut
  {NoStop}%
\bibitem [{\citenamefont {Poboiko}\ \emph
  {et~al.}(2025{\natexlab{c}})\citenamefont {Poboiko}, \citenamefont {Gornyi},\
  and\ \citenamefont {Mirlin}}]{poboiko2025}%
  \BibitemOpen
  \bibfield  {author} {\bibinfo {author} {\bibfnamefont {I.}~\bibnamefont
  {Poboiko}}, \bibinfo {author} {\bibfnamefont {I.~V.}\ \bibnamefont
  {Gornyi}},\ and\ \bibinfo {author} {\bibfnamefont {A.~D.}\ \bibnamefont
  {Mirlin}},\ }\href {https://doi.org/10.1103/2k3q-h6lz} {\bibfield  {journal}
  {\bibinfo  {journal} {Phys. Rev. B}\ }\textbf {\bibinfo {volume} {112}},\
  \bibinfo {pages} {L220202} (\bibinfo {year}
  {2025}{\natexlab{c}})}\BibitemShut {NoStop}%
\bibitem [{\citenamefont {Fan}\ \emph {et~al.}(2026{\natexlab{a}})\citenamefont
  {Fan}, \citenamefont {Yin},\ and\ \citenamefont
  {Garc\'{\i}a-Garc\'{\i}a}}]{garcia2025}%
  \BibitemOpen
  \bibfield  {author} {\bibinfo {author} {\bibfnamefont {B.}~\bibnamefont
  {Fan}}, \bibinfo {author} {\bibfnamefont {C.}~\bibnamefont {Yin}},\ and\
  \bibinfo {author} {\bibfnamefont {A.~M.}\ \bibnamefont
  {Garc\'{\i}a-Garc\'{\i}a}},\ }\href {https://doi.org/10.1103/x7vx-tqr4}
  {\bibfield  {journal} {\bibinfo  {journal} {Phys. Rev. B}\ }\textbf {\bibinfo
  {volume} {113}},\ \bibinfo {pages} {094317} (\bibinfo {year}
  {2026}{\natexlab{a}})}\BibitemShut {NoStop}%
\bibitem [{\citenamefont {Pan}\ \emph {et~al.}(2025)\citenamefont {Pan},
  \citenamefont {Shapourian},\ and\ \citenamefont {Jian}}]{pan2025topological}%
  \BibitemOpen
  \bibfield  {author} {\bibinfo {author} {\bibfnamefont {H.}~\bibnamefont
  {Pan}}, \bibinfo {author} {\bibfnamefont {H.}~\bibnamefont {Shapourian}},\
  and\ \bibinfo {author} {\bibfnamefont {C.-M.}\ \bibnamefont {Jian}},\ }\href
  {https://doi.org/10.1103/r8mr-zbx1} {\bibfield  {journal} {\bibinfo
  {journal} {Phys. Rev. B}\ }\textbf {\bibinfo {volume} {112}},\ \bibinfo
  {pages} {144301} (\bibinfo {year} {2025})}\BibitemShut {NoStop}%
\bibitem [{\citenamefont {Xiao}\ and\ \citenamefont
  {Kawabata}(2026)}]{xiao2026symmetry}%
  \BibitemOpen
  \bibfield  {author} {\bibinfo {author} {\bibfnamefont {Z.}~\bibnamefont
  {Xiao}}\ and\ \bibinfo {author} {\bibfnamefont {K.}~\bibnamefont
  {Kawabata}},\ }\href {https://doi.org/10.1103/1q83-jcbw} {\bibfield
  {journal} {\bibinfo  {journal} {Phys. Rev. B}\ }\textbf {\bibinfo {volume}
  {113}},\ \bibinfo {pages} {134307} (\bibinfo {year} {2026})}\BibitemShut
  {NoStop}%
\bibitem [{\citenamefont {Bhuiyan}\ \emph {et~al.}(2026)\citenamefont
  {Bhuiyan}, \citenamefont {Pan},\ and\ \citenamefont
  {Jian}}]{bhuiyan2026free}%
  \BibitemOpen
  \bibfield  {author} {\bibinfo {author} {\bibfnamefont {A.}~\bibnamefont
  {Bhuiyan}}, \bibinfo {author} {\bibfnamefont {H.}~\bibnamefont {Pan}},\ and\
  \bibinfo {author} {\bibfnamefont {C.-M.}\ \bibnamefont {Jian}},\ }\href
  {https://doi.org/10.1103/nk38-ygyq} {\bibfield  {journal} {\bibinfo
  {journal} {Phys. Rev. Res.}\ }\textbf {\bibinfo {volume} {8}},\ \bibinfo
  {pages} {023147} (\bibinfo {year} {2026})}\BibitemShut {NoStop}%
\bibitem [{\citenamefont {Fan}\ \emph {et~al.}(2026{\natexlab{b}})\citenamefont
  {Fan}, \citenamefont {Yin},\ and\ \citenamefont
  {Garc\'{\i}a-Garc\'{\i}a}}]{garcia2026b}%
  \BibitemOpen
  \bibfield  {author} {\bibinfo {author} {\bibfnamefont {B.}~\bibnamefont
  {Fan}}, \bibinfo {author} {\bibfnamefont {C.}~\bibnamefont {Yin}},\ and\
  \bibinfo {author} {\bibfnamefont {A.~M.}\ \bibnamefont
  {Garc\'{\i}a-Garc\'{\i}a}},\ }\href {https://doi.org/10.1103/qwtt-66nh}
  {\bibfield  {journal} {\bibinfo  {journal} {Phys. Rev. B}\ }\textbf {\bibinfo
  {volume} {113}},\ \bibinfo {pages} {054304} (\bibinfo {year}
  {2026}{\natexlab{b}})}\BibitemShut {NoStop}%
\bibitem [{\citenamefont {Evers}\ and\ \citenamefont {Mirlin}(2008)}]{evers08}%
  \BibitemOpen
  \bibfield  {author} {\bibinfo {author} {\bibfnamefont {F.}~\bibnamefont
  {Evers}}\ and\ \bibinfo {author} {\bibfnamefont {A.~D.}\ \bibnamefont
  {Mirlin}},\ }\href {https://doi.org/10.1103/RevModPhys.80.1355} {\bibfield
  {journal} {\bibinfo  {journal} {Rev. Mod. Phys.}\ }\textbf {\bibinfo {volume}
  {80}},\ \bibinfo {pages} {1355} (\bibinfo {year} {2008})}\BibitemShut
  {NoStop}%
\bibitem [{\citenamefont {Altland}\ and\ \citenamefont
  {Zirnbauer}(1997)}]{altland1997nonstandard}%
  \BibitemOpen
  \bibfield  {author} {\bibinfo {author} {\bibfnamefont {A.}~\bibnamefont
  {Altland}}\ and\ \bibinfo {author} {\bibfnamefont {M.~R.}\ \bibnamefont
  {Zirnbauer}},\ }\href {https://doi.org/10.1103/PhysRevB.55.1142} {\bibfield
  {journal} {\bibinfo  {journal} {Phys. Rev. B}\ }\textbf {\bibinfo {volume}
  {55}},\ \bibinfo {pages} {1142} (\bibinfo {year} {1997})}\BibitemShut
  {NoStop}%
\bibitem [{\citenamefont {Schnyder}\ \emph {et~al.}(2008)\citenamefont
  {Schnyder}, \citenamefont {Ryu}, \citenamefont {Furusaki},\ and\
  \citenamefont {Ludwig}}]{schnyder2008classification}%
  \BibitemOpen
  \bibfield  {author} {\bibinfo {author} {\bibfnamefont {A.~P.}\ \bibnamefont
  {Schnyder}}, \bibinfo {author} {\bibfnamefont {S.}~\bibnamefont {Ryu}},
  \bibinfo {author} {\bibfnamefont {A.}~\bibnamefont {Furusaki}},\ and\
  \bibinfo {author} {\bibfnamefont {A.~W.~W.}\ \bibnamefont {Ludwig}},\ }\href
  {https://doi.org/10.1103/PhysRevB.78.195125} {\bibfield  {journal} {\bibinfo
  {journal} {Phys. Rev. B}\ }\textbf {\bibinfo {volume} {78}},\ \bibinfo
  {pages} {195125} (\bibinfo {year} {2008})}\BibitemShut {NoStop}%
\bibitem [{\citenamefont {Slevin}\ and\ \citenamefont
  {Ohtsuki}(2014)}]{Ohtsuki2014}%
  \BibitemOpen
  \bibfield  {author} {\bibinfo {author} {\bibfnamefont {K.}~\bibnamefont
  {Slevin}}\ and\ \bibinfo {author} {\bibfnamefont {T.}~\bibnamefont
  {Ohtsuki}},\ }\href {https://doi.org/10.1088/1367-2630/16/1/015012}
  {\bibfield  {journal} {\bibinfo  {journal} {New Journal of Physics}\ }\textbf
  {\bibinfo {volume} {16}},\ \bibinfo {pages} {015012} (\bibinfo {year}
  {2014})}\BibitemShut {NoStop}%
\bibitem [{\citenamefont {Slevin}\ and\ \citenamefont
  {Ohtsuki}(2016)}]{slevin2016}%
  \BibitemOpen
  \bibfield  {author} {\bibinfo {author} {\bibfnamefont {K.}~\bibnamefont
  {Slevin}}\ and\ \bibinfo {author} {\bibfnamefont {T.}~\bibnamefont
  {Ohtsuki}},\ }\href {https://doi.org/10.7566/JPSJ.85.104712} {\bibfield
  {journal} {\bibinfo  {journal} {Journal of the Physical Society of Japan}\
  }\textbf {\bibinfo {volume} {85}},\ \bibinfo {pages} {104712} (\bibinfo
  {year} {2016})}\BibitemShut {NoStop}%
\bibitem [{\citenamefont {Wang}\ \emph
  {et~al.}(2021{\natexlab{a}})\citenamefont {Wang}, \citenamefont {Ohtsuki},\
  and\ \citenamefont {Shindou}}]{wang2021}%
  \BibitemOpen
  \bibfield  {author} {\bibinfo {author} {\bibfnamefont {T.}~\bibnamefont
  {Wang}}, \bibinfo {author} {\bibfnamefont {T.}~\bibnamefont {Ohtsuki}},\ and\
  \bibinfo {author} {\bibfnamefont {R.}~\bibnamefont {Shindou}},\ }\href
  {https://doi.org/10.1103/PhysRevB.104.014206} {\bibfield  {journal} {\bibinfo
   {journal} {Physical Review B}\ }\textbf {\bibinfo {volume} {104}},\ \bibinfo
  {pages} {014206} (\bibinfo {year} {2021}{\natexlab{a}})}\BibitemShut
  {NoStop}%
\bibitem [{\citenamefont {Wang}\ \emph
  {et~al.}(2021{\natexlab{b}})\citenamefont {Wang}, \citenamefont {Pan},
  \citenamefont {Ohtsuki}, \citenamefont {Gruzberg},\ and\ \citenamefont
  {Shindou}}]{Wang2021multicriticality}%
  \BibitemOpen
  \bibfield  {author} {\bibinfo {author} {\bibfnamefont {T.}~\bibnamefont
  {Wang}}, \bibinfo {author} {\bibfnamefont {Z.}~\bibnamefont {Pan}}, \bibinfo
  {author} {\bibfnamefont {T.}~\bibnamefont {Ohtsuki}}, \bibinfo {author}
  {\bibfnamefont {I.~A.}\ \bibnamefont {Gruzberg}},\ and\ \bibinfo {author}
  {\bibfnamefont {R.}~\bibnamefont {Shindou}},\ }\href
  {https://doi.org/10.1103/PhysRevB.104.184201} {\bibfield  {journal} {\bibinfo
   {journal} {Phys. Rev. B}\ }\textbf {\bibinfo {volume} {104}},\ \bibinfo
  {pages} {184201} (\bibinfo {year} {2021}{\natexlab{b}})}\BibitemShut
  {NoStop}%
\bibitem [{\citenamefont {Mirlin}\ and\ \citenamefont
  {Evers}(2000)}]{Mirlin2000multifractality}%
  \BibitemOpen
  \bibfield  {author} {\bibinfo {author} {\bibfnamefont {A.~D.}\ \bibnamefont
  {Mirlin}}\ and\ \bibinfo {author} {\bibfnamefont {F.}~\bibnamefont {Evers}},\
  }\href {https://doi.org/10.1103/PhysRevB.62.7920} {\bibfield  {journal}
  {\bibinfo  {journal} {Phys. Rev. B}\ }\textbf {\bibinfo {volume} {62}},\
  \bibinfo {pages} {7920} (\bibinfo {year} {2000})}\BibitemShut {NoStop}%
\bibitem [{\citenamefont {Mildenberger}\ \emph {et~al.}(2002)\citenamefont
  {Mildenberger}, \citenamefont {Evers},\ and\ \citenamefont
  {Mirlin}}]{Mildenberger2002dimensionality}%
  \BibitemOpen
  \bibfield  {author} {\bibinfo {author} {\bibfnamefont {A.}~\bibnamefont
  {Mildenberger}}, \bibinfo {author} {\bibfnamefont {F.}~\bibnamefont
  {Evers}},\ and\ \bibinfo {author} {\bibfnamefont {A.~D.}\ \bibnamefont
  {Mirlin}},\ }\href {https://doi.org/10.1103/PhysRevB.66.033109} {\bibfield
  {journal} {\bibinfo  {journal} {Phys. Rev. B}\ }\textbf {\bibinfo {volume}
  {66}},\ \bibinfo {pages} {033109} (\bibinfo {year} {2002})}\BibitemShut
  {NoStop}%
\bibitem [{\citenamefont {Mirlin}\ \emph {et~al.}(2003)\citenamefont {Mirlin},
  \citenamefont {Evers},\ and\ \citenamefont
  {Mildenberger}}]{Mirlin2003wavefunction}%
  \BibitemOpen
  \bibfield  {author} {\bibinfo {author} {\bibfnamefont {A.~D.}\ \bibnamefont
  {Mirlin}}, \bibinfo {author} {\bibfnamefont {F.}~\bibnamefont {Evers}},\ and\
  \bibinfo {author} {\bibfnamefont {A.}~\bibnamefont {Mildenberger}},\ }\href
  {https://doi.org/10.1088/0305-4470/36/12/323} {\bibfield  {journal} {\bibinfo
   {journal} {Journal of Physics A: Mathematical and General}\ }\textbf
  {\bibinfo {volume} {36}},\ \bibinfo {pages} {3255} (\bibinfo {year}
  {2003})}\BibitemShut {NoStop}%
\bibitem [{\citenamefont {Obuse}\ \emph {et~al.}(2007)\citenamefont {Obuse},
  \citenamefont {Subramaniam}, \citenamefont {Furusaki}, \citenamefont
  {Gruzberg},\ and\ \citenamefont {Ludwig}}]{Obuse2007multifractality}%
  \BibitemOpen
  \bibfield  {author} {\bibinfo {author} {\bibfnamefont {H.}~\bibnamefont
  {Obuse}}, \bibinfo {author} {\bibfnamefont {A.~R.}\ \bibnamefont
  {Subramaniam}}, \bibinfo {author} {\bibfnamefont {A.}~\bibnamefont
  {Furusaki}}, \bibinfo {author} {\bibfnamefont {I.~A.}\ \bibnamefont
  {Gruzberg}},\ and\ \bibinfo {author} {\bibfnamefont {A.~W.~W.}\ \bibnamefont
  {Ludwig}},\ }\href {https://doi.org/10.1103/PhysRevLett.98.156802} {\bibfield
   {journal} {\bibinfo  {journal} {Phys. Rev. Lett.}\ }\textbf {\bibinfo
  {volume} {98}},\ \bibinfo {pages} {156802} (\bibinfo {year}
  {2007})}\BibitemShut {NoStop}%
\bibitem [{\citenamefont {Evers}\ \emph {et~al.}(2008)\citenamefont {Evers},
  \citenamefont {Mildenberger},\ and\ \citenamefont
  {Mirlin}}]{Evers2008multifractality}%
  \BibitemOpen
  \bibfield  {author} {\bibinfo {author} {\bibfnamefont {F.}~\bibnamefont
  {Evers}}, \bibinfo {author} {\bibfnamefont {A.}~\bibnamefont
  {Mildenberger}},\ and\ \bibinfo {author} {\bibfnamefont {A.~D.}\ \bibnamefont
  {Mirlin}},\ }\href {https://doi.org/10.1103/PhysRevLett.101.116803}
  {\bibfield  {journal} {\bibinfo  {journal} {Phys. Rev. Lett.}\ }\textbf
  {\bibinfo {volume} {101}},\ \bibinfo {pages} {116803} (\bibinfo {year}
  {2008})}\BibitemShut {NoStop}%
\bibitem [{\citenamefont {Obuse}\ \emph {et~al.}(2008)\citenamefont {Obuse},
  \citenamefont {Subramaniam}, \citenamefont {Furusaki}, \citenamefont
  {Gruzberg},\ and\ \citenamefont {Ludwig}}]{Obuse2008boundary}%
  \BibitemOpen
  \bibfield  {author} {\bibinfo {author} {\bibfnamefont {H.}~\bibnamefont
  {Obuse}}, \bibinfo {author} {\bibfnamefont {A.~R.}\ \bibnamefont
  {Subramaniam}}, \bibinfo {author} {\bibfnamefont {A.}~\bibnamefont
  {Furusaki}}, \bibinfo {author} {\bibfnamefont {I.~A.}\ \bibnamefont
  {Gruzberg}},\ and\ \bibinfo {author} {\bibfnamefont {A.~W.~W.}\ \bibnamefont
  {Ludwig}},\ }\href {https://doi.org/10.1103/PhysRevLett.101.116802}
  {\bibfield  {journal} {\bibinfo  {journal} {Phys. Rev. Lett.}\ }\textbf
  {\bibinfo {volume} {101}},\ \bibinfo {pages} {116802} (\bibinfo {year}
  {2008})}\BibitemShut {NoStop}%
\bibitem [{\citenamefont {Obuse}\ \emph {et~al.}(2010)\citenamefont {Obuse},
  \citenamefont {Subramaniam}, \citenamefont {Furusaki}, \citenamefont
  {Gruzberg},\ and\ \citenamefont {Ludwig}}]{Obuse2010confromal}%
  \BibitemOpen
  \bibfield  {author} {\bibinfo {author} {\bibfnamefont {H.}~\bibnamefont
  {Obuse}}, \bibinfo {author} {\bibfnamefont {A.~R.}\ \bibnamefont
  {Subramaniam}}, \bibinfo {author} {\bibfnamefont {A.}~\bibnamefont
  {Furusaki}}, \bibinfo {author} {\bibfnamefont {I.~A.}\ \bibnamefont
  {Gruzberg}},\ and\ \bibinfo {author} {\bibfnamefont {A.~W.~W.}\ \bibnamefont
  {Ludwig}},\ }\href {https://doi.org/10.1103/PhysRevB.82.035309} {\bibfield
  {journal} {\bibinfo  {journal} {Phys. Rev. B}\ }\textbf {\bibinfo {volume}
  {82}},\ \bibinfo {pages} {035309} (\bibinfo {year} {2010})}\BibitemShut
  {NoStop}%
\bibitem [{\citenamefont {Puschmann}\ \emph {et~al.}(2021)\citenamefont
  {Puschmann}, \citenamefont {Hernang{\'o}mez-P{\'e}rez}, \citenamefont {Lang},
  \citenamefont {Bera},\ and\ \citenamefont {Evers}}]{Puschmann2021quartic}%
  \BibitemOpen
  \bibfield  {author} {\bibinfo {author} {\bibfnamefont {M.}~\bibnamefont
  {Puschmann}}, \bibinfo {author} {\bibfnamefont {D.}~\bibnamefont
  {Hernang{\'o}mez-P{\'e}rez}}, \bibinfo {author} {\bibfnamefont
  {B.}~\bibnamefont {Lang}}, \bibinfo {author} {\bibfnamefont {S.}~\bibnamefont
  {Bera}},\ and\ \bibinfo {author} {\bibfnamefont {F.}~\bibnamefont {Evers}},\
  }\href {https://doi.org/10.1103/PhysRevB.103.235167} {\bibfield  {journal}
  {\bibinfo  {journal} {Phys. Rev. B}\ }\textbf {\bibinfo {volume} {103}},\
  \bibinfo {pages} {235167} (\bibinfo {year} {2021})}\BibitemShut {NoStop}%
\bibitem [{\citenamefont {Poboiko}\ and\ \citenamefont
  {Mirlin}(2026)}]{poboiko2026quantum}%
  \BibitemOpen
  \bibfield  {author} {\bibinfo {author} {\bibfnamefont {I.}~\bibnamefont
  {Poboiko}}\ and\ \bibinfo {author} {\bibfnamefont {A.~D.}\ \bibnamefont
  {Mirlin}},\ }\href {https://doi.org/10.1103/w1yq-xxbk} {\bibfield  {journal}
  {\bibinfo  {journal} {Phys. Rev. B}\ }\textbf {\bibinfo {volume} {113}},\
  \bibinfo {pages} {144311} (\bibinfo {year} {2026})}\BibitemShut {NoStop}%
\bibitem [{\citenamefont {Oshima}\ \emph {et~al.}(2025)\citenamefont {Oshima},
  \citenamefont {Mochizuki}, \citenamefont {Hamazaki},\ and\ \citenamefont
  {Fuji}}]{oshima2025topology}%
  \BibitemOpen
  \bibfield  {author} {\bibinfo {author} {\bibfnamefont {H.}~\bibnamefont
  {Oshima}}, \bibinfo {author} {\bibfnamefont {K.}~\bibnamefont {Mochizuki}},
  \bibinfo {author} {\bibfnamefont {R.}~\bibnamefont {Hamazaki}},\ and\
  \bibinfo {author} {\bibfnamefont {Y.}~\bibnamefont {Fuji}},\ }\href
  {https://doi.org/10.1103/PhysRevLett.134.240401} {\bibfield  {journal}
  {\bibinfo  {journal} {Phys. Rev. Lett.}\ }\textbf {\bibinfo {volume} {134}},\
  \bibinfo {pages} {240401} (\bibinfo {year} {2025})}\BibitemShut {NoStop}%
\bibitem [{\citenamefont {Wang}\ \emph {et~al.}(2025)\citenamefont {Wang},
  \citenamefont {Vasseur}, \citenamefont {Trebst}, \citenamefont {Ludwig},\
  and\ \citenamefont {Zhu}}]{wang2025decoherence}%
  \BibitemOpen
  \bibfield  {author} {\bibinfo {author} {\bibfnamefont {Q.}~\bibnamefont
  {Wang}}, \bibinfo {author} {\bibfnamefont {R.}~\bibnamefont {Vasseur}},
  \bibinfo {author} {\bibfnamefont {S.}~\bibnamefont {Trebst}}, \bibinfo
  {author} {\bibfnamefont {A.~W.~W.}\ \bibnamefont {Ludwig}},\ and\ \bibinfo
  {author} {\bibfnamefont {G.-Y.}\ \bibnamefont {Zhu}},\ }\href@noop {}
  {\bibinfo {title} {Decoherence-induced self-dual criticality in topological
  states of matter}} (\bibinfo {year} {2025}),\ \Eprint
  {https://arxiv.org/abs/2502.14034} {arXiv:2502.14034 [quant-ph]} \BibitemShut
  {NoStop}%
\bibitem [{\citenamefont {Yang}\ \emph {et~al.}(2026)\citenamefont {Yang},
  \citenamefont {Ludwig},\ and\ \citenamefont {Jian}}]{yang2026decoding}%
  \BibitemOpen
  \bibfield  {author} {\bibinfo {author} {\bibfnamefont {Z.}~\bibnamefont
  {Yang}}, \bibinfo {author} {\bibfnamefont {A.~W.~W.}\ \bibnamefont
  {Ludwig}},\ and\ \bibinfo {author} {\bibfnamefont {C.-M.}\ \bibnamefont
  {Jian}},\ }\href@noop {} {\bibinfo {title} {Decoding coherent errors in toric
  codes on honeycomb and square lattices: duality to {Majorana} monitored
  dynamics and symmetry classes}} (\bibinfo {year} {2026}),\ \Eprint
  {https://arxiv.org/abs/2604.08650} {arXiv:2604.08650 [cond-mat.stat-mech]}
  \BibitemShut {NoStop}%
\bibitem [{\citenamefont {Gisin}\ and\ \citenamefont
  {Percival}(1992)}]{gisin1992quantum}%
  \BibitemOpen
  \bibfield  {author} {\bibinfo {author} {\bibfnamefont {N.}~\bibnamefont
  {Gisin}}\ and\ \bibinfo {author} {\bibfnamefont {I.~C.}\ \bibnamefont
  {Percival}},\ }\href {https://doi.org/10.1088/0305-4470/25/21/023} {\bibfield
   {journal} {\bibinfo  {journal} {Journal of Physics A: Mathematical and
  General}\ }\textbf {\bibinfo {volume} {25}},\ \bibinfo {pages} {5677}
  (\bibinfo {year} {1992})}\BibitemShut {NoStop}%
\bibitem [{\citenamefont {Turkeshi}\ \emph {et~al.}(2021)\citenamefont
  {Turkeshi}, \citenamefont {Biella}, \citenamefont {Fazio}, \citenamefont
  {Dalmonte},\ and\ \citenamefont {Schir{\`o}}}]{turkeshi2021}%
  \BibitemOpen
  \bibfield  {author} {\bibinfo {author} {\bibfnamefont {X.}~\bibnamefont
  {Turkeshi}}, \bibinfo {author} {\bibfnamefont {A.}~\bibnamefont {Biella}},
  \bibinfo {author} {\bibfnamefont {R.}~\bibnamefont {Fazio}}, \bibinfo
  {author} {\bibfnamefont {M.}~\bibnamefont {Dalmonte}},\ and\ \bibinfo
  {author} {\bibfnamefont {M.}~\bibnamefont {Schir{\`o}}},\ }\href
  {https://doi.org/10.1103/PhysRevB.103.224210} {\bibfield  {journal} {\bibinfo
   {journal} {Phys. Rev. B}\ }\textbf {\bibinfo {volume} {103}},\ \bibinfo
  {pages} {224210} (\bibinfo {year} {2021})}\BibitemShut {NoStop}%
\bibitem [{\citenamefont {Klich}\ and\ \citenamefont
  {Levitov}(2009)}]{levitov2009}%
  \BibitemOpen
  \bibfield  {author} {\bibinfo {author} {\bibfnamefont {I.}~\bibnamefont
  {Klich}}\ and\ \bibinfo {author} {\bibfnamefont {L.}~\bibnamefont
  {Levitov}},\ }\href {https://doi.org/10.1103/PhysRevLett.102.100502}
  {\bibfield  {journal} {\bibinfo  {journal} {Phys. Rev. Lett.}\ }\textbf
  {\bibinfo {volume} {102}},\ \bibinfo {pages} {100502} (\bibinfo {year}
  {2009})}\BibitemShut {NoStop}%
\bibitem [{\citenamefont {Burmistrov}\ \emph {et~al.}(2017)\citenamefont
  {Burmistrov}, \citenamefont {Tikhonov}, \citenamefont {Gornyi},\ and\
  \citenamefont {Mirlin}}]{Burmistrov2017}%
  \BibitemOpen
  \bibfield  {author} {\bibinfo {author} {\bibfnamefont {I.}~\bibnamefont
  {Burmistrov}}, \bibinfo {author} {\bibfnamefont {K.}~\bibnamefont
  {Tikhonov}}, \bibinfo {author} {\bibfnamefont {I.}~\bibnamefont {Gornyi}},\
  and\ \bibinfo {author} {\bibfnamefont {A.}~\bibnamefont {Mirlin}},\ }\href
  {https://doi.org/https://doi.org/10.1016/j.aop.2017.05.011} {\bibfield
  {journal} {\bibinfo  {journal} {Annals of Physics (NY)}\ }\textbf {\bibinfo
  {volume} {383}},\ \bibinfo {pages} {140} (\bibinfo {year}
  {2017})}\BibitemShut {NoStop}%
\bibitem [{\citenamefont {Fan}\ and\ \citenamefont
  {Garc{\'i}a-Garc{\'i}a}(2026)}]{fan2026entanglement}%
  \BibitemOpen
  \bibfield  {author} {\bibinfo {author} {\bibfnamefont {B.}~\bibnamefont
  {Fan}}\ and\ \bibinfo {author} {\bibfnamefont {A.~M.}\ \bibnamefont
  {Garc{\'i}a-Garc{\'i}a}},\ }\href@noop {} {\bibinfo {title} {Entanglement
  transitions and multifractality in monitored free-fermions with random
  long-range hopping}} (\bibinfo {year} {2026}),\ \Eprint
  {https://arxiv.org/abs/2607.23871} {arXiv:2607.23871 [quant-ph]} \BibitemShut
  {NoStop}%
\bibitem [{\citenamefont {Hikami}(1981)}]{HikamiRG}%
  \BibitemOpen
  \bibfield  {author} {\bibinfo {author} {\bibfnamefont {S.}~\bibnamefont
  {Hikami}},\ }\href
  {https://doi.org/https://doi.org/10.1016/0370-2693(81)90989-8} {\bibfield
  {journal} {\bibinfo  {journal} {Physics Letters B}\ }\textbf {\bibinfo
  {volume} {98}},\ \bibinfo {pages} {208} (\bibinfo {year} {1981})}\BibitemShut
  {NoStop}%
\bibitem [{\citenamefont {Wegner}(1989)}]{wegner1989}%
  \BibitemOpen
  \bibfield  {author} {\bibinfo {author} {\bibfnamefont {F.}~\bibnamefont
  {Wegner}},\ }\href
  {https://doi.org/https://doi.org/10.1016/0550-3213(89)90063-1} {\bibfield
  {journal} {\bibinfo  {journal} {Nuclear Physics B}\ }\textbf {\bibinfo
  {volume} {316}},\ \bibinfo {pages} {663} (\bibinfo {year}
  {1989})}\BibitemShut {NoStop}%
\bibitem [{Note1()}]{Note1}%
  \BibitemOpen
  \bibinfo {note} {To compare our result \protect \eqref {eq:entropy:log} with
  the corresponding formula in Ref.~\cite {fava2023}, one should take into
  account that (i) our bare conductance $g_0$ is related to the bare coupling
  $g_B$ of Ref.~\cite {fava2023} via $g_0 = 2/g_B^{\cite {fava2023}}$; (ii) the
  entropy in Ref.~\cite {fava2023} is calculated for open boundary conditions,
  i.e., for a single cut, while we consider periodic boundary conditions and
  thus two cuts, which gives an additional factor of two in
  $S_{A}(L)$.}\BibitemShut {Stop}%
\bibitem [{\citenamefont {K\"onig}\ \emph {et~al.}(2012)\citenamefont
  {K\"onig}, \citenamefont {Ostrovsky}, \citenamefont {Protopopov},\ and\
  \citenamefont {Mirlin}}]{koenig2012metal-insulator}%
  \BibitemOpen
  \bibfield  {author} {\bibinfo {author} {\bibfnamefont {E.~J.}\ \bibnamefont
  {K\"onig}}, \bibinfo {author} {\bibfnamefont {P.~M.}\ \bibnamefont
  {Ostrovsky}}, \bibinfo {author} {\bibfnamefont {I.~V.}\ \bibnamefont
  {Protopopov}},\ and\ \bibinfo {author} {\bibfnamefont {A.~D.}\ \bibnamefont
  {Mirlin}},\ }\href {https://doi.org/10.1103/PhysRevB.85.195130} {\bibfield
  {journal} {\bibinfo  {journal} {Phys. Rev. B}\ }\textbf {\bibinfo {volume}
  {85}},\ \bibinfo {pages} {195130} (\bibinfo {year} {2012})}\BibitemShut
  {NoStop}%
\bibitem [{\citenamefont {Karcher}\ \emph {et~al.}(2023)\citenamefont
  {Karcher}, \citenamefont {Gruzberg},\ and\ \citenamefont
  {Mirlin}}]{Karcher2023AIII}%
  \BibitemOpen
  \bibfield  {author} {\bibinfo {author} {\bibfnamefont {J.~F.}\ \bibnamefont
  {Karcher}}, \bibinfo {author} {\bibfnamefont {I.~A.}\ \bibnamefont
  {Gruzberg}},\ and\ \bibinfo {author} {\bibfnamefont {A.~D.}\ \bibnamefont
  {Mirlin}},\ }\href {https://doi.org/10.1103/PhysRevB.107.L020201} {\bibfield
  {journal} {\bibinfo  {journal} {Phys. Rev. B}\ }\textbf {\bibinfo {volume}
  {107}},\ \bibinfo {pages} {L020201} (\bibinfo {year} {2023})}\BibitemShut
  {NoStop}%
\bibitem [{\citenamefont {Fu}\ and\ \citenamefont
  {Kane}(2012)}]{fu2012topology}%
  \BibitemOpen
  \bibfield  {author} {\bibinfo {author} {\bibfnamefont {L.}~\bibnamefont
  {Fu}}\ and\ \bibinfo {author} {\bibfnamefont {C.~L.}\ \bibnamefont {Kane}},\
  }\href {https://doi.org/10.1103/PhysRevLett.109.246605} {\bibfield  {journal}
  {\bibinfo  {journal} {Phys. Rev. Lett.}\ }\textbf {\bibinfo {volume} {109}},\
  \bibinfo {pages} {246605} (\bibinfo {year} {2012})}\BibitemShut {NoStop}%
\bibitem [{\citenamefont {Chalker}\ \emph {et~al.}(2001)\citenamefont
  {Chalker}, \citenamefont {Read}, \citenamefont {Kagalovsky}, \citenamefont
  {Horovitz}, \citenamefont {Avishai},\ and\ \citenamefont
  {Ludwig}}]{chalker2001thermal}%
  \BibitemOpen
  \bibfield  {author} {\bibinfo {author} {\bibfnamefont {J.~T.}\ \bibnamefont
  {Chalker}}, \bibinfo {author} {\bibfnamefont {N.}~\bibnamefont {Read}},
  \bibinfo {author} {\bibfnamefont {V.}~\bibnamefont {Kagalovsky}}, \bibinfo
  {author} {\bibfnamefont {B.}~\bibnamefont {Horovitz}}, \bibinfo {author}
  {\bibfnamefont {Y.}~\bibnamefont {Avishai}},\ and\ \bibinfo {author}
  {\bibfnamefont {A.~W.~W.}\ \bibnamefont {Ludwig}},\ }\href
  {https://doi.org/10.1103/PhysRevB.65.012506} {\bibfield  {journal} {\bibinfo
  {journal} {Phys. Rev. B}\ }\textbf {\bibinfo {volume} {65}},\ \bibinfo
  {pages} {012506} (\bibinfo {year} {2001})}\BibitemShut {NoStop}%
\bibitem [{\citenamefont {Gruzberg}\ \emph {et~al.}(2013)\citenamefont
  {Gruzberg}, \citenamefont {Mirlin},\ and\ \citenamefont
  {Zirnbauer}}]{gruzberg2013classification}%
  \BibitemOpen
  \bibfield  {author} {\bibinfo {author} {\bibfnamefont {I.~A.}\ \bibnamefont
  {Gruzberg}}, \bibinfo {author} {\bibfnamefont {A.~D.}\ \bibnamefont
  {Mirlin}},\ and\ \bibinfo {author} {\bibfnamefont {M.~R.}\ \bibnamefont
  {Zirnbauer}},\ }\href {https://doi.org/10.1103/PhysRevB.87.125144} {\bibfield
   {journal} {\bibinfo  {journal} {Phys. Rev. B}\ }\textbf {\bibinfo {volume}
  {87}},\ \bibinfo {pages} {125144} (\bibinfo {year} {2013})}\BibitemShut
  {NoStop}%
\bibitem [{\citenamefont {Altland}\ \emph {et~al.}(2015)\citenamefont
  {Altland}, \citenamefont {Bagrets},\ and\ \citenamefont
  {Kamenev}}]{altland2015topology}%
  \BibitemOpen
  \bibfield  {author} {\bibinfo {author} {\bibfnamefont {A.}~\bibnamefont
  {Altland}}, \bibinfo {author} {\bibfnamefont {D.}~\bibnamefont {Bagrets}},\
  and\ \bibinfo {author} {\bibfnamefont {A.}~\bibnamefont {Kamenev}},\ }\href
  {https://doi.org/10.1103/PhysRevB.91.085429} {\bibfield  {journal} {\bibinfo
  {journal} {Phys. Rev. B}\ }\textbf {\bibinfo {volume} {91}},\ \bibinfo
  {pages} {085429} (\bibinfo {year} {2015})}\BibitemShut {NoStop}%
\bibitem [{\citenamefont {Karcher}\ \emph {et~al.}(2022)\citenamefont
  {Karcher}, \citenamefont {Gruzberg},\ and\ \citenamefont
  {Mirlin}}]{Karcher2022AII}%
  \BibitemOpen
  \bibfield  {author} {\bibinfo {author} {\bibfnamefont {J.~F.}\ \bibnamefont
  {Karcher}}, \bibinfo {author} {\bibfnamefont {I.~A.}\ \bibnamefont
  {Gruzberg}},\ and\ \bibinfo {author} {\bibfnamefont {A.~D.}\ \bibnamefont
  {Mirlin}},\ }\href {https://doi.org/10.1103/physrevb.106.104202} {\bibfield
  {journal} {\bibinfo  {journal} {Phys. Rev. B}\ }\textbf {\bibinfo {volume}
  {106}},\ \bibinfo {pages} {104202} (\bibinfo {year} {2022})}\BibitemShut
  {NoStop}%
\bibitem [{\citenamefont {Levine}\ \emph {et~al.}(1983)\citenamefont {Levine},
  \citenamefont {Libby},\ and\ \citenamefont {Pruisken}}]{levine1983electron}%
  \BibitemOpen
  \bibfield  {author} {\bibinfo {author} {\bibfnamefont {H.}~\bibnamefont
  {Levine}}, \bibinfo {author} {\bibfnamefont {S.~B.}\ \bibnamefont {Libby}},\
  and\ \bibinfo {author} {\bibfnamefont {A.~M.~M.}\ \bibnamefont {Pruisken}},\
  }\href {https://doi.org/10.1103/PhysRevLett.51.1915} {\bibfield  {journal}
  {\bibinfo  {journal} {Phys. Rev. Lett.}\ }\textbf {\bibinfo {volume} {51}},\
  \bibinfo {pages} {1915} (\bibinfo {year} {1983})}\BibitemShut {NoStop}%
\bibitem [{\citenamefont {Khmel'nitskii}(1983)}]{khmelnitskii1983quantization}%
  \BibitemOpen
  \bibfield  {author} {\bibinfo {author} {\bibfnamefont {D.~E.}\ \bibnamefont
  {Khmel'nitskii}},\ }\href {http://jetpletters.ru/ps/0/article_22668.shtml}
  {\bibfield  {journal} {\bibinfo  {journal} {JETP Letters}\ }\textbf {\bibinfo
  {volume} {38}},\ \bibinfo {pages} {552} (\bibinfo {year} {1983})}\BibitemShut
  {NoStop}%
\bibitem [{\citenamefont {Pruisken}(1984)}]{prusiken1984on}%
  \BibitemOpen
  \bibfield  {author} {\bibinfo {author} {\bibfnamefont {A.}~\bibnamefont
  {Pruisken}},\ }\href
  {https://doi.org/https://doi.org/10.1016/0550-3213(84)90101-9} {\bibfield
  {journal} {\bibinfo  {journal} {Nuclear Physics B}\ }\textbf {\bibinfo
  {volume} {235}},\ \bibinfo {pages} {277} (\bibinfo {year}
  {1984})}\BibitemShut {NoStop}%
\bibitem [{\citenamefont {Pruisken}(1985)}]{pruisken1985dilute}%
  \BibitemOpen
  \bibfield  {author} {\bibinfo {author} {\bibfnamefont {A.~M.~M.}\
  \bibnamefont {Pruisken}},\ }\href {https://doi.org/10.1103/PhysRevB.32.2636}
  {\bibfield  {journal} {\bibinfo  {journal} {Phys. Rev. B}\ }\textbf {\bibinfo
  {volume} {32}},\ \bibinfo {pages} {2636} (\bibinfo {year}
  {1985})}\BibitemShut {NoStop}%
\bibitem [{\citenamefont {Huckestein}(1995)}]{huckestein1995scaling}%
  \BibitemOpen
  \bibfield  {author} {\bibinfo {author} {\bibfnamefont {B.}~\bibnamefont
  {Huckestein}},\ }\href {https://doi.org/10.1103/RevModPhys.67.357} {\bibfield
   {journal} {\bibinfo  {journal} {Rev. Mod. Phys.}\ }\textbf {\bibinfo
  {volume} {67}},\ \bibinfo {pages} {357} (\bibinfo {year} {1995})}\BibitemShut
  {NoStop}%
\bibitem [{\citenamefont {Nahum}\ \emph {et~al.}(2013)\citenamefont {Nahum},
  \citenamefont {Serna}, \citenamefont {Somoza},\ and\ \citenamefont
  {Ortu\~no}}]{nahum2013loop}%
  \BibitemOpen
  \bibfield  {author} {\bibinfo {author} {\bibfnamefont {A.}~\bibnamefont
  {Nahum}}, \bibinfo {author} {\bibfnamefont {P.}~\bibnamefont {Serna}},
  \bibinfo {author} {\bibfnamefont {A.~M.}\ \bibnamefont {Somoza}},\ and\
  \bibinfo {author} {\bibfnamefont {M.}~\bibnamefont {Ortu\~no}},\ }\href
  {https://doi.org/10.1103/PhysRevB.87.184204} {\bibfield  {journal} {\bibinfo
  {journal} {Phys. Rev. B}\ }\textbf {\bibinfo {volume} {87}},\ \bibinfo
  {pages} {184204} (\bibinfo {year} {2013})}\BibitemShut {NoStop}%
\bibitem [{\citenamefont {Sang}\ \emph {et~al.}(2021)\citenamefont {Sang},
  \citenamefont {Li}, \citenamefont {Zhou}, \citenamefont {Chen}, \citenamefont
  {Hsieh},\ and\ \citenamefont {Fisher}}]{sang2021entanglement}%
  \BibitemOpen
  \bibfield  {author} {\bibinfo {author} {\bibfnamefont {S.}~\bibnamefont
  {Sang}}, \bibinfo {author} {\bibfnamefont {Y.}~\bibnamefont {Li}}, \bibinfo
  {author} {\bibfnamefont {T.}~\bibnamefont {Zhou}}, \bibinfo {author}
  {\bibfnamefont {X.}~\bibnamefont {Chen}}, \bibinfo {author} {\bibfnamefont
  {T.~H.}\ \bibnamefont {Hsieh}},\ and\ \bibinfo {author} {\bibfnamefont
  {M.~P.}\ \bibnamefont {Fisher}},\ }\href
  {https://doi.org/10.1103/PRXQuantum.2.030313} {\bibfield  {journal} {\bibinfo
   {journal} {PRX Quantum}\ }\textbf {\bibinfo {volume} {2}},\ \bibinfo {pages}
  {030313} (\bibinfo {year} {2021})}\BibitemShut {NoStop}%
\bibitem [{\citenamefont {Klocke}\ and\ \citenamefont
  {Buchhold}(2023)}]{Klocke2023}%
  \BibitemOpen
  \bibfield  {author} {\bibinfo {author} {\bibfnamefont {K.}~\bibnamefont
  {Klocke}}\ and\ \bibinfo {author} {\bibfnamefont {M.}~\bibnamefont
  {Buchhold}},\ }\href {https://doi.org/10.1103/PhysRevX.13.041028} {\bibfield
  {journal} {\bibinfo  {journal} {Phys. Rev. X}\ }\textbf {\bibinfo {volume}
  {13}},\ \bibinfo {pages} {041028} (\bibinfo {year} {2023})}\BibitemShut
  {NoStop}%
\bibitem [{\citenamefont {Klocke}\ \emph {et~al.}(2025)\citenamefont {Klocke},
  \citenamefont {Simm}, \citenamefont {Zhu}, \citenamefont {Trebst},\ and\
  \citenamefont {Buchhold}}]{klocke2025entanglement}%
  \BibitemOpen
  \bibfield  {author} {\bibinfo {author} {\bibfnamefont {K.}~\bibnamefont
  {Klocke}}, \bibinfo {author} {\bibfnamefont {D.}~\bibnamefont {Simm}},
  \bibinfo {author} {\bibfnamefont {G.-Y.}\ \bibnamefont {Zhu}}, \bibinfo
  {author} {\bibfnamefont {S.}~\bibnamefont {Trebst}},\ and\ \bibinfo {author}
  {\bibfnamefont {M.}~\bibnamefont {Buchhold}},\ }\href
  {https://doi.org/10.1103/PhysRevB.111.224301} {\bibfield  {journal} {\bibinfo
   {journal} {Phys. Rev. B}\ }\textbf {\bibinfo {volume} {111}},\ \bibinfo
  {pages} {224301} (\bibinfo {year} {2025})}\BibitemShut {NoStop}%
\bibitem [{\citenamefont {Senthil}\ and\ \citenamefont
  {Fisher}(2000)}]{senthil2000quasiparticle}%
  \BibitemOpen
  \bibfield  {author} {\bibinfo {author} {\bibfnamefont {T.}~\bibnamefont
  {Senthil}}\ and\ \bibinfo {author} {\bibfnamefont {M.~P.~A.}\ \bibnamefont
  {Fisher}},\ }\href {https://doi.org/10.1103/PhysRevB.61.9690} {\bibfield
  {journal} {\bibinfo  {journal} {Phys. Rev. B}\ }\textbf {\bibinfo {volume}
  {61}},\ \bibinfo {pages} {9690} (\bibinfo {year} {2000})}\BibitemShut
  {NoStop}%
\bibitem [{\citenamefont {Bocquet}\ \emph {et~al.}(2000)\citenamefont
  {Bocquet}, \citenamefont {Serban},\ and\ \citenamefont
  {Zirnbauer}}]{bocquet2000disordered}%
  \BibitemOpen
  \bibfield  {author} {\bibinfo {author} {\bibfnamefont {M.}~\bibnamefont
  {Bocquet}}, \bibinfo {author} {\bibfnamefont {D.}~\bibnamefont {Serban}},\
  and\ \bibinfo {author} {\bibfnamefont {M.}~\bibnamefont {Zirnbauer}},\ }\href
  {https://doi.org/https://doi.org/10.1016/S0550-3213(00)00208-X} {\bibfield
  {journal} {\bibinfo  {journal} {Nuclear Physics B}\ }\textbf {\bibinfo
  {volume} {578}},\ \bibinfo {pages} {628} (\bibinfo {year}
  {2000})}\BibitemShut {NoStop}%
\bibitem [{\citenamefont {Mildenberger}\ \emph {et~al.}(2007)\citenamefont
  {Mildenberger}, \citenamefont {Evers}, \citenamefont {Mirlin},\ and\
  \citenamefont {Chalker}}]{mildenberger2007density}%
  \BibitemOpen
  \bibfield  {author} {\bibinfo {author} {\bibfnamefont {A.}~\bibnamefont
  {Mildenberger}}, \bibinfo {author} {\bibfnamefont {F.}~\bibnamefont {Evers}},
  \bibinfo {author} {\bibfnamefont {A.~D.}\ \bibnamefont {Mirlin}},\ and\
  \bibinfo {author} {\bibfnamefont {J.~T.}\ \bibnamefont {Chalker}},\ }\href
  {https://doi.org/10.1103/PhysRevB.75.245321} {\bibfield  {journal} {\bibinfo
  {journal} {Phys. Rev. B}\ }\textbf {\bibinfo {volume} {75}},\ \bibinfo
  {pages} {245321} (\bibinfo {year} {2007})}\BibitemShut {NoStop}%
\bibitem [{\citenamefont {Laumann}\ \emph {et~al.}(2012)\citenamefont
  {Laumann}, \citenamefont {Ludwig}, \citenamefont {Huse},\ and\ \citenamefont
  {Trebst}}]{Laumann2012disorder}%
  \BibitemOpen
  \bibfield  {author} {\bibinfo {author} {\bibfnamefont {C.~R.}\ \bibnamefont
  {Laumann}}, \bibinfo {author} {\bibfnamefont {A.~W.~W.}\ \bibnamefont
  {Ludwig}}, \bibinfo {author} {\bibfnamefont {D.~A.}\ \bibnamefont {Huse}},\
  and\ \bibinfo {author} {\bibfnamefont {S.}~\bibnamefont {Trebst}},\ }\href
  {https://doi.org/10.1103/PhysRevB.85.161301} {\bibfield  {journal} {\bibinfo
  {journal} {Phys. Rev. B}\ }\textbf {\bibinfo {volume} {85}},\ \bibinfo
  {pages} {161301(R)} (\bibinfo {year} {2012})}\BibitemShut {NoStop}%
\bibitem [{\citenamefont {Fulga}\ \emph {et~al.}(2020)\citenamefont {Fulga},
  \citenamefont {Oreg}, \citenamefont {Mirlin}, \citenamefont {Stern},\ and\
  \citenamefont {Mross}}]{Fulga2020temperature}%
  \BibitemOpen
  \bibfield  {author} {\bibinfo {author} {\bibfnamefont {I.~C.}\ \bibnamefont
  {Fulga}}, \bibinfo {author} {\bibfnamefont {Y.}~\bibnamefont {Oreg}},
  \bibinfo {author} {\bibfnamefont {A.~D.}\ \bibnamefont {Mirlin}}, \bibinfo
  {author} {\bibfnamefont {A.}~\bibnamefont {Stern}},\ and\ \bibinfo {author}
  {\bibfnamefont {D.~F.}\ \bibnamefont {Mross}},\ }\href
  {https://doi.org/10.1103/PhysRevLett.125.236802} {\bibfield  {journal}
  {\bibinfo  {journal} {Phys. Rev. Lett.}\ }\textbf {\bibinfo {volume} {125}},\
  \bibinfo {pages} {236802} (\bibinfo {year} {2020})}\BibitemShut {NoStop}%
\bibitem [{sup()}]{suppl}%
  \BibitemOpen
  \href@noop {} {}\bibinfo {note} {See Supplemental Material for additional
  numerical data}\BibitemShut {NoStop}%
\bibitem [{\citenamefont {Luo}\ \emph {et~al.}(2022)\citenamefont {Luo},
  \citenamefont {Xiao}, \citenamefont {Kawabata}, \citenamefont {Ohtsuki},\
  and\ \citenamefont {Shindou}}]{Luo2022unifying}%
  \BibitemOpen
  \bibfield  {author} {\bibinfo {author} {\bibfnamefont {X.}~\bibnamefont
  {Luo}}, \bibinfo {author} {\bibfnamefont {Z.}~\bibnamefont {Xiao}}, \bibinfo
  {author} {\bibfnamefont {K.}~\bibnamefont {Kawabata}}, \bibinfo {author}
  {\bibfnamefont {T.}~\bibnamefont {Ohtsuki}},\ and\ \bibinfo {author}
  {\bibfnamefont {R.}~\bibnamefont {Shindou}},\ }\href
  {https://doi.org/10.1103/PhysRevResearch.4.L022035} {\bibfield  {journal}
  {\bibinfo  {journal} {Phys. Rev. Res.}\ }\textbf {\bibinfo {volume} {4}},\
  \bibinfo {pages} {L022035} (\bibinfo {year} {2022})}\BibitemShut {NoStop}%
\bibitem [{\citenamefont {Zabalo}\ \emph {et~al.}(2022)\citenamefont {Zabalo},
  \citenamefont {Gullans}, \citenamefont {Wilson}, \citenamefont {Vasseur},
  \citenamefont {Ludwig}, \citenamefont {Gopalakrishnan}, \citenamefont
  {Huse},\ and\ \citenamefont {Pixley}}]{zabalo2022operator}%
  \BibitemOpen
  \bibfield  {author} {\bibinfo {author} {\bibfnamefont {A.}~\bibnamefont
  {Zabalo}}, \bibinfo {author} {\bibfnamefont {M.~J.}\ \bibnamefont {Gullans}},
  \bibinfo {author} {\bibfnamefont {J.~H.}\ \bibnamefont {Wilson}}, \bibinfo
  {author} {\bibfnamefont {R.}~\bibnamefont {Vasseur}}, \bibinfo {author}
  {\bibfnamefont {A.~W.~W.}\ \bibnamefont {Ludwig}}, \bibinfo {author}
  {\bibfnamefont {S.}~\bibnamefont {Gopalakrishnan}}, \bibinfo {author}
  {\bibfnamefont {D.~A.}\ \bibnamefont {Huse}},\ and\ \bibinfo {author}
  {\bibfnamefont {J.~H.}\ \bibnamefont {Pixley}},\ }\href
  {https://doi.org/10.1103/PhysRevLett.128.050602} {\bibfield  {journal}
  {\bibinfo  {journal} {Phys. Rev. Lett.}\ }\textbf {\bibinfo {volume} {128}},\
  \bibinfo {pages} {050602} (\bibinfo {year} {2022})}\BibitemShut {NoStop}%
\bibitem [{\citenamefont {Chhabra}\ \emph {et~al.}(1989)\citenamefont
  {Chhabra}, \citenamefont {Meneveau}, \citenamefont {Jensen},\ and\
  \citenamefont {Sreenivasan}}]{chhabra1989direct}%
  \BibitemOpen
  \bibfield  {author} {\bibinfo {author} {\bibfnamefont {A.~B.}\ \bibnamefont
  {Chhabra}}, \bibinfo {author} {\bibfnamefont {C.}~\bibnamefont {Meneveau}},
  \bibinfo {author} {\bibfnamefont {R.~V.}\ \bibnamefont {Jensen}},\ and\
  \bibinfo {author} {\bibfnamefont {K.~R.}\ \bibnamefont {Sreenivasan}},\
  }\href {https://doi.org/10.1103/PhysRevA.40.5284} {\bibfield  {journal}
  {\bibinfo  {journal} {Phys. Rev. A}\ }\textbf {\bibinfo {volume} {40}},\
  \bibinfo {pages} {5284} (\bibinfo {year} {1989})}\BibitemShut {NoStop}%
\bibitem [{\citenamefont {Kardar}\ \emph {et~al.}(1986)\citenamefont {Kardar},
  \citenamefont {Parisi},\ and\ \citenamefont {Zhang}}]{kardar1986dynamic}%
  \BibitemOpen
  \bibfield  {author} {\bibinfo {author} {\bibfnamefont {M.}~\bibnamefont
  {Kardar}}, \bibinfo {author} {\bibfnamefont {G.}~\bibnamefont {Parisi}},\
  and\ \bibinfo {author} {\bibfnamefont {Y.-C.}\ \bibnamefont {Zhang}},\ }\href
  {https://doi.org/10.1103/PhysRevLett.56.889} {\bibfield  {journal} {\bibinfo
  {journal} {Phys. Rev. Lett.}\ }\textbf {\bibinfo {volume} {56}},\ \bibinfo
  {pages} {889} (\bibinfo {year} {1986})}\BibitemShut {NoStop}%
\bibitem [{\citenamefont {Prior}\ \emph {et~al.}(2005)\citenamefont {Prior},
  \citenamefont {Somoza},\ and\ \citenamefont
  {Ortu{\~n}o}}]{prior2005conductance}%
  \BibitemOpen
  \bibfield  {author} {\bibinfo {author} {\bibfnamefont {J.}~\bibnamefont
  {Prior}}, \bibinfo {author} {\bibfnamefont {A.~M.}\ \bibnamefont {Somoza}},\
  and\ \bibinfo {author} {\bibfnamefont {M.}~\bibnamefont {Ortu{\~n}o}},\
  }\href {https://doi.org/10.1103/PhysRevB.72.024206} {\bibfield  {journal}
  {\bibinfo  {journal} {Phys. Rev. B}\ }\textbf {\bibinfo {volume} {72}},\
  \bibinfo {pages} {024206} (\bibinfo {year} {2005})}\BibitemShut {NoStop}%
\bibitem [{\citenamefont {Mu}\ \emph {et~al.}(2024)\citenamefont {Mu},
  \citenamefont {Gong},\ and\ \citenamefont {Lemari{\'e}}}]{mu2024kardar}%
  \BibitemOpen
  \bibfield  {author} {\bibinfo {author} {\bibfnamefont {S.}~\bibnamefont
  {Mu}}, \bibinfo {author} {\bibfnamefont {J.}~\bibnamefont {Gong}},\ and\
  \bibinfo {author} {\bibfnamefont {G.}~\bibnamefont {Lemari{\'e}}},\ }\href
  {https://doi.org/10.1103/PhysRevLett.132.046301} {\bibfield  {journal}
  {\bibinfo  {journal} {Phys. Rev. Lett.}\ }\textbf {\bibinfo {volume} {132}},\
  \bibinfo {pages} {046301} (\bibinfo {year} {2024})}\BibitemShut {NoStop}%
\bibitem [{\citenamefont {Swain}\ \emph {et~al.}(2026)\citenamefont {Swain},
  \citenamefont {Adam},\ and\ \citenamefont {Lemari{\'e}}}]{swain2026two}%
  \BibitemOpen
  \bibfield  {author} {\bibinfo {author} {\bibfnamefont {N.}~\bibnamefont
  {Swain}}, \bibinfo {author} {\bibfnamefont {S.}~\bibnamefont {Adam}},\ and\
  \bibinfo {author} {\bibfnamefont {G.}~\bibnamefont {Lemari{\'e}}},\ }\href
  {https://doi.org/10.1103/pbrz-3lrl} {\bibfield  {journal} {\bibinfo
  {journal} {Phys. Rev. Res.}\ }\textbf {\bibinfo {volume} {8}},\ \bibinfo
  {pages} {013038} (\bibinfo {year} {2026})}\BibitemShut {NoStop}%
\bibitem [{\citenamefont {Lemari{\'e}}(2019)}]{lemarie2019glassy}%
  \BibitemOpen
  \bibfield  {author} {\bibinfo {author} {\bibfnamefont {G.}~\bibnamefont
  {Lemari{\'e}}},\ }\href {https://doi.org/10.1103/PhysRevLett.122.030401}
  {\bibfield  {journal} {\bibinfo  {journal} {Phys. Rev. Lett.}\ }\textbf
  {\bibinfo {volume} {122}},\ \bibinfo {pages} {030401} (\bibinfo {year}
  {2019})}\BibitemShut {NoStop}%
\bibitem [{\citenamefont {Guo}\ \emph {et~al.}(2025)\citenamefont {Guo},
  \citenamefont {Foster}, \citenamefont {Jian},\ and\ \citenamefont
  {Ludwig}}]{foster2025field}%
  \BibitemOpen
  \bibfield  {author} {\bibinfo {author} {\bibfnamefont {H.}~\bibnamefont
  {Guo}}, \bibinfo {author} {\bibfnamefont {M.~S.}\ \bibnamefont {Foster}},
  \bibinfo {author} {\bibfnamefont {C.-M.}\ \bibnamefont {Jian}},\ and\
  \bibinfo {author} {\bibfnamefont {A.~W.~W.}\ \bibnamefont {Ludwig}},\ }\href
  {https://doi.org/10.1103/gdxd-pw8v} {\bibfield  {journal} {\bibinfo
  {journal} {Phys. Rev. B}\ }\textbf {\bibinfo {volume} {112}},\ \bibinfo
  {pages} {064304} (\bibinfo {year} {2025})}\BibitemShut {NoStop}%
\bibitem [{\citenamefont {Foster}\ \emph {et~al.}(2026)\citenamefont {Foster},
  \citenamefont {Guo}, \citenamefont {Jian},\ and\ \citenamefont
  {Ludwig}}]{foster2026free}%
  \BibitemOpen
  \bibfield  {author} {\bibinfo {author} {\bibfnamefont {M.~S.}\ \bibnamefont
  {Foster}}, \bibinfo {author} {\bibfnamefont {H.}~\bibnamefont {Guo}},
  \bibinfo {author} {\bibfnamefont {C.-M.}\ \bibnamefont {Jian}},\ and\
  \bibinfo {author} {\bibfnamefont {A.~W.~W.}\ \bibnamefont {Ludwig}},\ }\href
  {https://doi.org/10.1103/874y-tk4t} {\bibfield  {journal} {\bibinfo
  {journal} {Phys. Rev. B}\ }\textbf {\bibinfo {volume} {114}},\ \bibinfo
  {pages} {024306} (\bibinfo {year} {2026})}\BibitemShut {NoStop}%
\bibitem [{\citenamefont {Fan}\ \emph {et~al.}(2026{\natexlab{c}})\citenamefont
  {Fan}, \citenamefont {Poboiko},\ and\ \citenamefont {Mirlin}}]{Data}%
  \BibitemOpen
  \bibfield  {author} {\bibinfo {author} {\bibfnamefont {B.}~\bibnamefont
  {Fan}}, \bibinfo {author} {\bibfnamefont {I.}~\bibnamefont {Poboiko}},\ and\
  \bibinfo {author} {\bibfnamefont {A.~D.}\ \bibnamefont {Mirlin}},\ }\href
  {[URL]} {} (\bibinfo {year} {2026}{\natexlab{c}})\BibitemShut {NoStop}%
\bibitem [{\citenamefont {Politis}\ \emph {et~al.}(2012)\citenamefont
  {Politis}, \citenamefont {Romano},\ and\ \citenamefont
  {Wolf}}]{politis2012subsampling}%
  \BibitemOpen
  \bibfield  {author} {\bibinfo {author} {\bibfnamefont {D.~N.}\ \bibnamefont
  {Politis}}, \bibinfo {author} {\bibfnamefont {J.~P.}\ \bibnamefont
  {Romano}},\ and\ \bibinfo {author} {\bibfnamefont {M.}~\bibnamefont {Wolf}},\
  }\href@noop {} {\emph {\bibinfo {title} {Subsampling}}}\ (\bibinfo
  {publisher} {Springer Science \& Business Media},\ \bibinfo {year}
  {2012})\BibitemShut {NoStop}%
\end{thebibliography}%
\let\addcontentsline\oldaddcontentsline
\onecolumngrid
\clearpage

\allowdisplaybreaks

\renewcommand{\thefigure}{S\arabic{figure}}
\setcounter{figure}{0}
\renewcommand{\theequation}{S\arabic{equation}}
\setcounter{equation}{0}
\renewcommand\thesection{S\arabic{section}}
\setcounter{section}{0}

	\title{Supplemental Material for ''Scaling properties of measurement-induced phase transitions in one-dimensional free Majorana systems''}
	
	\begin{abstract}
		In this Supplemental Material, we provide additional numerical data that are analogous to those shown in the figures of the main text but obtained for different parameter values. In particular, in the main text, we largely focused on the $J=0.75$ cut of the phase diagram when showing the data for class DIII. Here, we present analogous data for other values of $J$, which support the universality of the observed physics and in particular of the critical behavior at the MIPT. We further show additional examples of fits used for determination of $\Delta_q$ and $\alpha_q$ in the multifractal analysis of the correlation function.
	\end{abstract}
	
	\maketitle
 	\onecolumngrid

\begin{figure}[!htbp]
		\centering
        \subfigure[]{\label{fig:Iac_vs_mu_J0p25}
			\includegraphics[width=5.5cm]{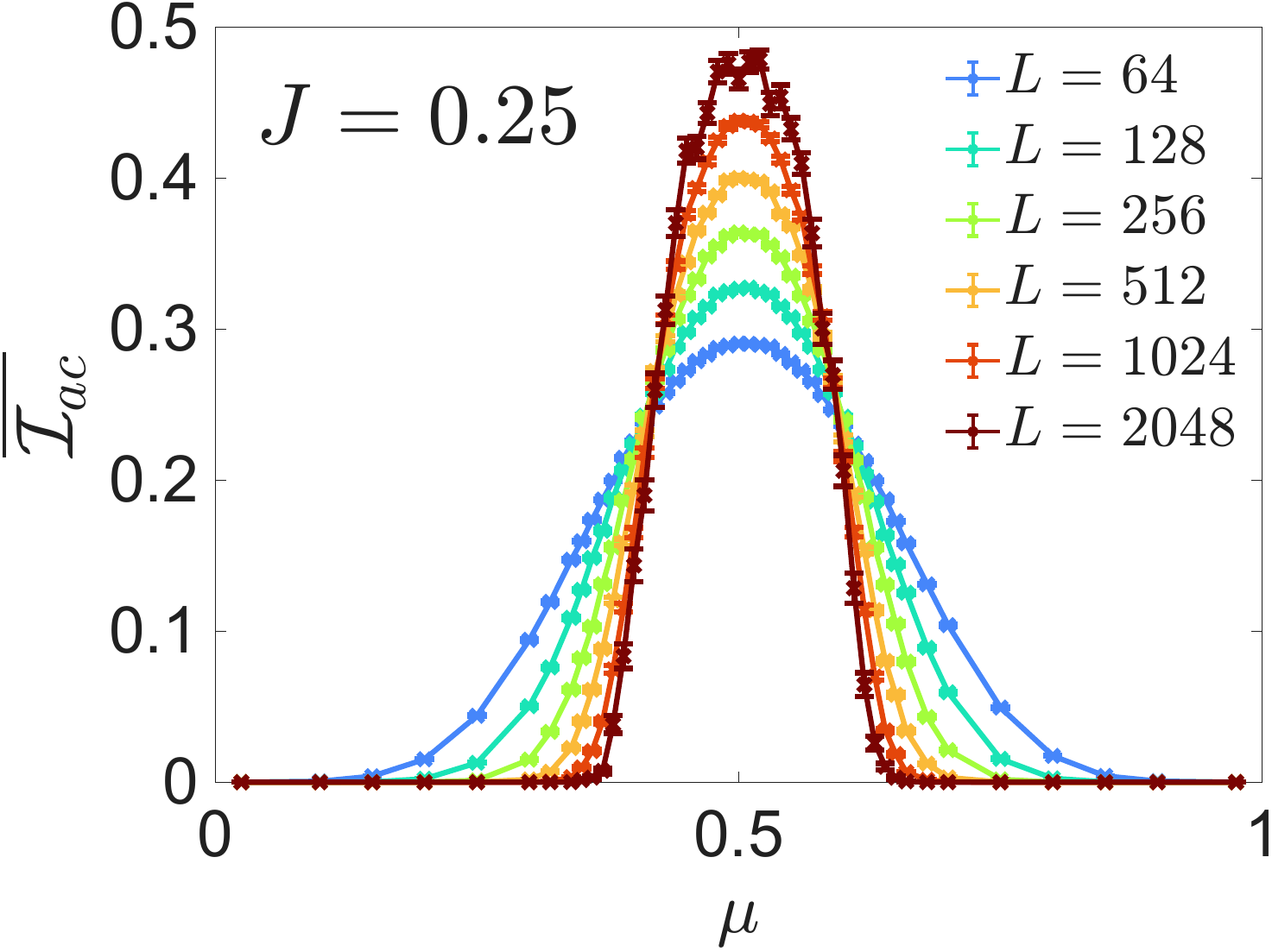}}
		\subfigure[]{\label{fig:collapse_Iac_vs_mu_J0p25_1_abs}
			\includegraphics[width=5.5cm]{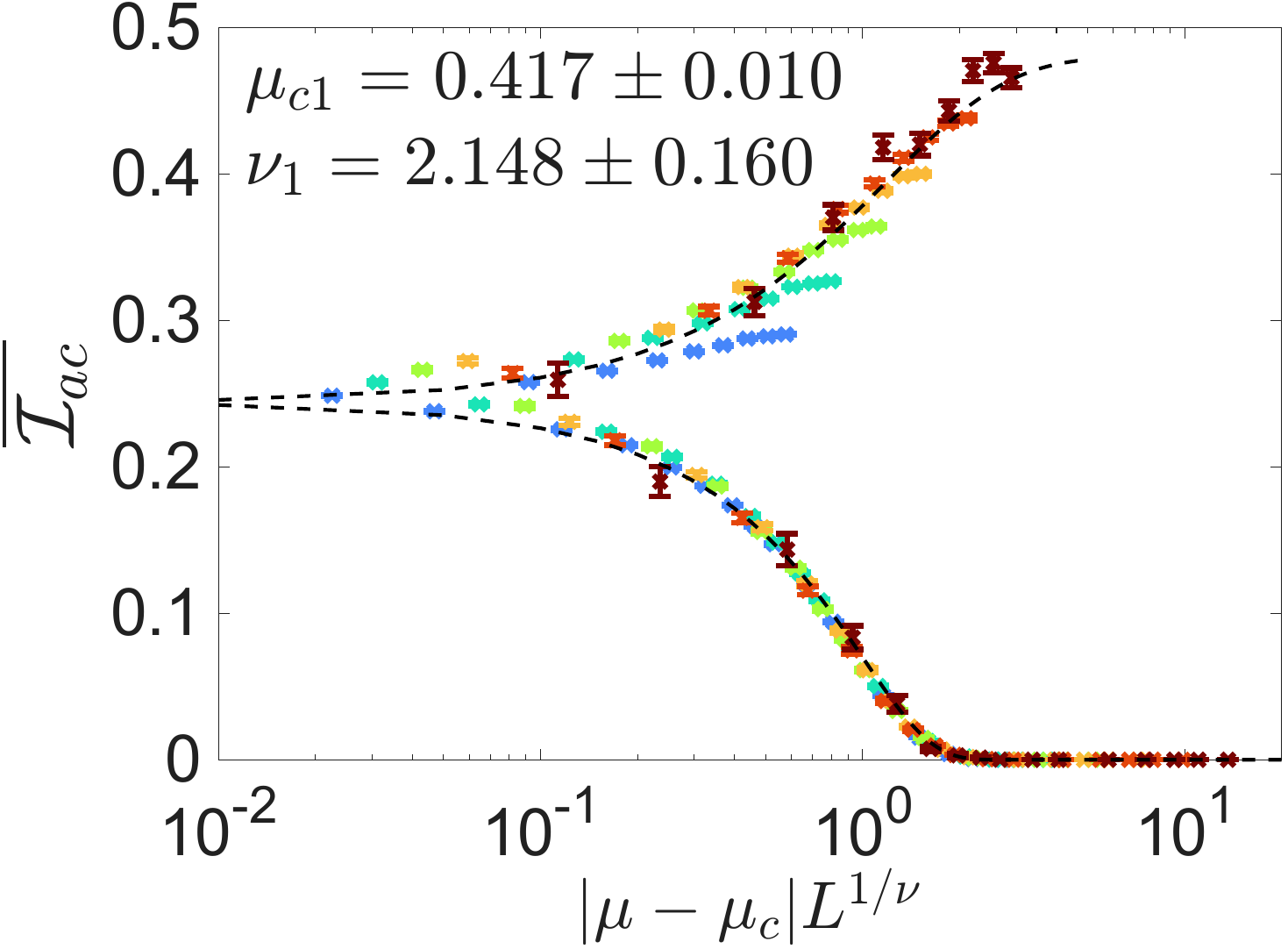}}
		\subfigure[]{\label{fig:collapse_Iac_vs_mu_J0p25_2_abs}
			\includegraphics[width=5.5cm]{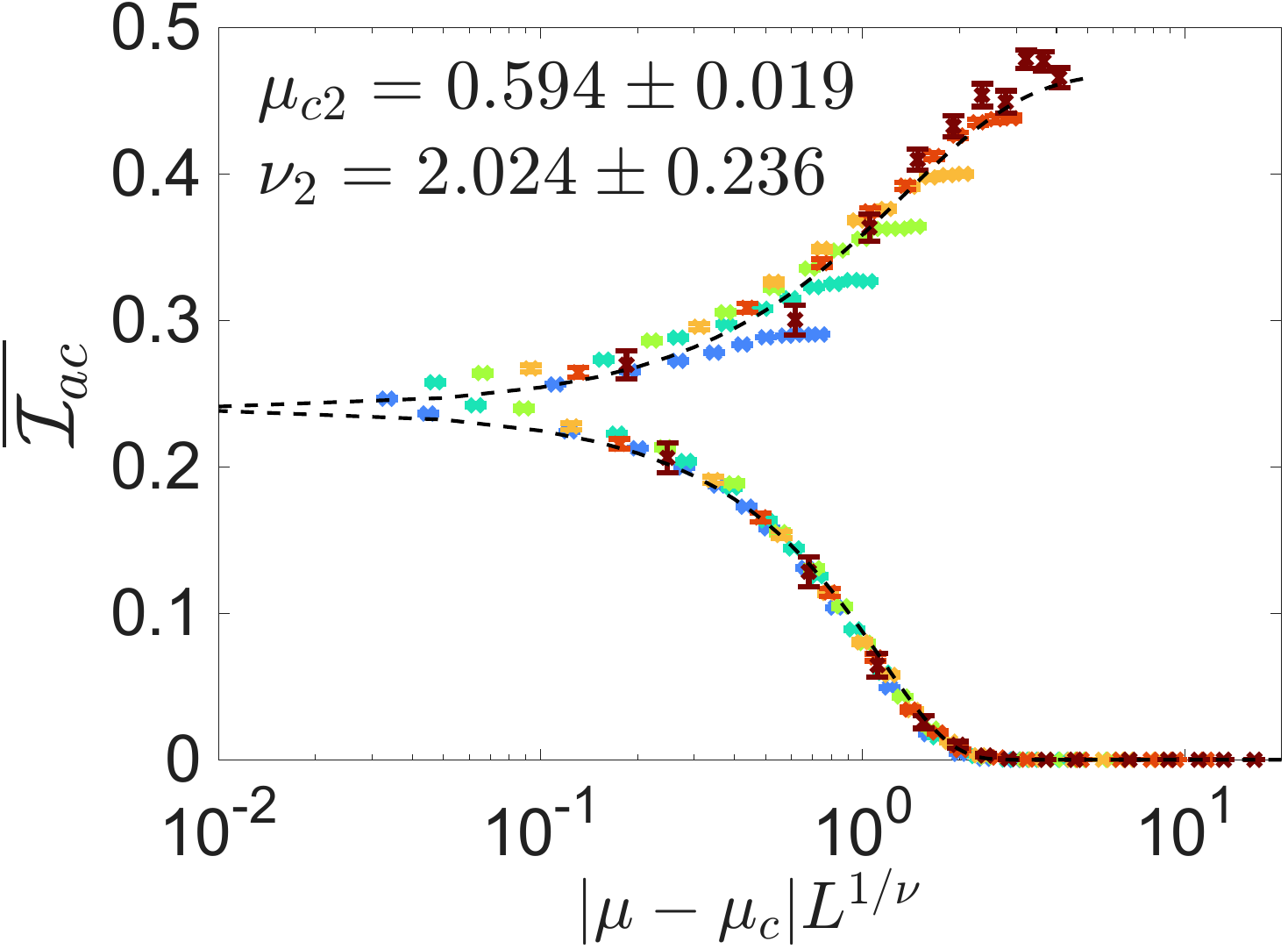}}
		\subfigure[]{\label{fig:Iac_vs_mu_J0p5}
			\includegraphics[width=5.5cm]{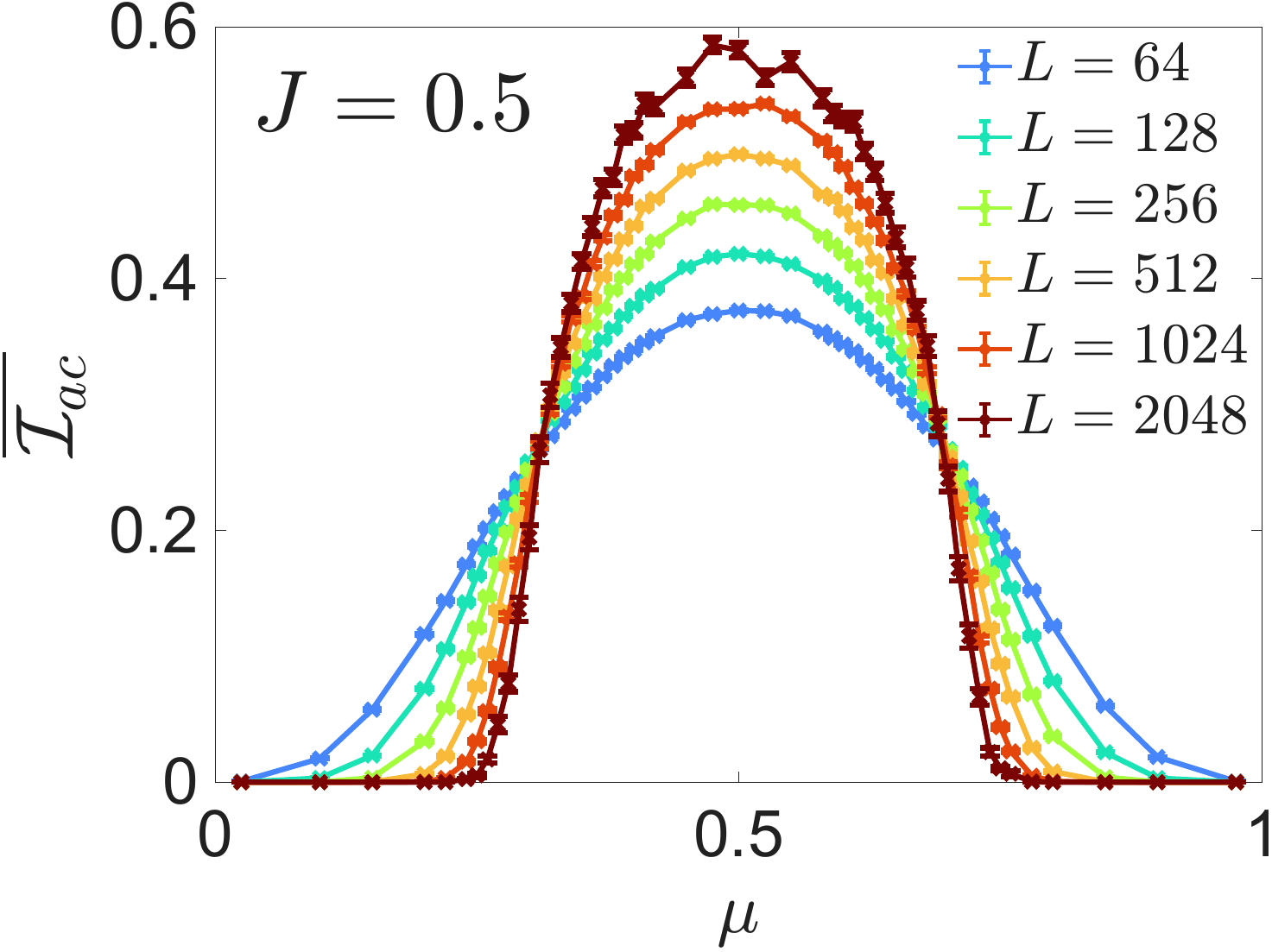}}
		\subfigure[]{\label{fig:collapse_Iac_vs_mu_J0p5_1_abs}
			\includegraphics[width=5.5cm]{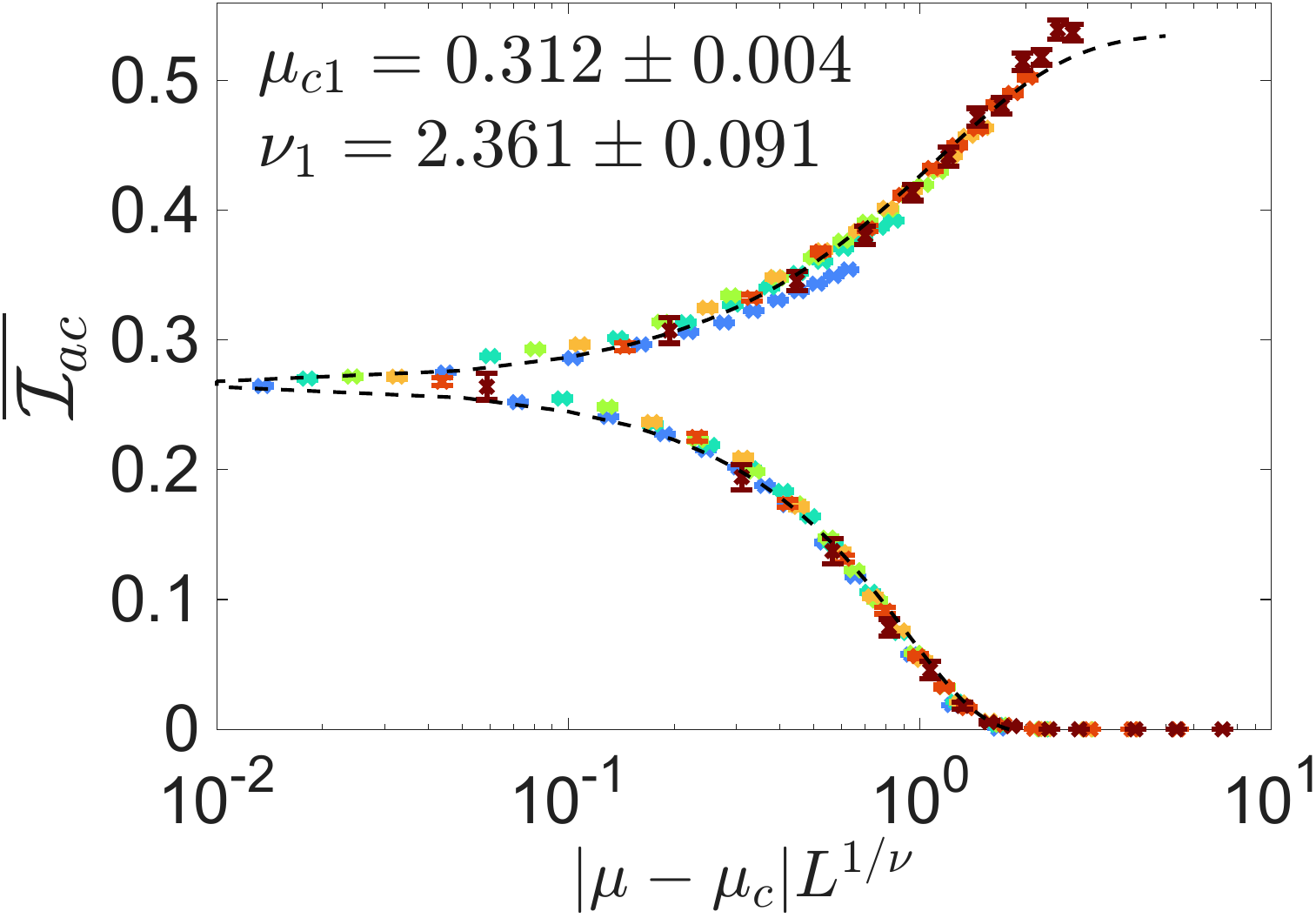}}
		\subfigure[]{\label{fig:collapse_Iac_vs_mu_J0p5_2_abs}
			\includegraphics[width=5.5cm]{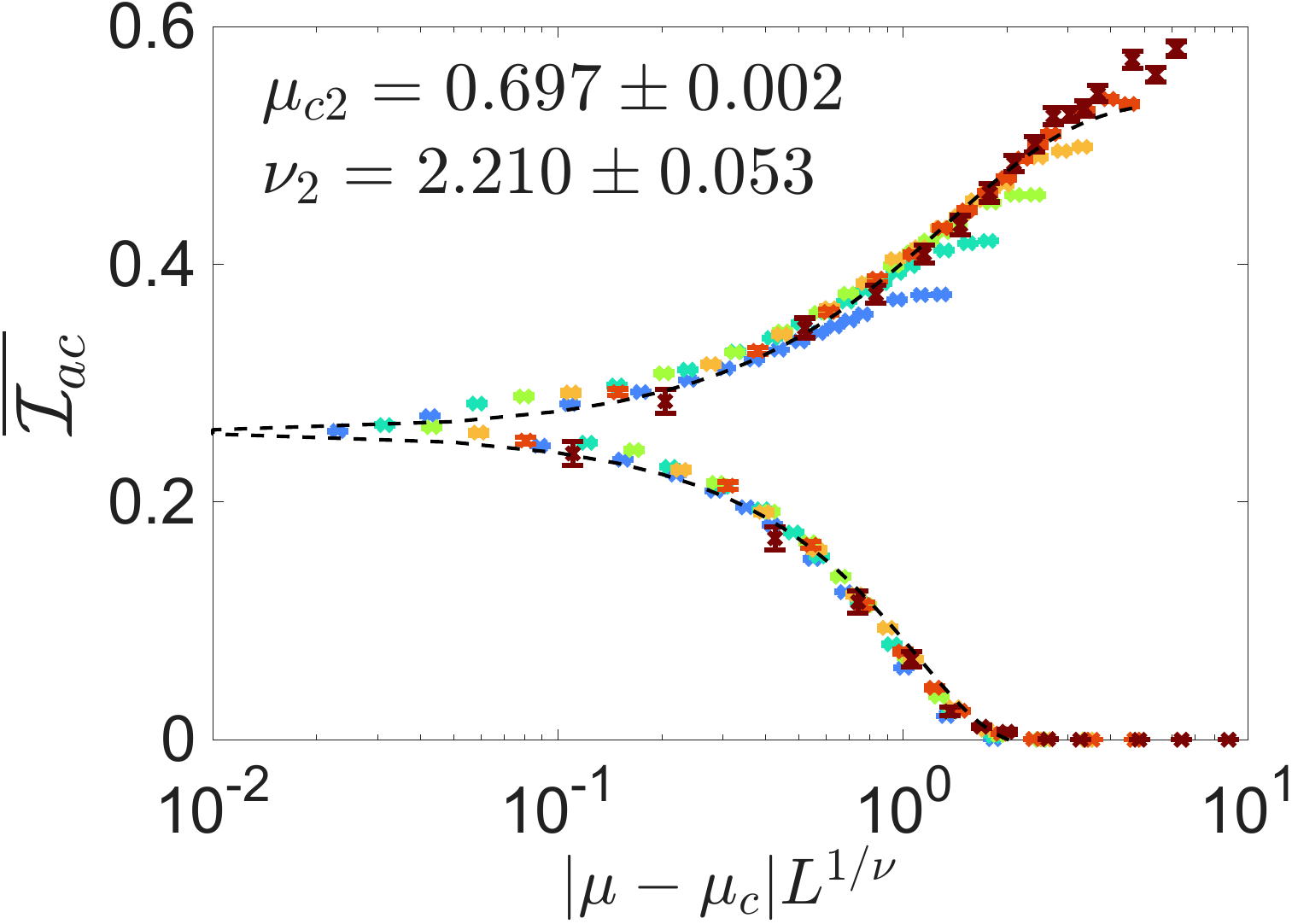}}
		\subfigure[]{\label{fig:Iac_vs_mu_J1p0}
			\includegraphics[width=5.5cm]{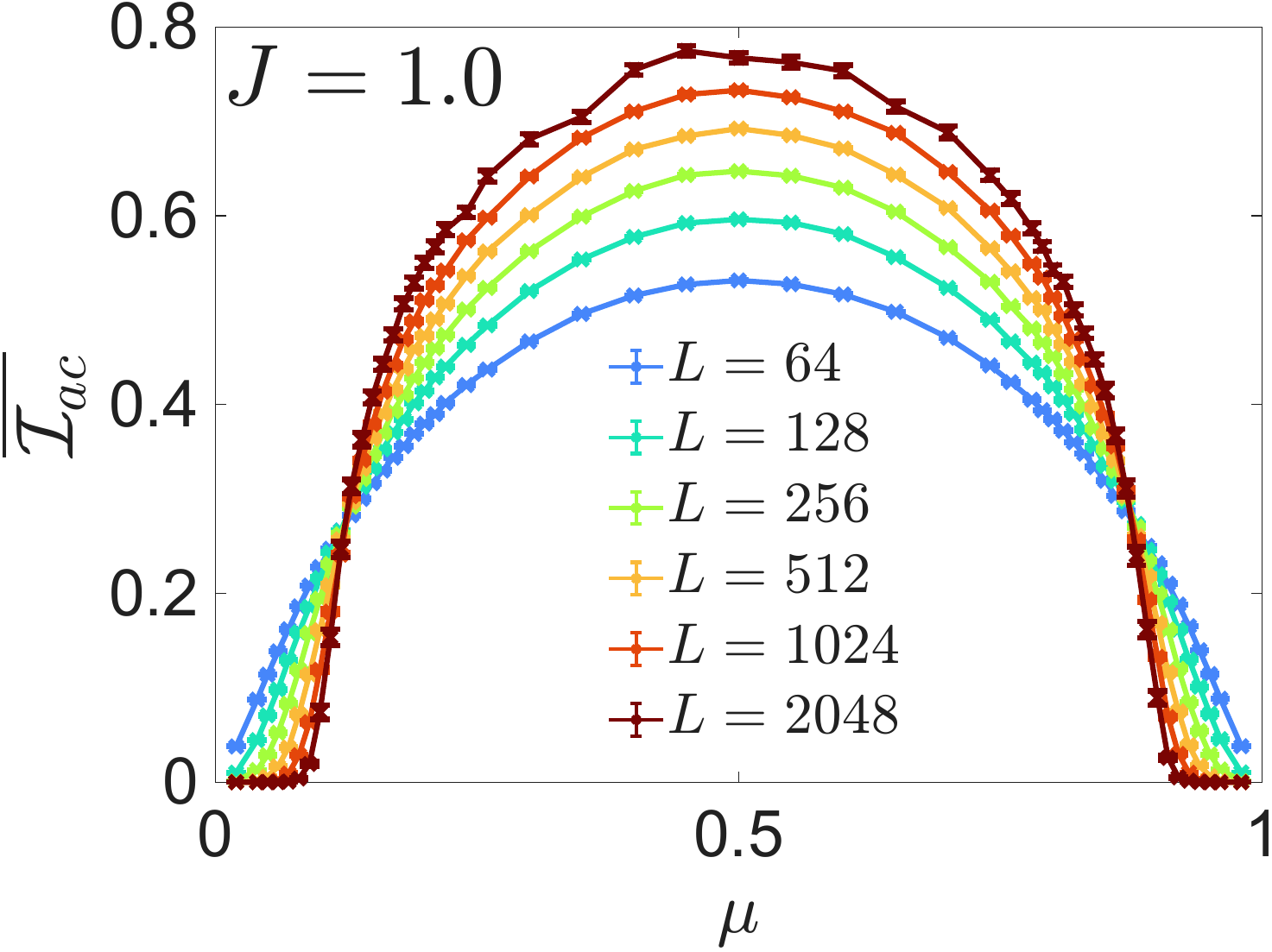}}
		\subfigure[]{\label{fig:collapse_Iac_vs_mu_J1p0_1_abs}
			\includegraphics[width=5.5cm]{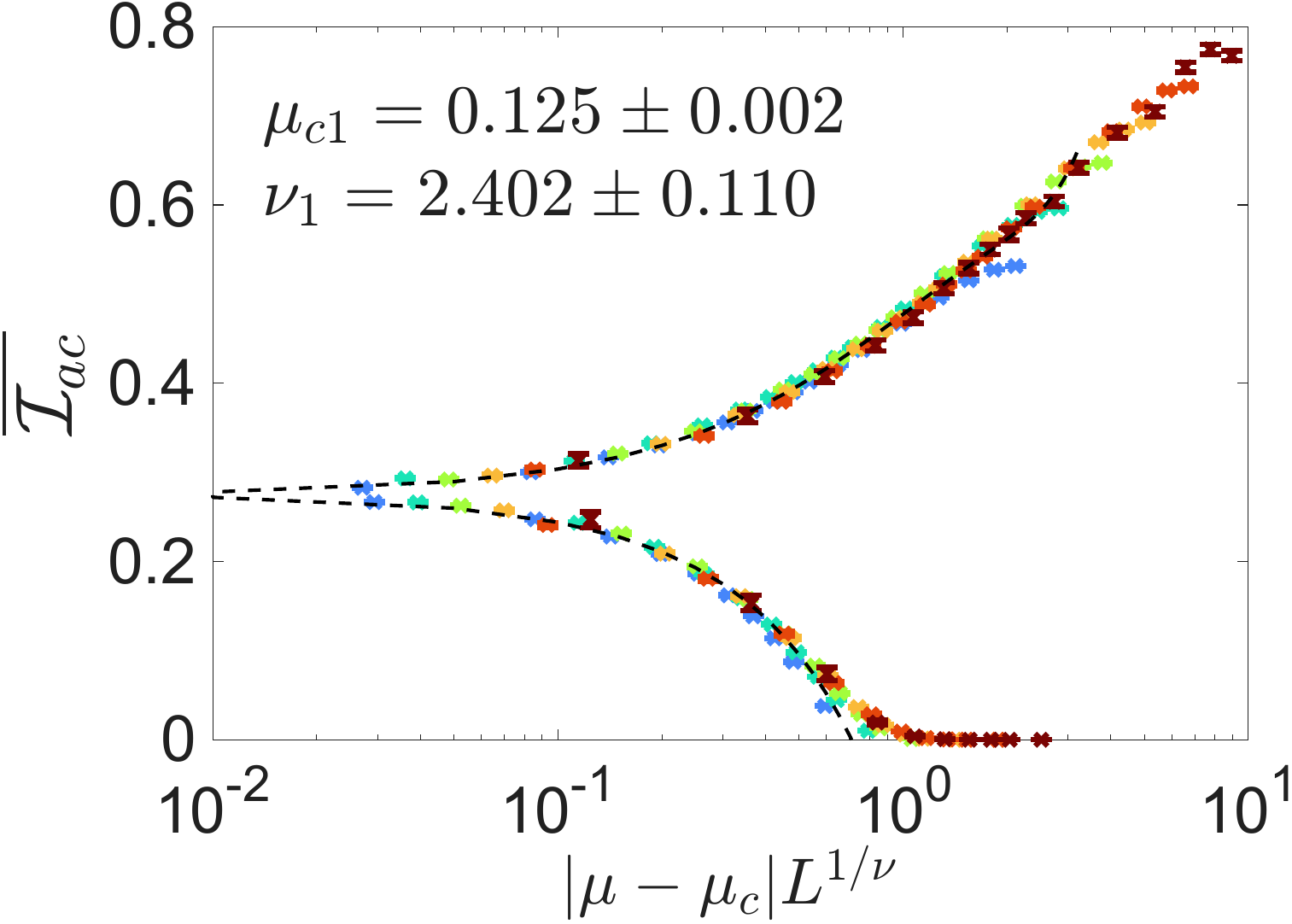}}
		\subfigure[]{\label{fig:collapse_Iac_vs_mu_J1p0_2_abs}
			\includegraphics[width=5.5cm]{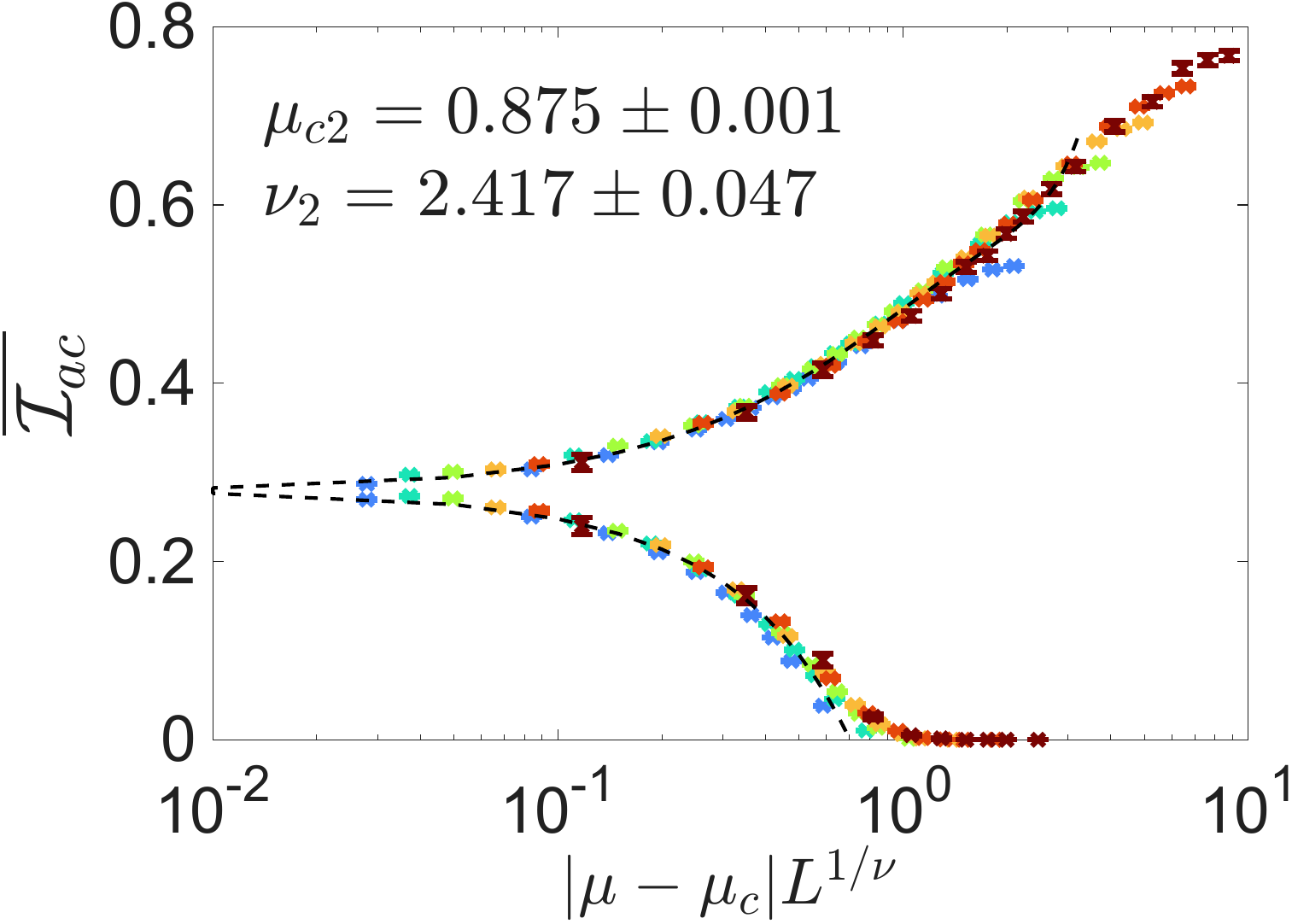}}
\caption{ Determination of MIPT points and of the correlation-length critical index $\nu$ by scaling analysis of the the mutual information $\mathcal{I}_{ac}$. 
Shown are  $\overline{\mathcal{I}_{ac}}$ as a function of $\mu$ for different system sizes and the corresponding scaling collapses for both MIPT points.
All data here are for the class DIII ($J>0$). In the main text, the results for the class-DIII MIPT at $J=0.75$ are presented. Here, we show analogous data for $J=0.25$, 0.5, and 1.0. 
		}\label{Fig:Iac_vs_mu_com}
	\end{figure}

Figure~\ref{Fig:Iac_vs_mu_com} shows the finite-size scaling of the class-DIII MIPT for
$J=0.25$, 0.5, and 1.0. This figure is analogous to Figs.~3(c) and
~3(d) of the main text when such an analysis is presented for $J=0.75$.
For $J=0.25$, the results are significantly affected by mutual closeness between two critical points and their closeness to the class-D critical point at $(J=0, \mu=0.5)$. This leads to a much worse quality of the scaling collapse (for accessible range of system sizes) and, as a consequence, to a sizable downward shift of the values of $\nu$ obtained from the scaling analysis at $J=0.25$. While the index $\nu$ should be independent of $J$ by virtue of universality, one would need considerably larger system sizes to obtain its value with a high accuracy from data at small $J$.

%%%%%%%%%%%%%%%%%%%%%%%%%%%%%
%%%%%%%%%%%%%%%%%%%%%%%%%%%%%

\begin{figure}[!htbp]
		\centering
		\includegraphics[width=5cm]{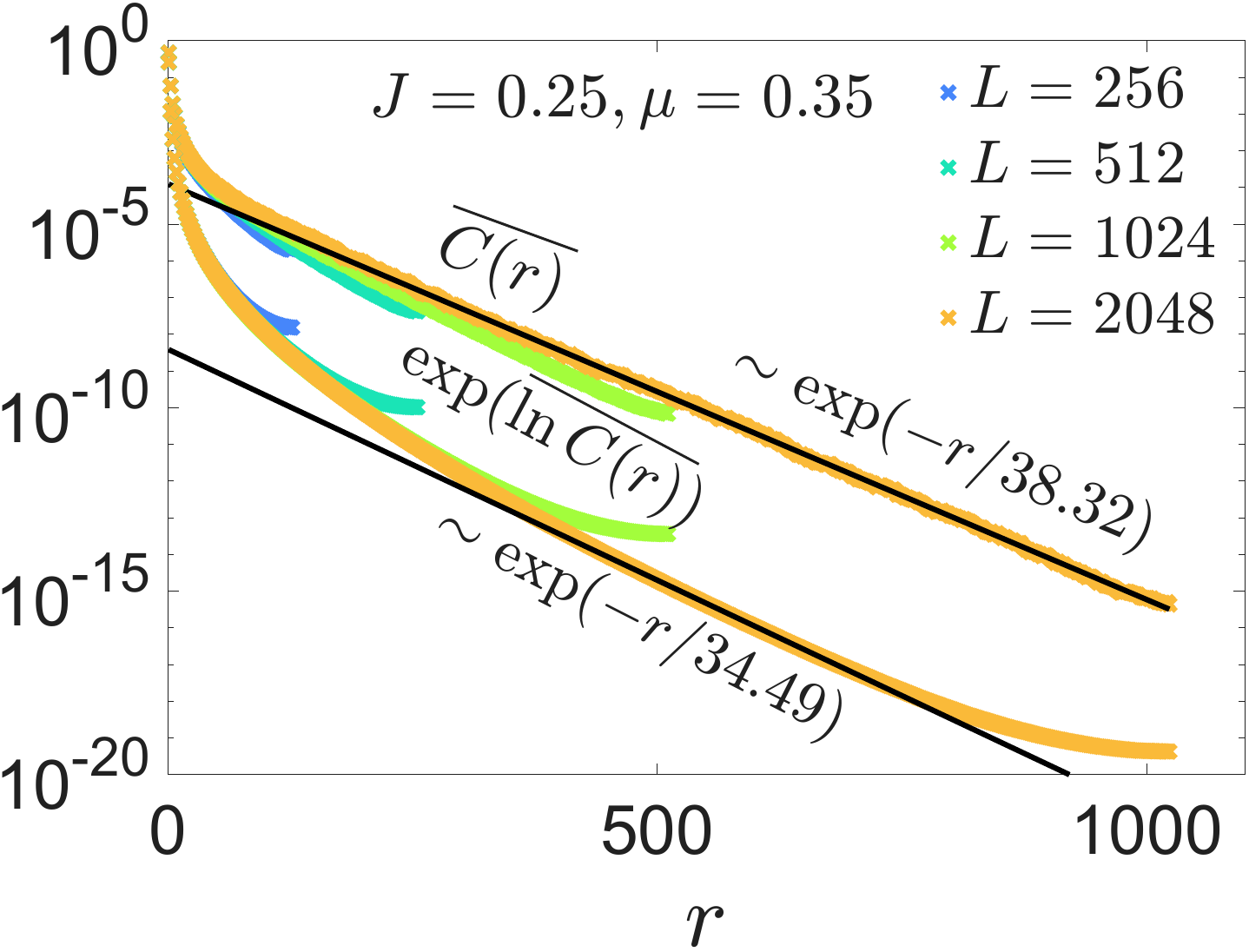} \hspace{0.2cm}
		\includegraphics[width=5cm]{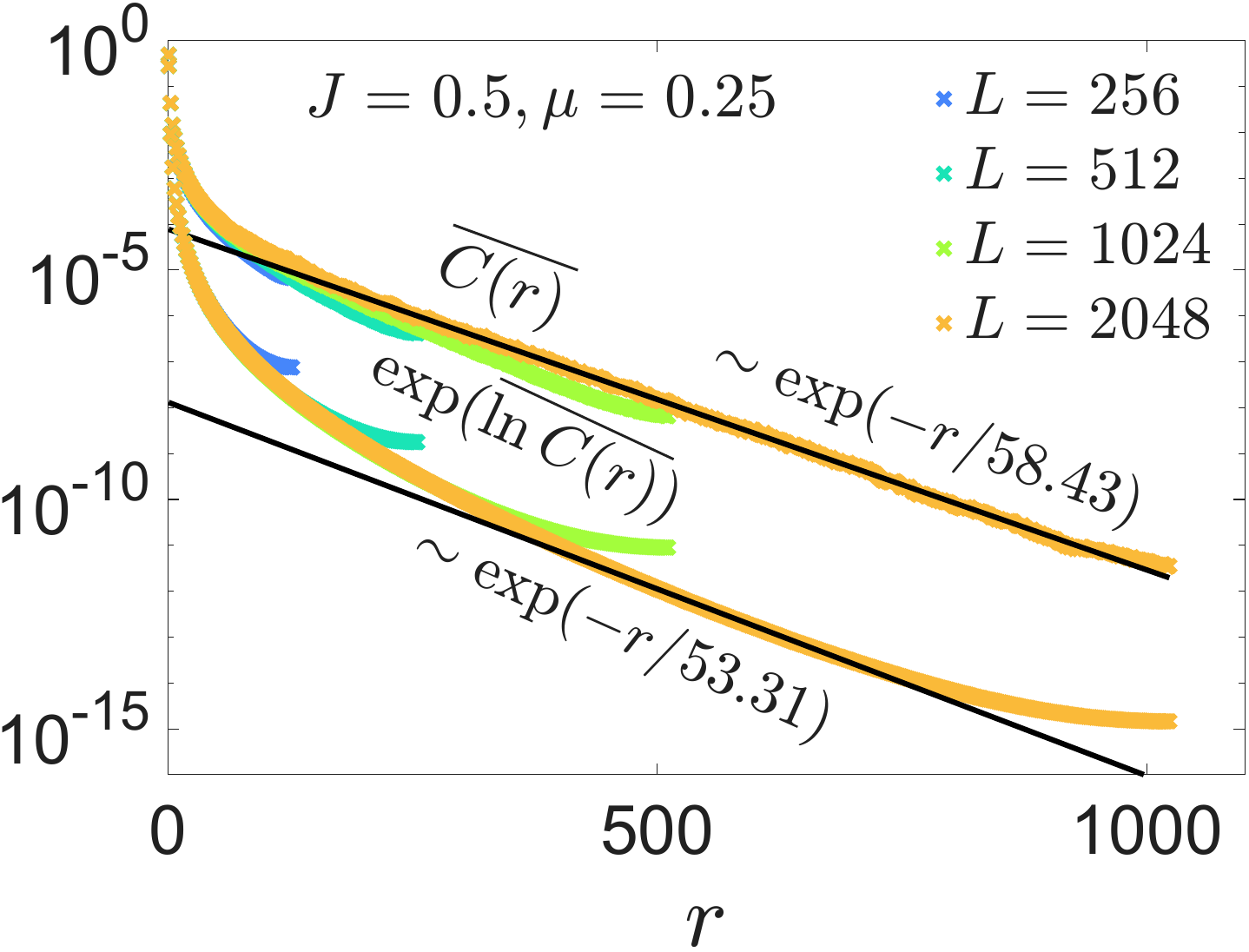} \hspace{0.2cm}
		\includegraphics[width=5cm]{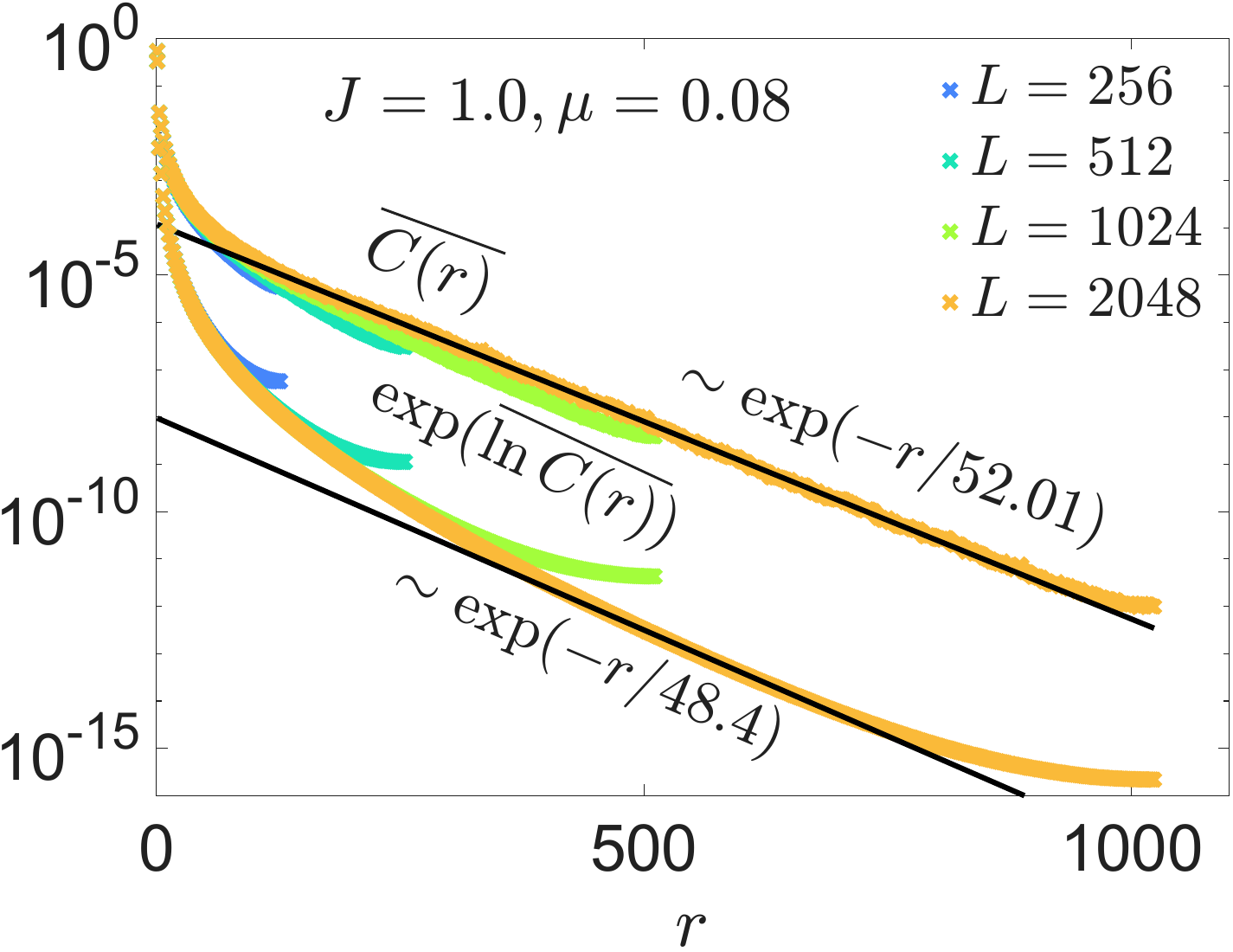}  
	\caption{Average $\overline{C(r)}$ and typical $\exp(\overline{\ln C(r)})$ values of the correlation function as functions of $r$ in the localized phase of class DIII, for $J=0.25$ (left), 0.5 (middle), and 1.0 (right). The fits correspond to the exponential decay. The behavior is analogous to that in the localized phase of class D shown in the left panel of Fig.~7 of the main text.
		}\label{Fig:Cr_area_law}
	\end{figure}

Figure~\ref{Fig:Cr_area_law} presents the average and typical value of the
correlation function $C(r)$ in the localized phase in class DIII, for several values of $J$.  These data are analogous to those in the left panel of Fig.~7 of the main text that shows a similar behavior in the localized phase of class D. 

%%%%%%%%%%%%%%%%%%%%%%%%%%%%%%%%%
%%%%%%%%%%%%%%%%%%%%%%%%%%%%%

\begin{figure}[!htbp]
		\centering
		\includegraphics[width=5cm]{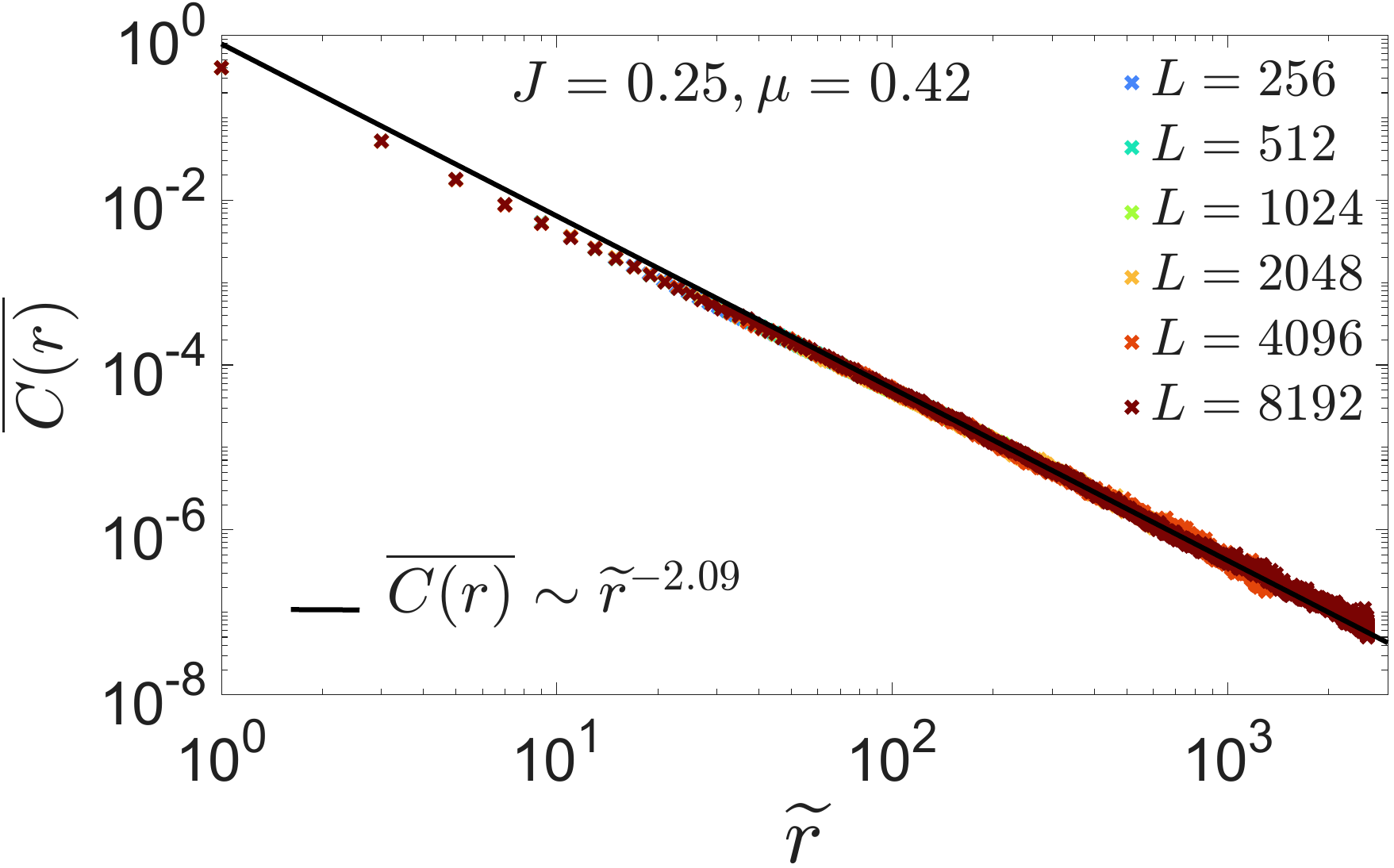} \hspace{0.2cm}
		\includegraphics[width=5cm]{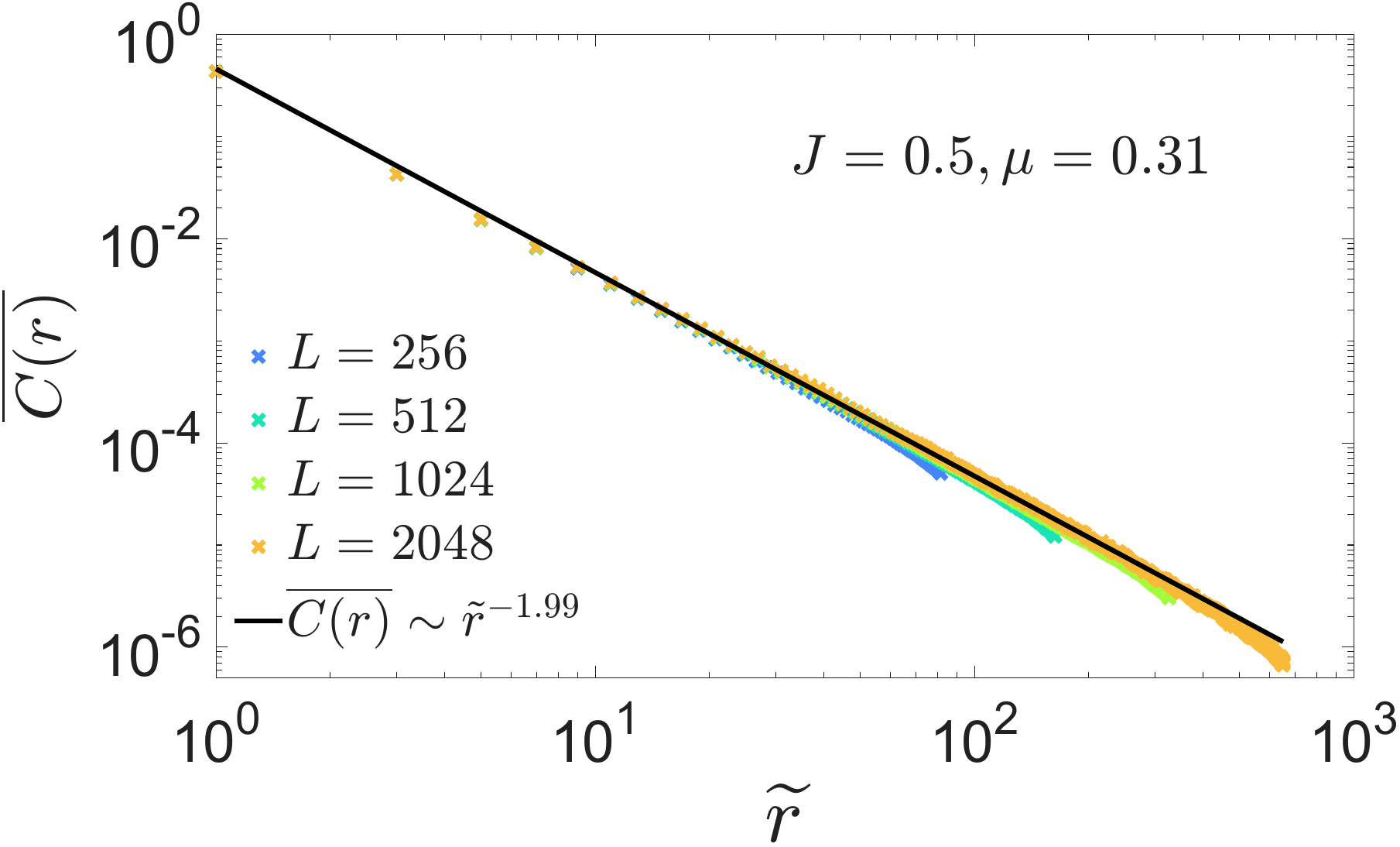} \hspace{0.2cm}
		\includegraphics[width=5cm]{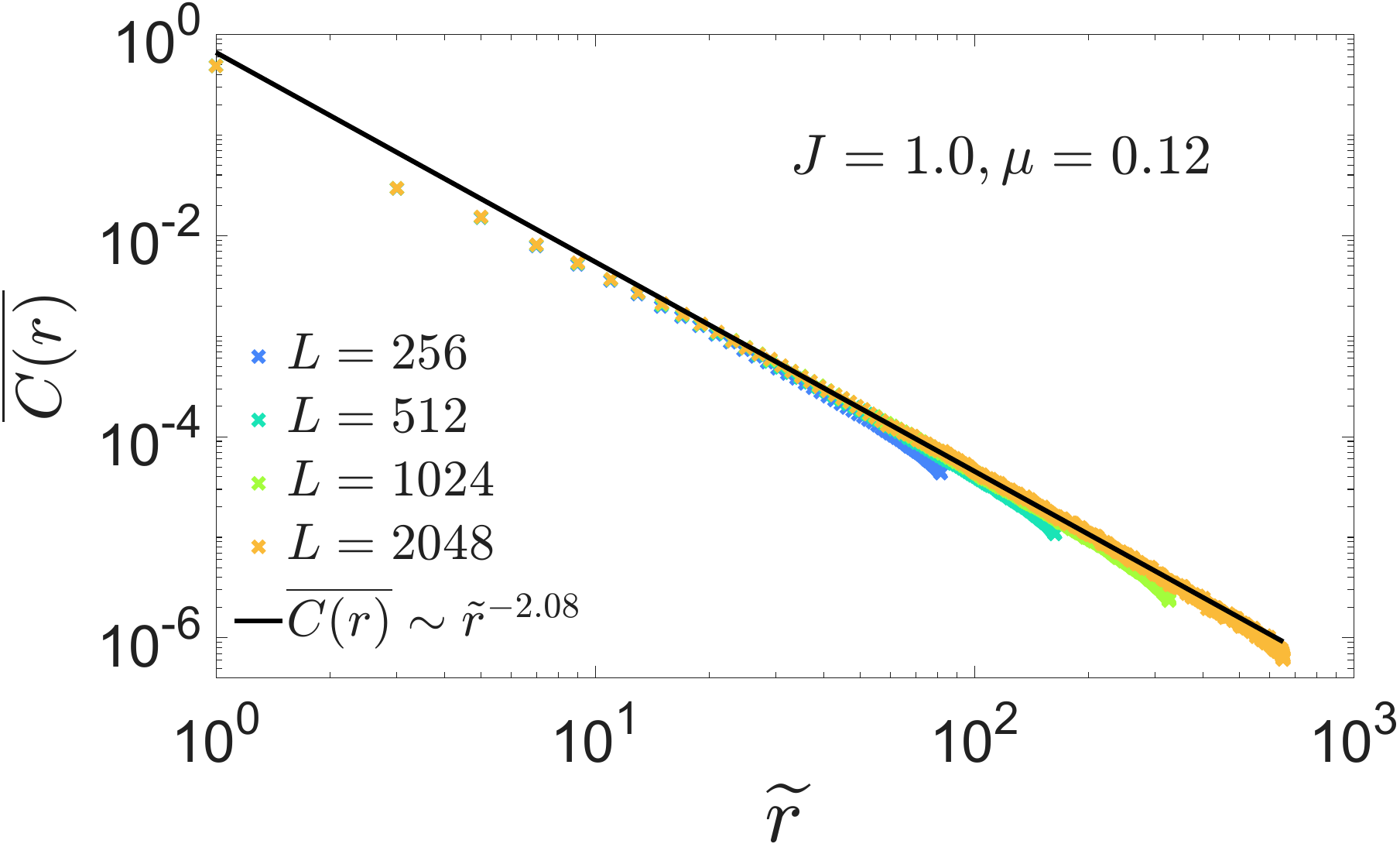}  \\ \vspace{0.2cm}
		\includegraphics[width=5cm]{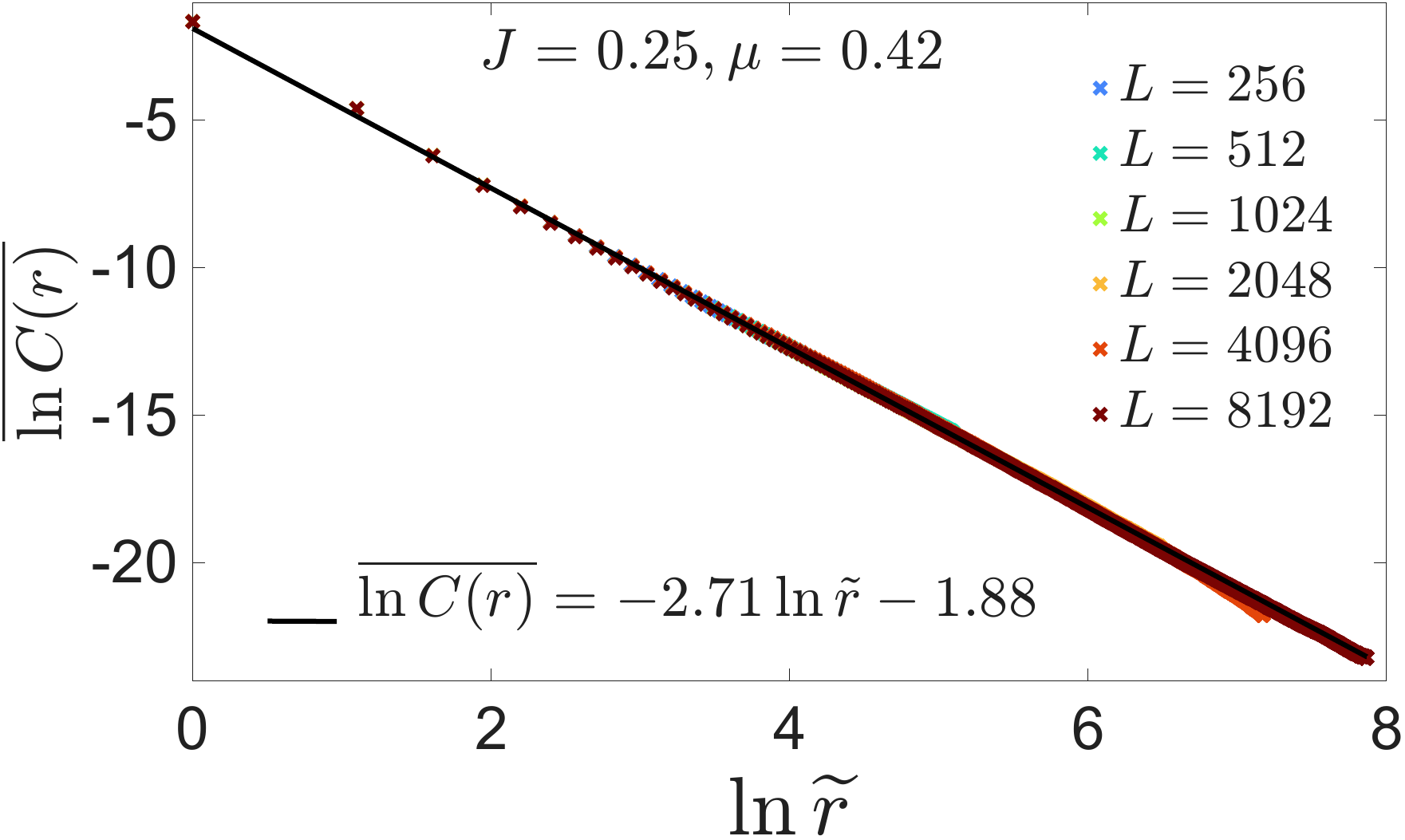} \hspace{0.2cm}
		\includegraphics[width=5cm]{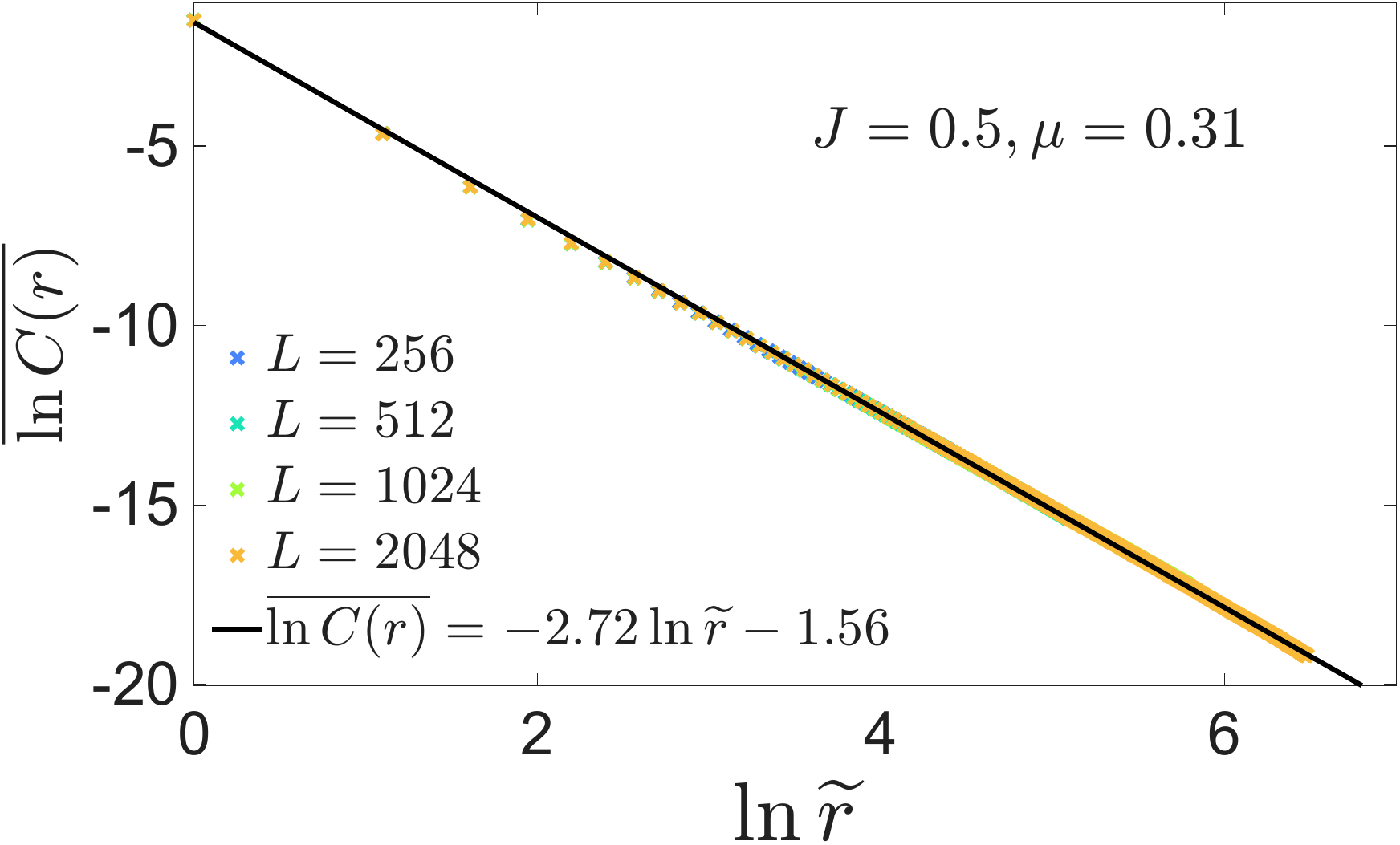} \hspace{0.2cm}
		\includegraphics[width=5cm]{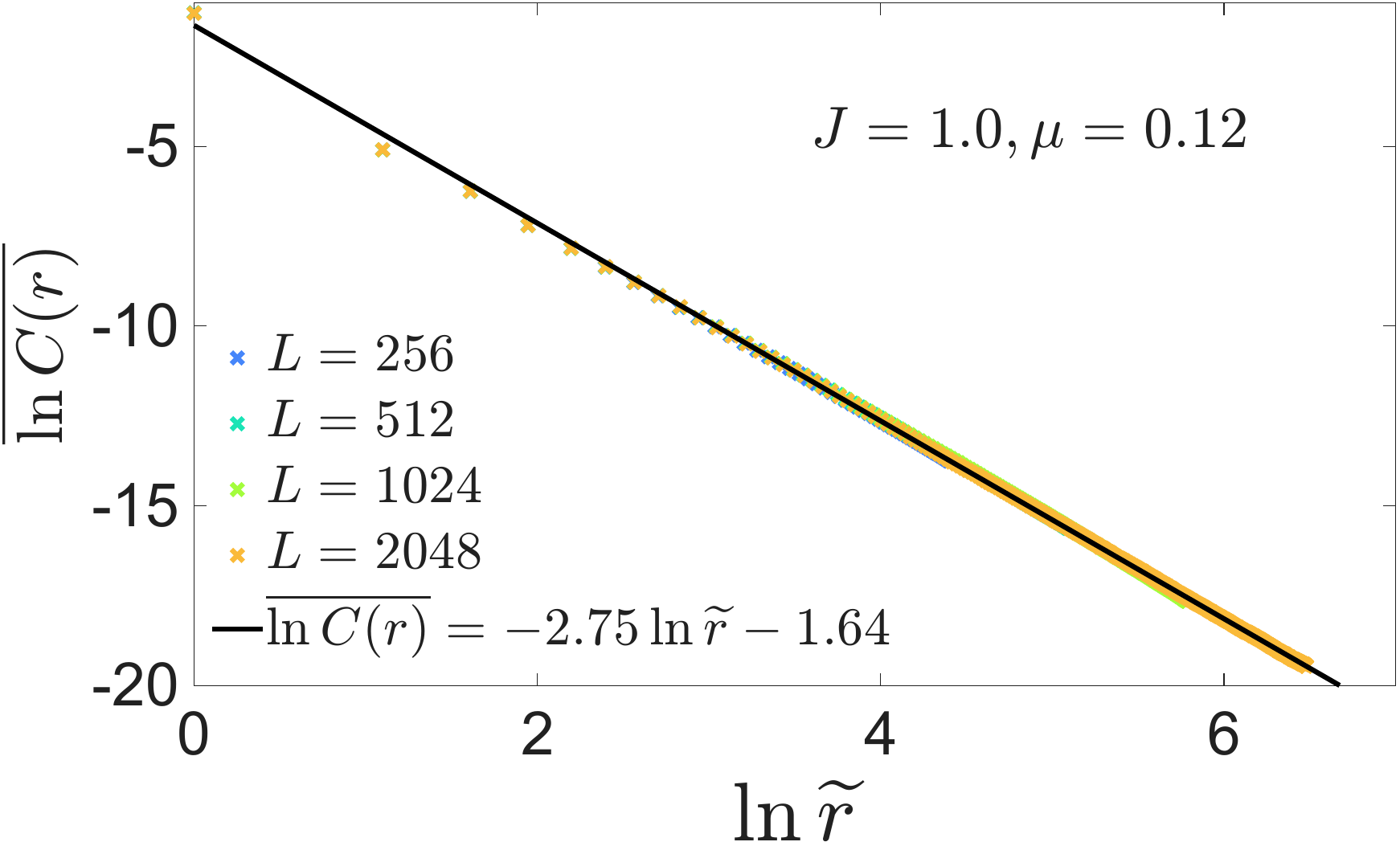}  
		\caption{Correlation function $C(r)$ at MIPT criticality in class DIII for $J=0.25$ (left), $J=0.5$ (middle), and $J=1.0$ (right). The data are analogous to those for $J=0.75$ shown in Fig.~8 of the main text. 
        {\it Upper panels:} Average correlation function $\overline{C(r)}$ at criticality, 
        plotted as a function of $\widetilde{r} = \frac{L}{\pi} \sin(\frac{\pi r}{L})$ to account for periodic boundary conditions. A power-law decay with the analytically predicted exponent, $\overline{C(r)} \sim \widetilde{r}^{-2}$, is observed. {\it Lower panels:} Logarithm of the typical correlation function, 
        $\overline{\ln C(r)}$, at criticality. The typical correlation function shows a considerably faster power-law decay than the average one, $\exp(\overline{\ln C(r)}) \sim \widetilde{r}^{-\alpha_0}$, with $\alpha_0 \approx 2.75$, which is a manifestation of multifractality.
		}\label{Fig:Cr_critical}
	\end{figure}

In Fig.~\ref{Fig:Cr_critical}, we 
present the data for the average and typical correlation function $C(r)$ at MIPT critical points in class DIII for $J=0.25$, 0.5, and $J=1.0$. The behavior is fully analogous to that for $J=0.75$ which is shown in Fig.~8 of the main text.

%%%%%%%%%%%%%%%%%%%%%%%%%%%%
%%%%%%%%%%%%%%%%%%%%%%%%%%%%

\begin{figure}[!htbp]
		\centering
		\includegraphics[width=5.cm]{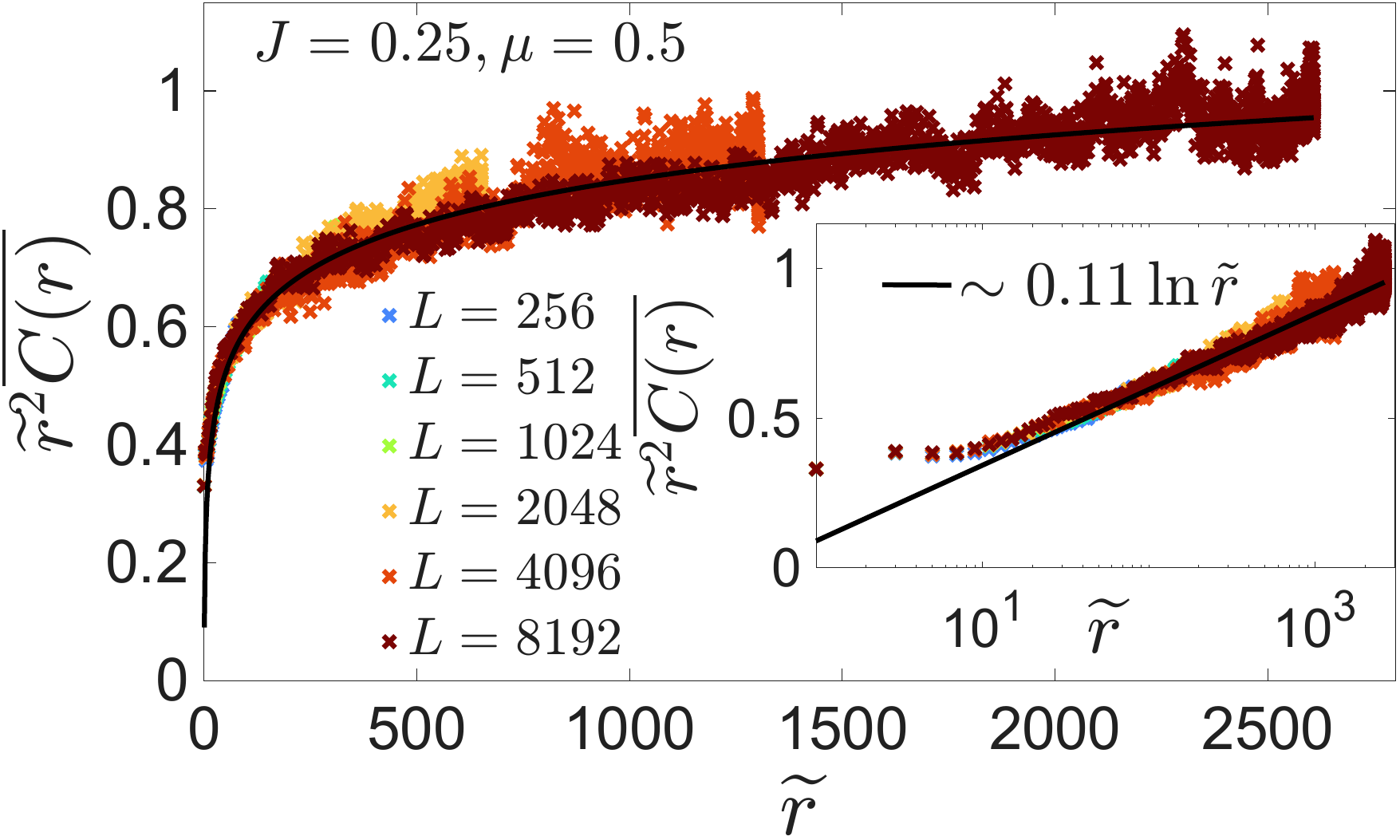} \hspace{0.2cm}
		\includegraphics[width=5.cm]{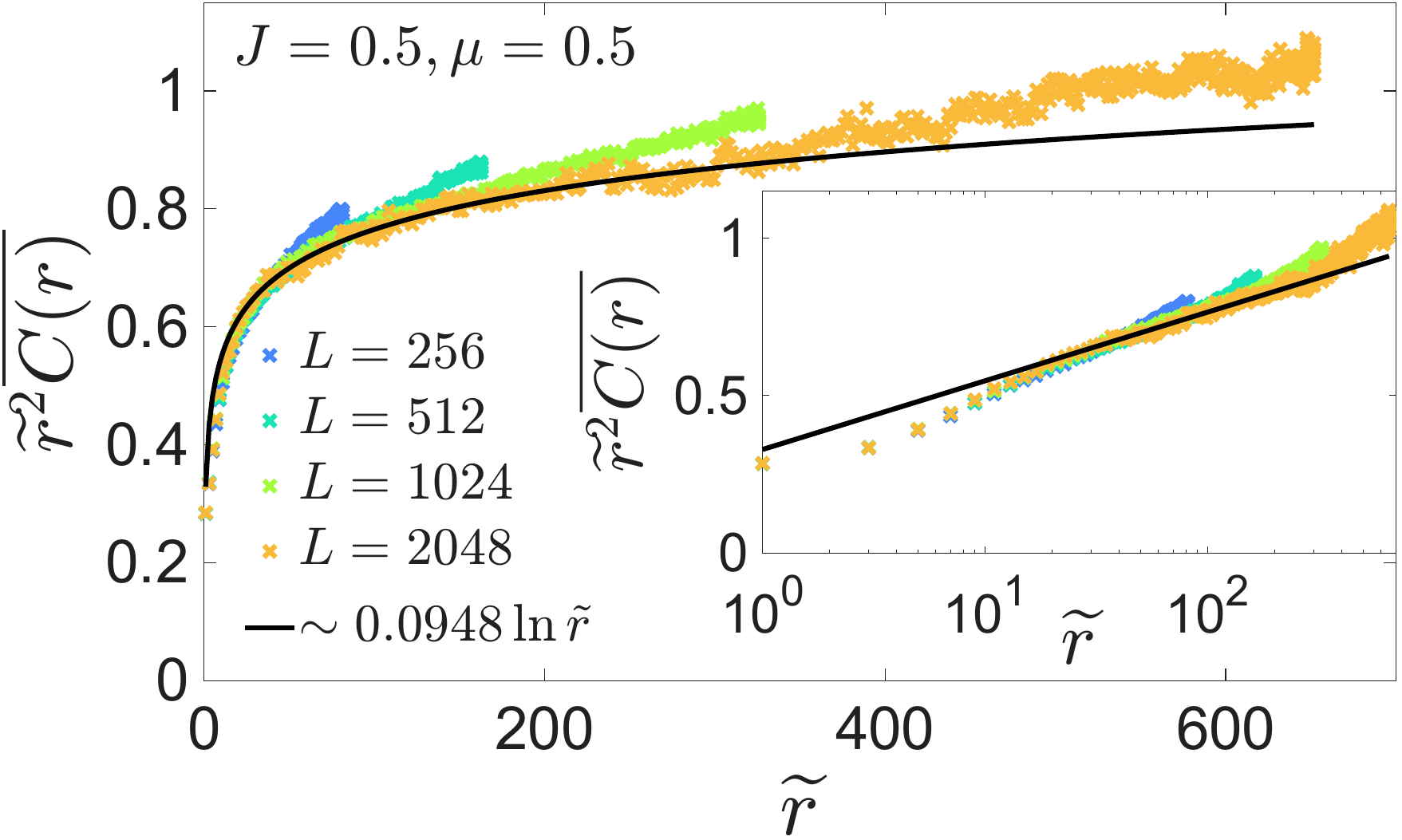} \hspace{0.2cm}
		\includegraphics[width=5.cm]{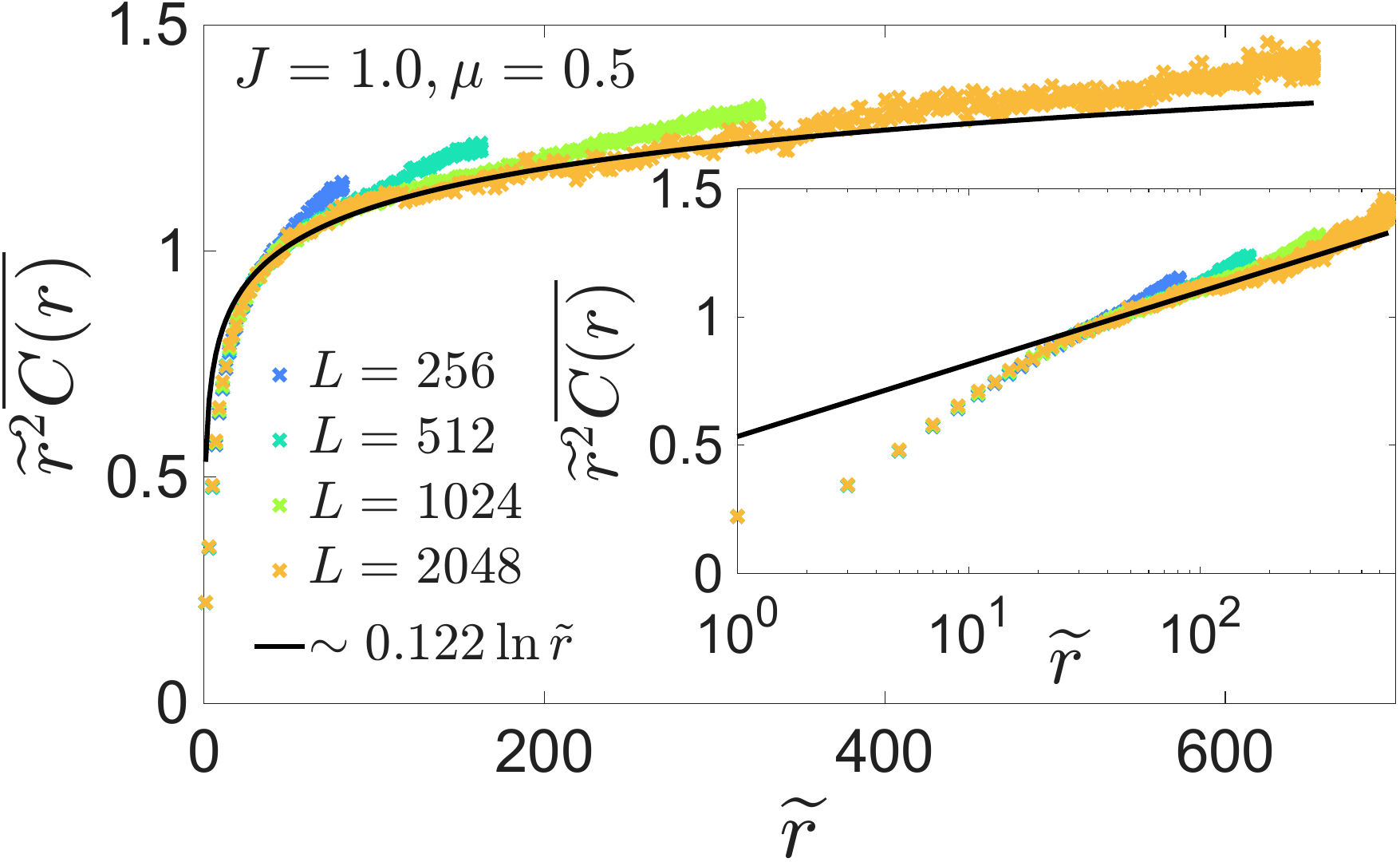}
		\caption{Correlation function in the delocalized phase of class DIII for $J=0.25$ (left), $J=0.5$ (middle), and $J=0.75$ (right).
The data are analogous to those for $J=0.75$ shown in the right panel of Fig.~8. The average correlation function $\overline{C(r)}$ mutliplied by $\widetilde{r}^{2}$  shows a logarithmic increase with
        $\widetilde{r}$.
        The fits correspond to the behavior  $\overline{C(r)} = \widetilde{r}^{-2}(a_1 \ln \widetilde{r} + b_1)$. The obtained values of the coefficient $a_1$ yield $a_1 \approx 0.11$, with small fluctuations. Insets show the same data plotted with a logarithmic scale for $\widetilde{r}$.
		}\label{Fig:Cr_lnL_square}
	\end{figure}

Figure~\ref{Fig:Cr_lnL_square} presents the results for the correlation function $C(r)$ in the delocalized phase of class DIII, for $J=0.25$, 0.5, and J=1.0. The behavior is analogous to that for $J=0.75$ which is shown in the right panel of Fig.~8 of the main text.

%%%%%%%%%%%%%%%%%%%%%%%
\begin{figure}[!htbp]
		\centering
		\includegraphics[width=5cm]{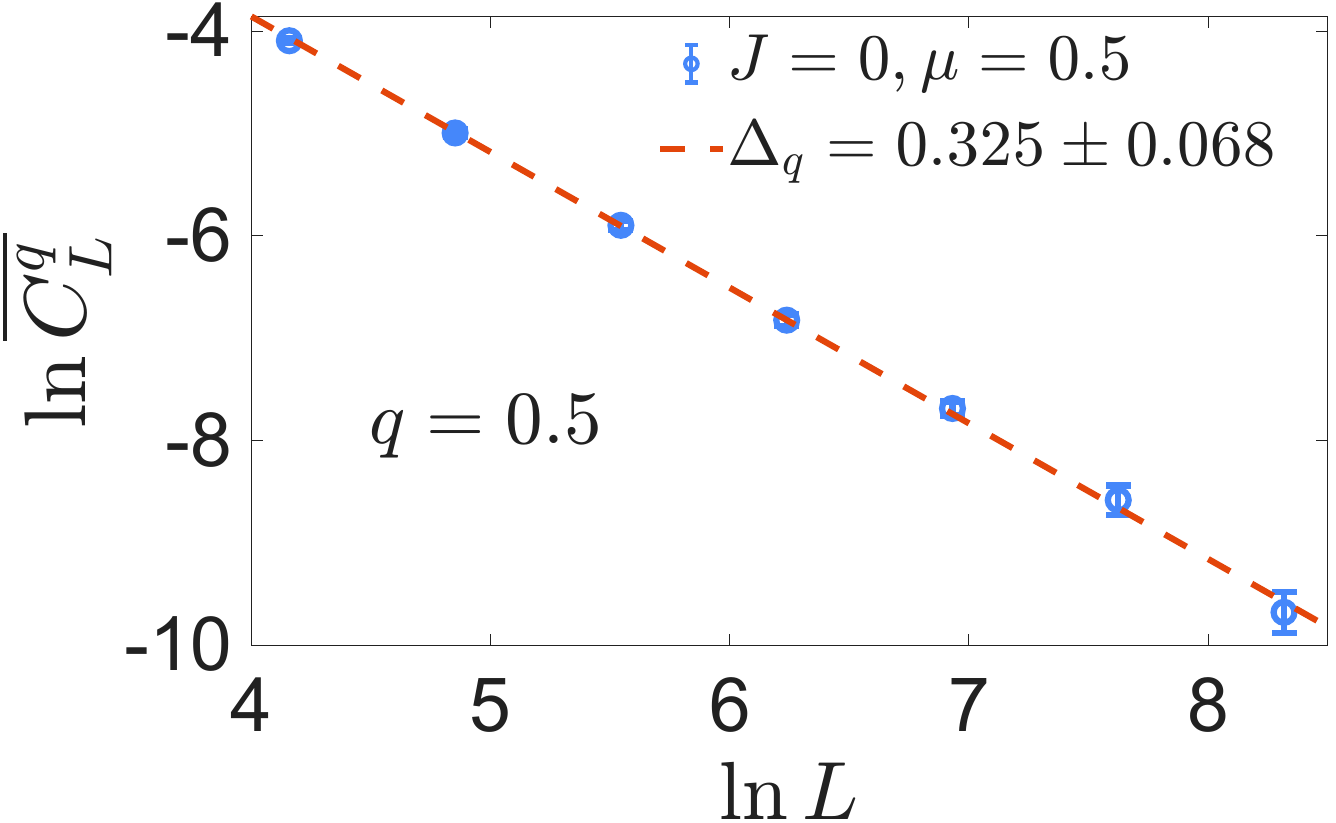} \hspace{0.5cm}
		\includegraphics[width=5cm]{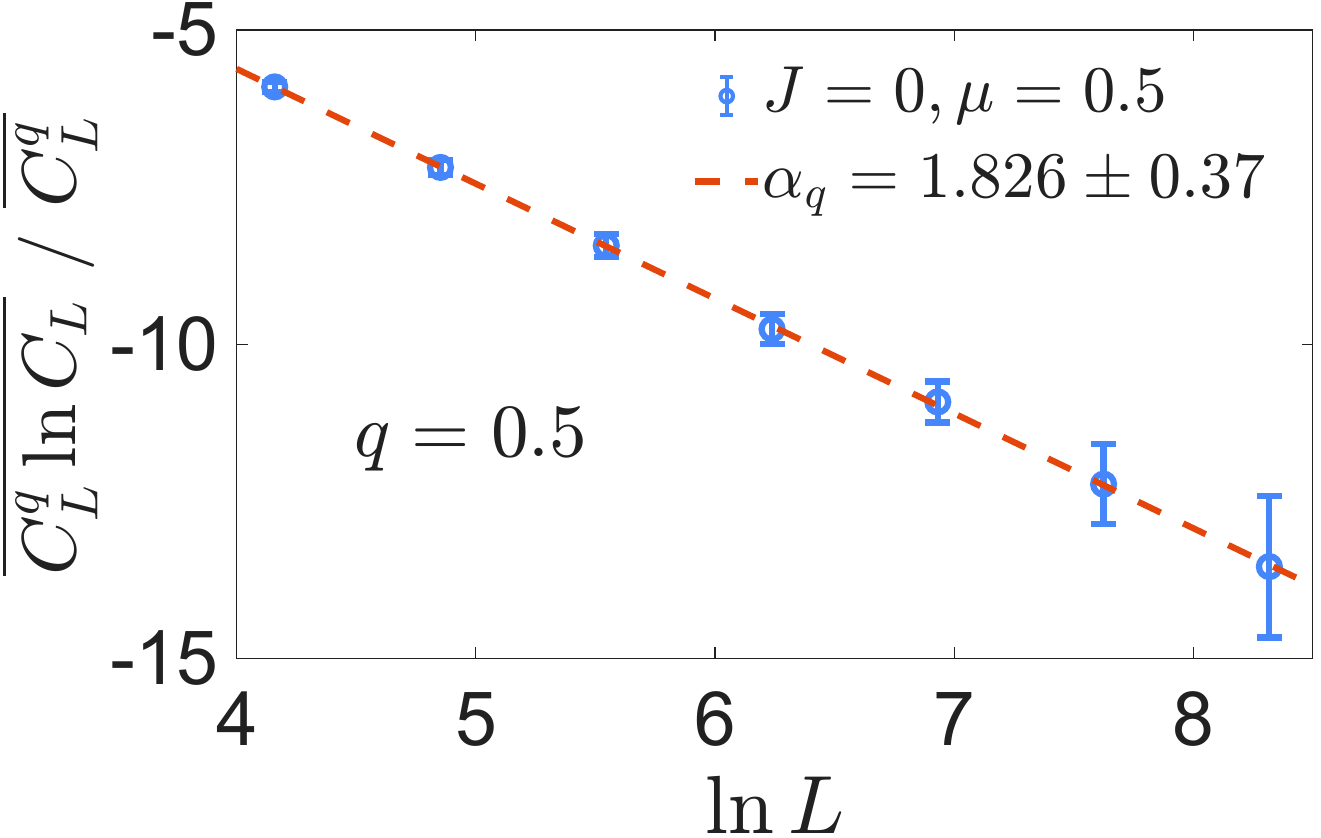} \\ \vspace{0.2cm}
		\includegraphics[width=5cm]{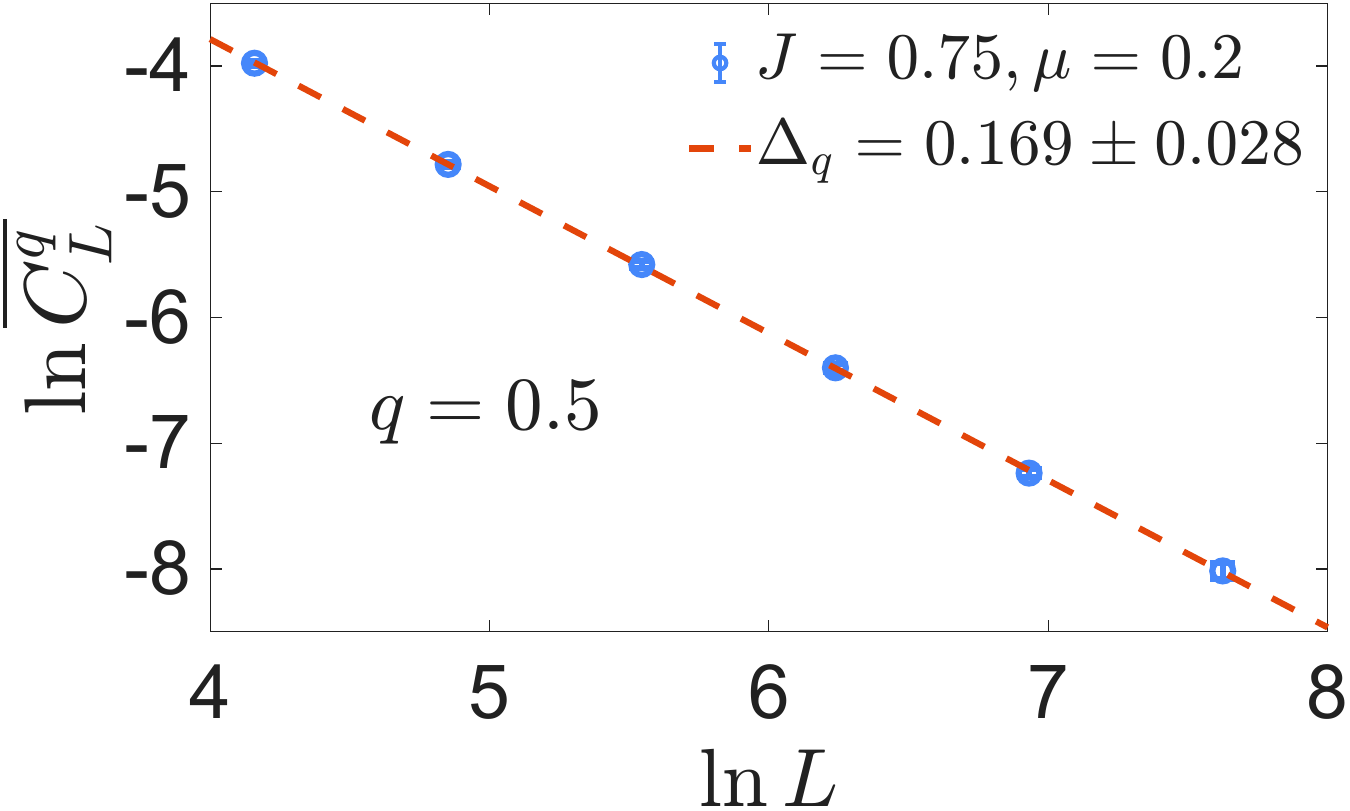} \hspace{0.5cm}
		\includegraphics[width=5cm]{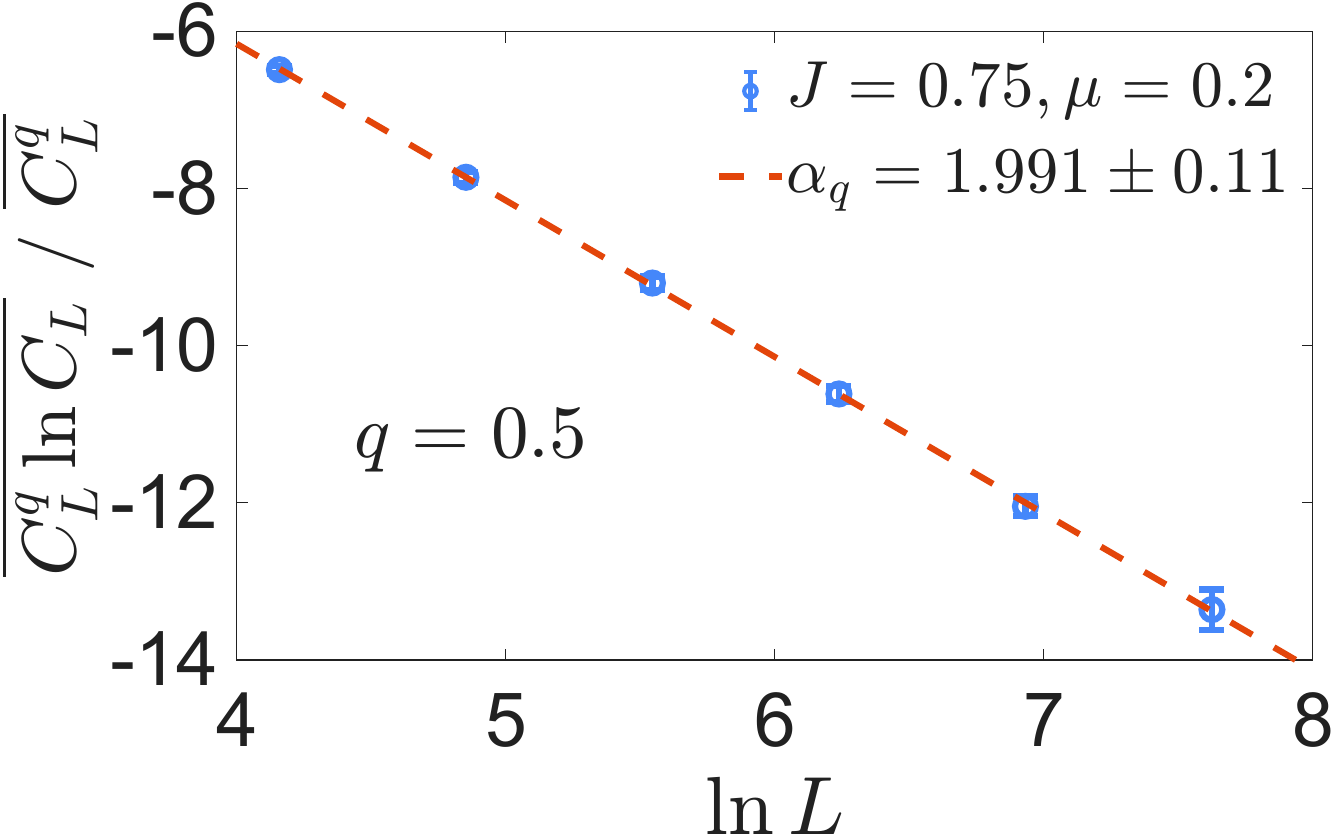}
		\caption{Linear fits used to extract $\Delta_q$ and $\alpha_q$ in the multifractal analysis of fluctuations of the correlation function at critical points. The results for $q = 0.5$ are shown. The figure is analogous to Fig.~16 in Appendix E of the article, where the data for $q=1$ are presented. It is seen that statistical uncertainties of $\Delta_q$ and $\alpha_q$ are smaller for $q=0.5$ in comparison with $q=1$.
}\label{Fig:fit_delta_q_alpha_q_q0p5}
	\end{figure}

%%%%%%%%%%%%%%%%%%%%%%%%%%%%%%%%	
Figure~\ref{Fig:fit_delta_q_alpha_q_q0p5} illustrates determination of the exponents $\Delta_q$ and $\alpha_q$ in the multifractal analysis of fluctuations of the correlation function at critical points (Sec. IV D of the article). 
Here we show the data for $q=0.5$, which are obtained in the same way as the results for $q = 1.0$ presented in Fig.~16 of Appendix E of the article. It is seen that statistical errors are smaller for $q=0.5$.

%%%%%%%%%%%%%%%%%%%%%%%%%%
%%%%%%%%%%%%%%%%%%%%%%%%%%%%%	

\begin{figure}[!htbp]
		\centering
		\subfigure[]{\label{fig:Pro_Iac_vs_L_mu0p35_J0p25}
			\includegraphics[width=5cm]{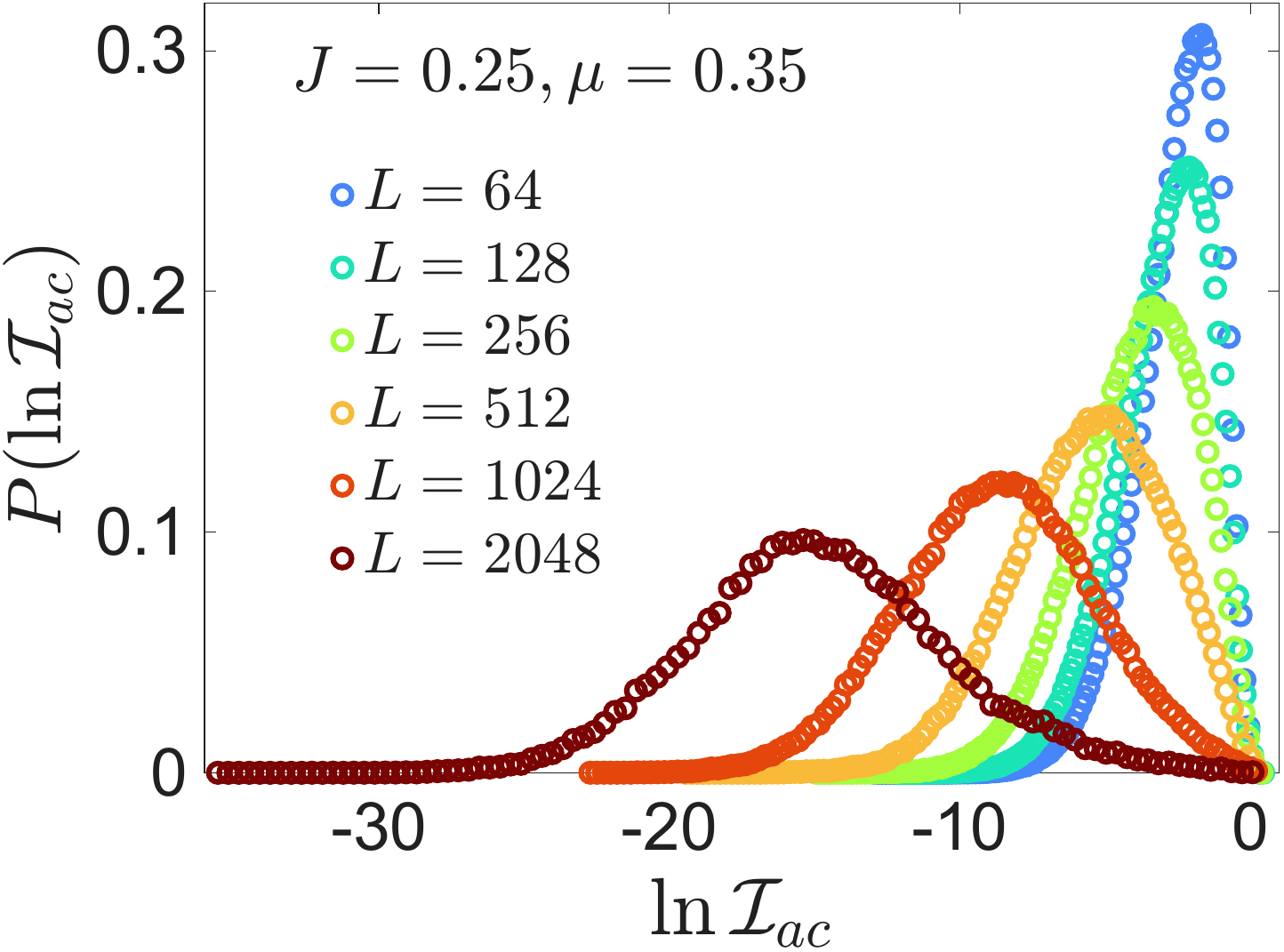} }
		\subfigure[]{\label{fig:Pro_Iac_vs_L_mu0p42_J0p25}
			\includegraphics[width=5cm]{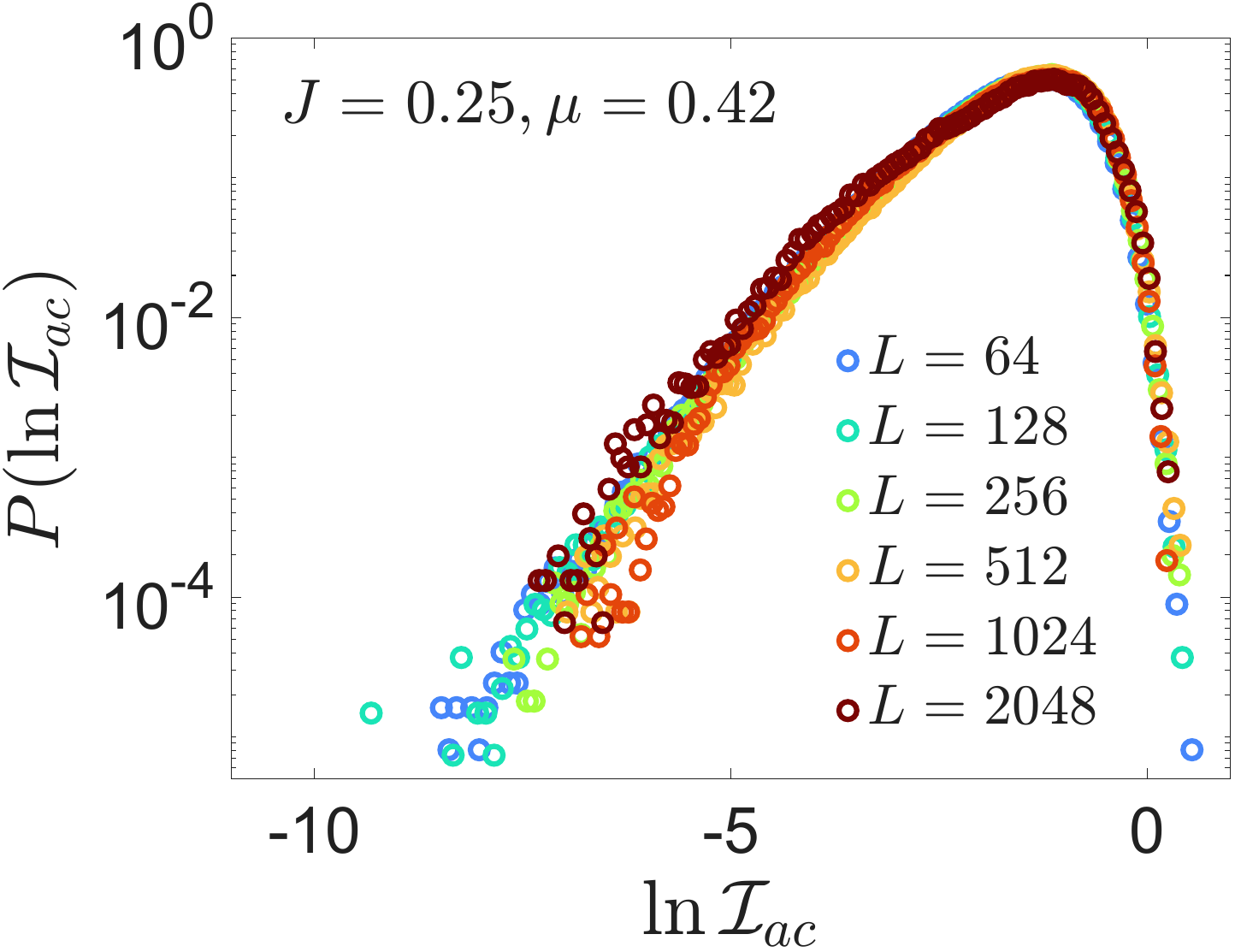} }
		\subfigure[]{\label{fig:Pro_Iac_vs_L_mu0p5_J0p25}
			\includegraphics[width=5cm]{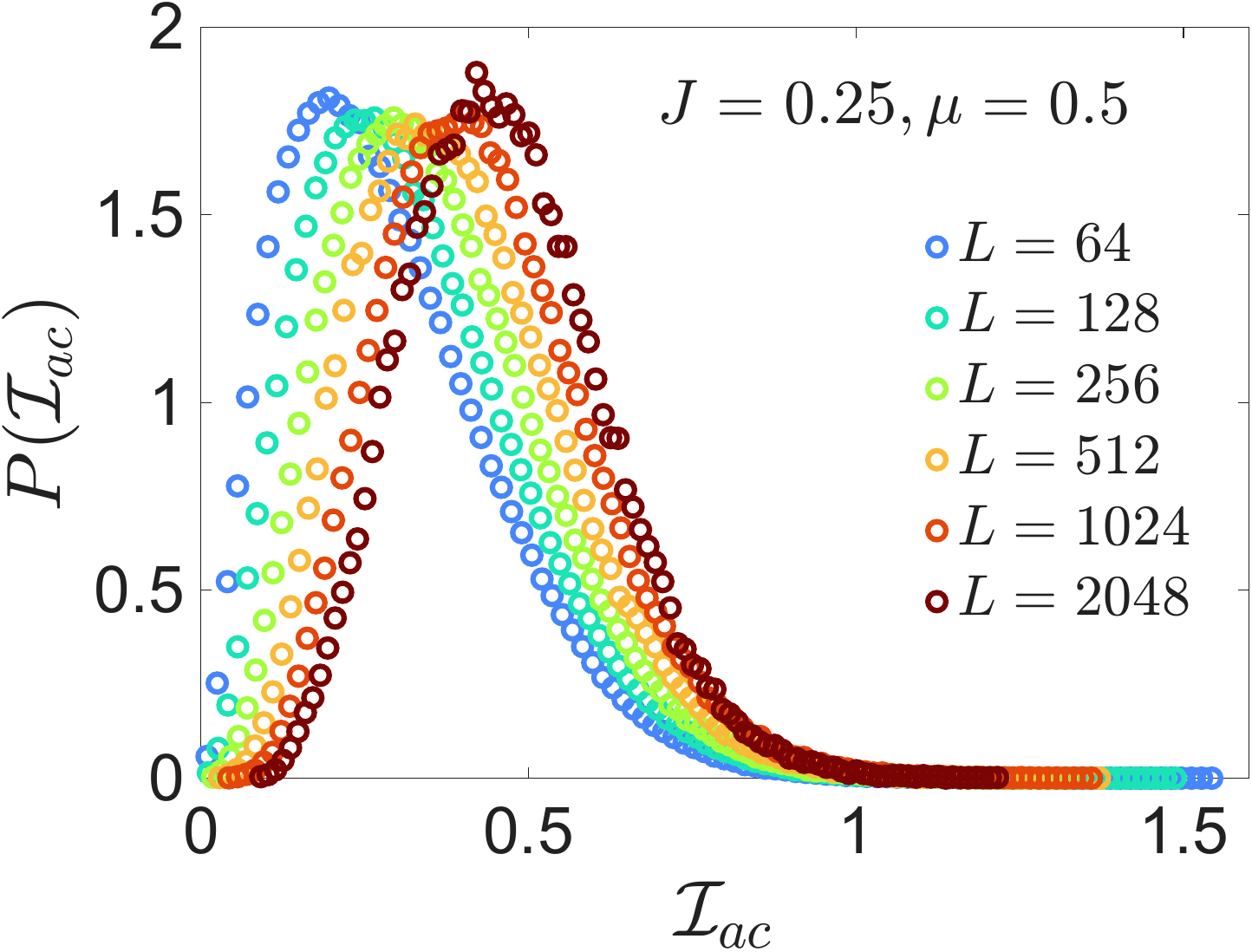} }
		\subfigure[]{\label{fig:Pro_Iac_vs_L_mu0p25_J0p5}
			\includegraphics[width=5cm]{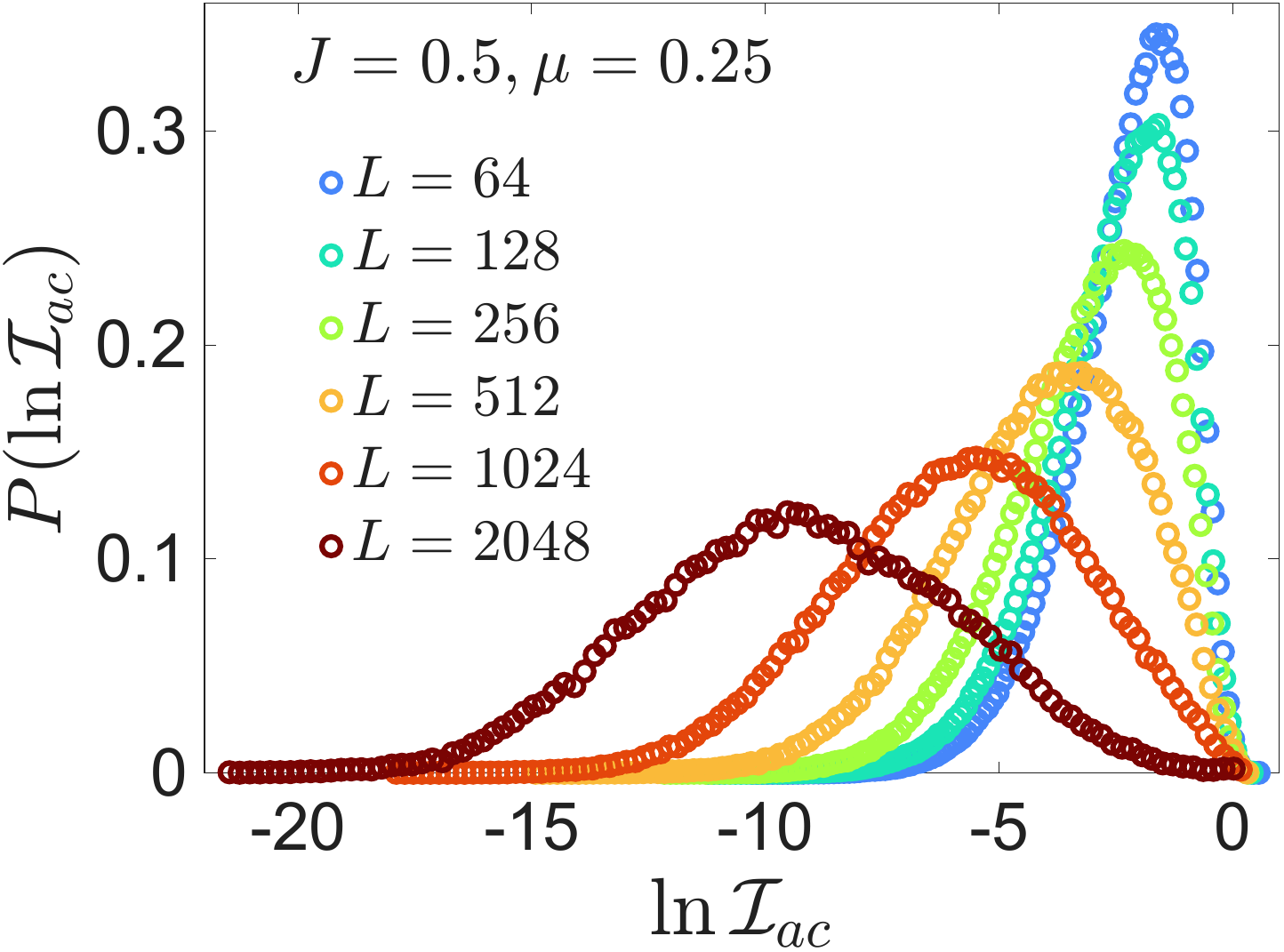} }
		\subfigure[]{\label{fig:Pro_Iac_vs_L_mu0p31_J0p5}
			\includegraphics[width=5cm]{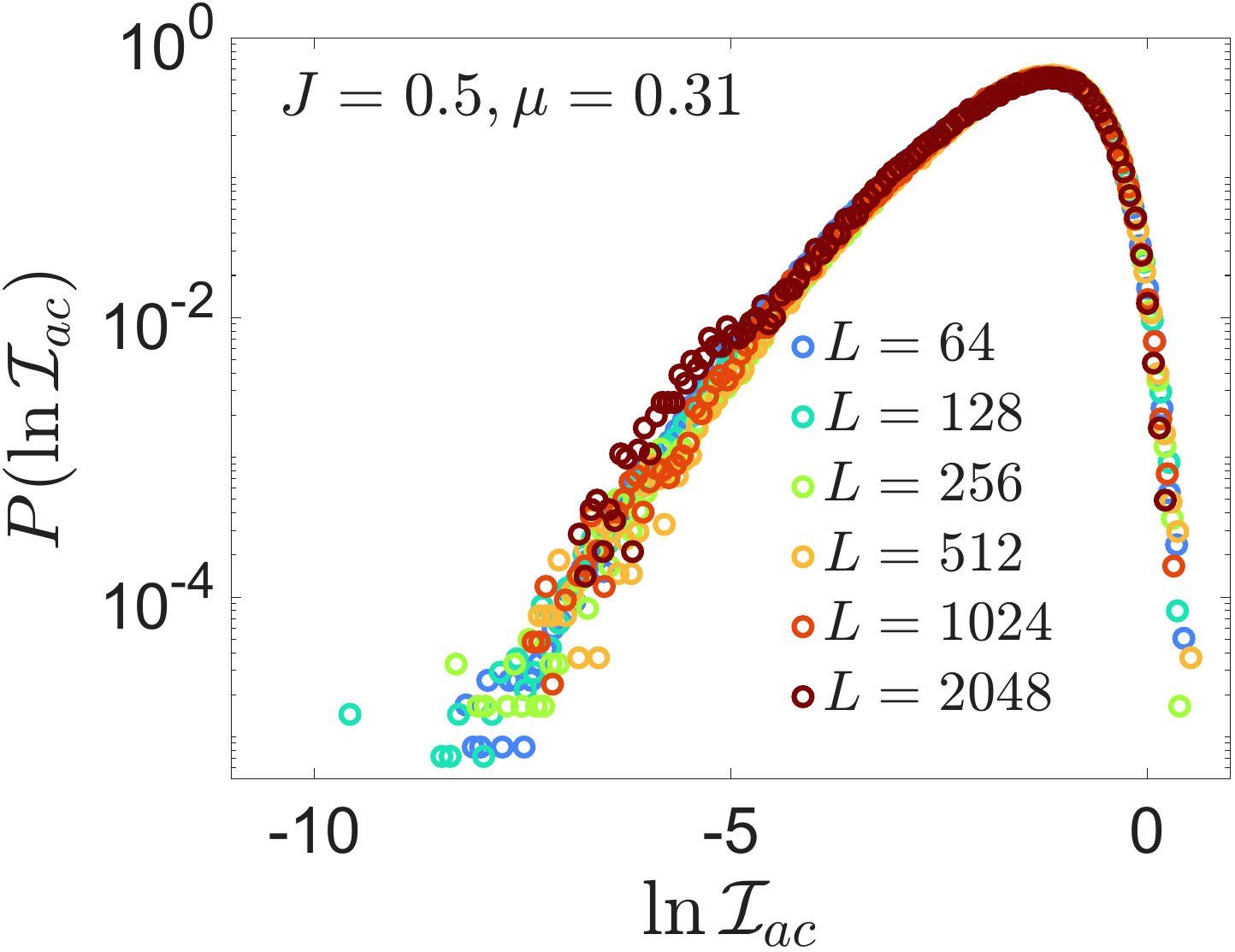} }
		\subfigure[]{\label{fig:Pro_Iac_vs_L_mu0p5_J0p5}
			\includegraphics[width=5cm]{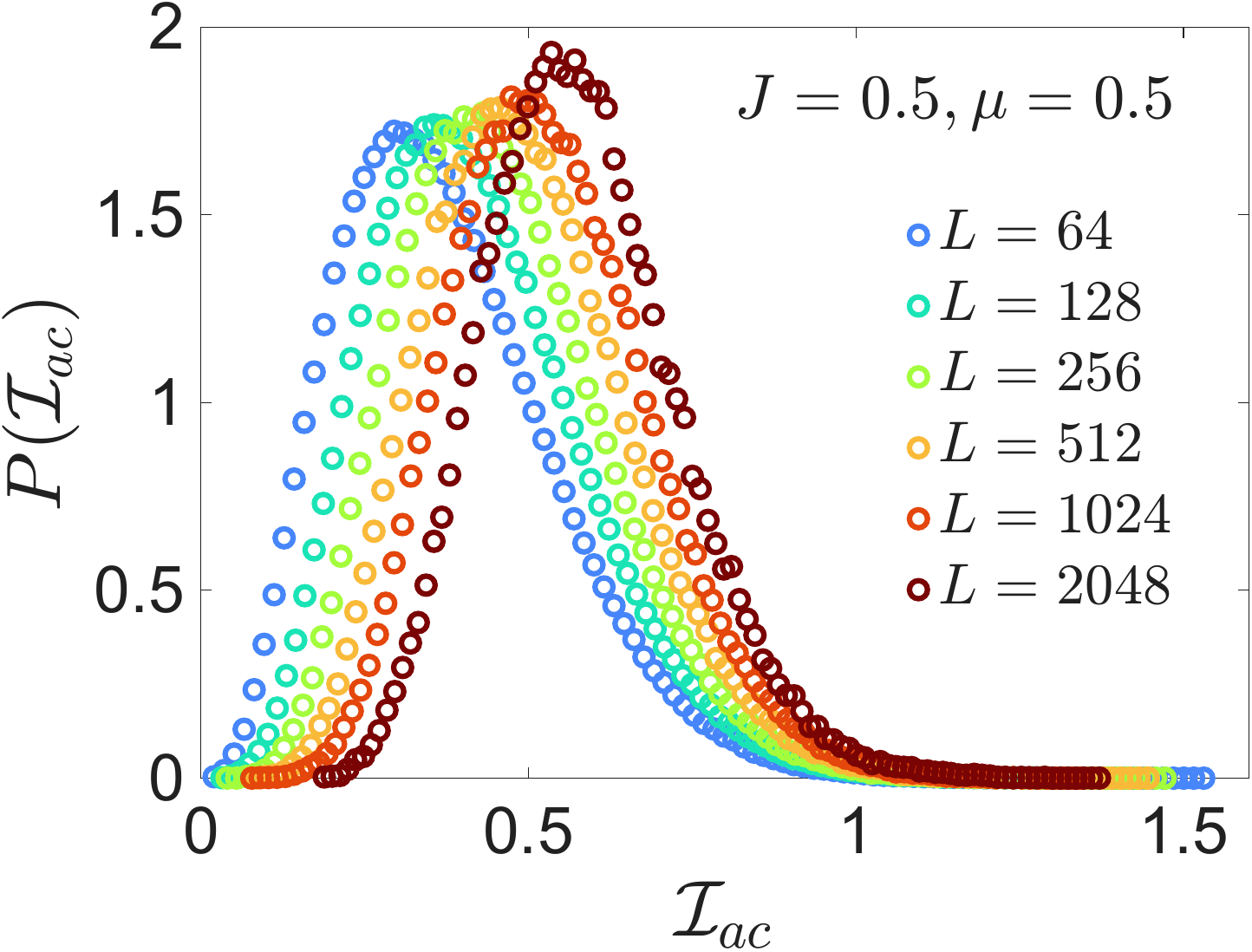}}
		\subfigure[]{\label{fig:Pro_Iac_vs_L_mu0p08_J1p0}
			\includegraphics[width=5cm]{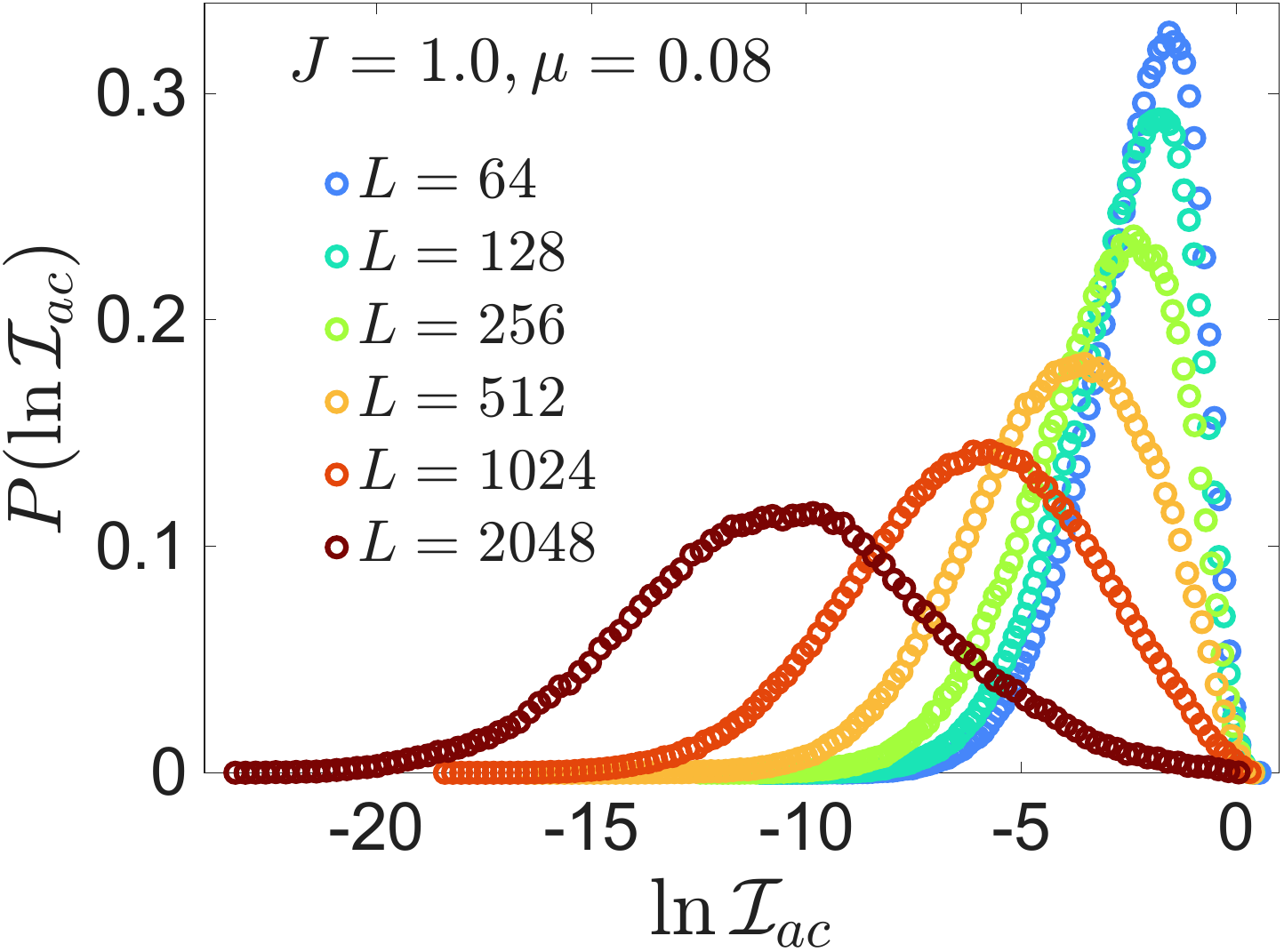} }
		\subfigure[]{\label{fig:Pro_Iac_vs_L_mu0p12_J1p0}
			\includegraphics[width=5cm]{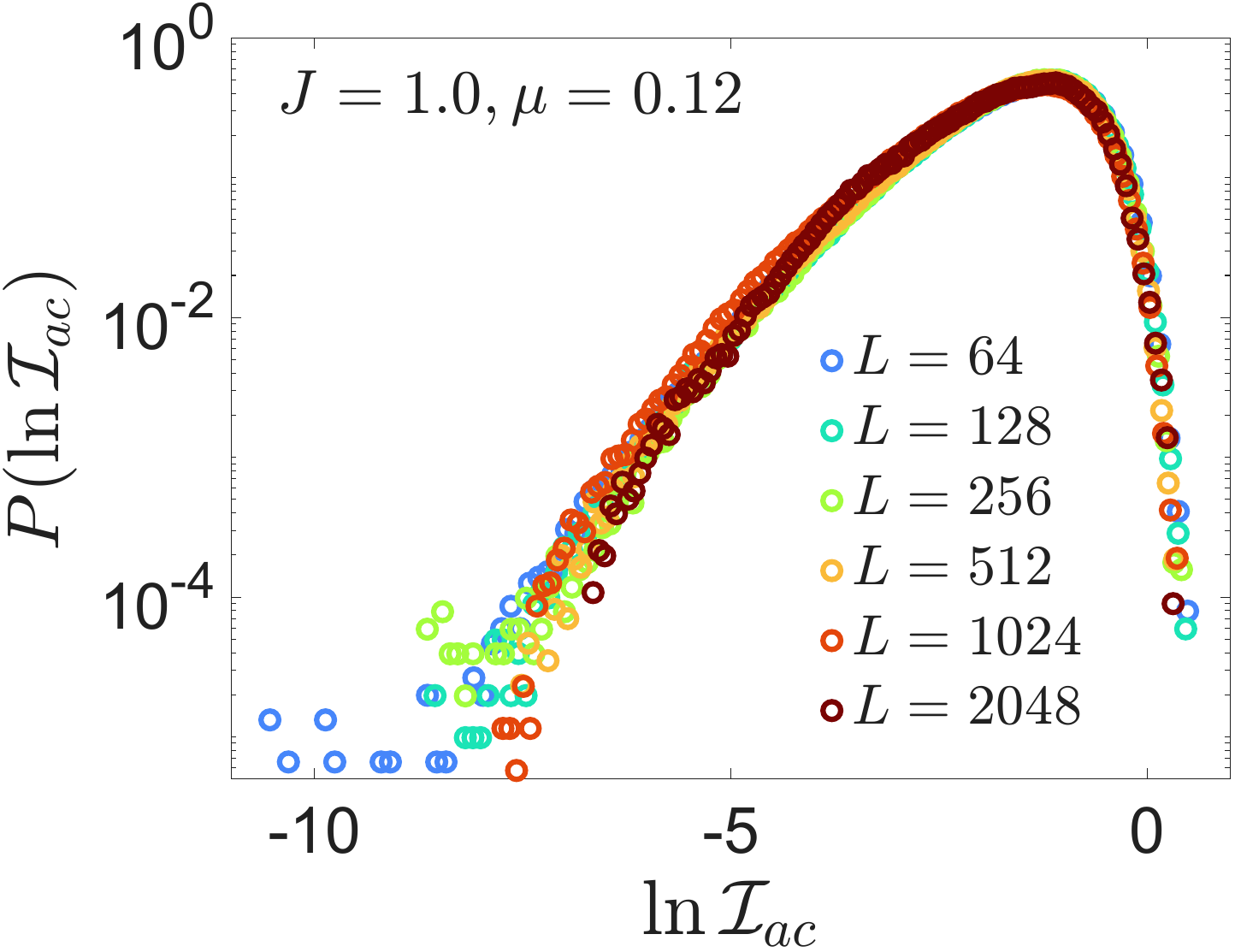} }
		\subfigure[]{\label{fig:Pro_Iac_vs_L_mu0p5_J1p0}
			\includegraphics[width=5cm]{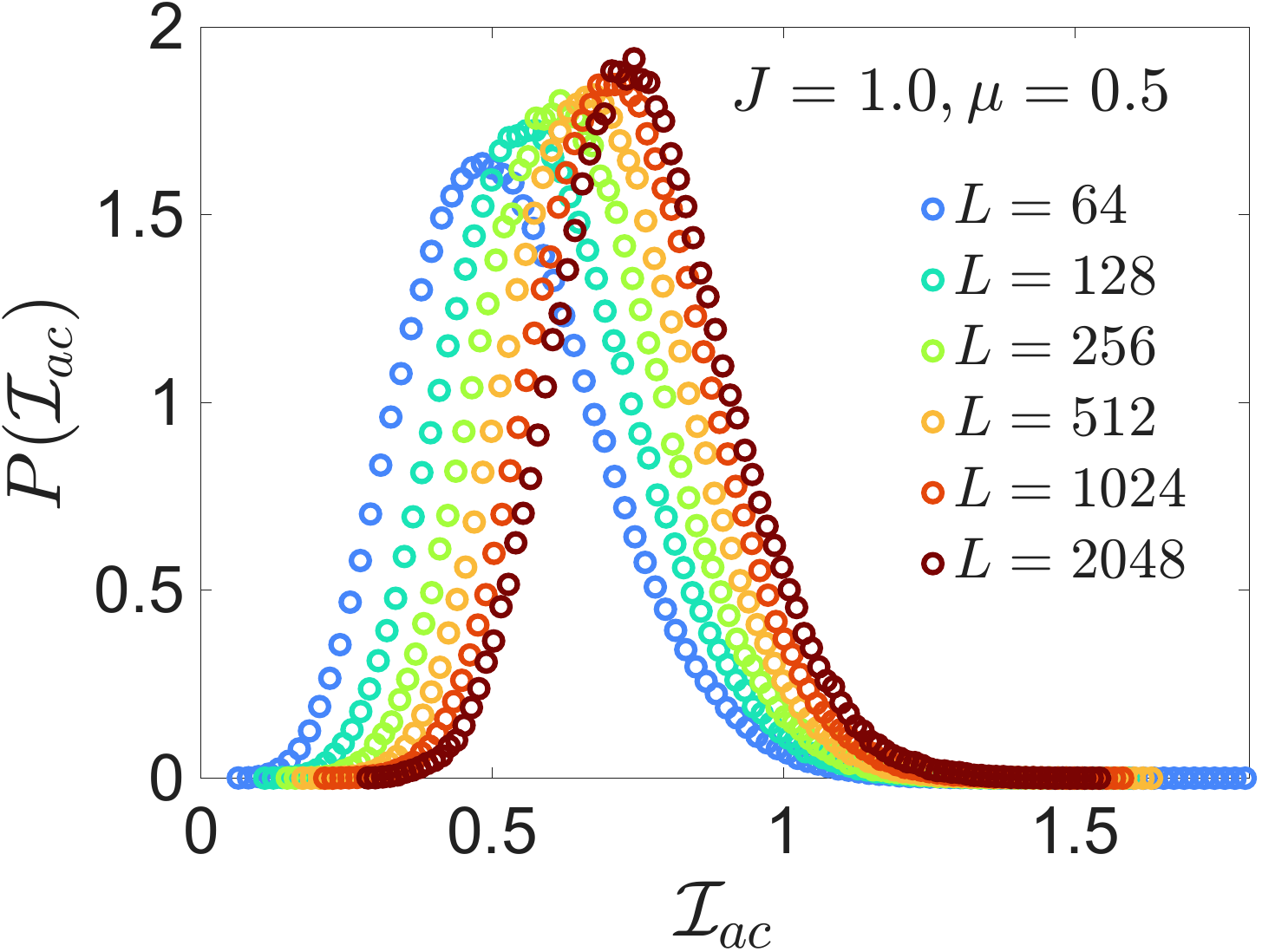}}
		\caption{
			Statistics of mutual information $\mathcal{I}_{ac}$ in class DIII for $J=0.25$ (upper row), $J=0.5$ (middle row), and $J=1.0$ (lower row). 
			Left column: $P(\ln \mathcal{I}_{ac})$ in the localized phase. Middle column:  $P(\ln \mathcal{I}_{ac})$ at MIPT criticality. Right column: $P(\mathcal{I}_{ac})$ in the delocalized phase. The data are analogous to those for $J=0.75$ presented in Fig.~11 of the main text.   
		}\label{Fig:Pro_Iac_vs_L_J_com}
	\end{figure}

In Fig.~\ref{Fig:Pro_Iac_vs_L_J_com}, we show results for distribution of mutual information $\mathcal{I}_{ac}$ in class DIII for $J=0.25$, 0.5, and 1.0,  in the localized phase, at the MIPT critical point, and in the delocalized phase.
The data are analogous to those presented in Fig.~11 of the main text, where $J=0.75$. 

%%%%%%%%%%%%%%%%%%%%%%%%%%%%%%%%%%
%%%%%%%%%%%%%%%%%%%%%%%%%%%%%%%%%

\begin{figure}[!htbp]
	\centering
	\includegraphics[width=4cm]{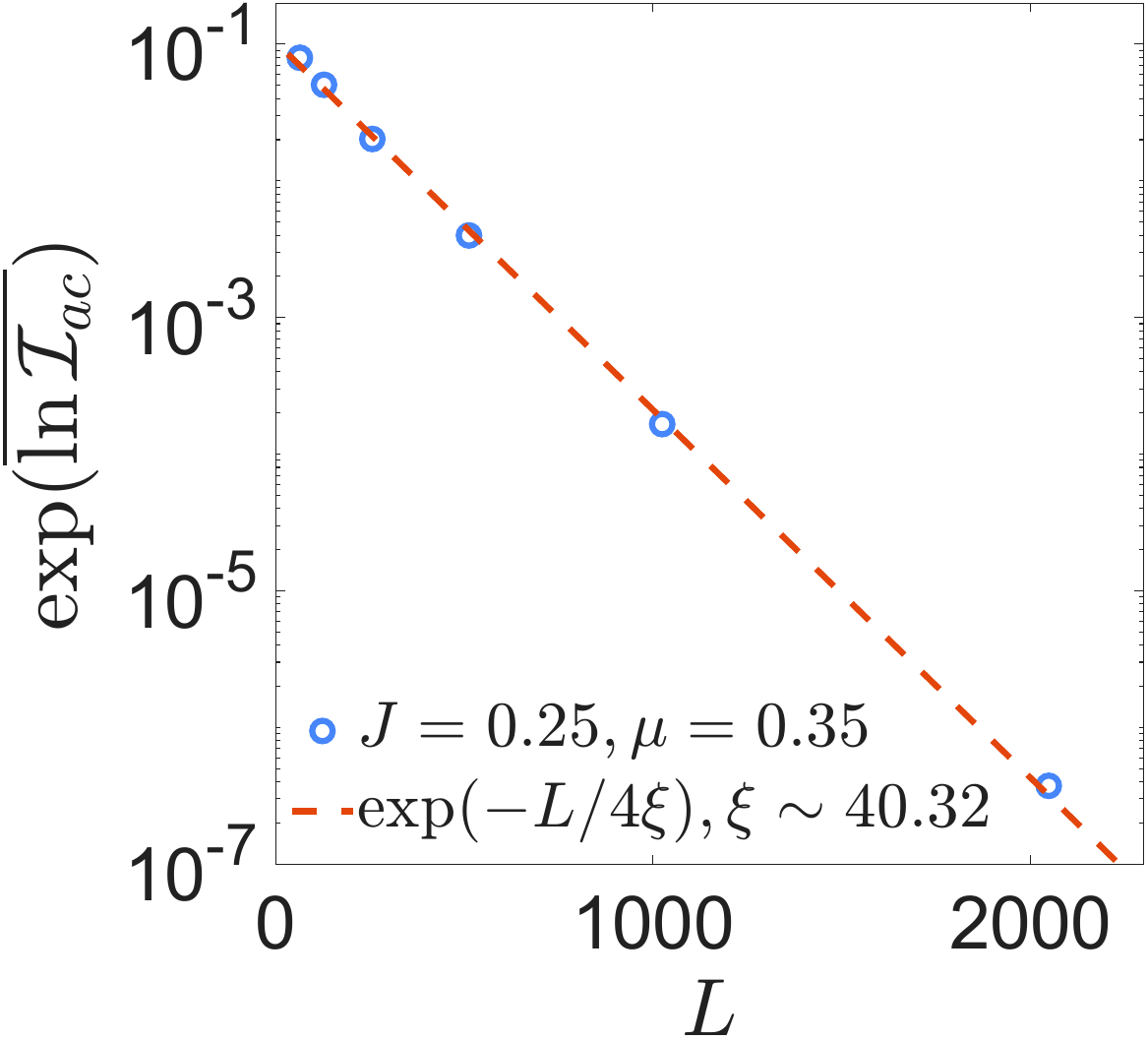}
	\includegraphics[width=4cm]{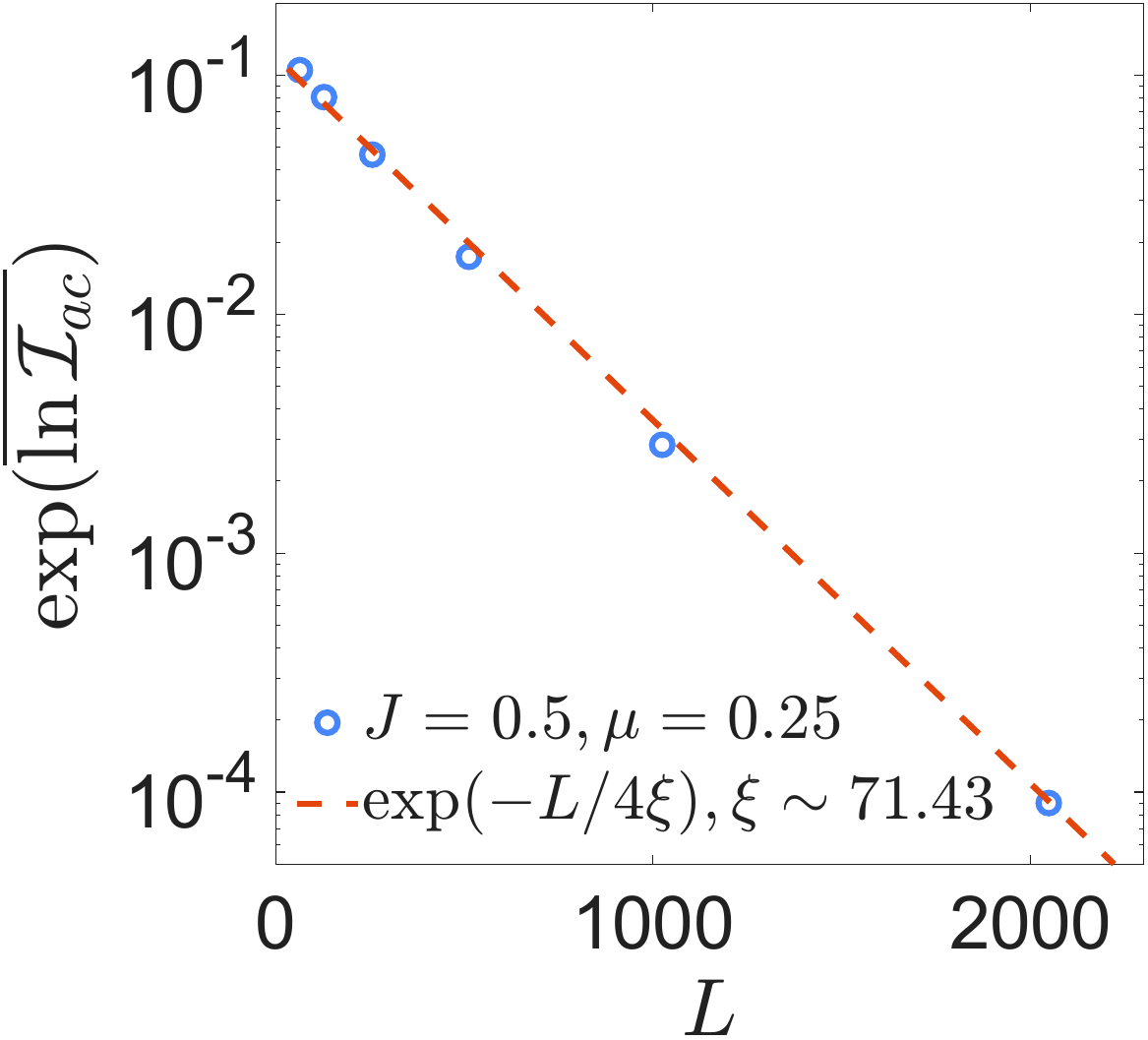} 
	\includegraphics[width=4cm]{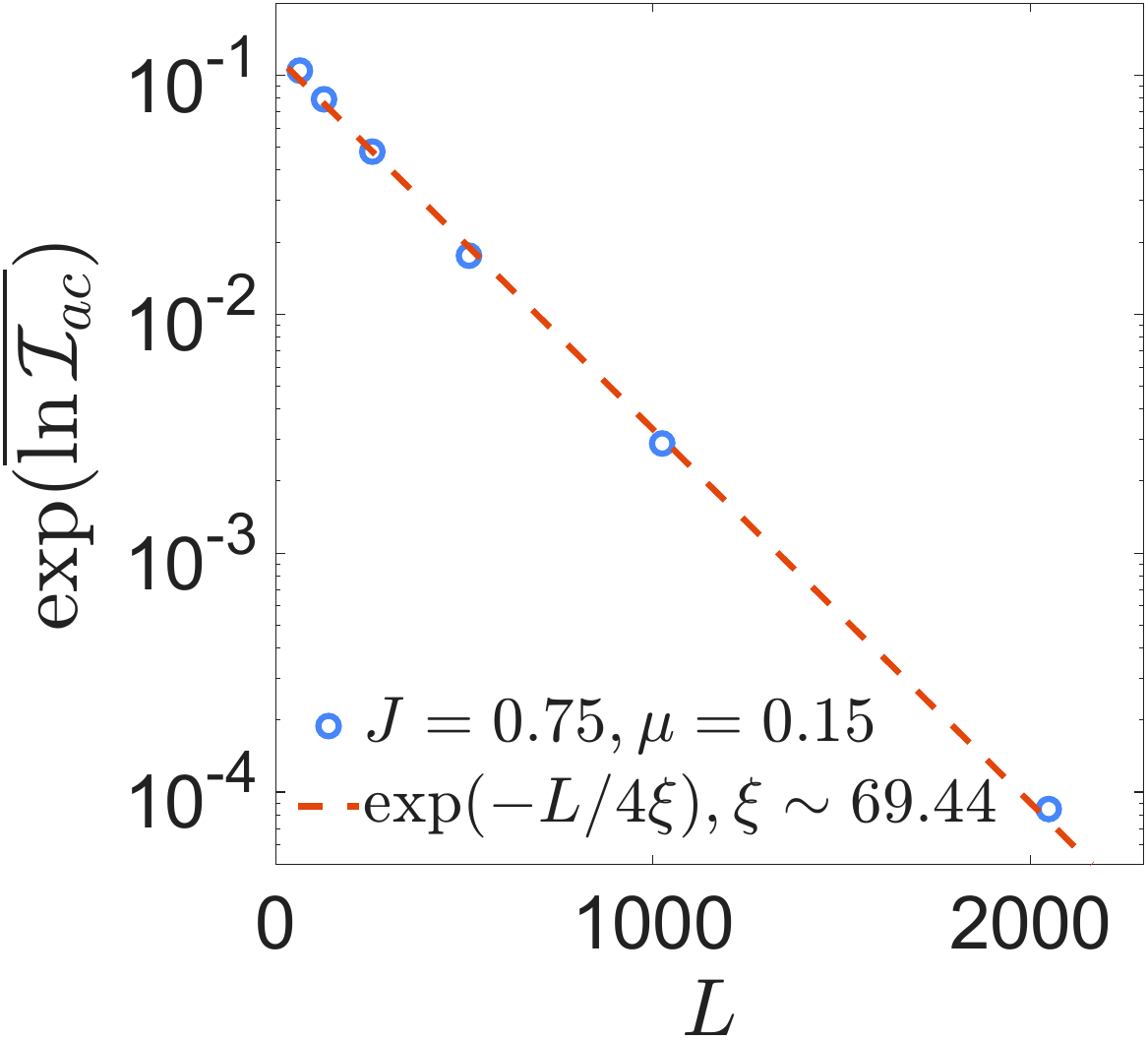}
	\includegraphics[width=4cm]{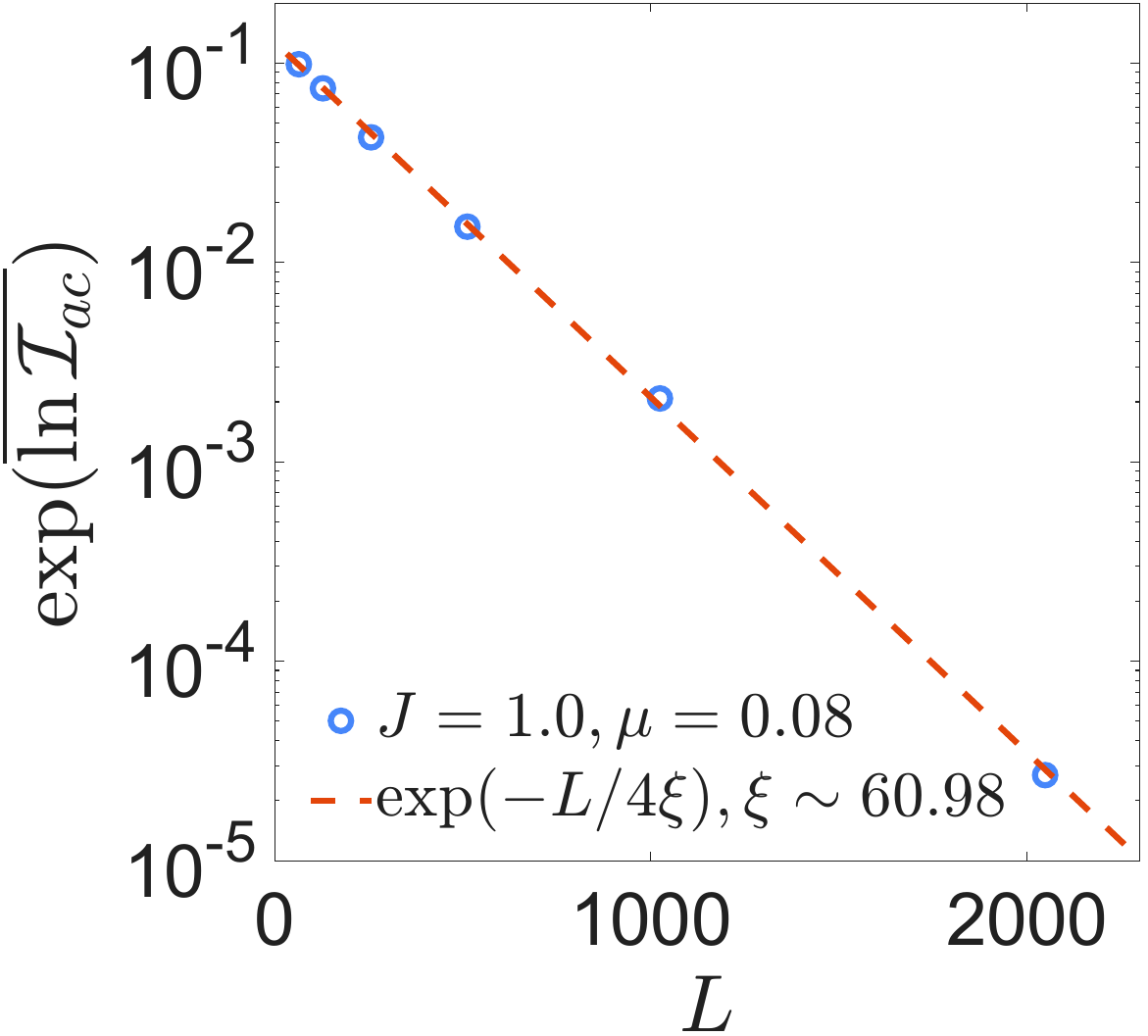}
    
	\includegraphics[width=4cm]{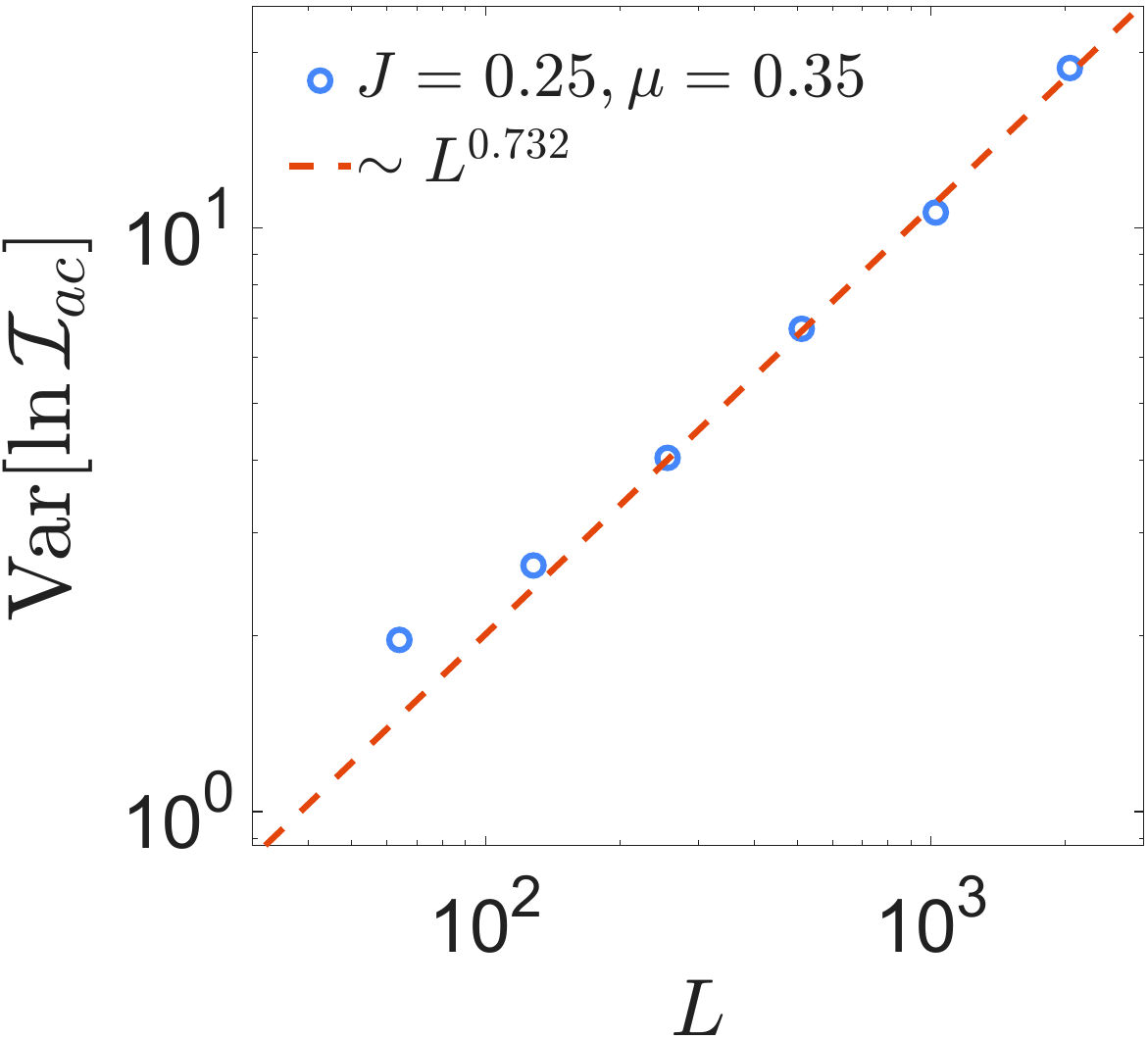} 
	\includegraphics[width=4cm]{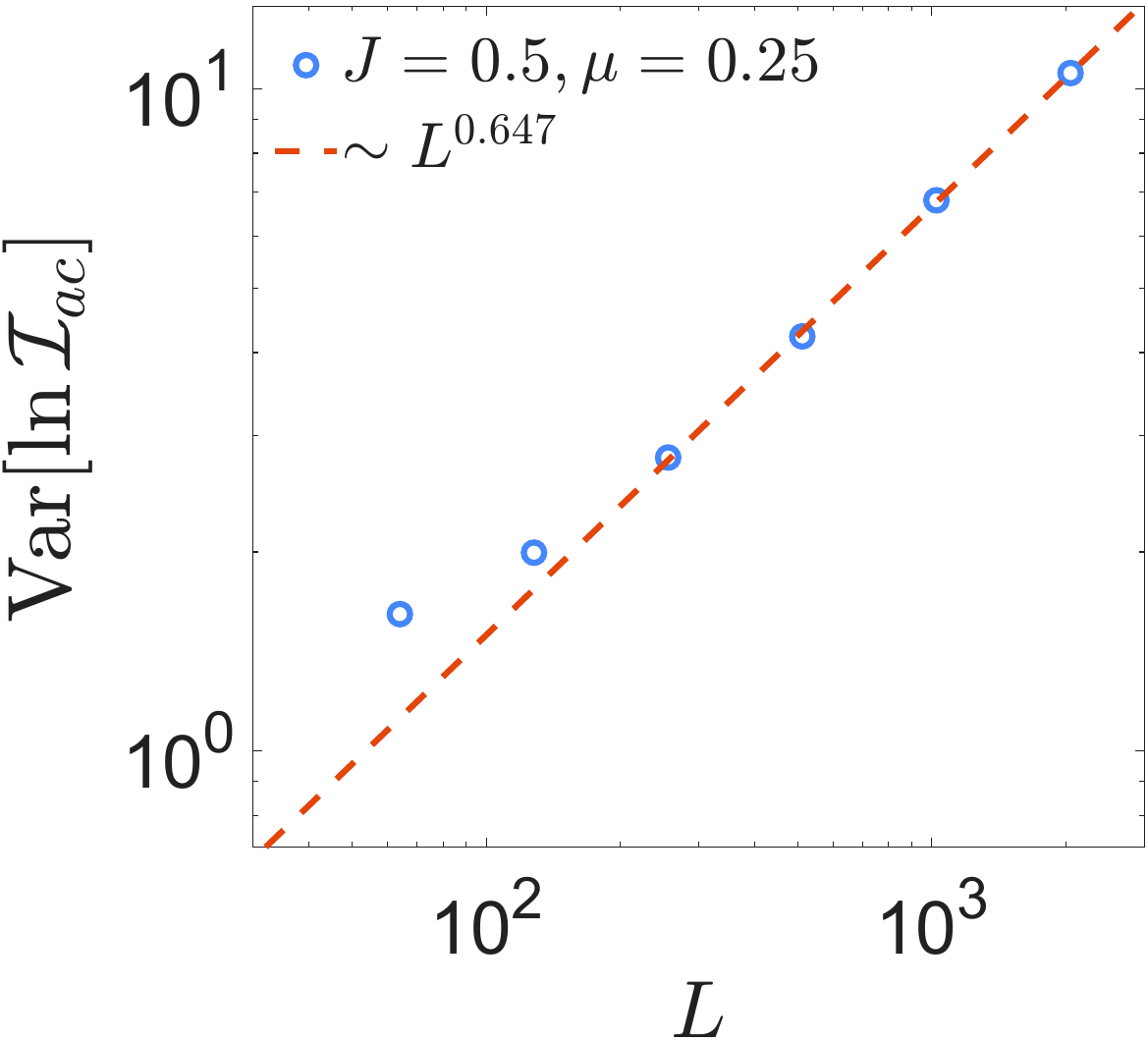}
	\includegraphics[width=4cm]{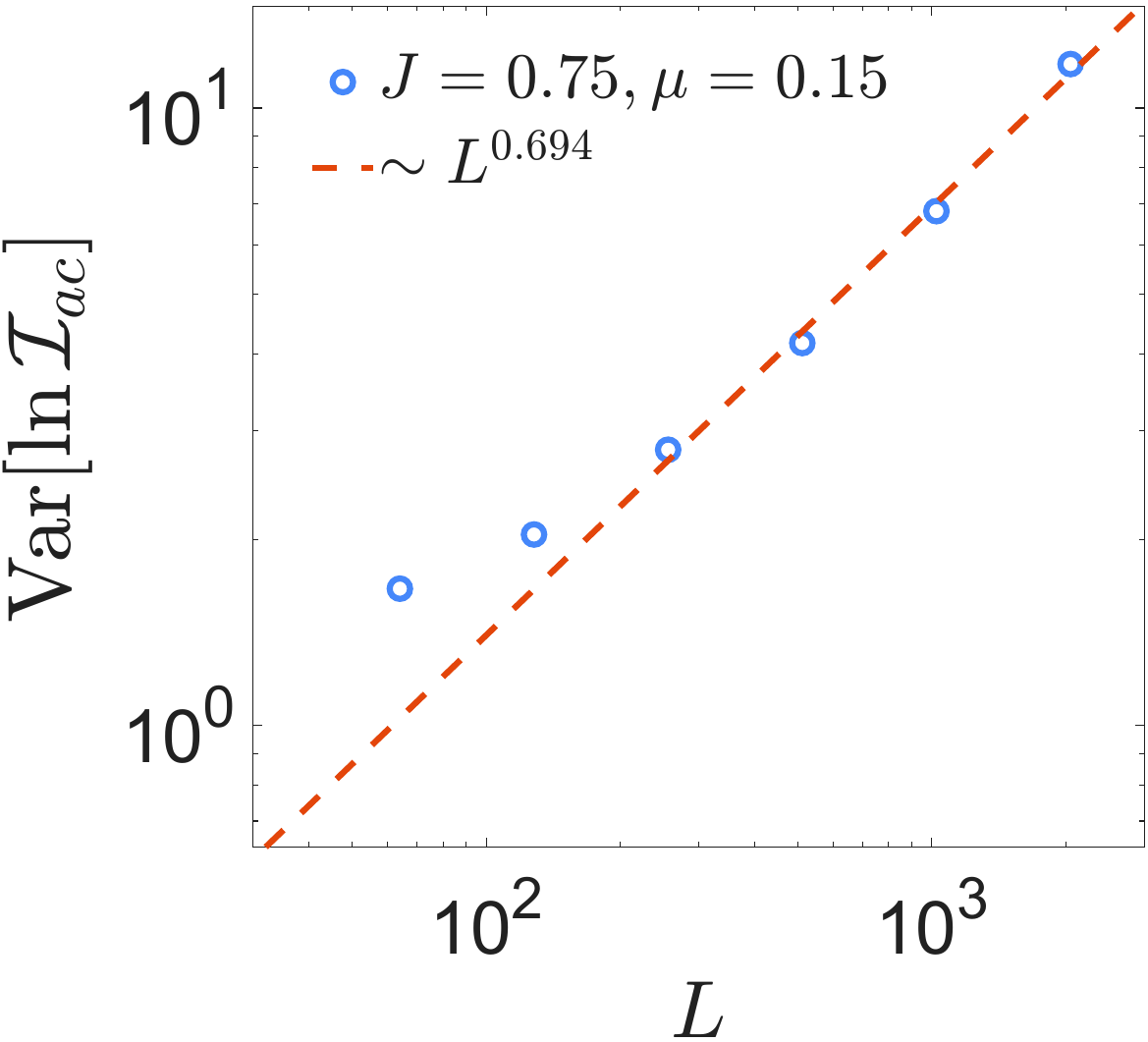}
	\includegraphics[width=4cm]{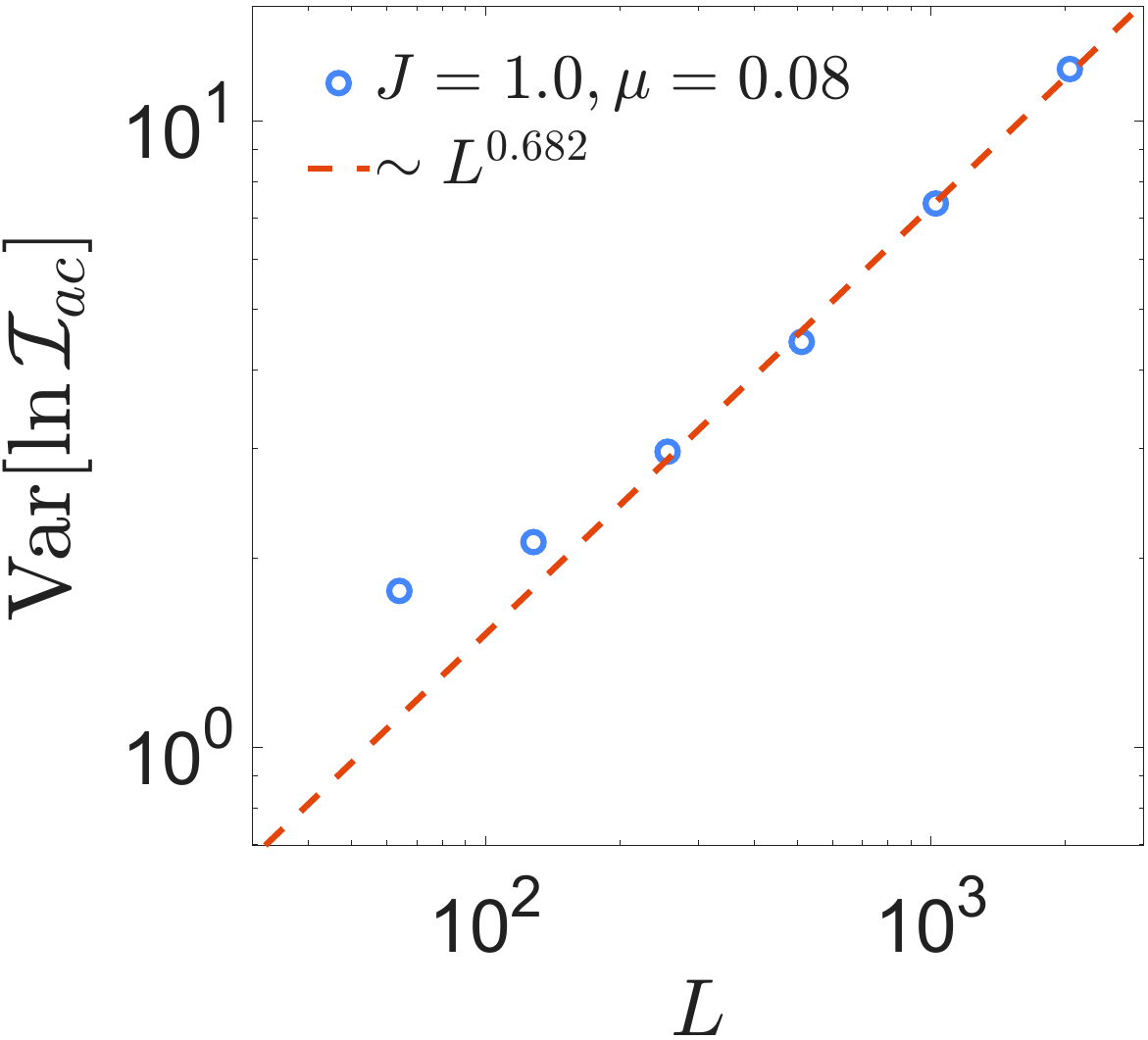}
 
	\caption{Characteristics of the 
     distribution of mutual information $\mathcal{I}_{ac}$ in several points in the localized phase of class DIII. The values of $J$ and $\mu$ are shown in each panel. The results are analogous to those for the localized phase of class D ($J=0$) shown in Fig.~12.
    {\it Upper row:} typical value $\mathcal{I}_{ac}^{\rm (typ)} = \exp(\overline{\ln \mathcal{I}_{ac}})$. The dashed lines are fits to
$\mathcal{I}_{ac}^{\rm (typ)} \sim \exp(-L/4\xi)$, yielding values of $\xi$ shown in the legends. 
     {\it Lower row:} variance of the logarithm of mutual information, with fits to $\text{Var}[\ln \mathcal{I}_{ac}] \sim L^\eta$. The obtained values of $\eta$ are shown in the legend. They are in the range $0.65 - 0.73$, supporting the conjecture that $\eta$ is determined by the KPZ theory, yielding $\eta=2/3$.
}\label{Fig:var_lnIac_vs_L_arealaw_com}
\end{figure}

Figure \ref{Fig:var_lnIac_vs_L_arealaw_com} presents characteristics of the distribution of logarithm of mutual information in the localized phase of class DIII, for $J=0.25$, 0.5, 0.75, and 1.0. The upper-row panels show the exponential decay of the typical value of 
the mutual information $\mathcal{I}_{ac}^{\rm (typ)} = \exp(\overline{\ln \mathcal{I}_{ac}})$. The lower panels demonstrate the power-law scaling of the 
variance of the logarithm of mutual information, $\text{Var}[\ln \mathcal{I}_{ac}] \sim L^\eta$. The resulting values of $\eta$ confirm the conjecture that this exponent is governed by the KPZ theory, implying that $\eta=2/3$. The data in this figure are analogous to the findings for the class-D ($J=0$) localized phase  which are presented in
Fig.~12.

%%%%%%%%%%%%%%%%%%%%%%%
%%%%%%%%%%%%%%%%%%%%%

\begin{figure}[!htbp]
		\centering
		\subfigure[]{\label{fig:SA_vs_t_vs_dt_mu0p5_0p1_J0_L64}
			\includegraphics[width=6cm]{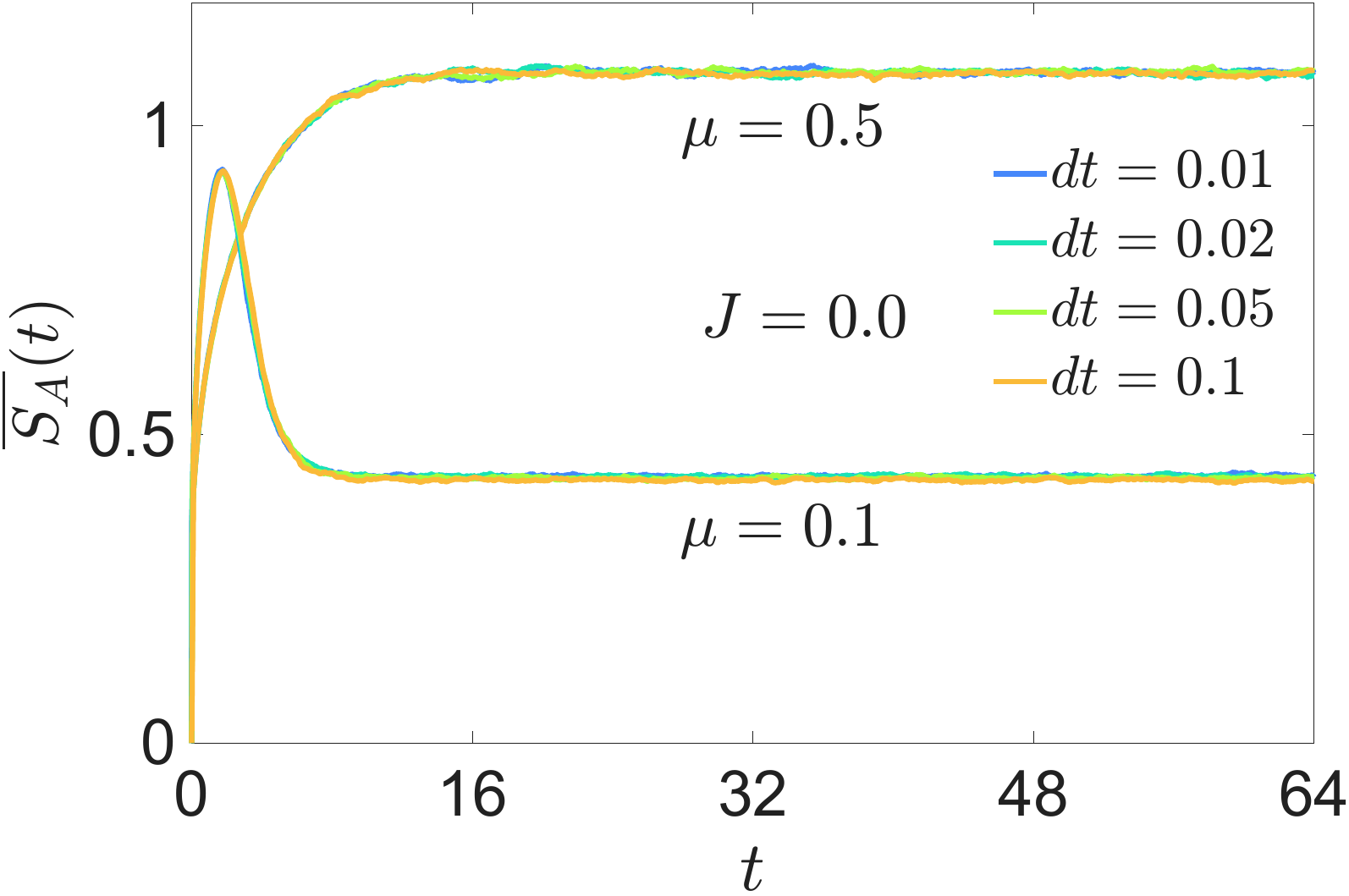} }
		\subfigure[]{\label{fig:SA_vs_t_vs_dt_mu0p5_0p1_J0p75_L64}
			\includegraphics[width=6cm]{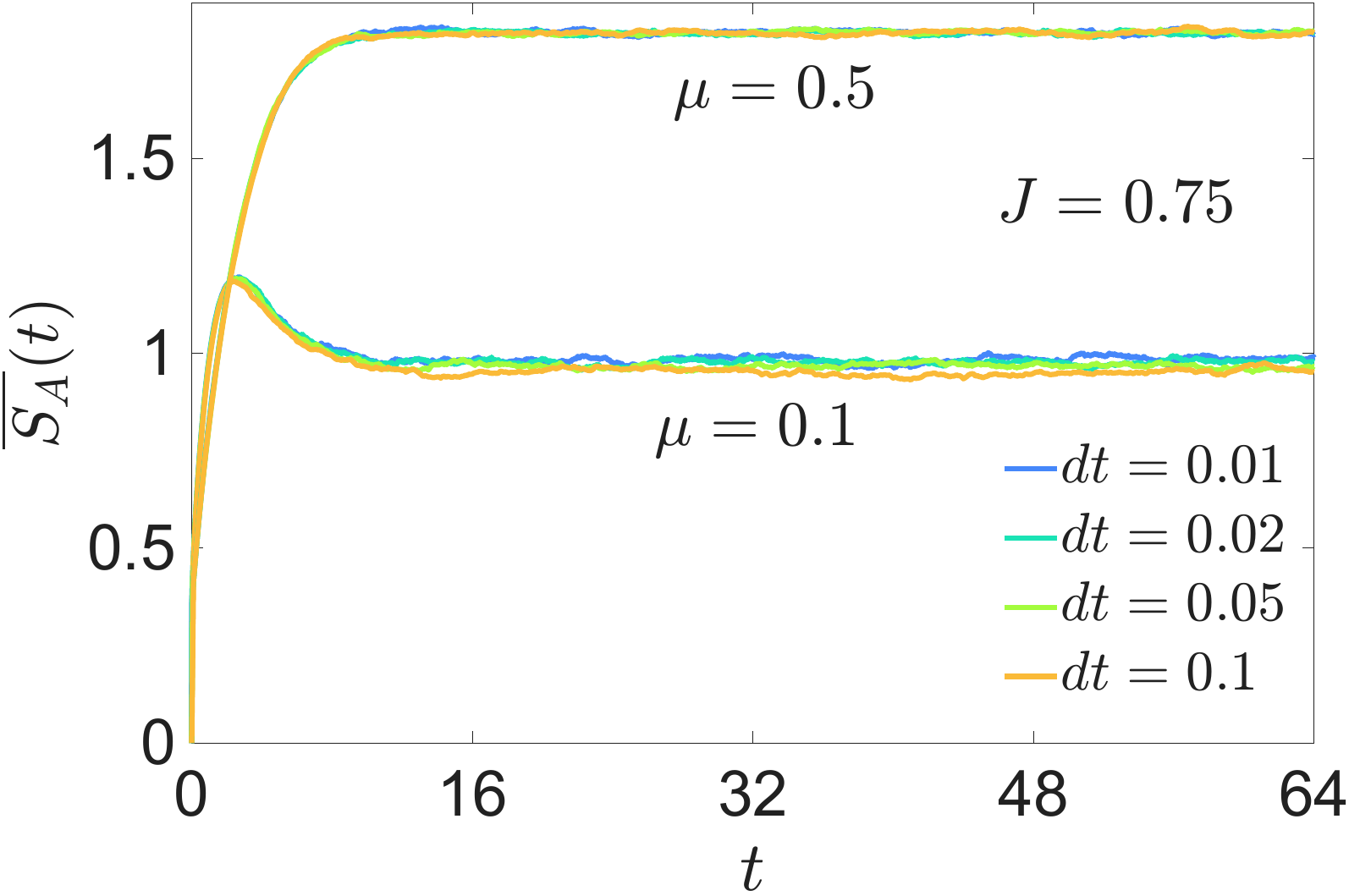} }
		\caption{
        Time evolution of the averaged half-chain entanglement entropy for different values of the time step $dt$ at measurement parameter $\mu = 0.1$ 
        and $\mu = 0.5$ for \subref{fig:SA_vs_t_vs_dt_mu0p5_0p1_J0_L64} class D ($J = 0$) and \subref{fig:SA_vs_t_vs_dt_mu0p5_0p1_J0p75_L64} class DIII ($J = 0.75$). The system size is $L=64$, and the results are averaged over 4096 quantum trajectories.	
		}\label{Fig:SA_vs_t}
	\end{figure}

Figure \ref{Fig:SA_vs_t} illustrates convergence of numerical data in the limit of a small time step $dt$ used for discretization of time evolution. Specifically, we show in this figure the evolution of the averaged half-chain entanglement entropy $\overline{S_A}(L)$ for different values of the time step $dt$ from $dt=0.01$ to $dt=0.1$ at two representative measurement strengths $\mu = 0.1$ and $\mu =0.5$, for both classes D ($J = 0$) and DIII ($J = 0.75$). It is seen that, for both symmetry classes, 
the time evolution is insensitive to the choice of $dt$ for $dt \leq 0.05$. 
We use $dt = 0.02$ throughout this work.
    
%%%%%%%%%%%%%%%%%%%%%%%%%%%%%%%%%%
%%%%%%%%%%%%%%%%%%%%%%%%%%%%%%%%%

\end{document}